\documentclass[11pt]{article}
\newcommand{\cmp}{Comm. Math. Phys.~}

\newcommand{\jmp}{J. Math. Phys.~}

\newcommand{\jpa}{J. Phys. A~}

\newcommand{\njp}{New. J. Phys.~}

\newcommand{\prl}{Phys. Rev. Lett.~}
\newcommand{\pra}{Phys. Rev. A~}

\newcommand{\pla}{Phys. Lett. A~}

\usepackage{appendix}
\usepackage{epstopdf}
\usepackage{xcolor}
\usepackage[T1]{fontenc}
\usepackage[sc]{mathpazo}
\usepackage{amsmath}
\usepackage{amssymb}
\usepackage{graphicx,color}
\usepackage{framed}
\usepackage{booktabs}
\usepackage{placeins}
\usepackage{mathtools}
\usepackage{multirow}
\usepackage{enumerate}
\usepackage{amsthm}% theorems and proofs
\usepackage{amsfonts,mathrsfs}
\usepackage{geometry} % allows easy specifying of the page layout
\usepackage{ifthen}

\usepackage[unicode=true,pdfusetitle, bookmarks=true,bookmarksnumbered=false,bookmarksopen=false, breaklinks=false,pdfborder={0 0 0},backref=false,colorlinks=false] {hyperref}
\hypersetup{
colorlinks,linkcolor=myurlcolor,citecolor=myurlcolor,urlcolor=myurlcolor}
\definecolor{myurlcolor}{rgb}{0,0,0.7}% Color highlighted for numbers in citations and theorems

\usepackage{color}

\newcommand{\blue}{\textcolor{blue}}

\newcommand{\proj}[1]{| #1\rangle\!\langle #1 |}

\usepackage{hyperref}
\hypersetup{pdfpagemode=UseNone}

\newcommand{\tinyspace}{\mspace{1mu}}

\newcommand{\op}[1]{\operatorname{#1}}

\newcommand{\abs}[1]{\left\lvert\tinyspace #1 \tinyspace\right\rvert}

\newcommand{\norm}[1]{\left\lVert\tinyspace #1 \tinyspace\right\rVert}

\renewcommand{\det}{\operatorname{det}}
\renewcommand{\t}{{\scriptscriptstyle\mathsf{T}}}

\newcommand{\sep}[1]{\setft{Sep}\left(#1\right)}

\newcommand{\rank}{\op{rank}}

\newcommand{\sign}{\op{sign}}

\def\sep{\mathrm{sep}}
\def\haar{\mathrm{Haar}}
\def\Res{\mathrm{Res}}

\def \dif {\mathrm{d}}
\def \diag {\mathrm{diag}}

\def\I{\mathbb{1}}

\def\zero{\mathbf{0}}

\def\bdlambda{\boldsymbol{\lambda}}

\def\bdomega{\boldsymbol{\omega}}
\def\bdsigma{\boldsymbol{\sigma}}
\def\ee{\mathrm{e}}

\newenvironment{mylist}[1]{\begin{list}{}{
    \setlength{\leftmargin}{#1}
    \setlength{\rightmargin}{0mm}
    \setlength{\labelsep}{2mm}
    \setlength{\labelwidth}{8mm}
    \setlength{\itemsep}{0mm}}}
    {\end{list}}

\def\ot{\otimes}

\newcommand{\iinner}[2]{\langle #1 | #2\rangle}
\newcommand{\out}[2]{| #1\rangle\langle #2 |}
\newcommand{\Inner}[2]{\left\langle #1 , #2\right\rangle}
\newcommand{\Innerm}[3]{\left\langle #1 \left| #2 \right| #3 \right\rangle}

\newcommand{\Herm}{\mathrm{Herm}}

\newcommand{\pa}[1]{(#1)}
\newcommand{\Pa}[1]{\left(#1\right)}

\newcommand{\Br}[1]{\left[#1\right]}
\newcommand{\set}[1]{\{#1\}}
\newcommand{\Set}[1]{\left\{#1\right\}}

\newcommand{\bra}[1]{\langle#1|}

\newcommand{\ket}[1]{|#1\rangle}

\DeclareMathOperator{\trace}{Tr}
\newcommand{\ptr}[2]{\trace_{#1}\pa{#2}}
\newcommand{\Ptr}[2]{\trace_{#1}\Pa{#2}}
\newcommand{\tr}[1]{\ptr{}{#1}}
\newcommand{\Tr}[1]{\Ptr{}{#1}}

\newcommand{\Abs}[1]{\left|\tinyspace#1\tinyspace\right|}

\def\cE{\mathcal{E}}
\def\cG{\mathcal{G}}\def\cH{\mathcal{H}}\def\cI{\mathcal{I}}\def\cJ{\mathcal{J}}
\def\cM{\mathcal{M}}\def\cN{\mathcal{N}}\def\cO{\mathcal{O}}
\def\cR{\mathcal{R}}
\def\cV{\mathcal{V}}\def\cX{\mathcal{X}}

\def\bU{\mathbf{U}}

\def\bsA{\boldsymbol{A}}\def\bsB{\boldsymbol{B}}\def\bsD{\boldsymbol{D}}\def\bsE{\boldsymbol{E}}
\def\bsG{\boldsymbol{G}}\def\bsH{\boldsymbol{H}}
\def\bsK{\boldsymbol{K}}\def\bsM{\boldsymbol{M}}\def\bsO{\boldsymbol{O}}
\def\bsS{\boldsymbol{S}}\def\bsT{\boldsymbol{T}}
\def\bsU{\boldsymbol{U}}\def\bsV{\boldsymbol{V}}\def\bsW{\boldsymbol{W}}\def\bsX{\boldsymbol{X}}

\def\bsa{\boldsymbol{a}}\def\bsb{\boldsymbol{b}}\def\bse{\boldsymbol{e}}

\def\bsu{\boldsymbol{u}}\def\bsv{\boldsymbol{v}}\def\bsx{\boldsymbol{x}}\def\bsy{\boldsymbol{y}}

\def\rB{\mathrm{B}}\def\rD{\mathrm{D}}

\def\rO{\mathrm{O}}
\def\rS{\mathrm{S}}
\def\rU{\mathrm{U}}

\def\sC{\mathscr{C}}\def\sD{\mathscr{D}}

\def\sK{\mathscr{K}}\def\sL{\mathscr{L}}
\def\sQ{\mathscr{Q}}\def\sR{\mathscr{R}}

\def\S{\textsf{S}}

\def\bbC{\mathbb{C}}\def\bbE{\mathbb{E}}

\def\bbQ{\mathbb{Q}}\def\bbR{\mathbb{R}}

\def\bbZ{\mathbb{Z}}

\newtheorem{thrm}{Theorem}[section]
\newtheorem{lem}[thrm]{Lemma}
\newtheorem{prop}[thrm]{Proposition}
\newtheorem{cor}[thrm]{Corollary}
\theoremstyle{definition}
\newtheorem{definition}[thrm]{Definition}
\newtheorem{remark}[thrm]{Remark}

\numberwithin{equation}{section}

\newcounter{questionnumber}

\newcommand{\Psep}{P_{\mathrm{sep}}}                      % separability probability on an orbit
\newcommand{\PI}{P_{\mathrm{I}}}
\newcommand{\PII}{P_{\mathrm{II}}}
\newcommand{\PIII}{P_{\mathrm{III}}}
\newcommand{\rmd}{\mathrm{d}}
\newcommand{\PT}{{\scriptscriptstyle\mathsf{T}_B}}                   % partial transpose
\newcommand{\arccosh}{\operatorname{arccosh}}

\newcommand{\sgn}{\operatorname{sgn}}
\newcommand{\Real}{\operatorname{Re}}

\newcommand{\figplaceholder}[2]{%
  \IfFileExists{figures/#1}{\includegraphics[width=#2]{figures/#1}}%
  {\fbox{\parbox[c][0.28\textheight][c]{#2}{\centering\small Figure file \texttt{\detokenize{#1}} not yet generated.}}}}

\begin{document}

%====================================================================================================%
\title{\Large \bf Separability probability of two-qubit states with a fixed spectrum}
%====================================================================================================%

\author{\blue{Lin Zhang}\footnote{E-mail: godyalin@163.com}\\
{\it \small School of Mathematical Sciences, Hangzhou Dianzi University, Hangzhou 310018, China}}

\date{}

\maketitle

\begin{abstract}
We determine the probability $\Psep(\Lambda)$ that a two-qubit state with prescribed spectrum $\Lambda$ is separable when its eigenbasis is drawn from the Haar measure. For every spectrum, $\Psep$ is an explicit elementary function of the eigenvalues. It is a sum of one universal term for each choice of a distinguished pair of eigenvalues, built from four polynomials and switched on by the discriminant of a quadratic equation, and the absolutely separable region is exactly the region in which no term is active. The proof writes the derivative of $\Psep$ along a common shift of the eigenvalues as the jump of an averaged resolvent across the real axis and evaluates it with Gaussian integration and the Harish-Chandra--Itzykson--Zuber integral. The jump then reduces, for each pair of eigenvalues, to a one-dimensional rational integral whose interval of integration is nonempty exactly when the discriminant is positive; the finite algebraic identities involved are verified by exact computation. The closed form gives a new derivation of the Hilbert--Schmidt separability probability $8/33$, proves the rational values conjectured for the induced measures with ancilla dimension up to $20$.
\end{abstract}

\newpage\tableofcontents\newpage
%===================================================%
\section{Introduction}\label{sec:intro}
%===================================================%

How likely is a randomly chosen mixed state of a composite system to be separable? Since the question was posed by \.{Z}yczkowski \emph{et al}~\cite{Zyczkowski1998,Zyczkowski1999}, the probability of separability has been studied for many measures on the set of density matrices~\cite{Slater1999,Szarek2005,Szarek2006,Aubrun2014,Horodecki2009,BengtssonZyczkowski2017}. For the two-qubit system and the Hilbert--Schmidt measure, a long series of numerical and semi-analytical studies~\cite{Slater2007,SlaterDunkl2012,Slater2013,SlaterDunkl2015b,FeiJoynt2016,Slater2018}, including Monte Carlo sampling of the state space~\cite{Shang2015,Seah2015}, pointed to the value $8/33$. This value was recently established by Huong and Khoi~\cite{HuongKhoi2024}; see also the self-contained account of Zhang \emph{et al}~\cite{ZhangJiangXie2025}. Their argument conditions on the reduced state of one qubit: Milz and Strunz observed that the separability probability of the states with a fixed reduced state does not depend on that reduced state~\cite{MilzStrunz2015}, Lovas and Andai proved this~\cite{LovasAndai2017}, and the remaining volume can then be computed with the Duistermaat--Heckman measure.

In this paper, we condition on the global spectrum instead. Fix $\Lambda=(\lambda_1,\lambda_2,\lambda_3,\lambda_4)$ and let the eigenbasis of the state be a Haar-random unitary frame. The probability
\begin{equation}\label{eq:Pdef-intro}
\Psep(\Lambda)=\Pr\Set{\bsU\in\rU(4):\bsU\Lambda \bsU^\dagger\ \text{is separable}}
\end{equation}
is a function on the simplex of spectra. Unlike the Hilbert--Schmidt separability probability at a fixed reduced state, which is a constant~\cite{LovasAndai2017}, it depends on $\Lambda$; in exchange, it determines the separability probability of every unitarily invariant ensemble at once (Section~\ref{sec:ensembles}). It also has a direct physical reading. The spectrum of a state is invariant under global unitary transformations, whereas separability refers to a particular factorization of the Hilbert space; a global unitary is equivalent to a change of the tensor-product structure~\cite{Zanardi2001,Zanardi2004,Thirring2011}. Thus $\Psep(\Lambda)$ is the fraction of tensor-product structures, chosen uniformly, with respect to which a state of spectrum $\Lambda$ is separable. More generally, the spectrum fixes the mixedness of a state, and mixedness limits the quantum resources that a state can carry; for coherence, this limit takes the form of trade-off relations between coherence and mixedness~\cite{Che2023}.

Two extreme cases are known. The set $\Set{\Lambda:\Psep(\Lambda)=1}$ is the set of absolutely separable spectra~\cite{KusZyczkowski2001}; for two-qubit states, this set is characterized by the inequality $\lambda_1\leqslant\lambda_3+2\sqrt{\lambda_2\lambda_4}$ of Verstraete, Audenaert and De Moor~\cite{Verstraete2001}, where $\lambda_1\geqslant\lambda_2\geqslant\lambda_3\geqslant\lambda_4\geqslant0$, see also~\cite{IshizakaHiroshima2000,GurvitsBarnum2002,Hildebrand2007,Johnston2013,Arunachalam2015,Jivulescu2015,SerranoEnsastiga2023}. States of rank at most two have $\Psep=0$. Between these extremes, $\Psep$ is elementary for a few highly degenerate spectra (Section~\ref{sec:families}); otherwise it has been studied numerically~\cite{Zyczkowski1999,Slater2009}. For the restricted class of $X$-states, the separable states have been classified according to the degeneracies of the spectrum~\cite{KhvedelidzeTorosyan2016}. Slater~\cite{Slater2009} emphasized the value of separability functions parameterized by the eigenvalues: every unitarily invariant ensemble of density matrices has Haar-distributed eigenvectors, so its separability probability is the average of $\Psep(\Lambda)$ over its eigenvalue density~\cite{Hall1998,ZyczkowskiSommers2001,SommersZyczkowski2003}. This includes the Bures measure and the other measures induced by monotone metrics~\cite{Slater2021}. On the same orbits, the distribution of the reduced spectra is known exactly~\cite{Christandl2014,Zhang2026}, as are the average linear entropy of a subsystem~\cite{ZhangXiang2017} and, through the Duistermaat--Heckman measure, the spectral density of mixtures of states drawn from given orbits~\cite{ZhangJiangWu2019}; the distribution of separability is the subject of the present work. For random states of large dimension, the spectrum of the partial transpose converges to explicit limit laws, such as a shifted semicircular distribution~\cite{Aubrun2012,BanicaNechita2013}; the present results concern the opposite regime of two-qubit states with a fixed spectrum. Our results are the following.
\paragraph{A closed form for all spectra.} For every full-rank spectrum, $\Psep$ is given by an explicit formula (Theorem~\ref{thm:general}). Each of the six partitions of the eigenvalues into a distinguished pair and a complementary pair contributes one term, built from four universal polynomials and from the roots of a quadratic equation. A term is switched on when the discriminant of its quadratic becomes positive, and the region in which no term is active is exactly the absolutely separable region (Proposition~\ref{prop:AS}). The rank-three formula (Corollary~\ref{cor:rank3}) and the formula for rank-three spectra with a repeated eigenvalue (Corollary~\ref{cor:ray}) are limits of the full-rank one.
\paragraph{Method.} Along the common shift $\Lambda\mapsto\Lambda+t(1,1,1,1)$, the derivative of $\Psep$ is the jump across the real axis of the averaged resolvent of the partial transpose. Gaussian integration, a reduction to the Schmidt form of an auxiliary vector and the Harish-Chandra-Itzykson-Zuber (HCIZ) integral~\cite{HarishChandra1957,ItzyksonZuber1980} reduce this resolvent to a one-dimensional integral over a Schmidt parameter of $24$ Weyl terms. The jump comes only from logarithms of quadratic polynomials in the Schmidt parameter, and the discriminant of the quadratic belonging to a pair of eigenvalues is exactly the discriminant that switches the pair term on. The remaining integrals are rational and integrate to the pair terms (Section~\ref{sec:proof-general}).
\paragraph{Structure.} $\Psep$ is real analytic on full-rank spectra with distinct eigenvalues away from the switching surfaces and the surface $\lambda_1=\lambda_2+\lambda_3+\lambda_4$. At a generic point of a switching surface, the pair term switches on with the power $\frac72$ of its discriminant, and across $\lambda_1=\lambda_2+\lambda_3+\lambda_4$, the formula has a term proportional to $\delta^3\log\abs{\delta}$ (Corollary~\ref{cor:structure}). For rank-three spectra with a repeated eigenvalue, the two branch points of the formula of Corollary~\ref{cor:ray} switch on with exponent $\frac52$.
\paragraph{Ensemble averages.} Averaged over the Hilbert--Schmidt measure, the closed form gives $\frac8{33}$, the value established by Huong and Khoi~\cite{HuongKhoi2024}. Zhang \emph{et al} \cite{ZhangJiangXie2025} subsequently provided a self-contained proof of this result. For the measures induced by partial trace~\cite{ZyczkowskiSommers2001} it gives, for ancilla dimensions $K=3,\dots,20$, exactly the rational values conjectured by Slater and Dunkl~\cite{SlaterDunkl2015},
$$
1-3(2K^2-2K+1) C_{K-1}\binom{3K}{K}^{-1}
$$
with $C_n:=\frac1{n+1}\binom{2n}{n}$ the $n$th Catalan numbers.

The paper is organized as follows. Section~\ref{sec:prelim} fixes the setting, states the determinant and polygon criteria, and introduces the pair partitions, their discriminants and the region types they define, together with the spectra for which $\Psep$ is elementary. Section~\ref{sec:results} states the results: the full-rank closed form (Theorem~\ref{thm:general}), its rank-three and repeated-eigenvalue corollaries, the analytic structure of the formula, the distribution of the negativity, and the averages over unitarily invariant ensembles. Section~\ref{sec:proof-general} proves the theorem and, at its end, the corollaries. Section~\ref{sec:discussion} collects the open problems.

The appendices carry the auxiliary material, so that the main text contains nothing but statements and the proof of Theorem~\ref{thm:general} and of its corollaries. Appendix~\ref{app:aabb} treats the spectrum with two twofold degenerate eigenvalues; Appendix~\ref{app:equivalence} shows that the two forms of Theorem~\ref{thm:general} are equivalent; Appendix~\ref{app:hciz} collects the analytic lemmas on the integrability of the jump, on constancy along the shift and on continuity in the spectrum; Appendix~\ref{app:3rdDFO} evaluates the third-order differential operator that produces Lemma~\ref{lem:radial}; Appendix~\ref{app:sharp} proves the sharp alternant behind Lemma~\ref{lem:block}; Appendix~\ref{app:certs} lists the exact certificates together with the protocol by which each finite identity of Section~\ref{sec:proof-general} is checked; Appendix~\ref{app:construction} describes how the closed forms were first found; Appendix~\ref{app:local} gives local expansions of the rank-three formula, which serve as independent checks; Appendix~\ref{app:ensembles} computes the ensemble averages and the value $8/33$.

%===================================================%
\section{Preliminaries}\label{sec:prelim}\label{sec:setting}
%===================================================%

This section fixes the notation. We introduce the separability probability on a unitary orbit and the two equivalent criteria for two-qubit separability (Sections~\ref{sec:orbit} and~\ref{sec:polygon}), the combinatorial data attached to a spectrum, namely the pair partitions, their discriminants and the region types they define (Section~\ref{sec:partitions}), and the spectra for which $\Psep$ is elementary (Section~\ref{sec:families}).

%---------------------------------------------------%
\subsection{Separability probability on a unitary orbit}\label{sec:orbit}
%---------------------------------------------------%

Let $\Lambda=(\lambda_1,\lambda_2,\lambda_3,\lambda_4)$ with $\lambda_1\geqslant\lambda_2\geqslant\lambda_3\geqslant\lambda_4\geqslant0$ and $\sum_i\lambda_i=1$, and let
\begin{equation}
\rho_{\bsU,\Lambda}=\bsU\diag(\Lambda)\bsU^\dagger,\qquad \bsU\in\rU(4)\ \text{Haar distributed},
\end{equation}
be a random point of the unitary orbit of $\diag(\Lambda)$ on $\bbC^2\ot\bbC^2$. We write $\rho^\PT$ for the partial transpose with respect to the second qubit. For a two-qubit state is separable if and only if $\rho^\PT\succeq\zero$~\cite{Peres1996,Horodecki1996}, so
\begin{eqnarray}\label{eq:Pdef}
P_{\sep}(\Lambda)=\Pr\Set{\bsU\in\rU(4):\rho_{\bsU,\Lambda}^\PT\succeq\zero}=\mu_{\haar}\Set{\bsU\in\rU(4):\rho_{\bsU,\Lambda}^\PT\succeq\zero},
\end{eqnarray}
where $\mu_{\haar}$ is the normalized Haar measure (i.e., uniform probability measure) over the unitary group $\rU(4)$. \emph{According to Eq.~\eqref{eq:Pdef}, the function $\Psep$ is symmetric in the eigenvalues, and we extend it to unnormalized spectra by $\Psep(c\Lambda)=\Psep(\Lambda)$ for $c>0$}. The partial transpose of a two-qubit state has at most one negative eigenvalue~\cite{SanperaTarrachVidal1998}, so that
\begin{equation}\label{eq:det-criterion}
\rho\ \text{separable}\iff\det\Pa{\rho^\PT}\geqslant0
\end{equation}
\cite{Augusiak2008} (this also follows from Proposition~\ref{prop:polygon} below), and
$$
\Psep(\Lambda)=\Pr\Set{\bsU\in\rU(4):\det\Pa{\rho_{\bsU,\Lambda}^\PT}\geqslant0}.
$$

%---------------------------------------------------%
\subsection{Wootters roots and the polygon criterion}\label{sec:polygon}
%---------------------------------------------------%

Let $\widetilde\rho=(\sigma_y\ot\sigma_y)\,\rho^*(\sigma_y\ot\sigma_y)$ and let $r_1\geqslant r_2\geqslant r_3\geqslant r_4\geqslant0$ be the square roots of the eigenvalues of $\rho\widetilde\rho$, so that the concurrence is $\max(0,r_1-r_2-r_3-r_4)$~\cite{HillWootters1997,Wootters1998}. The determinant in~\eqref{eq:det-criterion} has a simple expression in terms of these roots.

\begin{prop}\label{prop:polygon}
For every two-qubit density matrix $\rho$, with $X=\Tr{\rho\widetilde\rho}=\sum^4_{i=1}r_i^2$, $Y=\Tr{(\rho\widetilde\rho)^2}=\sum^4_{i=1}r_i^4$ and $p=\frac12\sum^4_{i=1}r_i$,
\begin{eqnarray}\label{eq:polygon}
16\det\Pa{\rho^\PT}=X^2-2Y+8\det\Pa{\rho}=16\prod_{i=1}^4(p-r_i).
\end{eqnarray}
\end{prop}

\begin{proof}
The first equality $16\det(\rho^\PT)=\Pa{\Tr{\rho\widetilde\rho}}^2-2\Tr{(\rho\widetilde\rho)^2}+8\det(\rho)$ holds for any two-qubit state $\rho$, which can be checked using \cite[Lemmas C1 and C2]{ZhangXieTao2025}. For the second,
\begin{eqnarray*}
r_1r_2r_3r_4&=&\sqrt{\det(\rho)\det(\widetilde\rho)}=\det(\rho), \\
\prod^4_{i=1}\Pa{\sum^4_{j=1}r_j-2r_i}&=&2\sum_{1\leqslant i<j\leqslant4}r_i^2r_j^2-\sum^4_{i=1}r_i^4+8\prod^4_{i=1}r_i=X^2-2Y+8\prod^4_{i=1}r_i.
\end{eqnarray*}
This completes the proof.
\end{proof}

The right-hand side of~\eqref{eq:polygon} has the form of Brahmagupta's formula\footnote{Brahmagupta's formula states that the area
$A$ of a cyclic quadrilateral (a four-sided polygon whose vertices all lie on a single circle) with side lengths $l_1,l_2,l_3,l_4$ is given by:
$A=\sqrt{(s-l_1)(s-l_2)(s-l_3)(s-l_4)}$, where $s=\frac12\sum^4_{k=1}l_k$ is the \emph{semiperimeter} of the quadrilateral.} for the area of a cyclic quadrilateral with sides $r_1,\dots,r_4$. Since at most one factor $p-r_i$ can be negative, namely $p-r_1$, the proposition gives
\begin{equation}\label{eq:polygon-criterion}
\rho\ \text{separable}\iff r_1\leqslant r_2+r_3+r_4 ,
\end{equation}
in agreement with the vanishing of the concurrence. On an orbit $\det(\rho)=\prod^4_{i=1}\lambda_i$ is fixed, so
$$
P_{\sep}(\Lambda)=\Pr\Set{\bsU\in\rU(4):2Y-X^2\leqslant8\textstyle\prod^4_{i=1}\lambda_i}
$$
is the distribution function of a single scalar. For a rank-three spectrum $r_4=0$, and~\eqref{eq:polygon} reduces to Heron's formula: $\Psep(a,b,c,0)$ is the probability that the three nonzero Wootters roots are the sides of a triangle.

\begin{remark}\label{rem:COE}
In the magic basis~\cite{HillWootters1997}, the spin flip is complex conjugation, $\widetilde\rho=\overline\rho$, and the Wootters roots of $\rho_{\bsU,\Lambda}$ are the singular values of $\sqrt\Lambda\bsU^{\t}\bsU\sqrt\Lambda$. For Haar-distributed $\bsU$, the symmetric unitary matrix $\bsS:=\bsU^{\t}\bsU$ is distributed according to the circular orthogonal ensemble (COE), so $\Psep(\Lambda)$ is a statement about the singular values of a COE matrix weighted by $\sqrt\Lambda$ on both sides.
\end{remark}

\begin{remark}\label{rem:moments}
The partial-transpose moments $p_k=\tr{(\rho^\PT)^k}$ satisfy $p_1=1$ and $p_2=\tr{\rho^2}=\sum^4_{i=1}\lambda_i^2$, and Newton's identity gives $24\det\Pa{\rho^\PT}=1-6p_2+3p_2^2+8p_3-6p_4$. On a fixed orbit, separability is therefore a half-plane condition on $(p_3,p_4)$; these moments are accessible by randomized measurements~\cite{Elben2020,YuImaiGuhne2021,Zhang2023}. More generally, when one subsystem is a qubit, the Bargmann invariants built from the state and its marginals determine the full spectrum of the partial transpose~\cite{ZhangXie2026}.
\end{remark}

%---------------------------------------------------%
\subsection{Pair partitions, discriminants and region types}\label{sec:partitions}
%---------------------------------------------------%

Everything in the closed form of Section~\ref{sec:results} is indexed by the six ways of splitting the spectrum into a \emph{distinguished pair} and a \emph{complementary pair}. We introduce this data here, together with the elementary fact that decides which of the six terms are active. Throughout this subsection, $\bdlambda=(\lambda_1,\lambda_2,\lambda_3,\lambda_4)$ is a vector with $\lambda_1\geqslant\lambda_2\geqslant\lambda_3\geqslant\lambda_4\geqslant0$, and for a pair partition $\sigma=(ij|kl)$ we write
$$
(R,S,P,Q)=(\lambda_i,\lambda_j,\lambda_k,\lambda_l)\qquad(R>S,\ P>Q),
$$
so that $\set{R,S}$ is the distinguished pair and $\set{P,Q}$ the complementary one.

A \emph{pair partition} $\sigma=(ij|kl)$ splits $\set{1,2,3,4}$ into $\set{i,j}$ with $i<j$ and $\set{k,l}$ with $k<l$; the pair $\set{i,j}$ is distinguished, so there are six pair partitions
$$
\frak P:=\Set{(12|34),(13|24),(14|23),(23|14),(24|13),(34|12)}.
$$
To each pair partition $\sigma=(ij|kl)\in\frak P$, we associate the quadratic equation, discriminant and root
\begin{eqnarray}\label{eq:quadratic4}
\begin{cases}
\tau^2-(\lambda_i-\lambda_j)\tau+\lambda_k\lambda_l=0,\\
\Delta_\sigma(\bdlambda)=(\lambda_i-\lambda_j)^2-4\lambda_k\lambda_l,\\
\tau_\sigma(\bdlambda)=\tfrac12(\lambda_i-\lambda_j+\sqrt{\Delta_\sigma(\bdlambda)}),
\end{cases}
\end{eqnarray}
where $\tau_\sigma(\bdlambda)$ is chosen as follows:
\begin{itemize}
\item when the roots are complex, it is the root satisfying $\Im(\tau_\sigma(\bdlambda))=\frac12\sqrt{-\Delta_\sigma}>0$;
\item when the roots are real, it is the larger root.
\end{itemize}

The six discriminants decide both the geometry and the formula: the term of $\sigma$ is active exactly when $\Delta_\sigma(\bdlambda)>0$, and no term is active exactly on the absolutely separable region. The first statement is the content of Theorem~\ref{thm:general} and is proved in Section~\ref{sec:proof-general}; the second is elementary.

\begin{prop}\label{prop:AS}
For $\lambda_1\geqslant\lambda_2\geqslant\lambda_3\geqslant\lambda_4\geqslant0$, all six discriminants satisfy $\Delta_\sigma\leqslant0$ if and only if $\Delta_{(13|24)}\leqslant0$, that is, if and only if $\Lambda$ is absolutely separable~\eqref{eq:AS}.
\end{prop}

\begin{proof}
Recall that for a pair partition $\sigma=(ij|kl)\in\frak P$, $\Delta_\sigma=(\lambda_i-\lambda_j)^2-4\lambda_k\lambda_l$. Assume $\lambda_1\geqslant\lambda_2\geqslant\lambda_3\geqslant \lambda_4\geqslant0$. The six discriminants are
\begin{eqnarray*}
\Delta_{(13|24)}&=&(\lambda_1-\lambda_3)^2-4\lambda_2\lambda_4,\\
\Delta_{(14|23)}&=&(\lambda_1-\lambda_4)^2-4\lambda_2\lambda_3,\\
\Delta_{(24|13)}&=&(\lambda_2-\lambda_4)^2-4\lambda_1\lambda_3,\\
\Delta_{(12|34)}&=&(\lambda_1-\lambda_2)^2-4\lambda_3\lambda_4,\\
\Delta_{(23|14)}&=&(\lambda_2-\lambda_3)^2-4\lambda_1\lambda_4,\\
\Delta_{(34|12)}&=&(\lambda_3-\lambda_4)^2-4\lambda_1\lambda_2.
\end{eqnarray*}
The implication "all six $\Delta_\sigma\leqslant 0\implies \Delta_{(13|24)}\leqslant 0$" is trivial. So it remains to prove the converse: if
$\Delta_{(13|24)}\leqslant 0$, then all six discriminants are $\leqslant 0$. The condition $\Delta_{(13|24)}\leqslant 0$ is equivalent to
$(\lambda_1-\lambda_3)^2\leqslant 4\lambda_2\lambda_4$. Since $\lambda_1\geqslant \lambda_3$, this means
$\lambda_1-\lambda_3\leqslant 2\sqrt{\lambda_2\lambda_4}$. We shall use the elementary inequalities
$\sqrt{\lambda_3}+\sqrt{\lambda_4}\leqslant 2\sqrt{\lambda_2}$ because $\lambda_3,\lambda_4\leqslant \lambda_2$, and
$\sqrt{\lambda_2}+\sqrt{\lambda_3}\geqslant 2\sqrt{\lambda_4}$ because $\lambda_2,\lambda_3\geqslant \lambda_4$. Also,
$\lambda_3-\lambda_4\leqslant \lambda_2$.  That is,
\begin{eqnarray}
\lambda_1-\lambda_3&\leqslant& 2\sqrt{\lambda_2\lambda_4},\label{ineq:1}\\
\sqrt{\lambda_3}+\sqrt{\lambda_4}&\leqslant& 2\sqrt{\lambda_2},\label{ineq:2}\\
\sqrt{\lambda_2}+\sqrt{\lambda_3}&\geqslant&2\sqrt{\lambda_4},\label{ineq:3}\\
\lambda_3-\lambda_4&\leqslant& \lambda_2.\label{ineq:4}
\end{eqnarray}
\begin{enumerate}[(1)]
\item \textbf{Deriving $\Delta_{(14|23)}\leqslant0$.} We have
$$
\lambda_1-\lambda_4=(\lambda_1-\lambda_3)+(\lambda_3-\lambda_4)
\leqslant 2\sqrt{\lambda_2\lambda_4}+(\lambda_3-\lambda_4).
$$
It remains to show
$$
2\sqrt{\lambda_2\lambda_4}+(\lambda_3-\lambda_4)\leqslant 2\sqrt{\lambda_2\lambda_3}.
$$
If $\lambda_3=\lambda_4$, this is trivial. If $\lambda_3>\lambda_4$, divide by $\sqrt{\lambda_3}-\sqrt{\lambda_4}>0$. The inequality becomes
$\sqrt{\lambda_3}+\sqrt{\lambda_4}\leqslant 2\sqrt{\lambda_2}$, which is exactly Eq.~\eqref{ineq:2}. Hence $\lambda_1-\lambda_4\leqslant 2\sqrt{\lambda_2\lambda_3}$, so $\Delta_{(14|23)}=(\lambda_1-\lambda_4)^2-4\lambda_2\lambda_3\leqslant 0$.
\item \textbf{Deriving $\Delta_{(12|34)}\leqslant0$.} We have
$$
\lambda_1-\lambda_2=(\lambda_1-\lambda_3)-(\lambda_2-\lambda_3)
\leqslant 2\sqrt{\lambda_2\lambda_4}-(\lambda_2-\lambda_3).
$$
It suffices to prove
$$
2\sqrt{\lambda_2\lambda_4}-(\lambda_2-\lambda_3)\leqslant 2\sqrt{\lambda_3\lambda_4}.
$$
Equivalently,
$$
2\sqrt{\lambda_4}\bigl(\sqrt{\lambda_2}-\sqrt{\lambda_3}\bigr)
\leqslant \lambda_2-\lambda_3
=(\sqrt{\lambda_2}-\sqrt{\lambda_3})(\sqrt{\lambda_2}+\sqrt{\lambda_3}).
$$
If $\lambda_2=\lambda_3$, this is trivial. Otherwise divide by $\sqrt{\lambda_2}-\sqrt{\lambda_3}>0$, obtaining
$2\sqrt{\lambda_4}\leqslant \sqrt{\lambda_2}+\sqrt{\lambda_3}$, which is exactly Eq.~\eqref{ineq:3}. Therefore $\lambda_1-\lambda_2\leqslant 2\sqrt{\lambda_3\lambda_4}$, and hence $\Delta_{(12|34)}=(\lambda_1-\lambda_2)^2-4\lambda_3\lambda_4\leqslant 0$.
\item   \textbf{Deriving $\Delta_{(24|13)}\leqslant0$.} Using $\lambda_2\leqslant \lambda_1$, we get
$\lambda_2-\lambda_4\leqslant \lambda_1-\lambda_4$. From the already proved $\Delta_{(14|23)}\leqslant 0$,
$\lambda_1-\lambda_4\leqslant 2\sqrt{\lambda_2\lambda_3}$. Since $\lambda_2\leqslant \lambda_1$, we also have
$2\sqrt{\lambda_2\lambda_3}\leqslant 2\sqrt{\lambda_1\lambda_3}$. Thus
$\lambda_2-\lambda_4\leqslant 2\sqrt{\lambda_1\lambda_3}$, so $\Delta_{(24|13)}=(\lambda_2-\lambda_4)^2-4\lambda_1\lambda_3\leqslant 0$.
\item \textbf{Deriving $\Delta_{(23|14)}\leqslant0$.} Since $\lambda_2\leqslant \lambda_1$, $\lambda_2-\lambda_3\leqslant \lambda_1-\lambda_3$. By Eq.~\eqref{ineq:1}, $\lambda_1-\lambda_3\leqslant 2\sqrt{\lambda_2\lambda_4}$. Because $\lambda_2\leqslant \lambda_1$,
$2\sqrt{\lambda_2\lambda_4}\leqslant 2\sqrt{\lambda_1\lambda_4}$. Hence $\lambda_2-\lambda_3\leqslant 2\sqrt{\lambda_1\lambda_4}$, so
$\Delta_{(23|14)}=(\lambda_2-\lambda_3)^2-4\lambda_1\lambda_4\leqslant 0$.
\item \textbf{Deriving $\Delta_{(34|12)}\leqslant0$.} Since $\lambda_3\leqslant \lambda_2$ and $\lambda_4\geqslant 0$, $\lambda_3-\lambda_4\leqslant \lambda_2$. Also, because $\lambda_2\leqslant \lambda_1$, $\lambda_2\leqslant 2\sqrt{\lambda_1\lambda_2}$.
Thus $\lambda_3-\lambda_4\leqslant 2\sqrt{\lambda_1\lambda_2}$, and therefore
$\Delta_{(34|12)}=(\lambda_3-\lambda_4)^2-4\lambda_1\lambda_2\leqslant 0$.
\end{enumerate}
We have shown that if $\Delta_{(13|24)}\leqslant 0$, then all six discriminants $\Delta_\sigma$ are $\leqslant 0$. The converse is immediate. Therefore
$\Delta_\sigma\leqslant 0$ for all $\sigma\in\frak P$ if and only if $\Delta_{(13|24)}\leqslant 0$.
\end{proof}

Table~\ref{tab:pairs} lists the six switching surfaces, and the last column gives their limits on the rank-three face; the pair partition $(34|12)$ never switches on.

\begin{table}[t]
\centering
\label{tab:pairs}
\renewcommand{\arraystretch}{1.3}
\small
\begin{tabular}{@{}lll@{}}
\toprule
$\sigma$ & $\Delta_\sigma=0$ & Limit $\lambda_4\to0$\\
\midrule
$(13|24)$ & $\lambda_1=\lambda_3+2\sqrt{\lambda_2\lambda_4}$, boundary of the absolutely separable region & $a=c$\\
$(14|23)$ & $\lambda_1-\lambda_4=2\sqrt{\lambda_2\lambda_3}$ & $a^2=4bc$\\
$(24|13)$ & $\lambda_2-\lambda_4=2\sqrt{\lambda_1\lambda_3}$ & $b^2=4ac$\\
$(12|34)$ & $\lambda_1-\lambda_2=2\sqrt{\lambda_3\lambda_4}$ & $a=b$\\
$(23|14)$ & $\lambda_2-\lambda_3=2\sqrt{\lambda_1\lambda_4}$ & $b=c$\\
$(34|12)$ & never reached & ---\\
\bottomrule
\end{tabular}\caption{The six pair partitions of Theorem~\ref{thm:general} and their switching surfaces $\Delta_\sigma(\bdlambda)=0$. The last column gives the limit $\lambda_4\to0$ in terms of the rank-three spectrum $(a,b,c,0)$.}
\end{table}

\begin{figure}[h!]\centering
{\begin{minipage}[b]{0.95\linewidth}
\includegraphics[width=1\textwidth]{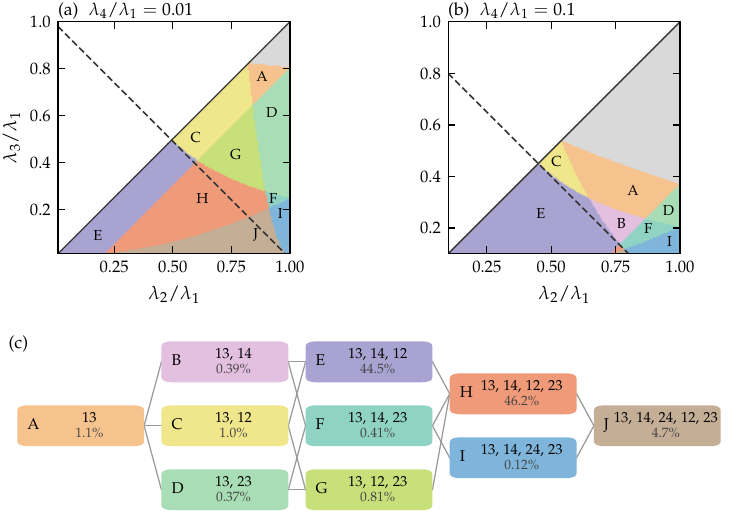}
\end{minipage}}
\caption{The ten region types, labelled A--J; a type is the set of pair partitions $(ij|kl)$ with $\Delta_\sigma>0$, written by the pairs $ij$. (a), (b) Slices $\lambda_4/\lambda_1=0.01$ and $0.1$ of the ordered simplex, coloured by region type; grey: absolutely separable region; dashed: $\lambda_1=\lambda_2+\lambda_3+\lambda_4$. (c) The types ordered by inclusion, with their probabilities under the Hilbert--Schmidt measure ($10^6$ samples); the absolutely separable region has probability $0.37\%$.}
\label{fig:regions}
\end{figure}

We call the set of $\sigma$ with $\Delta_\sigma>0$ the region type of a spectrum. By Proposition~\ref{prop:AS}, every region type other than the empty one contains $(13|24)$. Moreover, $\Delta_{(24|13)}>0$ implies $\Delta_{(14|23)}>0$ and $\Delta_{(23|14)}>0$: from $\lambda_2-\lambda_4>2\sqrt{\lambda_1\lambda_3}$ one gets $\lambda_1-\lambda_4>2\sqrt{\lambda_1\lambda_3}\geqslant2\sqrt{\lambda_2\lambda_3}$, and $\lambda_2-\lambda_3>2\sqrt{\lambda_1\lambda_4}+2\sqrt{\lambda_1}\bigl(\sqrt{\lambda_3}-\sqrt{\lambda_4}\bigr)-(\lambda_3-\lambda_4)\geqslant2\sqrt{\lambda_1\lambda_4}$ because $2\sqrt{\lambda_1}\geqslant\sqrt{\lambda_3}+\sqrt{\lambda_4}$. These constraints leave exactly ten nonempty region types, and each of them occurs. Figure~\ref{fig:regions} shows them on two slices of the simplex, together with their probabilities under the Hilbert--Schmidt measure; two types carry $91\%$ of that measure.

%---------------------------------------------------%
\subsection{Exactly solvable spectra}\label{sec:families}
%---------------------------------------------------%

Table~\ref{tab:1} lists the spectra for which $\Psep$ has an elementary derivation, together with the general results of Section~\ref{sec:results}.
\paragraph{Absolutely separable spectra.} By~\cite{Verstraete2001,Hildebrand2007}, $\Psep(\Lambda)=1$ if and only if
\begin{eqnarray}\label{eq:AS}
\lambda_1\leqslant \lambda_3 + 2\sqrt{\lambda_2\lambda_4}.
\end{eqnarray}
Indeed,  $(\bsU\Lambda\bsU^\dagger)^\PT\succeq\zero$ for all $\bsU\in\rU(4)$ if and only if
$$
\min_{\bsU\in\rU(4)}\lambda_{\min}((\bsU\Lambda\bsU^\dagger)^\PT)=\frac{\lambda_2+\lambda_4-\sqrt{(\lambda_1-\lambda_3)^2+(\lambda_2-\lambda_4)^2}}2\geqslant0,
$$
which is equivalent to Eq.~\eqref{eq:AS}.
\paragraph{Rank at most two.} Let $\rho$ be a two-qubit state with $\rank(\rho)\leqslant2$. The spin-flipped state is $\tilde\rho=(\sigma_y\ot\sigma_y)\rho^*(\sigma_y\ot\sigma_y)$, which implies that $\rank(\tilde\rho)=\rank(\rho)\leqslant2$. Therefore
$$
\rank(\rho\tilde\rho)\leqslant \min\Set{\rank(\rho),\rank(\tilde\rho)}=2.
$$
Hence the $4\times 4$ matrix $\rho\tilde\rho$ has at most two nonzero eigenvalues. Its eigenvalues are $r^2_k(k=1,2,3,4)$ with $r_1\geqslant r_2\geqslant r_3\geqslant r_4\geqslant0$. Thus $r_3=r_4=0$, and~\eqref{eq:polygon-criterion} requires $r_1=r_2$. Fix a spectrum $\Lambda=(\lambda_1,\lambda_2,0,0)$ with $\lambda_1\geqslant\lambda_2\geqslant0$, and consider the unitary orbit $\cO_\Lambda=\set{\bsU\Lambda\bsU:\bsU\in\rU(4)}$. The subset $\set{\bsU\in\rU(4):r_1(\bsU,\Lambda)=r_2(\bsU,\Lambda)}$ has Haar measure zero. Indeed, let $\bsM_{\bsU,\Lambda}=\rho_{\bsU,\Lambda}\tilde\rho_{\bsU,\Lambda}$, where $\rho_{\bsU,\Lambda}=\bsU\Lambda\bsU^\dagger$. The characteristic polynomial of $\bsM_{\bsU,\Lambda}$ is
$$
p_{\bsU,\Lambda}(\lambda)=\det(\lambda\I-\bsM_{\bsU,\Lambda}) = \lambda^4+a_3(\bsU,\Lambda)\lambda^3+a_2(\bsU,\Lambda)\lambda^2,
$$
because $\bsM_{\bsU,\Lambda}$ has at most two nonzero eigenvalues, so the constant and linear terms vanish. The two nonzero eigenvalues are the roots of $\lambda^2+a_3(\bsU,\Lambda)\lambda+a_2(\bsU,\Lambda)=0$. The condition $r_1=r_2$ is exactly the condition that this quadratic has a double root, i.e., its discriminant vanishes: $\phi_\Lambda(\bsU):=a_3(\bsU,\Lambda)^2-4a_2(\bsU,\Lambda)=0$. The coefficients $a_3,a_2$ are polynomial functions of the entries of $\bsM_{\bsU,\Lambda}$, hence real analytic functions of the entries of $\bsU$. Therefore $\phi_\Lambda$ is a real analytic function on $\rU(4)$, and its restriction to the orbit $\cO_\Lambda$ is real analytic. We now show that $\phi_\Lambda$ is not identically zero on $\cO_\Lambda$. It suffices to exhibit one $\bsU$ for which $\phi_\Lambda(\bsU)\neq0$.
\begin{itemize}
\item If $\rank(\rho)=1$, then $r_1>0$ and $r_2=r_3=r_4=0$, so $r_1\neq r_2$ for every $\bsU$. Thus $\phi_\Lambda\not\equiv0$.
\item If $\rank(\rho)=2$, take the spectrum $\Lambda=(1/2,1/2,0,0)$ and choose $\bsU$ such that
$$
\rho_{\bsU,\Lambda}=\frac12\proj{00}+\frac12\proj{\psi},  \qquad
\ket{\psi}=\frac{\ket{01}+\ket{10}}{\sqrt2}.
$$
A direct computation gives
$$
\rho_{\bsU,\Lambda}\tilde{\rho}_{\bsU,\Lambda}=  \begin{pmatrix}
  0&0&0&0\\
  0&\tfrac18&\tfrac18&0\\
  0&\tfrac18&\tfrac18&0\\
  0&0&0&0
\end{pmatrix},
$$
whose nonzero eigenvalues are $\frac14$ and $0$. Hence
$r_1=\frac12$ and $r_2=0$, so $r_1\neq r_2$ and $\phi_\Lambda(\bsU)\neq 0$. Thus $\phi_\Lambda$ is a non-zero real analytic function on the connected real analytic manifold $\cO_\Lambda$.
\end{itemize}
A standard fact from real analytic geometry states that the zero set of a non-constant real analytic function on a connected real analytic manifold has empty interior and hence Lebesgue measure zero. Since the Haar measure on $\rU(4)$ is absolutely continuous with respect to the volume measure on the orbit, the set $\Set{\bU\in\rU(4):\phi_\Lambda(\bsU)=0}$ has Haar measure zero. The set of separable states in the orbit $\cO_\Lambda$ is contained in $\Set{\bU\in\rU(4):\phi_\Lambda(\bsU)=0}$, which has measure zero. Therefore
$$
\Psep(\Lambda)=\mu_{\haar}\Set{\bU\in\rU(4):\phi_\Lambda(\bsU)=0}=0.
$$
The same argument applies to any rank-$\leqslant2$ spectrum, not only $(1/2,1/2,0,0)$; the example above merely shows that the discriminant $\phi_\Lambda$ is not identically zero on the orbit. Hence the probability of separability is zero for all rank-one and rank-two two-qubit states with fixed spectrum.
\paragraph{One eigenvalue above a threefold degenerate one.} For $\Lambda=(a,b,b,b)$ with $a>b$, write $\rho=b\I+(a-b)\proj{\psi}$ and $\ket\psi$ a Haar-random pure state with Schmidt coefficients $\sqrt x,\sqrt{1-x}$. The spectrum of $\rho^\PT$ is
$$
\Set{b+(a-b)x, b+(a-b)(1-x), b\pm (a-b)\sqrt{x(1-x)}},
$$
so $\rho$ is separable if and only if the concurrence $C=2\sqrt{x(1-x)}$ of $\ket\psi$ satisfies $C\leqslant\frac{2b}{a-b}$; this is the separability threshold of noisy pure states~\cite{VidalTarrach1999,Braunstein1999}. For Haar-random two-qubit pure states, the density of $u=1-2x\in[-1,1]$ is proportional to $u^2$~\cite{ZyczkowskiSommers2001}, whence $\Pr\Set{C\leqslant r}=1-(1-r^2)^{\frac32}$ for $0\leqslant r\leqslant1$. Therefore
\begin{eqnarray*}
\Psep(a,b,b,b) = 1 -  \Pa{1-r^2}^{\frac32},\quad r:=\frac{2b}{a-b}<1.
\end{eqnarray*}
The same argument applies to $\bbC^2\ot\bbC^d$: for the spectrum $(a,b,\dots,b)$, the concurrence of a Haar-random pure state satisfies $C^2\sim\mathrm{Beta}(d-1,\frac32)$, so $\rho^\PT\succeq\zero$ with probability $I_{r^2}(d-1,\frac32)$ when $r=\frac{2(1-a)}{2da-1}<1$, and with probability $1$ otherwise; here
$$
I_x(\alpha,\beta):= \frac1{\rB(\alpha,\beta)}\int^x_0 t^{\alpha-1}(1-t)^{\beta-1}\dif t,\quad (x\in[0,1],\alpha>0,\beta>0)
$$
is the \emph{regularized incomplete beta function}, where $\rB(\alpha,\beta)$ is the Beta function.
\paragraph{Two twofold degenerate eigenvalues.} For $\Lambda=(a,a,b,b)$ with $a>b$, one has $\rho=b\I+(a-b)\Pi$, where $\Pi$ is the projector onto a Haar-random two-dimensional subspace $\cV\subset\bbC^2\ot\bbC^2$. Let $\bsv_1,\bsv_2$ be an orthonormal basis of $\cV$ with coordinates in the magic basis, and let $s_1\geqslant s_2\geqslant0$ be the singular values of the symmetric matrix
$$
(\bsv_j^{\t}\bsv_k)_{j,k=1,2} = \begin{pmatrix}\bsv_1^{\t}\bsv_1 & \bsv_2^{\t}\bsv_2 \\ \bsv_2^{\t}\bsv_1 & \bsv_2^{\t}\bsv_2\end{pmatrix};
$$
they do not depend on the choice of basis.

\begin{prop}\label{prop:aabb}
The characteristic polynomial of $\Pi^\PT$ is $(\lambda^2-\lambda)^2-\frac1{16}(s_1^2-s_2^2)^2$. Consequently $\rho=b\I+(a-b)\Pi$ is separable if and only if $s_1^2-s_2^2\leqslant d:=\frac{4ab}{(a-b)^2}$, and
\begin{equation}\label{eq:aabb}
\Psep(a,a,b,b)=1-\frac{2+d}{2}\,\sqrt{1-d}+\frac32\,d^2\tanh^{-1}\Pa{\sqrt{1-d}}\qquad(d<1),
\end{equation}
while $\Psep=1$ for $d\geqslant1$, which is the absolutely separable region.
\end{prop}
The proof is given in Appendix~\ref{app:aabb}. The spectrum of $\Pi^\PT$ is symmetric about $\frac12$, with smallest eigenvalue $\frac12\Pa{1-\sqrt{1+s_1^2-s_2^2}}$, and the numbers $1-s_j^2$ are the transmission eigenvalues of a random symmetric unitary scattering matrix with two channels on each side, whose joint density is known~\cite{BarangerMello1994,Forrester2006}.
\paragraph{All spectra.} The general case is the subject of Theorem~\ref{thm:general} and its corollaries (Section~\ref{sec:results}).
\begin{table}[t]
\centering
\renewcommand{\arraystretch}{1.5}
\small
\begin{tabular}{@{}lll@{}}
\toprule
Spectrum & $\Psep$ & Reference\\
\midrule
$(\lambda_1-\lambda_3)^2\leqslant4\lambda_2\lambda_4$ & $1$ & \cite{Verstraete2001,Hildebrand2007}\\
rank $\leqslant2$ & $0$ & Section~\ref{sec:families}\\
$(a,b,b,b)$, $a>3b$ & $1-\Pa{1-\frac{4b^2}{(a-b)^2}}^{\frac32}$ & Section~\ref{sec:families}\\
$(a,a,b,b)$, $(a-b)^2>4ab$ & $1-\frac{2+d}{2}\sqrt{1-d}+\frac32\,d^2\tanh^{-1}\Pa{\sqrt{1-d}}$,\quad $d=\frac{4ab}{(a-b)^2}$ & Proposition~\ref{prop:aabb}\\
$(a,b,c,0)$ & Corollary~\ref{cor:rank3} & Section~\ref{sec:rank-three}\\
$(1,1,\kappa,0)$, $\kappa>0$ & Corollary~\ref{cor:ray} & Sections~\ref{sec:main}\\
all spectra & Theorem~\ref{thm:general} & Section~\ref{sec:proof-general}\\
\bottomrule
\end{tabular}\caption{Closed forms of $\Psep$: Elementary cases and the results of Section~\ref{sec:results}. For $(a,b,b,b)$ and $(a,a,b,b)$ the stated expression holds outside the absolutely separable region~\eqref{eq:AS}; inside it $\Psep=1$.}\label{tab:1}
\end{table}

%===================================================%
\section{Main results}\label{sec:results}
%===================================================%

We state the results in the order in which they are used: the full-rank closed form (Section~\ref{sec:full-rank}), its two degenerations (Sections~\ref{sec:rank-three} and~\ref{sec:main}), the analytic structure of the formula and the distribution of the negativity (Section~\ref{sec:structure}), and the averages over unitarily invariant ensembles (Section~\ref{sec:ensembles}). All proofs are deferred to Section~\ref{sec:proof-general}, where the two corollaries of Sections~\ref{sec:rank-three} and~\ref{sec:main} are obtained as limits of the full-rank formula.

The closed forms are built from one ingredient. For each partition of the nonzero eigenvalues into a \emph{distinguished pair} and a \emph{complementary pair} there is a quadratic equation, and its roots enter through a fixed combination of four universal polynomials.

%---------------------------------------------------%
\subsection{The full-rank closed form}\label{sec:full-rank}
%---------------------------------------------------%

Denote $\sK_i\equiv \sK_i(R,S,P,Q)$, where
\begin{eqnarray*}
\begin{cases}
\sK_2=&15P^4+10P^3Q-122P^2Q^2+10PQ^3+15Q^4-130(P^2+Q^2)(R^2+S^2)-10(P^2+Q^2)RS\\
&-94PQ(R^2+S^2)-1072PQRS-57R^4-42R^3S+198R^2S^2-42RS^3-57S^4,\\
\sK_3=&(P^3-3P^2Q-3PQ^2+Q^3)+\Br{3(P^2+Q^2)(R-S)-12PQ(R-S)}\\
&-3(P+Q)(R^2+4RS+S^2)-\Pa{R^3+3R^2S-3RS^2-S^3},\\
\sK_4=&(P^3-3P^2Q-3PQ^2+Q^3)-\Br{3(P^2+Q^2)(R-S)-12PQ(R-S)}\\
&-3(P+Q)(R^2+4RS+S^2)+\Pa{R^3+3R^2S-3RS^2-S^3}.
\end{cases}
\end{eqnarray*}
And define $\sD\equiv \sD(R,S,P,Q)$ and $\sC_i\equiv \sC_i(R,S,P,Q)$, where
\begin{eqnarray}\label{eq:C-polys}
\begin{cases}
\sD&=(P-Q)(P-R)(P-S)(Q-R)(Q-S)(R-S),\\
\sC_1&=-\tfrac23(P-Q)(R-S)\Br{(P^2+PQ+Q^2)(R^2+RS+S^2)+9PQRS}\sD,\\
\sC_2&=-\tfrac1{360}(P-Q)\sD\sK_2, \\
\sC_3&=-\tfrac1{48}\Br{(P+Q)-(R-S)}^3\sD\sK_3,\\
\sC_4&=\tfrac1{48}\Br{(P+Q)+(R-S)}^3\sD\sK_4.
\end{cases}
\end{eqnarray}

\begin{thrm}\label{thm:general}
For $\bdlambda=(\lambda_1,\lambda_2,\lambda_3,\lambda_4)$ with $\lambda_1\geqslant\lambda_2\geqslant\lambda_3\geqslant\lambda_4>0$, denote $\bdlambda_\sigma=(\lambda_i,\lambda_j,\lambda_k,\lambda_l)$ for $\sigma=(ij|kl)\in\frak P$, and $\Lambda=\diag(\lambda_1,\lambda_2,\lambda_3,\lambda_4)$. It holds that
\begin{center}
\fcolorbox{purple}{lightgray}{
\parbox{16.3cm}{
\begin{equation}\label{eq:rank4}
\begin{aligned}
P_{\sep}(\Lambda)=\frac{26}{15}+\frac1{[V_4(\bdlambda)]^2}\sum_{\sigma=(ij|kl)\in\frak P}&\Big(\sC_1(\bdlambda_\sigma)\log\abs{\tau_\sigma(\bdlambda)}+2\sC_2(\bdlambda_\sigma)\Re(\tau_\sigma(\bdlambda))\\
&+\sC_3(\bdlambda_\sigma)\log\Abs{\tfrac{\tau_\sigma(\bdlambda)-\lambda_k}{\tau_\sigma(\bdlambda)-\lambda_l}}+\sC_4(\bdlambda_\sigma)\log\Abs{\tfrac{\tau_\sigma(\bdlambda)+\lambda_k}{\tau_\sigma(\bdlambda)+\lambda_l}} \Big).
\end{aligned}
\end{equation}
}
}
\end{center}
At spectra with repeated eigenvalues, the right-hand side is understood as its limit, which exists.
\end{thrm}

The proof is given in Section~\ref{sec:proof-general}. The only switch between regions is the sign of the discriminants.
With $x_\sigma:=\lambda_i-\lambda_j, s_\sigma:=\sqrt{\Delta_\sigma}$, and let $h(u,v):=\frac12\log\Abs{\frac{u+v}{u-v}}$, the theorem is equivalent to
\begin{center}
\fcolorbox{purple}{lightgray}{
\parbox{16.3cm}{
\begin{eqnarray}
\Psep(\Lambda)&=&1+\sum_{\sigma\in\frak P:\,\Delta_\sigma>0}J_\sigma(\Lambda),\label{eq:J4}\\
J_\sigma(\Lambda)&=&\frac1{[V_4(\bdlambda)]^2}\Big(\sC_1(\bdlambda_\sigma)h(s_\sigma,x_\sigma)+\sC_2(\bdlambda_\sigma)s_\sigma+\sC_3(\bdlambda_\sigma)\bigl[h(s_\sigma,x_\sigma-2\lambda_k)-h(s_\sigma,x_\sigma-2\lambda_l)\bigr]\notag\\
&&~~~~~~~~~~~~~~~+\sC_4(\bdlambda_\sigma)\bigl[h(s_\sigma,x_\sigma+2\lambda_k)-h(s_\sigma,x_\sigma+2\lambda_l)\bigr]\Big).\notag
\end{eqnarray}
}
}
\end{center}
Indeed, when the roots of a quadratic~\eqref{eq:quadratic4} are complex,
\begin{eqnarray*}
|\tau_\sigma(\bdlambda)|^2&=&\lambda_k\lambda_l,\quad \Re(\tau_\sigma(\bdlambda))=\frac12(\lambda_i-\lambda_j),\\
|\tau_\sigma(\bdlambda)\pm\lambda_k|^2&=&\lambda_k(\lambda_k+\lambda_l\pm x_\sigma), \quad|\tau_\sigma(\bdlambda)\pm\lambda_l|^2=\lambda_l(\lambda_k+\lambda_l\pm x_\sigma),
\end{eqnarray*}
so that the term of $\sigma$ in~\eqref{eq:rank4} is a polynomial plus polynomials times $\log\lambda_k$ and $\log\lambda_l$. When all six roots are complex, the coefficient of each $\log\lambda_i$ vanishes identically and the rational part equals $1-\frac{26}{15}$; both are polynomial identities (Appendix~\ref{app:certs}). When the roots of $\sigma$ are real, i.e., $\Delta_\sigma>0$, $\tau_\pm=\tfrac12(\lambda_i-\lambda_j\pm\sqrt{\Delta_\sigma(\bdlambda)})=\frac12(x_\sigma\pm s_\sigma)$, and the term of $\sigma$ in~\eqref{eq:rank4} is a function $f(\tau_+)$ of the chosen root. Write it as $\frac12[f(\tau_+)+f(\tau_-)]+\frac12[f(\tau_+)-f(\tau_-)]$. The symmetric half coincides with the complex-root expression, because $\tau_+\tau_-=\lambda_k\lambda_l$, $\tau_++\tau_-=x_\sigma$ and $(\tau_+-\lambda_k)(\tau_--\lambda_k)=\lambda_k(\lambda_k+\lambda_l-x_\sigma)$, and the antisymmetric half is $[V_4(\bdlambda)]^2J_\sigma(\Lambda)$, see the Appendix~\ref{app:equivalence} for the details.

\begin{figure}[h!]\centering
{\begin{minipage}[b]{0.95\linewidth}
\includegraphics[width=1\textwidth]{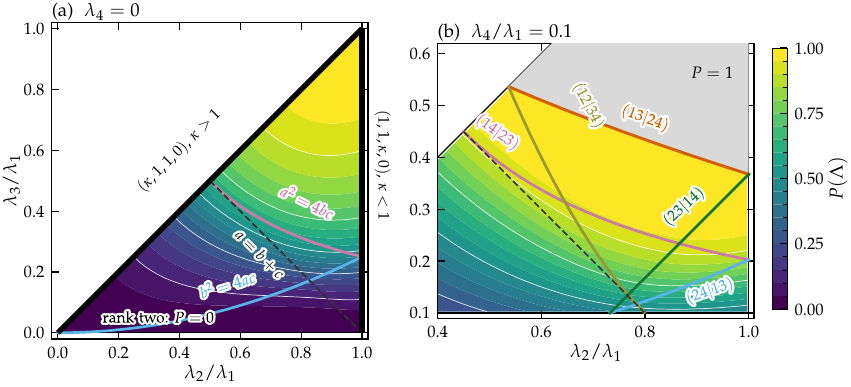}
\end{minipage}}
\caption{Separability probability $\Psep(\Lambda)$ in the coordinates $(\lambda_2/\lambda_1,\lambda_3/\lambda_1)$: (a) on the rank-three face $\lambda_4=0$ and (b) on the full-rank slice $\lambda_4/\lambda_1=0.1$, enlarged to the region where the pair terms switch on. Coloured lines are the switching surfaces $\Delta_\sigma=0$, labelled by the pair partition; the curves $a^2=4bc$ and $b^2=4ac$ in (a) are the limits of $(14|23)$ and $(24|13)$ and have the same colours. The dashed line is $\lambda_1=\lambda_2+\lambda_3+\lambda_4$ ($a=b+c$ in (a)). Grey: absolutely separable region, $\Psep=1$. The thick edges in (a) are the spectra with a repeated eigenvalue (Corollary~\ref{cor:ray}).}
\label{fig:map}
\end{figure}

%---------------------------------------------------%
\subsection{Rank three}\label{sec:rank-three}
%---------------------------------------------------%

Let $\Lambda=(\lambda_1,\lambda_2,\lambda_3,\lambda_4)=(a,b,c,0)$ with $a\geqslant b\geqslant c>0$, let $\ee_1,\ee_2,\ee_3$ be the elementary symmetric polynomials of $(a,b,c)$ and $V=(a-b)(a-c)(b-c)$. Then $[V_4(a,b,c,0)]^2=\ee_3^2V^2$. At $\lambda_4=0$, one has $\sC_k(x,0,y,z)=(xyz)c_k(x;y,z)$, where

\begin{equation}\label{eq:c-polys}
\begin{aligned}
c_1(x;y,z)&:=-\tfrac23\,x^3(x-y)(x-z)(y-z)^2(y^2+yz+z^2),\\
c_2(x;y,z)&:=\tfrac1{360}(x-y)(x-z)(y-z)^2\Big[57x^4+130x^2y^2+94x^2yz+130x^2z^2\\
&\qquad\qquad-15y^4-10y^3z+122y^2z^2-10yz^3-15z^4\Big],\\
c_3(x;y,z)&:=-\tfrac1{48}(x-y)(x-z)(y-z)(x-y-z)^3\\
&\qquad\times\Br{x^3+3x^2(y+z)-3x(y^2-4yz+z^2)-(y+z)(y^2-4yz+z^2)},\\
c_4(x;y,z)&:=\tfrac1{48}(x-y)(x-z)(y-z)(x+y+z)^3\\
&\qquad\times\Br{x^3-3x^2(y+z)-3x(y^2-4yz+z^2)+(y+z)(y^2-4yz+z^2)}.
\end{aligned}
\end{equation}
They are homogeneous of degrees $(\deg c_1,\deg c_2,\deg c_3,\deg c_4)=(9,8,9,9)$. In the rank-three case, the spectrum is $(\lambda_1,\lambda_2,\lambda_3,\lambda_4)=(a,b,c,0)$. One singles out one nonzero eigenvalue $x\in\set{\lambda_1,\lambda_2,\lambda_3}=\set{a,b,c}$, and lets $y,z$ be the other two, i.e., $\set{y,z}=\set{a,b,c}\backslash\set{x}$. For example, take $Q=0$ in the definition of $\sC_1$:
$$
\sC_1(R,S,P,0) =-\frac23P^4 RS(R-S)^2(R^2+RS+S^2) (P-R)(P-S).
$$
Thus, after identifying $(R,S,P)=(x,y,z)$, one obtains exactly $\sC_1(x,0,y,z)=(xyz) c_1(x;y,z)$. The same verification works for
$k=2,3,4$. For each eigenvalue $x=\lambda_i$ for $i=1,2,3$, with $(y,z)$ the other two, let $\tau_i$ be a root of
\begin{equation}\label{eq:quadratic3}
\tau^2-x\tau+yz=0,\qquad \tau_i=\tau_i(x,y,z)=\tfrac12\Pa{x+\sqrt{x^2-4yz}}\quad(i=1,2,3),
\end{equation}
with the same branch choice as in Theorem~\ref{thm:general}: $\Im(\tau_i)>0$ when the roots are complex, and the larger root when they are real.
\begin{cor}\label{cor:rank3}
For $a>b>c>0$,
\begin{center}
\fcolorbox{purple}{lightgray}{
\parbox{16.3cm}{
\begin{equation}\label{eq:rank3}
\begin{aligned}
\Psep(a,b,c,0)={}&-\frac{2(3\ee_1^3-6\ee_1\ee_2+5\ee_3)}{15\ee_3}\\
&+\frac1{\ee_3V^2}\sum_{i=1}^3\Br{c_1\log|\tau_i|+2c_2\Re(\tau_i)+c_3\log\Abs{\frac{\tau_i-y}{\tau_i-z}}+c_4\log\Abs{\frac{\tau_i+y}{\tau_i+z}}},
\end{aligned}
\end{equation}
}}
\end{center}
with $c_k=c_k(x;y,z)|_{x=\lambda_i}$ in the $i$th term. At spectra with repeated eigenvalues the right-hand side is understood as its limit, which exists.
\end{cor}

The proof, which takes the limit $\lambda_4\to0^+$ in Theorem~\ref{thm:general}, is given in Section~\ref{sec:proof-rank3}. If one naively sets $\lambda_4=0$ in the full-rank formula, the numerator also vanishes. The identities $\sC_k(x,0,y,z)=(xyz)c_k(x;y,z)$ show that the numerator $\sC_k$ vanishes exactly with the factor $xyz=\ee_3$, so the ratio
$$
\frac{\sC_k(x,0,y,z)}{[V_4(x,y,z,0)]^2} = \frac{\ee_3 c_k(x;y,z)}{\ee^2_3 V^2} = \frac{c_k}{\ee_3V^2}
$$
remains finite. This cancellation is precisely what produces the rank-three formula.

The roots for $x=a$ become real on the curve $a^2=4bc$, those for $x=b$ on $b^2=4ac$, and those for $x=c$ never do. In the region $a^2\leqslant4bc$ all three roots are complex, $|\tau_i|^2=yz$, $|\tau_i-y|^2=y(y+z-x)$ and $|\tau_i+y|^2=y\ee_1$, and~\eqref{eq:rank3} reduces, by an identity verified exactly (Appendix~\ref{app:certs}), to
\begin{equation}\label{eq:PI-rank3}
15\ee_3\Psep=\sum_{i=1}^3\frac{10\lambda_i^3(\lambda_j^2+\lambda_j\lambda_k+\lambda_k^2)\log\lambda_i}{(\lambda_i-\lambda_j)(\lambda_i-\lambda_k)}-3\ee_1^3+6\ee_1\ee_2-3\ee_3 .
\end{equation}
Across $a^2=4bc$ and $b^2=4ac$ a term switches on; with $s=\sqrt{x^2-4yz}$,
\begin{equation}\label{eq:J3}
\begin{aligned}
\Psep={}&\Psep^{(0)}+\sum_{x\in\{a,b\},\ x^2>4yz}J(x;y,z),\\
J(x;y,z)={}&\frac{1}{\ee_3V^2}\Bigl\{c_1\,h(s,x)+c_2\,s+c_3\bigl[h(s,x-2y)-h(s,x-2z)\bigr]\\
&\qquad\ +c_4\bigl[h(s,x+2y)-h(s,x+2z)\bigr]\Bigr\},
\end{aligned}
\end{equation}
where $\Psep^{(0)}$ denotes the right-hand side of~\eqref{eq:PI-rank3}. The logarithm $\log|\tau_i-y|$ is singular on $a=b+c$, and the factor $(x-y-z)^3$ in $c_3$ reduces this to a term $\propto(a-b-c)^3\log|a-b-c|$.

%---------------------------------------------------%
\subsection{A repeated eigenvalue}\label{sec:main}
%---------------------------------------------------%

Every rank-three spectrum with two equal nonzero eigenvalues is proportional to $(1,1,\kappa,0)$ for some $\kappa>0$: for $\kappa<1$ it is $(a,a,c,0)$ with $\kappa=c/a$, and for $\kappa>1$ it is $(a,b,b,0)$ with $\kappa=a/b$. We write $\Psep(\kappa)$ for $\Psep(1,1,\kappa,0)$. The corollary gives $\Psep(\kappa)$ in closed form for all $\kappa>0$.

\begin{cor}\label{cor:ray}
For $\kappa>0$,
\begin{equation}\label{eq:main}
\Psep(\kappa)=
\begin{cases}
\PI(\kappa), & 0<\kappa\leqslant\frac14,\\[2pt]
\PII(\kappa), & \frac14\leqslant\kappa\leqslant2,\\[2pt]
\PIII(\kappa), & \kappa\geqslant2,
\end{cases}
\end{equation}
where
\begin{align}
\PII(\kappa)&=\frac{30\kappa^3\log\kappa-3\kappa^5-10\kappa^3+15\kappa-2}{15\kappa(1-\kappa)^2},\label{eq:PII}\\
\PI(\kappa)&=\PII(\kappa)+\frac{120\kappa^3\tanh^{-1}(\sqrt{1-4\kappa})+(2-11\kappa-18\kappa^2)\sqrt{1-4\kappa}}{15\kappa(1-\kappa)^2},\label{eq:PI}\\
\PIII(\kappa)&=\PII(\kappa)+\frac{-30\kappa^3\arccosh(\kappa/2)+(3\kappa^4+16\kappa^2+8)\sqrt{\kappa^2-4}}{15\kappa(\kappa-1)^2}.\label{eq:PIII}
\end{align}
The singularity of $\PII$ at $\kappa=1$ is removable, with $\PII(1)=1$.
\end{cor}

The proof is in Section~\ref{sec:proof-ray}.

The onset exponent in~\eqref{eq:onsets} below is $\frac52$, not the exponent $\frac72$ of a single pair term (Corollary~\ref{cor:structure}): the coefficient in~\eqref{eq:s7} is singular on $a=b$ and on $b=c$, so that~\eqref{eq:s7} does not hold uniformly up to these edges, and on $a=b$ two terms switch on together. The following properties are read off from~\eqref{eq:main}--\eqref{eq:PIII}.

\begin{cor}\label{cor:main}
\begin{enumerate}[(a)]
\item $\Psep$ is real analytic on $(0,\frac14)$, $(\frac14,2)$ and $(2,\infty)$. At both branch points the correction switches on with exponent $\frac52$:
\begin{eqnarray}\label{eq:onsets}
\PI(\kappa)-\PII(\kappa)&=&\tfrac{64}{45}(1-4\kappa)^{\frac52}\bigl[1+O(1-4\kappa)\bigr],\\
\PIII(\kappa)-\PII(\kappa)&=&\tfrac85(\kappa-2)^{\frac52}\bigl[1+O(\kappa-2)\bigr],
\end{eqnarray}
so $\Psep$ is twice but not three times continuously differentiable at $\kappa=\frac14$ and at $\kappa=2$.
\item $\Psep(1)=1$, the spectrum $(1,1,1,0)$ lying on the boundary of the absolutely separable region~\eqref{eq:AS}, and $1-\Psep(\kappa)=\frac12(1-\kappa)^2+O\bigl((1-\kappa)^3\bigr)$. For $\kappa\ne1$ the spectrum is not absolutely separable, the entangled states form a nonempty open subset of the orbit, and $\Psep<1$.
\item As $\kappa\to0$ and $\kappa\to\infty$,
\begin{align}
\Psep(\kappa)&=\kappa^2\bigl(\tfrac83-2\log\kappa\bigr)+\kappa^3\bigl(\tfrac43-4\log\kappa\bigr)+O(\kappa^4\log\kappa),\\
\Psep(\kappa)&=\kappa^{-2}+\tfrac{28}{15}\kappa^{-3}+\tfrac{26}{15}\kappa^{-4}+O(\kappa^{-5}).
\end{align}
\end{enumerate}
\end{cor}

\begin{remark}\label{rem:unified}
On $0<\kappa\leqslant1$ the two branches are the real part of a single analytic expression. With $\alpha,\beta=\frac12(1\pm z)$, so that $\alpha\beta=\kappa$,
\begin{equation}\label{eq:unified}
\Psep(\kappa)=\Re\Pa{\frac{30\kappa^3(3\log\alpha-\log\beta)-3\kappa^5-10\kappa^3+15\kappa-2+(2-11\kappa-18\kappa^2)(\alpha-\beta)}{15\kappa(1-\kappa)^2}},
\end{equation}
because for $\kappa>\frac14$ the roots $\alpha,\beta$ are complex conjugate with $|\alpha|^2=\kappa$.
\end{remark}

\begin{remark}\label{rem:stieltjes}
With $\tau=1-\kappa$, the branch $\PII$ is a Stieltjes transform:
\begin{equation}\label{eq:stieltjes}
1-\PII(\kappa)=\frac{\tau^2}{2}\,\mathbb E\Br{\Pa{1-\tau\xi}^{-1}},\qquad \xi\sim\tfrac25\,\delta_0+\tfrac4{15}\,\delta_1+\tfrac13\,\mathrm{Beta}(2,3),
\end{equation}
for all $\kappa>0$. Both sides are analytic for $\tau\in\bbC\setminus[1,\infty)$, and their Taylor coefficients at $\tau=0$ agree: $\bbE[\xi^m]=\frac4{15}+\frac8{(m+2)(m+3)(m+4)}$ for $m\geqslant1$, so that $1-\PII=\sum_{n\geqslant2}q_n(1-\kappa)^n$ with $q_2=\frac12$ and $q_n=\frac2{15}+\frac4{n(n+1)(n+2)}$ for $n\geqslant3$. Equivalently, $Q=1-\PII$ is the solution, analytic at $\tau=0$, of $(1-\tau)Q'+\frac{2Q}{\tau}=2\tau+\frac{2\tau^3}{5(1-\tau)}$. The atom at $\xi=1$ produces the pole of $\PII$ at $\kappa=0$, and the continuous part the logarithm. In particular $\PII$ extends analytically to $\kappa\in\bbC\setminus(-\infty,0]$ and is regular at $\kappa=\frac14$ and $\kappa=2$, so the branch points of Corollary~\ref{cor:ray} come entirely from the corrections in~\eqref{eq:PI} and~\eqref{eq:PIII}.
\end{remark}

\begin{figure}[h!]\centering
{\begin{minipage}[b]{0.95\linewidth}
\includegraphics[width=1\textwidth]{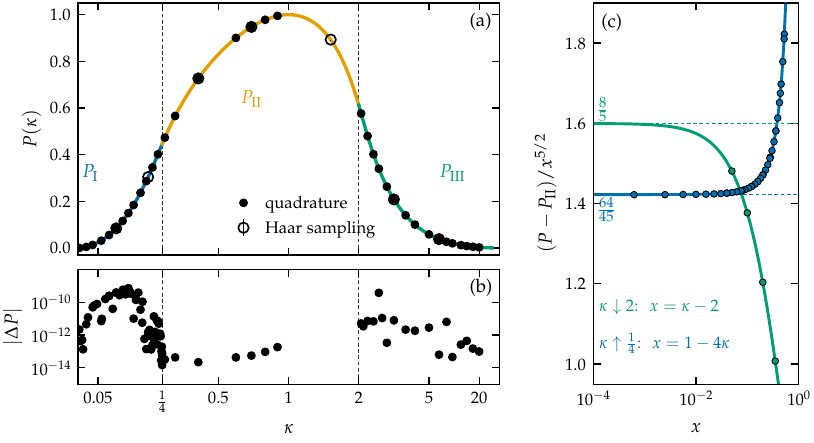}
\end{minipage}}
\caption{Corollary~\ref{cor:ray}. (a) $\Psep(\kappa)$ on the axis $\frac{\kappa}{1+\kappa}$; the line colour marks the branch $\PI$, $\PII$ or $\PIII$, and the dashed verticals mark $\kappa=\frac14$ and $\kappa=2$. Dots: deterministic high-precision quadratures; circles: direct Haar sampling ($2\times10^6$ states each; the $1\sigma$ bars are smaller than the symbols). (b) Absolute deviation of the quadratures from the closed form. (c) The corrections divided by $x^{\frac52}$, with $x=1-4\kappa$ below $\kappa=\frac14$ and $x=\kappa-2$ above $\kappa=2$; both tend to finite limits, $\frac{64}{45}$ and $\frac85$, so both corrections switch on with exponent $\frac52$. Dots are quadratures.}
\label{fig:main}
\end{figure}

Figure~\ref{fig:main} compares the formula with direct numerical evaluation.

%---------------------------------------------------%
\subsection{Analytic structure and the negativity}\label{sec:structure}
%---------------------------------------------------%

The formula of Theorem~\ref{thm:general} is an elementary function whose only singularities are the switching surfaces $\Delta_\sigma=0$ and the surface $\lambda_1=\lambda_2+\lambda_3+\lambda_4$; the order at which a pair term switches on, and the value $1$ on the absolutely separable region, are read off from it. Along a common shift of the spectrum the same formula gives the distribution of the negativity. Both proofs are in Section~\ref{sec:proof-structure}.

\begin{cor}\label{cor:structure}
On full-rank spectra with distinct eigenvalues, $\Psep$ is real analytic outside the surfaces $\Delta_\sigma=0$ and $\lambda_1=\lambda_2+\lambda_3+\lambda_4$. It equals $1$ exactly on the absolutely separable region. Near a point of $\Delta_\sigma=0$ outside the other surfaces, with $s_\sigma=\sqrt{\Delta_\sigma}$,
\begin{equation}\label{eq:s7}
J_\sigma=\frac{(\lambda_i+\lambda_j)^2\,s^7}{70\,(\lambda_i-\lambda_j)^3(\lambda_i-\lambda_k)(\lambda_i-\lambda_\ell)(\lambda_j-\lambda_k)(\lambda_j-\lambda_\ell)(\lambda_k-\lambda_\ell)^2}+O(s^9_\sigma),
\end{equation}
so $\Psep$ is three times but not four times continuously differentiable across the surface. Across $\lambda_1=\lambda_2+\lambda_3+\lambda_4$, with $\delta=\lambda_1-\lambda_2-\lambda_3-\lambda_4$, the formula contains terms proportional to $\delta^3\log|\delta|$.
\end{cor}
At $\lambda_4=0$, \eqref{eq:s7} for $(14|23)$ and $(24|13)$ gives the switching laws of the rank-three formula across $a^2=4bc$ and $b^2=4ac$. For $\sigma=(13|24)$ it describes how entangled states appear when a spectrum leaves the absolutely separable region; this law also follows from the geometry of the states with the most negative partial transpose on the orbit, which form a single local-unitary orbit of codimension seven (Proposition~\ref{prop:edge}); the exponent $\frac72$ is half this codimension.

\begin{figure}[h!]\centering
{\begin{minipage}[b]{0.95\linewidth}
\includegraphics[width=1\textwidth]{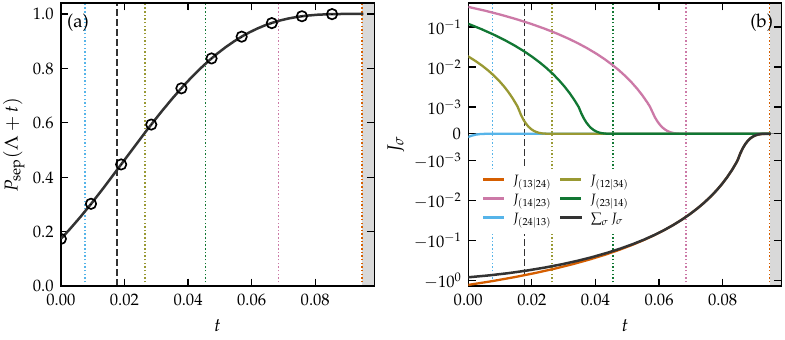}
\end{minipage}}
\caption{Theorem~\ref{thm:general} along a common shift, for $\Lambda\propto(0.5177,0.4076,0.0695,0.0052)$, which lies beyond $\lambda_1=\lambda_2+\lambda_3+\lambda_4$ and has five active pair terms. (a) $\Psep(\Lambda+t(1,1,1,1))$, which by Corollary~\ref{cor:negativity} is the distribution function of the negativity on the orbit of $\Lambda$ (mean $0.02488$); circles: direct Haar sampling ($2\times10^5$ states each). (b) The pair terms $J_\sigma$ of~\eqref{eq:J4} on a symmetric logarithmic scale, and their sum $\Psep-1$. Dotted verticals mark the switching points $\Delta_\sigma=0$ in the colour of the pair partition, the dashed vertical the crossing of $\lambda_1=\lambda_2+\lambda_3+\lambda_4$, and grey the absolutely separable region.}
\label{fig:shift}
\end{figure}

Theorem~\ref{thm:general} also gives, on every orbit, the distribution of the negativity~\cite{VidalWerner2002}, which we write as $\mathcal N(\rho)=\max\bigl(0,-\lambda_{\min}(\rho^\PT)\bigr)$. Since the partial transpose has at most one negative eigenvalue, $\mathcal N$ is also $\frac12(\|\rho^\PT\|_1-1)$.
\begin{cor}\label{cor:negativity}
For every spectrum $\Lambda$ and $t\geqslant0$,
\begin{eqnarray}\label{eq:negativity}
\Pr\Set{\bsU\in\rU(4): \cN(\rho_{\bsU,\Lambda})\leqslant t}&=&\Psep(\Lambda+t(1,1,1,1)),\\
\bbE_{\bsU}\Br{\mathcal N(\rho_{\bsU,\Lambda})}&=&\int_0^\infty\Br{1-\Psep(\Lambda+t(1,1,1,1))}\dif t .
\end{eqnarray}
\end{cor}
The density of $\mathcal N$ on $(0,\infty)$ is given by~\eqref{eq:jump-formula} at the shifted spectrum. Figure~\ref{fig:shift} shows an example.

%---------------------------------------------------%
\subsection{Averages over unitarily invariant ensembles}\label{sec:ensembles}
%---------------------------------------------------%

Let $\rho$ be a random two-qubit state whose law is invariant under $\rho\mapsto \bsV\rho\bsV^\dagger$ for all $\bsV\in\rU(4)$. Then $\rho=\bsU\diag(\Lambda)\bsU^\dagger$ with $\bsU$ Haar distributed and independent of the spectrum $\Lambda$, and
\begin{equation}\label{eq:average}
\Pr\Set{\rho\ \text{separable}}=\int\Psep(\Lambda)w(\Lambda)[\dif\Lambda] ,
\end{equation}
where $w$ is the density of the spectrum, normalized on the simplex of unordered spectra with respect to Lebesgue measure $[\dif\Lambda]$. We consider the induced measures, which include the Hilbert--Schmidt measure, and the Bures measure~\cite{Hall1998,ZyczkowskiSommers2001,ZyczkowskiSommers2003,SommersZyczkowski2003,BengtssonZyczkowski2017}. The induced measure with ancilla dimension $K$, obtained by tracing a Haar-random pure state on $\bbC^4\ot\bbC^K$, has
\begin{equation}
w_K(\Lambda)\propto [V_4(\bdlambda)]^2\prod_{i=1}^4\lambda_i^{K-4}\qquad(K\geqslant4),
\end{equation}
and for $K=3$ it is supported on rank-three states with $w_3\propto (abc)V^2$ on $(a,b,c,0)$; the case $K=4$ is the Hilbert--Schmidt measure.

Because the weights are symmetric, the average of the switched form~\eqref{eq:J4} reduces to a single pair term, $J_{(12|34)}$, integrated over the region where its roots are real and multiplied by $12$. In coordinates adapted to that pair term all square roots disappear and the integrand becomes a polynomial times the logarithms $\log t$, $\log(1-t)$, $\log|1-2t|$ and the same functions of a second variable, so every average is a rational number:

\begin{prop}\label{prop:rational}
For every integer $K\geqslant3$, the induced-measure average $P_K$ is a rational number.
\end{prop}

We carried out these integrals exactly, separately for each $K=3,\dots,20$ and with no input other than the closed forms and the weights (Appendix~\ref{app:ensembles}). The resulting averages are rational numbers, and all of them are given by
\begin{equation}\label{eq:PK}
P_K=1-\frac{3\,(2K^2-2K+1)C_{K-1}}{\binom{3K}{K}},\qquad C_n:=\frac1{n+1}\binom{2n}n .
\end{equation}
This formula was identified from the eighteen exact values; for general $K$ it is not derived. The first values are
\begin{equation}
P_3=\frac1{14},\quad P_4=\frac8{33},\quad P_5=\frac{61}{143},\quad P_6=\frac{259}{442},\quad P_7=\frac{27}{38},\quad P_8=\frac{5960}{7429}.
\end{equation}
The value $P_4=\frac8{33}$ is the Hilbert--Schmidt separability probability established in~\cite{HuongKhoi2024,ZhangJiangXie2025}, of which Theorem~\ref{thm:general} gives a new derivation. The values for $K\geqslant5$ coincide with the rational values found numerically by Slater and Dunkl~\cite{SlaterDunkl2015}, $P_3=\frac1{14}$ is the value their formula gives at $K=3$, and~\eqref{eq:PK} is identical, as a function of $K$, to their conjectured formula, which is thereby proved for $K\leqslant20$:
\begin{equation}
P_K=1-\frac{3\cdot4^{k+3}\,(2k^2+14k+25)\,\Gamma(k+\frac72)\,\Gamma(2k+9)}{\sqrt\pi\;\Gamma(3k+13)},\qquad k=K-4.
\end{equation}
Related results for the part of these probabilities with $\det\Pa{\rho^\PT}>\det(\rho)$, and for real and quaternionic analogues, appear in~\cite{SlaterDunkl2015b,Slater2018b}. Direct sampling of the induced measure ($2\times10^6$ states for each $K$) gives $0.07134(18)$, $0.24213(30)$, $0.42675(35)$ and $0.58639(35)$ for $K=3,4,5,6$. Here $K=3$ refers to $\rho=\frac{\bsG\bsG^\dagger}{\tr{\bsG\bsG^\dagger}}$ with $\bsG$ a $4\times3$ complex Ginibre matrix; the value $0.1652$ reported in~\cite{KhvedelidzeRogojin2018} for random rank-three states refers to a different construction of the rank-three ensemble. If~\eqref{eq:PK} holds for all $K$, as conjectured in~\cite{SlaterDunkl2015}, then for large $K$
\begin{equation}
1-P_K=\sqrt3\,K\Bigl(\frac{16}{27}\Bigr)^K\bigl[1+O(K^{-1})\bigr],
\end{equation}
and the entangled fraction decays exponentially in the ancilla dimension (compare the threshold phenomena of~\cite{Aubrun2014} in growing local dimension).

\paragraph{The Bures measure.}

For the Bures weight the same coordinates reduce~\eqref{eq:average} to a three-dimensional integral over the unit cube of an algebraic function times logarithms, namely~\eqref{eq:numerator-cube} with the weight $w_K/V_4^2$ replaced by $w_B/V_4^2$, which we evaluate by tanh--sinh quadrature in double precision, with the cube split at $t=\frac12$ and $u=\frac12$, where $\log|1-2t|$ and $\log|1-2u|$ are singular. Halving the step from $h=\frac1{32}$ to $\frac1{64}$ and from $\frac1{64}$ to $\frac1{128}$ changes the result by $2.2\times10^{-12}$ and $1.2\times10^{-12}$; at this level the changes are set by rounding and no longer decrease with $h$, and we take $2\times10^{-12}$ as the quadrature uncertainty. As a check, the same scheme reproduces the Bures normalization $\frac{\pi^2}{71680}$~\cite{SommersZyczkowski2003} to $10^{-12}$ and, with the weight replaced by the Hilbert--Schmidt one, the value $\frac8{33}$ to $10^{-15}$. By Theorem~\ref{thm:general},
\begin{equation}\label{eq:PB}
P_B=0.07331452344,
\end{equation}
with a quadrature uncertainty of $2\times10^{-12}$; the value at $h=\frac1{128}$ is $0.073314523438914$.

Direct sampling gives an estimate that does not use the closed form. For $7.5\times10^9$ states drawn from the Bures measure by the method of~\cite{Osipov2010}, the criterion~\eqref{eq:det-criterion} gives $0.0733193(30)$, which differs from~\eqref{eq:PB} by $1.6\sigma$. The same simulation excludes the value $\frac{1680(\sqrt2-1)}{\pi^8}=\allowbreak0.0733389$ proposed in~\cite{Slater2005} by $6.5\sigma$. The rational value $\frac{25}{341}=0.0733138$ proposed in~\cite{Slater2019} on the basis of quasi-random estimates differs from~\eqref{eq:PB} by $7.4\times10^{-7}$; this is below the resolution of the direct simulation, but far above the quadrature uncertainty of~\eqref{eq:PB}, so the quadrature excludes this value.

\begin{figure}[h!]\centering
{\begin{minipage}[b]{0.95\linewidth}
\includegraphics[width=1\textwidth]{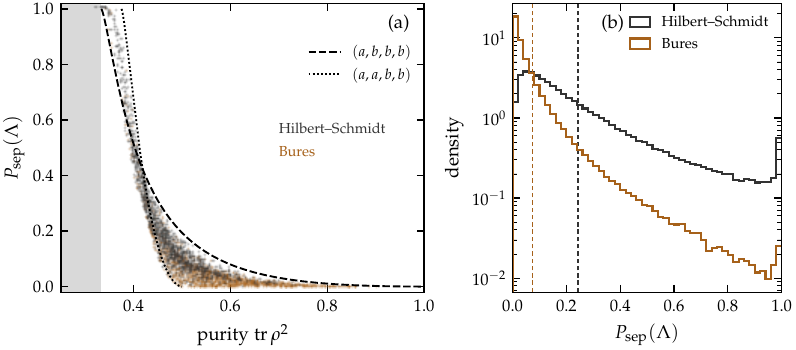}
\end{minipage}}
\caption{$\Psep(\Lambda)$ over the Hilbert--Schmidt and Bures ensembles. (a) $\Psep$ against the purity for $1500$ spectra from each ensemble, with the degenerate families of Table~\ref{tab:1}; grey: $\Tr{\rho^2}\leqslant\frac13$. (b) Distribution of $\Psep(\Lambda)$ under the two ensembles ($2\times10^5$ spectra each); dashed lines: the averages $8/33$ and $P_B$.}
\label{fig:purity}
\end{figure}

Figure~\ref{fig:purity} shows how the two measures weight the spectra. The Bures measure puts more weight on spectra of higher purity, where $\Psep$ is small; every state with $\tr{\rho^2}\leqslant\frac13$ is separable~\cite{Zyczkowski1998,GurvitsBarnum2002}.

\begin{table}[t]
\centering
\caption{Separability probabilities of unitarily invariant two-qubit ensembles. The values in the third column are averages of the closed forms of Section~\ref{sec:results}; for the Bures measure the control-variate estimate~\eqref{eq:PBcv} is $0.0733146(2)$.}
\label{tab:ensembles}
\renewcommand{\arraystretch}{1.35}
\small
\begin{tabular}{@{}p{0.2\textwidth}p{0.27\textwidth}p{0.2\textwidth}p{0.25\textwidth}@{}}
\toprule
Ensemble & Spectral weight & Closed-form average & Previous results\\
\midrule
induced, $K=3$ & $V^2abc$ on rank three & $1/14$ & formula of~\cite{SlaterDunkl2015} at $K=3$\\
Hilbert--Schmidt ($K=4$) & $V_4^2$ & $8/33$ & $8/33$, proved~\cite{HuongKhoi2024}\\
induced, $K\geqslant5$ & $V_4^2\prod\lambda_i^{K-4}$ & Eq.~\eqref{eq:PK}, $K\leqslant20$ & conjectured formula~\cite{SlaterDunkl2015}\\
Bures & $V_4^2\prod\lambda_i^{-1/2}\prod_{i<j}(\lambda_i+\lambda_j)^{-1}$ & $0.07331452344$ & $0.0733389$~\cite{Slater2005}; $25/341$~\cite{Slater2019}\\
\bottomrule
\end{tabular}
\end{table}

\begin{figure}[h!]\centering
{\begin{minipage}[b]{0.95\linewidth}
\includegraphics[width=1\textwidth]{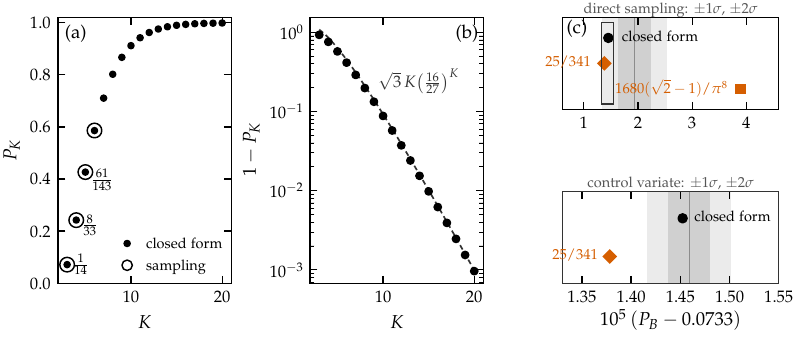}
\end{minipage}}
\caption{Ensemble averages. (a) Induced-measure averages $P_K$: exact values of the closed forms (dots) and direct sampling ($2\times10^6$ states each, circles). (b) $1-P_K$ on a logarithmic scale with the asymptote $\sqrt3\,K\Pa{\frac{16}{27}}^K$. (c) Bures average. Top: closed form and the values $\frac{25}{341}$~\cite{Slater2019} and $\frac{1680(\sqrt2-1)}{\pi^8}$~\cite{Slater2005}, against the $\pm1\sigma$ and $\pm2\sigma$ bands of direct sampling of $7.5\times10^9$ states. Bottom: the boxed interval enlarged, with the bands of the control-variate estimate~\eqref{eq:PBcv}.}
\label{fig:ensembles}
\end{figure}

%===================================================%
\section{Proofs of the main results}\label{sec:proof-general}
%===================================================%

We fix a full-rank spectrum $\Lambda$ with distinct eigenvalues; repeated eigenvalues are treated by continuity at the end. The spectrum need not be normalized, since $\Psep(c\Lambda)=\Psep(\Lambda)$ for $c>0$. After a sufficiently large common shift $\Lambda+t(1,1,1,1)$, every spectrum is absolutely separable\footnote{Indeed, given the ordering of $\lambda_1\geqslant\lambda_2\geqslant \lambda_3\geqslant \lambda_4\geqslant0$, for $t\geqslant\frac12$, $0\leqslant (\lambda_1+t)-(\lambda_3+t)\leqslant 1\leqslant 2t\leqslant 2\sqrt{(\lambda_2+t)(\lambda_2+t)}$. Thus $\Lambda+t(1,1,1,1)$ is absolutely separable.}, where $\Psep=1$ and no pair term is active; it therefore suffices to show that the two sides of~\eqref{eq:J4} have the same derivative along the shift. That is,
\begin{eqnarray*}
\frac{\dif}{\dif t}\Psep(\Lambda+t(1,1,1,1)) = \sum_{\sigma\in\frak P:\,\Delta_\sigma>0}\frac{\dif}{\dif t} J_\sigma(\Lambda+t(1,1,1,1)).
\end{eqnarray*}
The proof has four steps:
\begin{enumerate}[(i)]
\item the derivative of $\Psep$ along the common shift of the eigenvalues is the jump of an averaged resolvent across the real axis (Section~\ref{sec:jump});
\item Gaussian integration, a reduction to Schmidt form and the HCIZ integral write this resolvent as a one-dimensional integral over a Schmidt parameter (Section~\ref{sec:hciz});
\item the jump comes only from logarithms of quadratic polynomials in the Schmidt parameter, and the polynomial belonging to a pair partition is negative somewhere exactly when its discriminant is positive (Sections~\ref{sec:channels} and~\ref{sec:1d});
\item the resulting rational integrals are the shift derivatives of the pair terms (Sections~\ref{sec:wall} and~\ref{sec:conclusion}).
\end{enumerate}
The analytic lemmas are collected in Appendix~\ref{app:hciz}, the sharp alternant in Appendix~\ref{app:sharp}, and the finite algebraic identities, which are verified by exact computation, in Appendix~\ref{app:certs}. The proofs of the corollaries of Section~\ref{sec:results} are collected in Section~\ref{sec:proofs-cor}.

%---------------------------------------------------%
\subsection{The resolvent jump}\label{sec:jump}
%---------------------------------------------------%

Let $\rho_{\bsU,\Lambda}=\bsU\diag(\Lambda)\bsU^\dagger$ with $\bsU\in\rU(4)$ Haar distributed, denote $\bsA_{\bsU,\Lambda}=\rho_{\bsU,\Lambda}^\PT$, and
$$
a_1(\bsU,\Lambda)\leqslant a_2(\bsU,\Lambda)\leqslant a_3(\bsU,\Lambda)\leqslant a_4(\bsU,\Lambda)
$$
be the eigenvalues of $\bsA_{\bsU,\Lambda}$. Since the partial transpose of a two-qubit state has at most one negative eigenvalue~\cite{SanperaTarrachVidal1998},
$$
a_4(\bsU,\Lambda)\geqslant a_3(\bsU,\Lambda)\geqslant a_2(\bsU,\Lambda)\geqslant0.
$$
For $t\in\bbR_{\geqslant0}$, put $\Lambda(t)\equiv\Lambda+t(1,1,1,1)$. Then $\bsU\diag(\Lambda(t))\bsU^\dagger=\rho_{\bsU,\Lambda}+t\I$ and its partial transpose is $\bsA_{\bsU,\Lambda}+t\I=\Pa{\bsU\diag(\Lambda(t))\bsU^\dagger}^\PT$, so that
\begin{equation*}
\Psep(\Lambda(t))=\Pr\Set{\bsU\in\rU(4):a_1(\bsU,\Lambda)+t\geqslant0}.
\end{equation*}
The averaged resolvent
\begin{equation}\label{eq:resolvent}
\cG_\Lambda(z)=\bbE_{\bsU}\Br{\Tr{(\bsA_{\bsU,\Lambda}+z\I)^{-1}}}
\end{equation}
is holomorphic outside the real interval $[-a_4(\bsU,\Lambda),-a_1(\bsU,\Lambda)]$, and so is the Stieltjes transform
$$
S(z) := \int_{\bbR}\frac{\dif\nu(x)}{z-x}
$$
of a probability measure $\nu$ on $\bbR$. Its boundary values are given by the Sokhotski--Plemelj formula~\cite{Privalov1950,Muskhelishvili1972},
\begin{eqnarray}\label{eq:SPformula}
S(t\pm\mathrm i0) = \text{p.v.} \int_{\bbR} \frac{\dif\nu(x)}{t-x}\mp \mathrm i \pi p(t),
\end{eqnarray}
where $p$ is the density of $\nu$ at $t$. Note that Sokhotski--Plemelj formula is a fundamental result in complex analysis
and mathematical physics that describes the boundary values of a Cauchy-type integral when the
evaluation point approaches the contour of integration. It essentially relates the limiting values
of an analytic function from either side of a curve to the principal value integral along that curve
and the function’s density. Consequently
$$
\frac{\dif\nu(t)}{\dif t} = p(t)= -\frac1{2\pi\mathrm i}\Pa{S(t+\mathrm i0)-S(t-\mathrm i0)}.
$$

\begin{lem}\label{lem:jump}
In the sense of distributions on $t\in\bbR_{>0}$,
\begin{center}
\fcolorbox{purple}{lightgray}{
\parbox{16.3cm}{
\begin{equation}\label{eq:jump}
\frac{\dif}{\dif t}\Psep(\Lambda(t))=-\frac1{2\pi\mathrm i}\Pa{\cG_\Lambda(t+\mathrm i0)-\cG_\Lambda(t-\mathrm i0)}.
\end{equation}
}}
\end{center}
\end{lem}

\begin{proof}
Note that
$\cG_\Lambda(z)=\bbE_{\bsU}\Br{\Tr{(\bsA_{\bsU,\Lambda}+z\I)^{-1}}}$ is the Stieltjes transform of the sum of the distributions of $-a_j(\bsU,\Lambda)$. The averaged resolvent in Eq.~\eqref{eq:resolvent} becomes
\begin{eqnarray}
\cG_\Lambda(z)=\bbE_{\bsU}\Br{\Tr{(\bsA_{\bsU,\Lambda}+z\I)^{-1}}}=\sum^4_{j=1}\bbE_{\bsU}\Br{\frac1{a_j(\bsU,\Lambda)+z}}.
\end{eqnarray}
For $z\notin[-a_4(\bsU,\Lambda),-a_1(\bsU,\Lambda)]$, this is holomorphic. Introduce the random variables $X_j(\bsU,\Lambda):=-a_j(\bsU,\Lambda)$ for $j=1,2,3,4$. Then $\frac1{a_j(\bsU,\Lambda)+z}=\frac1{z-X_j(\bsU,\Lambda)}$. Hence $\cG_\Lambda(z)=\sum^4_{j=1}\bbE_{\bsU}\Br{\frac1{z-X_j(\bsU,\Lambda)}}$. For each $j$, the function $z\mapsto \bbE_{\bsU}\Br{\frac1{z-X_j(\bsU,\Lambda)}}$ is the Stieltjes transform of the probability distribution $\nu_j$ of $X_j$.

Therefore $S(t+\mathrm i0)-S(t-\mathrm i0)=-2\pi\mathrm i p(t)$, which is applied to each $X_j$ gives
\begin{eqnarray}\label{eq:Gdifference}
\cG_\Lambda(t+\mathrm i0) - \cG_\Lambda(t-\mathrm i0)=-2\pi\mathrm i \sum^4_{j=1}p_j(t),
\end{eqnarray}
where $p_j(t)$ is the density of $X_j(\bsU,\Lambda)=-a_j(\bsU,\Lambda)$. Recall that $a_2(\bsU,\Lambda)\geqslant0$. Hence $X_k(\bsU,\Lambda)\leqslant0$ for $k=2,3,4$. Therefore, for every $t>0$, $p_k(t)=0$ for $k=2,3,4$. Only $X_1(\bsU,\Lambda)=-a_1(\bsU,\Lambda)$ can take positive values, so only $j=1$ contributes to the sum in Eq.~\eqref{eq:Gdifference}:
$$
\cG_\Lambda(t+\mathrm i0) - \cG_\Lambda(t-\mathrm i0)=-2\pi\mathrm i p_1(t).
$$
Note that
\begin{eqnarray*}
\Psep(\Lambda(t))=\Pr\Set{\bsU\in\rU(4):a_1(\bsU,\Lambda)+t\geqslant0}=\Pr\Set{X_1(\bsU,\Lambda)\leqslant t}.
\end{eqnarray*}
This is the cumulative distribution function of $X_1(\bsU,\Lambda)$. Therefore, in the sense of distributions on $(0,+\infty)$,
\begin{eqnarray*}
\frac{\dif}{\dif t}\Psep(\Lambda(t))=p_1(t) =-\frac1{2\pi\mathrm i}\Pa{\cG_\Lambda(t+\mathrm i0)-\cG_\Lambda(t-\mathrm i0)}.
\end{eqnarray*}
If $X_1$ has an atom at some $t>0$, the derivative $\frac{\dif}{\dif t}\Psep(\Lambda(t))=p_1(t)$ contains a Dirac delta. The Stieltjes transform jump formula $S(t+\mathrm i0)-S(t-\mathrm i0)=-2\pi\mathrm i p(t)$ remains valid in the distributional sense: the boundary values of the Stieltjes transform encode both the absolutely continuous part and the atoms. Thus $\frac{\dif}{\dif t}\Psep(\Lambda(t))=-\frac1{2\pi\mathrm i}\Pa{\cG_\Lambda(t+\mathrm i0)-\cG_\Lambda(t-\mathrm i0)}$ holds as an identity of distributions on $t\in\bbR_{>0}$, as stated in the lemma.\end{proof}

Note that $(\bsA_{\bsU,\Lambda}+(t+z)\I)^{-1}=(\bsA_{\bsU,\Lambda(t)}+z\I)^{-1}$. By definitions of $\cG_\Lambda$ and $\cG_{\Lambda(t)}$,
$$
\cG_{\Lambda}(t+z) =\bbE_{\bsU} \Br{(\bsA_{\bsU,\Lambda}+(t+z)\I)^{-1}} = \bbE_{\bsU}\Br{(\bsA_{\bsU,\Lambda(t)}+z\I)^{-1}}=\cG_{\Lambda(t)}(z).
$$
Because of this observation, the jump at a point $t$ is the jump at $t=0$ for the spectrum $\Lambda(t)$, it follows that
\begin{eqnarray*}
\frac{\dif}{\dif t}\Psep(\Lambda(t))=-\frac1{2\pi\mathrm i}\Pa{\cG_{\Lambda(t)}(\mathrm i0)-\cG_{\Lambda(t)}(-\mathrm i0)}.
\end{eqnarray*}
It therefore suffices to compute the jump at $0$ for every spectrum.

%---------------------------------------------------%
\subsection{Gaussian and HCIZ representation}\label{sec:hciz}
%---------------------------------------------------%

Let $z>M_{\Lambda}=\max_{\bsU\in\rU(4)}\norm{\bsA_{\bsU,\Lambda}}$, so that $\bsA_{\bsU,\Lambda}+z\I=\bsA_{\bsU,\Lambda(z)}$ is positive definite, where $\Lambda(z)=\Lambda+z(1,1,1,1)$ and $\rho_{\bsU,\Lambda(z)}=\rho_{\bsU,\Lambda}+z\I$. For a positive definite $4\times4$ matrix $\bsB$,
$$
\tr{\bsB^{-1}}=\frac{\ee_3(\bsB)}{\det(\bsB)},
$$
where $\ee_3$ is the third elementary symmetric function of the four eigenvalues, and
\begin{equation}
\frac1{\det(\bsB)}=\frac1{\pi^4}\int_{\bbC^4}e^{-\Innerm{\bsx}{\bsB}{\bsx}}[\dif\bsx].
\end{equation}
With $\bsx=\sqrt{r}\bsv\in\bbC^4$, where $r>0$ and $\norm{\bsv}=1$, the Lebesgue measure factorizes as
\begin{eqnarray*}
[\dif\bsx]&=&(\sqrt{r})^7\dif(\sqrt{r}) \delta(1-\norm{\bsv})[\dif\bsv]=\frac12r^3\dif r\delta(1-\norm{\bsv})[\dif\bsv]\\
&=& \frac{\pi^4}{\Gamma(4)}r^3\dif r \times \frac{\Gamma(4)}{2\pi^4}\delta(1-\norm{\bsv})[\dif\bsv],
\end{eqnarray*}
one has $\pi^{-4}[\dif\bsx]=\frac16r^3\dif r\times \dif \rS(\bsv)$, where $\dif \rS(\bsv):=\frac{\Gamma(4)}{2\pi^4}\delta(1-\norm{\bsv})[\dif\bsv]$ is the normalized uniform measure on the unit sphere. Since the partial transpose is self-adjoint for the Hilbert--Schmidt inner product and $\Tr{\proj{\bsv}^\PT}=1$,
\begin{equation}
\Innerm{\bsx}{\bsA_{\bsU,\Lambda}+z\I}{\bsx}=r\Innerm{\bsv}{\bsA_{\bsU,\Lambda}+z\I}{\bsv}=r\Tr{\rho_{\bsU,\Lambda(z)}\bsB_{\bsv}},\qquad \bsB_{\bsv}=\proj{\bsv}^\PT .
\end{equation}
Hence
\begin{center}
\fcolorbox{purple}{lightgray}{
\parbox{16.3cm}{
\begin{eqnarray}\label{eq:gauss}
\cG_\Lambda(z) = \int_0^\infty\frac{r^3}6\dif r\int \dif \rS(\bsv)\bbE_{\bsU}\Br{\ee_3\Pa{\rho_{\bsU,\Lambda(z)}^\PT}\ee^{-r\tr{\rho_{\bsU,\Lambda(z)}\bsB_{\bsv}}}}.
\end{eqnarray}
}}
\end{center}
Indeed,
\begin{eqnarray*}
&&\cG_\Lambda(z)=\bbE_{\bsU}\Br{\Tr{(\bsA_{\bsU,\Lambda}+z\I)^{-1}}}=\bbE_{\bsU}\Br{\frac{\ee_3(\bsA_{\bsU,\Lambda}+z\I)}{\det(\bsA_{\bsU,\Lambda}+z\I)}}\\
&&=\bbE_{\bsU}\Br{\ee_3(\bsA_{\bsU,\Lambda(z)})\frac1{\pi^4}\int_{\bbC^4}\ee^{-\Innerm{\bsx}{\bsA_{\bsU,\Lambda(z)}}{\bsx}}[\dif\bsx]}\\
&&= \frac1{\pi^4}\int_{\bbC^4}[\dif\bsx]\bbE_{\bsU}\Br{\ee_3(\bsA_{\bsU,\Lambda(z)})\ee^{-\Innerm{\bsx}{\bsA_{\bsU,\Lambda(z)}}{\bsx}}}\\
&&=\int_0^\infty\frac{r^3}6\dif r\int \dif \rS(\bsv)\bbE_{\bsU}\Br{\ee_3\Pa{\rho_{\bsU,\Lambda(z)}^\PT}\ee^{-r\tr{\rho_{\bsU,\Lambda(z)}\bsB_{\bsv}}}},
\end{eqnarray*}
the integral being absolutely convergent for $z>M_\Lambda$.

\emph{The cubic insertion.} Write a Hermitian operator on $\bbC^2\ot\bbC^2$ as
\begin{equation}\label{eq:bloch}
\bsX=\frac14\Pa{x_0\I\ot \I+\bsa\cdot\boldsymbol\sigma\ot \I+\I\ot\bsb\cdot\boldsymbol\sigma+\sum^3_{i,j=1}T_{ij}\,\sigma_i\ot\sigma_j},
\end{equation}
where $\bsT=(T_{ij})\in\bbR^{3\times 3}$.

\begin{lem}\label{lem:e3}
It holds that
\begin{center}
\fcolorbox{purple}{lightgray}{
\parbox{16.3cm}{
$$
\ee_3(\bsX^\PT) - \ee_3(\bsX)=\frac14\det(\bsT)
$$
}}
\end{center}
for every Hermitian $\bsX\in\Herm(\bbC^4)$ written in the form of \eqref{eq:bloch}.
\end{lem}

\begin{proof}
From \cite[Lemma C1]{ZhangXieTao2025}, we see that the characteristic polynomial of $\bsX$ is given by
\begin{eqnarray*}
x^4 - x^3 + \frac{p+6}{16}x^2-\frac{2p-q+4}{64}x + \frac{p-q+r+1}{256}=0,
\end{eqnarray*}
where
\begin{eqnarray*}
\begin{cases}
p=&-2\Pa{\abs{\bsa}^2+\abs{\bsb}^2+\abs{\bsT}^2},\\
q=&-8\Pa{\Innerm{\bsa}{\bsT}{\bsb}-\det(\bsT)},\\
r=&\Pa{\abs{\bsa}^2-\abs{\bsb}^2}^2+2(\abs{\bsa}^2+\abs{\bsb}^2)\abs{\bsT}^2+2\abs{\bsT^\t\bsT}^2+8\Innerm{\bsa}{\widehat\bsT}{\bsb}\\
&
-\abs{\bsT}^4-4\Pa{\Innerm{\bsa}{\bsT\bsT^\t}{\bsa}+\Innerm{\bsb}{\bsT^\t\bsT}{\bsb}}.
\end{cases}
\end{eqnarray*}
where  $\widehat\bsT$ is the cofactor matrix of the correlation matrix $\bsT$. Let $\bsD=\diag(1,-1,1)$. Then
\begin{eqnarray*}
\bsX^\PT = \frac14\Pa{x_0\I\ot\I + \bsa\cdot\bdsigma\ot\I + \I\ot (\bsD\bsb)\cdot\bdsigma + \sum_{i,j}(\bsT\bsD)_{ij}\sigma_i\ot\sigma_j}
\end{eqnarray*}
whose characteristic polynomial  is given by
\begin{eqnarray*}
y^4 - y^3 + \frac{\tilde p+6}{16}y^2-\frac{2\tilde p- \tilde q+4}{64}y + \frac{\tilde p-\tilde q+\tilde r+1}{256}=0,
\end{eqnarray*}
where
\begin{eqnarray*}
\begin{cases}
\tilde p=&-2\Pa{\abs{\bsa}^2+\abs{\bsD\bsb}^2+\abs{\bsT\bsD}^2},\\
\tilde q=&-8\Pa{\Innerm{\bsa}{\bsT\bsD}{\bsD\bsb}-\det(\bsT\bsD)},\\
\tilde r=&\Pa{\abs{\bsa}^2-\abs{\bsD\bsb}^2}^2+2(\abs{\bsa}^2+\abs{\bsD\bsb}^2)\abs{\bsT\bsD}^2+2\abs{(\bsT\bsD)^\t(\bsT\bsD)}^2+8\Innerm{\bsa}{\widehat{\bsT\bsD}}{\bsD\bsb}\\
&
-\abs{\bsT\bsD}^4-4\Pa{\Innerm{\bsa}{(\bsT\bsD)(\bsT\bsD)^\t}{\bsa}+\Innerm{\bsD\bsb}{(\bsT\bsD)^\t(\bsT\bsD)}{\bsD\bsb}}.
\end{cases}
\end{eqnarray*}
Based on the above observations, we infer that
\begin{eqnarray*}
\ee_3(\bsX^\PT) - \ee_3(\bsX)  &=&  \frac{2\tilde p- \tilde q+4}{64} - \frac{2 p-  q+4}{64} = \frac{2(\tilde p - p) + (q-\tilde q)}{64}\\
&=& \frac{q-\tilde q}{64} = \frac14\det(\bsT),
\end{eqnarray*}
where
\begin{eqnarray*}
\tilde p &=& -2\Pa{\abs{\bsa}^2+\abs{\bsD\bsb}^2+\abs{\bsT\bsD}^2} = -2\Pa{\abs{\bsa}^2+\abs{\bsb}^2+\abs{\bsT}^2}=p,\\
\tilde q &=& -8\Pa{\Innerm{\bsa}{\bsT\bsD}{\bsD\bsb}-\det(\bsT\bsD)} = -8\Pa{\Innerm{\bsa}{\bsT}{\bsb}+\det(\bsT)} =q-16\det(\bsT),
\end{eqnarray*}
implying that
\begin{eqnarray*}
\ee_3(\bsX^\PT) - \ee_3(\bsX)  = \frac{q-\tilde q}{64} = \frac{16\det(\bsT)}{64} = \frac14\det(\bsT).
\end{eqnarray*}
This completes the proof.
\end{proof}

This is a polynomial identity of degree three (Appendix~\ref{app:certs}). We treat the source as a general Hermitian matrix $\Omega(\Theta)$, written in the following form with correlation coordinates $\Theta_{ij}$:
$$
\Omega(\Theta) =\Omega(\zero) +  \sum^3_{i,j=1}\Theta_{ij}\bsE_{ij},\qquad \bsE_{ij}=\frac14\sigma_i\ot\sigma_j,
$$
where $\Omega(\zero):=r\bsB_{\bsv}$ only after differentiating; this is why the HCIZ integral is needed for sources with arbitrary eigenvalues. Then $\partial_{\Theta_{ij}}\ee^{-\Tr{\bsX\Omega}}=(-\frac14T_{ij})\ee^{-\Tr{\bsX\Omega}}$, implying
\begin{eqnarray*}
\det(\bsT)\ee^{-\Tr{\bsX\Omega}} = (-4)^3\det(\partial_\Theta)\ee^{-\Tr{\bsX\Omega}},
\end{eqnarray*}
and since $\ee_3(\rho_{\bsU,\Lambda(z)})=\ee_3(\Lambda(z))$ is constant on the orbit, for $\bsX=\rho_{\bsU,\Lambda(z)}$ whose correlation matrix is $\bsT$,
\begin{eqnarray}\label{eq:insertion}
\bbE_{\bsU}[\ee_3\Pa{\Pa{\rho_{\bsU,\Lambda(z)}}^\PT}\ee^{-\Tr{\rho_{\bsU,\Lambda(z)}\Omega}}]=\Br{\ee_3(\Lambda(z))-16\det(\partial_\Theta)} \bbE_{\bsU}\Br{\ee^{-\Tr{\rho_{\bsU,\Lambda(z)}\Omega}}} .
\end{eqnarray}
Indeed,
\begin{eqnarray*}
&&\bbE_{\bsU}[\ee_3\Pa{\Pa{\rho_{\bsU,\Lambda(z)}}^\PT}\ee^{-\Tr{\rho_{\bsU,\Lambda(z)}\Omega}}]= \bbE_{\bsU}\Br{\Pa{\ee_3({\rho_{\bsU,\Lambda(z)}})+\frac14\det(\bsT)}\ee^{-\Tr{\rho_{\bsU,\Lambda(z)}\Omega}}}\\
&&= \bbE_{\bsU}\Br{\ee_3(\Lambda(z))\ee^{-\Tr{\rho_{\bsU,\Lambda(z)}\Omega}}} + \bbE_{\bsU}\Br{\frac14\det(\bsT)\ee^{-\Tr{\rho_{\bsU,\Lambda(z)}\Omega}}}\\
&&=\ee_3(\Lambda(z))\bbE_{\bsU}\Br{\ee^{-\Tr{\rho_{\bsU,\Lambda(z)}\Omega}}} -16 \bbE_{\bsU}\Br{\det(\partial_\Theta)\ee^{-\Tr{\rho_{\bsU,\Lambda(z)}\Omega}}}\\
&&=\ee_3(\Lambda(z))\bbE_{\bsU}\Br{\ee^{-\Tr{\rho_{\bsU,\Lambda(z)}\Omega}}} -16\det(\partial_\Theta) \bbE_{\bsU}\Br{\ee^{-\Tr{\rho_{\bsU,\Lambda(z)}\Omega}}}\\
&&=\Pa{\ee_3(\Lambda(z))-16\det(\partial_\Theta)} \bbE_{\bsU}\Br{\ee^{-\Tr{\rho_{\bsU,\Lambda(z)}\Omega}}} .
\end{eqnarray*}
The average on the right is the HCIZ integral~\cite{HarishChandra1957,ItzyksonZuber1980} (see~\cite{ZhangLin,ZinnJustinZuber2003} for a review):
\begin{equation}\label{eq:HCIZ}
\bbE_{\bsU}\Br{\ee^{-\Tr{\bsU\diag(\Lambda(z))\bsU^\dagger\Omega}}}=\frac{12}{V_4(\bdlambda(z))V_4(\bdomega)}\sum_{\pi\in S_4}\sign(\pi) \ee^{-\Inner{\bdlambda_\pi(z)}{\bdomega}},
\end{equation}
where $ \bdlambda_\pi(z)=(\lambda_{\pi(1)},\lambda_{\pi(2)},\lambda_{\pi(3)},\lambda_{\pi(4)})+z(1,1,1,1)$ and $\bdomega=(\omega_0,\omega_1,\omega_2,\omega_3)$ are the eigenvalues of $\Omega$, $V_4(\bdomega)=\prod_{1\leqslant i<j\leqslant 4}(\omega_i-\omega_j)$, and $V_4(\bdlambda(z))$ is the Vandermonde product of $\Lambda(z)$, which equals $V_4(\bdlambda)$ of $\Lambda$. We call the $24$ terms of the sum the Weyl terms. Thus from Eqs.~\eqref{eq:gauss} and \eqref{eq:insertion}, we get that
\begin{eqnarray*}
\cG_\Lambda(z) &=& \int_0^\infty\frac{r^3}6\dif r\int \dif \rS(\bsv)\bbE_{\bsU}\Br{\ee_3\Pa{\rho_{\bsU,\Lambda(z)}^\PT}\ee^{-r\tr{\rho_{\bsU,\Lambda(z)}\bsB_{\bsv}}}}\\
&=& \int_0^\infty\frac{r^3}6\dif r\int \dif \rS(\bsv) \Br{\ee_3(\Lambda(z))-16\det(\partial_\Theta)} \bbE_{\bsU}\Br{\ee^{-r\Tr{\rho_{\bsU,\Lambda(z)}\bsB_{\bsv}}}}\\
&=&  \int_0^\infty\frac{r^3}6\dif r\int \dif \rS(\bsv) \Br{\ee_3(\Lambda(z))-16\det(\partial_\Theta)}\Pa{\frac{12}{V_4(\bdlambda)V_4(\bdomega)}\sum_{\pi\in S_4}\sgn(\pi)\ee^{-\Inner{\bdlambda_\pi(z)}{\bdomega}}}\\
&=& \frac{12}{V_4(\bdlambda)}\sum_{\pi\in S_4} \sgn(\pi)\int_0^\infty\frac{r^3}6\dif r\int \dif \rS(\bsv)\Pa{\Br{\ee_3(\Lambda(z))-16\det(\partial_\Theta)}\frac{\ee^{-\Inner{\bdlambda_\pi(z)}{\bdomega}}}{V_4(\bdomega)}},
\end{eqnarray*}
where $\bdomega$ is the eigenvalues of $r\bsB_{\bsv}$. That is,
\begin{center}
\fcolorbox{purple}{lightgray}{
\parbox{16.3cm}{
\begin{eqnarray}\label{eq:G(z)rep}
\cG_\Lambda(z) = \frac{12}{V_4(\bdlambda)}\sum_{\pi\in S_4} \sgn(\pi)\int_0^\infty\frac{r^3}6\dif r\int \dif \rS(\bsv)\Pa{\Br{\ee_3(\Lambda(z))-16\det(\partial_\Theta)}\frac{\ee^{-\Inner{\bdlambda_\pi(z)}{\bdomega}}}{V_4(\bdomega)}}.
\end{eqnarray}
}}
\end{center}
\emph{Schmidt reduction.} A local unitary $\bsV\ot \bar\bsW$ maps $\bsB_{\bsv}=\proj{\bsv}^\PT$ to $(\bsV\ot\bar \bsW)\bsB_{\bsv}(\bsV\ot\bar \bsW)^\dagger$, which is absorbed into the Haar average, and it acts on the correlation coordinates by $\Theta\mapsto \bsO_1\Theta \bsO_2^{\t}$ with $\bsO_1,\bsO_2\in\rS\rO(3)$, which leaves $\det(\partial_\Theta)$ invariant. The $\bsv$-average therefore reduces to the Schmidt form $\bsv=(\cos\phi)\ket{00}+(\sin\phi)\ket{11}$, where $\phi\in[0,\frac\pi2]$. The concurrence $\tau=\sin(2\phi)$ of a uniformly distributed unit vector has density $3\tau\sqrt{1-\tau^2}$, since $\sqrt{1-\tau^2}=|u|$ with $u$ as in Section~\ref{sec:families}, whose density on $[0,1]$ is $3u^2$, and $\bsB_{\bsv}$ has the eigenvalues $\cos^2\phi,\sin^2\phi,\pm\cos\phi\sin\phi$, i.e., $\frac12(1\pm\sqrt{1-\tau^2})$ and $\pm\frac12\tau$. We use the rational parameter $y\in(0,1)$, $\tau=\frac{2y}{1+y^2}$, and
\begin{equation}\label{eq:schmidt-y}
\bdomega=\frac{r}2\Pa{1+\sqrt{1-\tau^2}, \tau,1-\sqrt{1-\tau^2},-\tau}=\frac{r}{1+y^2}\Pa{1,  y, y^2,-y},\quad 1>y>y^2>-y
\end{equation}
labelling the eigenvalues of $\Omega(\zero)=r\bsB_{\bsv}$ in this order. Then
\begin{eqnarray*}
3\tau\sqrt{1-\tau^2}\dif\tau=\frac{12y(1-y^2)^2}{(1+y^2)^4}\dif y,\quad
V_4(\bdomega)=2r^6\frac{y^3(1-y^2)^3}{(1+y^2)^6}.
\end{eqnarray*}

\begin{lem}\label{lem:radial}
Let $\bsb=(b_0,b_1,b_2,b_3)$, and let $\bdomega(\Theta)=(\omega_0(\Theta),\omega_1(\Theta),\omega_2(\Theta),\omega_3(\Theta))$ be the eigenvalue branches of $\Omega=\Omega(\Theta)$ near $\Omega(0)=r\bsB_{\bsv}$ with the labelling~\eqref{eq:schmidt-y}, where $\Theta=(\Theta_{ij})$ is the correlation matrix of $\Omega$:
$$
\Omega(\Theta) = \Omega(\zero) + \sum^3_{i,j=1}\Theta_{ij}\bsE_{ij},\qquad \bsE_{ij}=\frac14\sigma_i\ot\sigma_j.
$$
It holds that
\begin{center}
\fcolorbox{purple}{lightgray}{
\parbox{16.3cm}{
\begin{equation}\label{eq:radialization}
[\ee_3(\bsb)-16\det(\partial_\Theta)]\frac{\ee^{-\Inner{\bsb}{\bdomega}}}{V_4(\bdomega)}
=\frac{r^3A_3+r^2A_2+rA_1+A_0}{4r^3y^2(1-y^2)^2} \frac{\ee^{-\Inner{\bsb}{\bdomega}}}{V_4(\bdomega)},
\end{equation}
}}
\end{center}
where
\begin{eqnarray*}
\begin{cases}
A_3=y^2(1-y^2)^2\Br{4\ee_3(\bsb)+(b_1-b_3)^2(b_0-b_1+b_2-b_3)},\\
A_2=-y(1-y^2)(1+y^2)B_2(y,\bsb),\\
A_1=-(1+y^2)^2B_1(y,\bsb),\\
A_0=16(1+y^2)^4 ,
\end{cases}
\end{eqnarray*}
for
\begin{eqnarray*}
B_2(y,\bsb)&=& - 4b^2_0 y + b_0b_1(y^2+4y-5) + b_0b_3(-y^2+4y+5) + 3b^2_1(1-y^2) \\
&&+ b_1b_2(5y^2-4y-1) + 4b^2_2 y + b_2b_3(-5y^2-4y+1)+3b^2_3(y^2-1)\\
B_1(y,\bsb)&=& b_0(3y^4-2y^2-9) + b_1(3y^4-8y^3+2y^2-8y+3) + b_2(-9y^4-2y^2+3) \\
&&+ b_3(3y^4+8y^3+2y^2+8y+3)
\end{eqnarray*}
\end{lem}
The lemma is a finite algebraic identity. Its proof consists of expanding the eigenvalue branches of $\Omega(\Theta)$ to third order in the correlation coordinates $\Theta$, applying the differential operator $\ee_3(\bsb)-16\det(\partial_\Theta)$ to the function $\frac{\ee^{-\Inner{\bsb}{\bdomega}}}{V_4(\bdomega)}$, and then collecting powers of $r$ and $y$. All coefficients $A_k$ are obtained by exact polynomial expansion.

\begin{proof}
Let
$$
F(\bdomega(\Theta))= \frac{\ee^{-\Inner{\bsb}{\bdomega(\Theta)}}}{V_4(\bdomega(\Theta))},\qquad \omega_0(\Theta)>\omega_1(\Theta)>\omega_2(\Theta)>\omega_3(\Theta).
$$
It suffices to derive the formula, see the details in Appendix~\ref{app:3rdDFO}:
\begin{center}
\fcolorbox{purple}{lightgray}{
\parbox{16.3cm}{
\begin{eqnarray}
\Pa{\det(\partial_\Theta)F(\bdomega(\Theta))}|_{\Theta=\zero} =\frac{r^3\hat A_3+r^2\hat A_2+r\hat A_1+\hat A_0}{64r^3y^2(1-y^2)^2}F(\bdomega(\zero)),
\end{eqnarray}
}}
\end{center}
where
\begin{eqnarray*}
\begin{cases}
\hat A_3=-y^2(1-y^2)^2(b_1-b_3)^2(b_0-b_1+b_2-b_3),\\
\hat A_2=y(1-y^2)(1+y^2)B_2(y,\bsb),\\
\hat A_1=(1+y^2)^2B_1(y,\bsb),\\
\hat A_0=-16(1+y^2)^4 ,
\end{cases}
\end{eqnarray*}
for
\begin{eqnarray*}
B_2(y,\bsb)&=& - 4b^2_0 y + b_0b_1(y^2+4y-5) + b_0b_3(-y^2+4y+5) + 3b^2_1(1-y^2) \\
&&+ b_1b_2(5y^2-4y-1) + 4b^2_2 y + b_2b_3(-5y^2-4y+1)+3b^2_3(y^2-1),\\
B_1(y,\bsb)&=& b_0(3y^4-2y^2-9) + b_1(3y^4-8y^3+2y^2-8y+3) + b_2(-9y^4-2y^2+3) \\
&&+ b_3(3y^4+8y^3+2y^2+8y+3).
\end{eqnarray*}
Based on the above observation, we get that
\begin{eqnarray*}
&&\Br{\ee_3(\bsb) - 16\det(\partial_\Theta)}F(\bdomega(\Theta))|_{\Theta=\zero} = \Br{\ee_3(\bsb) -  \frac{r^3\hat A_3+r^2\hat A_2+r \hat A_1+\hat A_0}{4r^3y^2(1-y^2)^2}}F(\bdomega(\zero)) \\
&&=\frac{r^3 \Pa{4\ee_3(\bsb)y^2(1-y^2)^2- \hat A_3}- r^2 \hat A_2- r \hat A_1-\hat A_0}{4r^3y^2(1-y^2)^2}F(\bdomega(\zero))\\
&&=\frac{r^3A_3+r^2A_2+rA_1+A_0}{4r^3y^2(1-y^2)^2} \frac{\ee^{-\Inner{\bsb}{\bdomega}}}{V_4(\bdomega)},
\end{eqnarray*}
where
\begin{eqnarray*}
\begin{cases}
A_3&=4\ee_3(\bsb)y^2(1-y^2)^2- \hat A_3=y^2(1-y^2)^2 \Br{4\ee_3(\bsb)+ (b_1-b_3)^2(b_0-b_1+b_2-b_3)},\\
A_2&=-\hat A_2=- y(1-y^2)(1+y^2)B_2(y,\bsb), \\
A_1&=-\hat A_1=- (1+y^2)^2 B_1(y,\bsb),\\
A_0&=-\hat A_0=16(1+y^2)^4.
\end{cases}
\end{eqnarray*}
This completes the proof.
\end{proof}

Since $\bdomega$ is proportional to $r$, i.e., $\bdomega=r\tilde\bdomega$, where $\tilde\bdomega=\frac1{1+y^2}\Pa{1, y,y^2, -y}$, the coefficient $A_k$ is homogeneous of degree $k$ in $\bsb$: it collects the terms with $k$ factors $\Inner{\bsb}{\partial\bdomega}$ from the exponential, and every other derivative, acting on the eigenvalue branches or on $\frac1{V_4(\bdomega)}$, lowers the power of $r$ by one; the powers of $y$ and $1-y^2$ come from the gaps of the eigenvalues~\eqref{eq:schmidt-y}. Each term of $\det(\partial_\Theta)$ differentiates once in each of three distinct coordinates, so the eigenvalue branches are needed only to multilinear order. The identity is verified exactly: the eigenvalue branches are expanded to the required multilinear order by Newton iteration on the characteristic polynomial, over $\bbQ(r,y,\bsb)$ (Appendix~\ref{app:certs}). In~\eqref{eq:HCIZ}, $\ee_3(\Lambda(z))=\ee_3(\bdlambda_\pi(z))$ for every $\pi$, so Lemma~\ref{lem:radial} applies term by term. By~\eqref{eq:schmidt-y},
\begin{equation}
\Inner{\bsb}{\bdomega}=\Inner{\bsb}{r\tilde\bdomega}=r\frac{N_{\bsb}(y)}{1+y^2},\qquad N_{\bsb}(y)=b_0+b_2y^2+(b_1-b_3)y .
\end{equation}
Then, via $\dif S(\bsv)=\frac{12y(1-y^2)^2}{(1+y^2)^4}\dif y$, \eqref{eq:G(z)rep} is reduced to
\begin{eqnarray*}
&&\cG_\Lambda(z) =\int_0^\infty\dif r\int S(\bsv)\frac{12}{V_4(\bdlambda)}\sum_{\pi\in S_4} \sgn(\pi)\frac{r^3}6 \frac{\sum^3_{k=0}r^kA_k}{4r^3y^2(1-y^2)^2} \frac{\ee^{-\Inner{\bdlambda_\pi(z)}{\bdomega}}}{V_4(\bdomega)}\\
&&= \int_0^\infty\dif r\int^1_0\dif y  \frac{12y(1-y^2)^2}{(1+y^2)^4}\frac{12}{V_4(\bdlambda)}\sum_{\pi\in S_4} \sgn(\pi)\frac{r^3}6 \frac{\sum^3_{k=0}r^kA_k}{4r^3y^2(1-y^2)^2} \frac{(1+y^2)^6}{2r^6y^3(1-y^2)^3} \ee^{-\Inner{\bdlambda_\pi(z)}{\bdomega}}\\
&&=  \int^1_0\dif y \int_0^\infty\dif r\frac3{V_4(\bdlambda)}\frac{(1+y^2)^2}{y^4(1-y^2)^3}\sum_{\pi}\sign(\pi)\sum_{m=3}^6A_{6-m}(\bdlambda_\pi(z))r^{-m}\exp\Pa{-r\tfrac{N_{\bdlambda_\pi(z)}(y)}{1+y^2}}.
\end{eqnarray*}
In the above, collecting the factors $\frac16r^3$, $\frac{12}{V_4(\bdlambda)}$, $\frac1{V_4(\bdomega)}$, the density of $y$ and~\eqref{eq:radialization}, the integrand of~\eqref{eq:G(z)rep} becomes
\begin{equation}\label{eq:q-integrand}
\frac3{V_4(\bdlambda)}\frac{(1+y^2)^2}{y^4(1-y^2)^3}\sum_{\pi}\sign(\pi)\sum_{m=3}^6A_{6-m}(\bdlambda_\pi(z))r^{-m}\exp\Pa{-r\tfrac{N_{\bdlambda_\pi(z)}(y)}{1+y^2}}.
\end{equation}

Each term is singular at $r=0$, but the sum is integrable there, because it equals the integrand of~\eqref{eq:gauss}, which is $O(r^3)$. The exponents are positive: $\frac1r\Inner{\bdlambda_\pi(z)}{\bdomega}=\Tr{\rho \bsB_{\bsv}}$ for the state $\rho$ of spectrum $\Lambda(z)$ that is diagonal in an eigenbasis of $\bsB_{\bsv}$, with the eigenvalues in the order $\pi$, and $\tr{\rho \bsB_{\bsv}}=\Innerm{\bsv}{\rho^\PT}{\bsv}\geqslant z-M_\Lambda$. In particular $-\frac{N_{\bsb}(y)}{1+y^2}\leqslant M_\Lambda$ at $z=0$, for all $\bsb$ and $y$.
\begin{lem}\label{lem:mellin}
Let $f(r)=\sum_nc_nr^{-m_n}\ee^{-\beta_nr}$ be a finite sum with $m_n\in\set{3,4,5,6}$ and $\beta_n>0$, integrable on $(0,1)$. Then
\begin{equation}\label{eq:mellin}
\int_0^\infty f(r)\dif r =\sum_nc_n\frac{(-1)^{m_n}}{(m_n-1)!}\,\beta_n^{m_n-1}\log\beta_n+\sum_nc_n\,p_{m_n}(\beta_n),
\end{equation}
with the polynomials $p_m(\beta)=(-\beta)^{m-1}\frac{H_{m-1}-\gamma}{(m-1)!}$, where $H_n$ are the harmonic numbers and $\gamma$ is Euler's constant.
\end{lem}

\begin{proof}
Each term $r^{-m_n}\ee^{-\beta_n r}$ diverges at $r=0$ for $m_n\geqslant3$, although the sum $f(r)$ is integrable there. We therefore introduce an analytic regulator: for $\alpha>\max_nm_n-1$ (for instance $\alpha>5$), the integral
\begin{eqnarray}
I(\alpha) := \int^\infty_0 r^\alpha f(r)\dif r = \sum_n c_n \beta^{m_n-1-\alpha}_n\Gamma(\alpha-m_n+1)
\end{eqnarray}
converges and is meromorphic in $\alpha$. Since $f$ is integrable on $(0,1)$ and decays exponentially, $r^\alpha f(r)$ is dominated by an integrable function for $\alpha$ near $0$; hence $I$ is analytic at $\alpha=0$, and the residue of the simple pole at $\alpha=0$ must vanish. Expanding each term as $r^{-m}\ee^{-\beta r}=\sum_k(-\beta)^k r^{k-m}/k!$, this residue is the coefficient of the logarithmic divergence $r^{-1}$, so
\begin{eqnarray}\label{eq:intresult2}
\sum_n c_n \frac{(-1)^{m_n-1}}{(m_n-1)!} \beta_n^{m_n-1} = 0 .
\end{eqnarray}
Using $\Gamma(\alpha-m+1)=\frac{(-1)^{m-1}}{(m-1)!}\bigl[\alpha^{-1}+(H_{m-1}-\gamma)+O(\alpha)\bigr]$ for integer $m\geqslant1$ and $\beta^{m-1-\alpha}=\beta^{m-1}\bigl(1-\alpha\log\beta+O(\alpha^2)\bigr)$, and inserting into $I(\alpha)$, the $\alpha^{-1}$ coefficient is \eqref{eq:intresult2} and cancels; taking $\alpha\to0$ gives
\begin{eqnarray*}
\int_0^\infty f(r)\dif r=\sum_n c_n \frac{(-1)^{m_n}}{(m_n-1)!}\,\beta_n^{m_n-1}\log\beta_n+\sum_n c_n\,p_{m_n}(\beta_n),
\end{eqnarray*}
with $p_m(\beta)=(-\beta)^{m-1}\frac{H_{m-1}-\gamma}{(m-1)!}$, which is~\eqref{eq:mellin}.
\end{proof}

From the previous discussion, we have already obtained that
\begin{eqnarray*}
\cG_\Lambda(z) =\frac3{V_4(\bdlambda)}\int^1_0\dif y \frac{(1+y^2)^2}{y^4(1-y^2)^3}\int_0^\infty\dif r\sum_{\pi}\sign(\pi)\sum_{m=3}^6A_{6-m}(\bdlambda_\pi(z))r^{-m}\exp\Pa{-r\tfrac{N_{\bdlambda_\pi(z)}(y)}{1+y^2}}.
\end{eqnarray*}
Fix a permutation $\pi\in S_4$ and an exponent $m\in\set{3,4,5,6}$. Its contribution to the $r$-integral in the above expression has the form $cr^{-m}\ee^{-\beta r}$ with
$$
c=\sign(\pi)A_{6-m}(y,\bsb),\qquad m_n=m,\qquad \beta=\beta_n(y,\bsb)=\frac{N_{\bsb}(y)}{1+y^2}
$$
for $\bsb=\bdlambda_{\pi}(z)$. For $z>M_\Lambda$, all $\beta>0$, so Lemma~\ref{lem:mellin} applies term by term. (The integrability required by the lemma is the same cancellation \eqref{eq:intresult2} that the original integrand satisfies near $r=0$.)

Applying \eqref{eq:mellin} to the above expression exchanges the $r$-integral for a logarithmic part and a polynomial part:
$$
\int^\infty_0 cr^{-m}\ee^{-\beta r}\dif r \rightleftharpoons  c \Pa{\frac{(-1)^m\beta^{m-1}}{(m-1)!}\log\beta + p_m(\beta)}.
$$
Based on the observation, applying Lemma~\ref{lem:mellin} to~\eqref{eq:q-integrand}, we get that
\begin{eqnarray*}
&&\int_0^\infty\dif r\sum_{\pi\in S_4}\sign(\pi)\sum_{m=3}^6A_{6-m}(\bdlambda_\pi(z))r^{-m}\exp\Pa{-r\tfrac{N_{\bdlambda_\pi(z)}(y)}{1+y^2}}\\
&&=\sum_{\pi\in S_4}\sign(\pi)\sum_{m=3}^6A_{6-m}(\bdlambda_\pi(z)) \Pa{\tfrac{(-1)^m\Pa{\tfrac{N_{\bdlambda_\pi(z)}(y)}{1+y^2}}^{m-1}}{(m-1)!}\log\tfrac{N_{\bdlambda_\pi(z)}(y)}{1+y^2} +  p_m\Pa{\tfrac{N_{\bdlambda_\pi(z)}(y)}{1+y^2}}}\\
&&=\sum_{\pi\in S_4}\sign(\pi)\Big(\sum_{m=3}^6A_{6-m}(\bdlambda_\pi(z)) \tfrac{(-1)^m}{(m-1)!}\Pa{\tfrac{N_{\bdlambda_\pi(z)}(y)}{1+y^2}}^{m-1}\log\Pa{N_{\bdlambda_\pi(z)}(y)}\\
&&~~~+\sum_{m=3}^6A_{6-m}(\bdlambda_\pi(z)) \Br{p_m\Pa{\tfrac{N_{\bdlambda_\pi(z)}(y)}{1+y^2}}-\tfrac{(-1)^m}{(m-1)!}\Pa{\tfrac{N_{\bdlambda_\pi(z)}(y)}{1+y^2}}^{m-1}\log\Pa{1+y^2}}\Big).
\end{eqnarray*}
Denote
\begin{eqnarray*}
\cJ_{\bdlambda_\pi(z)}(y) &=&  (1+y^2)^2\sum_{m=3}^6A_{6-m}(\bdlambda_\pi(z)) \tfrac{(-1)^m}{(m-1)!}\Pa{\tfrac{N_{\bdlambda_\pi(z)}(y)}{1+y^2}}^{m-1},\\
\cE_\Lambda(y,z)&=&(1+y^2)^2\sum_{m=3}^6A_{6-m}(\bdlambda_\pi(z)) \Br{p_m\Pa{\tfrac{N_{\bdlambda_\pi(z)}(y)}{1+y^2}}-\tfrac{(-1)^m}{(m-1)!}\Pa{\tfrac{N_{\bdlambda_\pi(z)}(y)}{1+y^2}}^{m-1}\log\Pa{1+y^2}}.
\end{eqnarray*}
This implies, for $z>M_\Lambda$,
\begin{center}
\fcolorbox{purple}{lightgray}{
\parbox{16.3cm}{
\begin{equation}\label{eq:G-rep}
\cG_\Lambda(z)=\frac3{V_4(\bdlambda)}\int_0^1\Pa{\sum_{\pi}\sign(\pi)\cJ_{\bdlambda_\pi(z)}(y)\log N_{\bdlambda_\pi(z)}(y)+\cE_\Lambda(y,z)}\frac{\dif y}{y^4(1-y^2)^3},
\end{equation}
}}
\end{center}
where
\begin{equation}\label{eq:Jb}
\cJ_{\bsb}(y)=-\frac12A_3N_{\bsb}^2+\frac{A_2N_{\bsb}^3}{6(1+y^2)}-\frac{A_1N_{\bsb}^4}{24(1+y^2)^2}+\frac{A_0N_{\bsb}^5}{120(1+y^2)^3},
\end{equation}
\begin{center}
\begin{tabular}{ccccc}
\toprule
$m$ & $A_{6-m}$ & $\dfrac{(-1)^m}{(m-1)!}$ & denominator of $(1+y^2)$ & contribution to $\mathcal{J}_{\bsb}$\\
\midrule
$3$ & $A_3$ & $-\dfrac12$ & $(1+y^2)^{0}$ & $-\dfrac12 A_3 N_{\bsb}^2$\\[6pt]
$4$ & $A_2$ & $+\dfrac16$  & $(1+y^2)^{1}$ & $+\dfrac{A_2 N_{\bsb}^3}{6(1+y^2)}$\\[6pt]
$5$ & $A_1$ & $-\dfrac1{24}$& $(1+y^2)^{2}$ & $-\dfrac{A_1 N_{\bsb}^4}{24(1+y^2)^2}$\\[6pt]
$6$ & $A_0$ & $+\dfrac1{120}$&$(1+y^2)^{3}$ & $+\dfrac{A_0 N_{\bsb}^5}{120(1+y^2)^3}$\\
\bottomrule
\end{tabular}
\end{center}
and $\cE_\Lambda(y,z)$ collects the terms with $\log(1+y^2)$ and the polynomials $p_m$; for fixed $y$ it is a polynomial in $z$. Since $A_2$, $A_1$ and $A_0$ contain the factors $1+y^2$, $(1+y^2)^2$ and $(1+y^2)^4$, $\mathcal J_{\bsb}$ is a polynomial in $y$. Here $\bdlambda_\pi(z)$ is a permutation of $\Lambda(z)=\Lambda+z(1,1,1,1)$, so $N_{\bdlambda_\pi(z)}(y)$ equals its value at $z=0$ plus $z(1+y^2)$. Both sides of~\eqref{eq:G-rep} continue analytically to $z\in\bbC\setminus(-\infty,M_\Lambda]$. The $y$-integrand stays locally uniformly integrable, and the boundary values $z\to t\pm\mathrm i0$ may be taken under the integral. The polynomial $\cE_\Lambda(y,\cdot)$ has no jump, and $\log(N\pm\mathrm i0)$ jumps by $2\pi\mathrm i$ where $N<0$. With Lemma~\ref{lem:jump} this proves the following.

\begin{prop}\label{prop:jump-formula}
For a spectrum with distinct eigenvalues, and with $N_{\bsb}$ and $\cJ_{\bsb}$ evaluated at the spectrum itself,
\begin{equation}\label{eq:jump-formula}
\frac{\dif}{\dif t}\Big|_{t=0}\Psep(\Lambda(t))=-\frac3{V_4(\bdlambda)}\int^1_0\sum_{\pi\in S_4}\sign(\pi)\cJ_{\bdlambda_\pi}(y)\chi_{\set{N_{\bdlambda_\pi}(y)<0}}\frac{\dif y}{y^4(1-y^2)^3},
\end{equation}
for all spectra off the surfaces $\Delta_\sigma=0$ and $\lambda_1=\lambda_2+\lambda_3+\lambda_4$, where some $N_{\bsb}$ has a double root or vanishes at $y=1$, and along every shift line as an identity of locally integrable functions of $t$. If $\lambda_1\ne\lambda_2+\lambda_3+\lambda_4$, the integrand is bounded on $(0,1)$ (Appendix~\ref{app:hciz-integrability}).
\end{prop}

\begin{proof}
Throughout, $\Lambda$ is a full-rank spectrum with distinct eigenvalues. Denote
\begin{eqnarray*}
\cH(y,z):=\frac3{V_4(\bdlambda)}\Pa{\sum_{\pi}\sign(\pi)\cJ_{\bdlambda_\pi(z)}(y)\log N_{\bdlambda_\pi(z)}(y)+\cE_\Lambda(y,z)}.
\end{eqnarray*}
The $y$-integrand of~\eqref{eq:G-rep}, including the terms collected in $\cE_\Lambda$, is
\begin{equation}\label{eq:gyz}
g(y,z)=\frac{\mathcal H(y,z)}{y^4(1-y^2)^3}.
\end{equation}
\begin{itemize}
\item \textbf{Step 1: Analytic continuation of the resolvent.} Let $\cO=\bbC\backslash(-\infty,M_\Lambda]$. Because
\begin{eqnarray*}
N_{\bdlambda_\pi(z)}(y) = N_{\bdlambda_\pi(0)}(y) + z(1+y^2+y-y) = N_{\bdlambda_\pi}(y) + z(1+y^2),
\end{eqnarray*}
the bound $-\frac{N_{\bdlambda_\pi(0)}(y) }{1+y^2}\leqslant M_\Lambda$ implies that no $N_{\bdlambda_\pi(z)}(y)$ vanishes for $z\in\cO$. Hence $\cH$ is analytic on a neighbourhood of $[0,1]\times\cO$. For real $z>M_\Lambda$, $g(\cdot,z)$ is the fixed-Schmidt-parameter average
of the original \eqref{eq:gauss}; it is finite and continuous on $[0,1]$, because the
HCIZ quotient has removable singularities where source eigenvalues coincide,
which occurs only at $y=0$ and $y=1$. The Taylor vanishing of the boundary
derivatives of $\cH$ at $y=0,1$ on $(M_\Lambda,\infty)$ propagates by analyticity
to all of $\cO$. Consequently $g(\cdot,z)$ is bounded near $y=0,1$,
locally uniformly for $z\in\cO$, and
$$
\cG_\Lambda(z)=\int^1_0 g(y,z)\dif y
$$
is holomorphic on $\mathcal O$. It agrees with the resolvent on
$(M_\Lambda,\infty)$, hence on all of $\mathcal O$.
\item \textbf{Step 2: Boundary values may be taken under the integral.} Let $t\in\bbR$ be such that no $N_{\bdlambda_\pi(t)}(y)$ vanishes at $y=0$ or $y=1$ or has a double root in $(0,1)$; this excludes only finitely many values of
$t$. As $\eta\downarrow0$,
\begin{eqnarray*}
\log N_{\bdlambda_\pi(t\pm\mathrm i\eta)}(y) \longrightarrow
\log|N_{\bdlambda_\pi(t)}(y)|\pm\mathrm i\pi \chi_{\set{N_{\bdlambda_\pi(t)}(y)<0}}.
\end{eqnarray*}
In the interior of $(0,1)$ the integrands are dominated by
$C(1+\sum_\pi |\log|N_{\bdlambda_\pi(t)}(y)||)$; near $y=0$ and $y=1$ the Taylor
argument of Step~1 applies uniformly for $z$ near $t$ in the closed upper or
lower half-plane. By dominated convergence,
\begin{equation}\label{eq:4.28a}
\cG_\Lambda(t\pm \mathrm i 0)=\int^1_0 g(y,t\pm \mathrm i0)\dif y.
\end{equation}
\item \textbf{Step 3: Jump of the two constituents of \eqref{eq:G-rep}.} Evaluate the two pieces of \eqref{eq:G-rep} on the two sides of the real axis.\\
\emph{The residual $\cE_\Lambda$ has no jump.} By construction $\cE_\Lambda(y,z)$ is a polynomial in $z$ for fixed $y$; it has no branch cut along the real axis. Therefore
$$
\cE_\Lambda(y,t+\mathrm i0) - \cE_\Lambda(y,t-\mathrm i0)=0.
$$
\emph{The logarithm $\log N_{\bdlambda_\pi(z)}$ carries the jump.} The boundary values of the logarithm are
\begin{eqnarray*}
\log N_{\bdlambda_\pi(t\pm\mathrm i0)}(y)=\log|N_{\bdlambda_\pi(t)}(y)|\pm\mathrm i\pi\chi_{\set{N_{\bdlambda_\pi(t)}(y)<0}}.
\end{eqnarray*}
Subtracting the lower from the upper boundary value gives
\begin{equation}\label{eq:4.29b}
\log N_{\bdlambda_\pi(t+\mathrm i0)}(y) - \log N_{\bdlambda_\pi(t-\mathrm i0)}(y) = 2\pi \mathrm i\chi_{\set{N_{\bdlambda_\pi(t)}(y)<0}}.
\end{equation}
Thus the only discontinuity of $\cG_\Lambda$ across the real axis comes from the
$\log N_{\bdlambda_\pi(t)}(y)$ terms; the principal-value part $\log|N_{\bdlambda_\pi(t)}|$ and the residual
$\cE_\Lambda$ cancel in the jump.
\item \textbf{Step 4: Assemble the jump and apply Lemma~\ref{lem:jump}.} Insert the boundary values \eqref{eq:4.28a} into \eqref{eq:G-rep}. The residual contributes zero
to the difference $\cG_\Lambda(t+\mathrm i0)-\cG_\Lambda(t- \mathrm i0)$.
Using \eqref{eq:4.29b}, the jump
of the resolvent is carried entirely by the logarithmic Weyl terms. Substituting
this jump into Lemma~\ref{lem:jump} (Eq.~\eqref{eq:jump}), the factor $-1/(2\pi \mathrm i)$ from the
Stieltjes inversion combines with the $2\pi\mathrm i$ jump in \eqref{eq:4.29b}; the Weyl signs
$\sign(\pi)$ and the signs $\frac{(-1)^m}{(m-1)!}$ already built into $\cJ_{\bdlambda_\pi(z)}$
(Eq.~\eqref{eq:Jb}, from Lemma~\ref{lem:mellin}) are retained. The resulting density is
\begin{eqnarray*}
\frac{\dif}{\dif t}\Psep(\Lambda(t))&=&-\frac1{2\pi\mathrm i}\Pa{\cG_{\Lambda(t)}(\mathrm i0)-\cG_{\Lambda(t)}(-\mathrm i0)} = -\frac1{2\pi\mathrm i}\Pa{\cG_\Lambda(t+\mathrm i0)-\cG_\Lambda(t- \mathrm i0)}\\
&=& -\frac1{2\pi\mathrm i}\int^1_0 [g(y,t+ \mathrm i0)-g(y,t- \mathrm i0)]\dif y\\
&=& -\frac1{2\pi\mathrm i}\int^1_0 [\cH(y,t+ \mathrm i0)-\cH(y,t - \mathrm i0)]\frac{\dif y}{y^4(1-y^2)^3}.
\end{eqnarray*}
Here we see that
\begin{eqnarray*}
&&\cH(y,t+ \mathrm i0)-\cH(y,t - \mathrm i0) \\
&=& \frac3{V_4(\bdlambda)}\Pa{\sum_{\pi}\sign(\pi)\cJ_{\bdlambda_\pi(t+ \mathrm i0)}(y)\log N_{\bdlambda_\pi(t+ \mathrm i0)}(y)+\cE_\Lambda(y,t+ \mathrm i0)}\\
&&-\frac3{V_4(\bdlambda)}\Pa{\sum_{\pi}\sign(\pi)\cJ_{\bdlambda_\pi(t- \mathrm i0)}(y)\log N_{\bdlambda_\pi(t- \mathrm i0)}(y)+\cE_\Lambda(y,t- \mathrm i0)}\\
&=& \frac3{V_4(\bdlambda)}\Br{\sum_{\pi}\sign(\pi)\Pa{\cJ_{\bdlambda_\pi(t+ \mathrm i0)}(y)\log N_{\bdlambda_\pi(t+ \mathrm i0)}(y) - \cJ_{\bdlambda_\pi(t- \mathrm i0)}(y)\log N_{\bdlambda_\pi(t- \mathrm i0)}(y)}}\\
&& -  \frac3{V_4(\bdlambda)}\Br{\cE_\Lambda(y,t+ \mathrm i0) - \cE_\Lambda(y,t- \mathrm i0)},
\end{eqnarray*}
implying that, via $\cJ_{\bdlambda_\pi(t\pm \mathrm i0)}(y)=\cJ_{\bdlambda_\pi(t)}(y)$,
\begin{eqnarray*}
&&\cH(y,t+ \mathrm i0)-\cH(y,t - \mathrm i0) \\
&=& \frac3{V_4(\bdlambda)}\Br{\sum_{\pi}\sign(\pi)\cJ_{\bdlambda_\pi(t)}(y)\Pa{\log N_{\bdlambda_\pi(t+ \mathrm i0)}(y) - \log N_{\bdlambda_\pi(t- \mathrm i0)}(y)}}\\
&=&  \frac3{V_4(\bdlambda)}\sum_{\pi}\sign(\pi)\cJ_{\bdlambda_\pi(t)}(y) \cdot 2\pi\mathrm i \chi_{\set{N_{\bdlambda_\pi(t)}(y)<0}}.
\end{eqnarray*}
Thus, we have that
\begin{center}
\fcolorbox{purple}{lightgray}{
\parbox{15cm}{
\begin{equation}\label{eq:4.30c}
\frac{\dif}{\dif t}\Psep(\Lambda(t)) =-\frac{3}{V_4(\bdlambda)}\int_0^1\sum_{\pi\in S_4}\sign(\pi)
\cJ_{\bdlambda_\pi(t)}(y)\chi_{\set{N_{\bdlambda_\pi(t)}(y)<0}}\frac{\dif y}{y^4(1-y^2)^3}.
\end{equation}
}}
\end{center}
At $t=0$, the shifted spectrum $\Lambda(t)$ is replaced by $\Lambda$ itself, so
$N_{\bdlambda_\pi(t)}$ and $\cJ_{\bdlambda_\pi(t)}$ are evaluated at the spectrum; writing
$z=0$ in the notation of the statement gives exactly \eqref{eq:jump-formula}.
\item \textbf{Step 5: The excluded surfaces.} The clean boundary-value argument of Steps~1--2 requires that no $N_{\bdlambda_\pi(t)}(\cdot)$
is singular as a function of $y$. Two types of obstruction are excluded:
\begin{itemize}
  \item \textbf{Double root in $(0,1)$: $\Delta_\sigma=0$.} For the pair
        partition $\sigma=(ij|kl)$, the relevant $N_{\bdlambda_\pi(t)}(y)$ is a quadratic in
        $y$ (Lemma~\ref{lem:channels}). It has a double root in $(0,1)$ precisely when its
        discriminant vanishes,
        $$
        \Delta_\sigma(\bdlambda)=(\lambda_i-\lambda_j)^2-4\lambda_k\lambda_l=0.
        $$
        At such a point the two roots $y_\pm$ collide and the boundary-value
        domination degenerates.
  \item \textbf{Vanishing at $y=1$: $\lambda_1=\lambda_2+\lambda_3+\lambda_4$.}
        Evaluating the linear form at $y=1$,
        $$
        N_{\bsb}(1)=b_0+b_1+b_2-b_3=\sum^3_{i=0}b_i-2b_3=\sum^3_{i=0}\lambda_i-2b_3,\qquad \bsb=\bdlambda_\pi.
        $$
        The wall $\lambda_1=\lambda_2+\lambda_3+\lambda_4$ is where a Weyl
        term vanishes at the endpoint $y=1$; near this wall the rational
        kernel has a third-order pole at $y=1$ whose removal requires the
        cancellation of Lemma~\ref{lem:block} (Step~6 below).
\end{itemize}
Off these finitely many algebraic surfaces, every $N_{\bsb}$ either has two
distinct roots in $(0,1)$ or none, and none vanishes at $y=0$ or $y=1$, so
\eqref{eq:jump-formula} holds pointwise.
\item \textbf{Step 6: Integrability of the integrand.} We verify that the right-hand side of  \eqref{eq:jump-formula} is integrable on $(0,1)$.
\begin{enumerate}[(1)]
  \item \textbf{Near $y=0$.} $N_{\bsb}(0)=b_0>0$ for a full-rank spectrum, so the
        indicator $\chi_{\set{N_{\bsb}<0}}$ vanishes near $y=0$; the integrand
        vanishes there.
  \item \textbf{Near $y=1$, when $\lambda_1<\lambda_2+\lambda_3+\lambda_4$.}
        Here $N_{\bsb}(1)=\sum^3_{i=0}b_i-2b_3>0$ for every $\bsb$, so again the
        negative set does not reach $y=1$.
  \item \textbf{Near $y=1$, when $\lambda_1>\lambda_2+\lambda_3+\lambda_4$.}
        Exactly the six permutations with $b_3=\lambda_1$ are negative near
        $y=1$. By Lemma~\ref{lem:block}, their alternating sum of polynomials
        $\cJ_{\bsb}(y)$ has a zero of order five at $y=1$. After division
        by $y^4(1-y^2)^3$, the apparent third-order pole at $y=1$ is
        removable.
  \item \textbf{In the interior.} Away from $y=0,1$, the integrand is a
        piecewise rational function without poles (Lemma~\ref{lem:W}); its only
        possible singularities are $y=0,1,-1$.
\end{enumerate}
Hence the integrand is bounded on $(0,1)$ whenever
$\lambda_1\neq\lambda_2+\lambda_3+\lambda_4$. Along a shift line, the wall
$\lambda_1=\lambda_2+\lambda_3+\lambda_4$ is crossed for at most one value of
$t$.
\item \textbf{Step 7: Local integrability along the shift and the a.e. identity.} On $(0,\infty)$, $\cG_\Lambda$ is, up to sign and orientation, the Stieltjes transform of the law $\mu$ of $-a_1(\bsU,\Lambda)$; the other three eigenvalues do
not contribute there (Lemma~\ref{lem:jump}). Its boundary values are
finite at all but finitely many $t>0$. The singular part of a finite measure
is concentrated where the imaginary part of its Stieltjes transform has infinite
boundary values, so $\mu$ can have atoms only at these finitely many points.

The function $t\mapsto\Psep(\Lambda(t))$ is continuous (the
determinant $\det(\rho^{\t_B})$ varies continuously with $\Lambda$, its zero set
has Haar measure zero unless it vanishes identically, and dominated convergence
applies). Hence $\mu$ has no atoms, $\Psep(\Lambda(t))$ is absolutely
continuous on $(0,\infty)$, and its derivative is given by \eqref{eq:jump-formula} almost
everywhere. Each $J_\sigma(\Lambda(t))$ is continuous in $t$ and
piecewise continuously differentiable with finitely many breakpoints; this is
why the identity extends along every shift line as an equality of locally
integrable functions of $t$, not merely at regular points.
\item \textbf{Step 8: The indicator selects the active Weyl terms.} The condition $N_{\bsb}(y)<0$ is the switching rule of Theorem~\ref{thm:general}. For a pair partition $\sigma=(ij|kl)$, write $(R,S,P,Q)=(\lambda_i,\lambda_j,\lambda_k,\lambda_l)$
with $R>S$, $P>Q$, and set $x_\sigma=R-S,u_\sigma=P+Q,d_\sigma=P-Q$. Lemma~\ref{lem:channels} shows:
\begin{itemize}
  \item the quadratic $N_{\bsb}(y)$ is negative somewhere in $(0,1)$ if and only
        if $\Delta_\sigma=x^2_\sigma-u^2_\sigma+d^2_\sigma=(\lambda_i-\lambda_j)^2-4\lambda_k\lambda_l>0$;
  \item in that case the negative set is an explicit interval (or two
        intervals in the case $x_\sigma>u_\sigma$, i.e., $\lambda_1>\lambda_2+\lambda_3+\lambda_4$).
\end{itemize}
Thus the indicator $\chi_{\set{N_{\bsb}(y)<0}}$ restricts the sum over the $24$ Weyl
terms to precisely the pair partitions whose discriminant is positive; all
other Weyl terms have $N_{\bsb}(y)>0$ on $(0,1)$ and contribute zero to \eqref{eq:jump-formula}. This is
the analytic counterpart of the statement that a pair term is active exactly
when $\Delta_\sigma>0$.\qedhere
\end{itemize}
\end{proof}

%\begin{remark}[Sign convention] The kernel $\cJ_{\bdlambda_\pi(t)}$ contains the per-term coefficients $(-1)^m/(m-1)!$ for $m=3,4,5,6$ (Eq.~(4.26)); the overall minus sign in Lemma~4.1 is the resolvent-to-density inversion. Equivalently, in the later one-dimensional reduction one defines $W_{P,Q;R,S}(y)=-3\mathcal J_{(Q,P,S,R)}(y)/[y^4(1-y^2)^3]$, and the density is $-(1/V_4)\int W$, which reproduces the plus sign in (4.27).\end{remark}

%---------------------------------------------------%
\subsection{Pair partitions and the switching rule}\label{sec:channels}
%---------------------------------------------------%

Each permutation $\bsb=(b_0,b_1,b_2,b_3)=\bdlambda_\pi(z)$ determines a pair partition: $\set{b_1,b_3}$ is the distinguished pair and $\set{b_0,b_2}$ the complementary one. Note that
$$
N_{\bsb}(y)=b_0+b_2y^2+(b_1-b_3)y.
$$
The linear coefficient of $N_{\bsb}$ is $b_1-b_3$, i.e., the difference inside the distinguished pair, and the constant/quadratic coefficients are the two members of the complementary pair in the order $b_0,b_2$.

For a fixed oriented pair partition $\sigma=(ij|kl)$, i.e., $(R,S,P,Q)=(\lambda_i,\lambda_j,\lambda_k,\lambda_l)$ with $R>S$ and $P>Q$, one has $\set{b_1,b_3}=\set{R,S}$ and $\set{b_0,b_2}=\set{P,Q}$, so $2\times 2=4$ words, and
$$
N_{\bsb}(y)\in\Set{P+Qy^2\pm x_\sigma y, Q+Py^2\pm x_\sigma y},\qquad x_\sigma=R-S>0.
$$
The $24$ permutations thus split into six classes of four; each class has two members with $b_1-b_3=+x_\sigma$ and two with $b_1-b_3=-x_\sigma$. Note also, for all four members,
$$
N_{\bsb}(1) =
\begin{cases}
u_\sigma-x_\sigma&\text{if }b_1-b_3=-x_\sigma;\\
u_\sigma+x_\sigma&\text{if }b_1-b_3=+x_\sigma,
\end{cases}
$$
with $u_\sigma=P+Q$. So the wall "$N_{\bsb}(1)=0$" is the same for the whole class, and reads $x_\sigma=u_\sigma$. Let $\epsilon_\sigma=\frac{\sD}{V_4(\bdlambda)}\in\set{\pm1}$, the sign of the permutation that orders $(P,Q,R,S)$ as $\Lambda$.

\begin{lem}\label{lem:channels}
The four permutations belonging to $\sigma$ are $\bsb=(P,R,Q,S)$ and $(Q,R,P,S)$, for which $b_1-b_3=x_\sigma$, and $\bsb=(Q,S,P,R)$ and $(P,S,Q,R)$.
\begin{enumerate}[(a)]
\item if $b_1-b_3=x_\sigma>0$, then $N_{\bsb}>0$ on $(0,1)$;
\item for $\bsb=(P,S,Q,R)$, $N_{\bsb}(y)=P+Qy^2-x_\sigma y$ is negative somewhere on $(0,1)$ if and only if $x_\sigma>u_\sigma$, and then exactly on $\cI_b:=(\frac{x_\sigma-s_\sigma}{2Q},1)$.
\item for $\bsb=(Q,S,P,R)$, $N_{\bsb}(y)=Q+Py^2-x_\sigma y$ is negative somewhere on $(0,1)$ if and only if $\Delta_\sigma>0$, and then exactly on $\cI_c:=(y_-,\min(y_+,1))$ with $y_\pm=\frac{x_\sigma \pm s_\sigma}{2P}$, $s_\sigma=\sqrt{\Delta_\sigma}$;

\end{enumerate}
The signs are $\sign(\bsb)=\epsilon_\sigma$ in case~(b) and $-\epsilon_\sigma$ in case~(c). See the following table:
\begin{table}[htbp]
\centering
\begin{tabular}{|c|c|c|c|}
\hline
\textbf{Cases} & $\bsb = (b_0, b_1, b_2, b_3)$ & $N_{\bsb}(y)$ & $\sign$ \\
\hline
(a) & $(P, R, Q, S)$ & $P + Qy^2 + x_\sigma y$ & $-\epsilon_\sigma$ \\
\hline
(a) & $(Q, R, P, S)$ & $Q + Py^2 + x_\sigma y$ & $+\epsilon_\sigma$\\
\hline
(b) & $(P, S, Q, R)$ & $P + Qy^2 - x_\sigma y$ & $+\epsilon_\sigma$ \\
\hline
(c) & $(Q, S, P, R)$ & $Q + Py^2 - x_\sigma y$ & $-\epsilon_\sigma$ \\
\hline
\end{tabular}
\end{table}
\end{lem}

\begin{figure}[h!]\centering
{\begin{minipage}[b]{0.95\linewidth}
\includegraphics[width=1\textwidth]{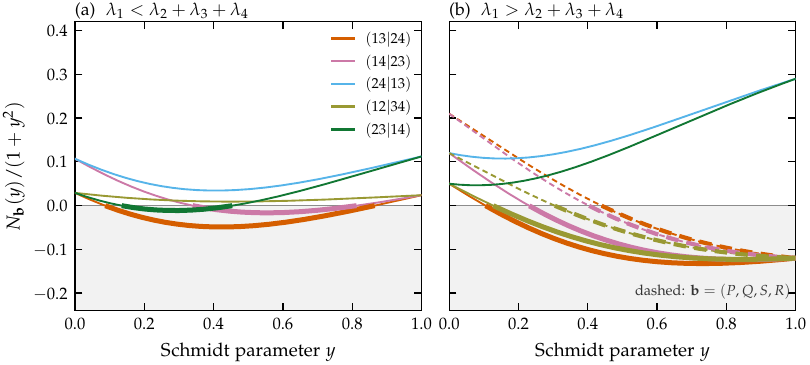}
\end{minipage}}
\caption{The functions $\frac{N_{\bsb}(y)}{1+y^2}$ of Lemma~\ref{lem:channels} for the five pair partitions that can switch on, as functions of the Schmidt parameter $y$, for (a) $\Lambda\propto(0.4761,0.3876,0.1071,0.0291)$ and (b) $\Lambda=(0.62,0.21,0.12,0.05)$. Solid: $\bsb=(Q,S,P,R)$; dashed: $\bsb=(P,S,Q,R)$, shown for the pair partitions with $x_\sigma>u_\sigma$. The thick parts are where a curve is negative; they occur exactly for the pair partitions with $\Delta_\sigma>0$. In (b), $\lambda_1>\lambda_2+\lambda_3+\lambda_4$, and the curves of the three pair partitions with $i=1$ are negative up to $y=1$, where all six meet.}
\label{fig:mechanism}
\end{figure}

\begin{proof}
\begin{itemize}
\item \textbf{Step 1 (the four members).} The two orderings of the distinguished pair times the two orderings of the complementary pairgive exactly
$$
(P,R,Q,S),\qquad (Q,R,P,S),\qquad (P,S,Q,R),\qquad (Q,S,P,R),
$$
with $b_1-b_3=+x_\sigma$ for the first two and $-x_\sigma$ for the last two.
\item\textbf{Step 2, case (a).} For $\bsb=(P,R,Q,S)$: $N_{\bsb}(y)=P+Qy^2+x_\sigma y$, a sum of three non-negative terms with $P>0$; for $\bsb=(Q,R,P,S)$: $N_{\bsb}=Q+Py^2+x_\sigma y$, likewise. So $N_{\bsb}(y)>0$ on $(0,1)$, the indicator vanishes, and these two members never contribute to \eqref{eq:jump-formula}. (Equivalently: no cancellation of the $\ee^{-\Inner{\bsb}{\bdomega}}$ factors can occur for them, so no logarithm gets a branch point inside $(0,1)$.)
\item \textbf{Step 3, case (b):} $\bsb=(P,S,Q,R),N_{\bsb}=P+Qy^2-x_\sigma y$. Put $s_\sigma=\sqrt{\Delta_\sigma}$ where $\Delta_\sigma=x^2_\sigma-4PQ$. The roots (if real) of $N_{\bsb}(y)=0$, they are $y_\pm=\frac{x_\sigma\pm s_\sigma}{2Q}$; their product if $P/Q>1$ (by assumption $P>Q$) and their sum $\frac{x_\sigma}Q>0$, so both are positive, and at most one lies in $(0,1)$. Also $N_{\bsb}(0)=P>0$.\\
$(\Longrightarrow)$. Suppose $N_{\bsb}(y_0)<0$ for some $y_0\in(0,1)$. Then $y_0\in(y_-,y_+)$, so $y_-<1$ and, by $y_+y_-=P/Q>1$, $y_+>P/Q>1$. Hence $N_{\bsb}(1)=P+Q-x_\sigma=u_\sigma-x_\sigma<0$, i.e, $x_\sigma>u_\sigma$.\\
$(\Longleftarrow)$ Let $x_\sigma>u_\sigma$. Then
$$
s^2_\sigma=x^2_\sigma-4PQ>u^2_\sigma-4PQ = (P-Q)^2>0,
$$
so the roots are real, and $N_{\bsb}(1)=u_\sigma-x_\sigma<0$ while $N_{\bsb}(0)=P>0$; by continuity there is a root in $(0,1)$, and it is the smaller one, $y_-$. Then $y_+=\frac{P/Q}{y_-}>P/Q>1$. Therefore
$$
\Set{y\in(0,1): N_{\bsb}(y)<0} = (y_-,1)=\Pa{\frac{x_\sigma-s_\sigma}{2Q},1},
$$
on which $N_{\bsb}(y)<0$, while $N_{\bsb}(y)>0$ on $(0,y_-)$. This is the interval used in \eqref{eq:channel-sum}. Consequently, $x_\sigma>u_\sigma$ implies that $\Delta_\sigma=x^2_\sigma-u^2_\sigma>0$, so case (b) is automatically compatible with the restriction $\sigma$: $\Delta_\sigma>0$ in \eqref{eq:channel-sum}; and $x_\sigma=u_\sigma$ is exactly the degenerate configuration $y_+=1,N_{\bsb}(1)=0$ excluded in Step 5 of the proof of Proposition~\ref{prop:jump-formula}.
\item \textbf{Step 4, case (c):} $\bsb=(Q,S,P,R),N_{\bsb}=Q+Py^2-x_\sigma y=P(y-y_+)(y-y_-)$, where $y_\pm = \frac{x_\sigma\pm s_\sigma}{2P}$.
\begin{itemize}
\item If $\Delta_\sigma<0$:  no real roots, $P>0$, so $N_{\bsb}>0$ on $\bbR$--no contribution.
\item If $\Delta=0$: $N_{\bsb}=P(y-y_*)^2$ with $y_*=\frac{x_\sigma}{2P}$; $N_{\bsb}>0$, negative nowhere (this is the degenerate surface $\Delta_\sigma=0$ of Step 5, where $y_-=y_+$ collide).
\item If $\Delta_\sigma>0:y_\pm>0$ (positive sum and product $Q/P>0$), and $y_-y_+=Q/P<1$; since $y_-<y_+$, necessarily $y_-<1$, while $y_+$ may be on either side of $1$. Hence the negative set is exactly $(y_-,y_+)$, and inside $(0,1)$:
$$
\Set{y\in(0,1): N_{\bsb}(y)<0}=(y_-,\min(y_+,1))\neq\emptyset.
$$
Whether the truncation bites is decided by
$$
y_+<1 \iff x_\sigma+s_\sigma<2P\iff x_\sigma<\min(2P,u_\sigma),
$$
so the upper end is $1$ (truncated) precisely when $x_\sigma>2P$ or $x_\sigma>u_\sigma$ --- the situation in which the pole of $W$ at $y=1$ is approached and the $1-\eta$ cutoff of \eqref{eq:channel-sum} is needed.
\end{itemize}
Note that for $x_\sigma>u_\sigma$ both members are active and their negative sets are nested: $\Pa{\frac{x_\sigma-s_\sigma}{2Q},1}\subset (y^{(c)}_-,1)$ because $Q<P$ and both discriminants coincide. (This is the configuration of Figure~\ref{fig:mechanism} (b), where all curves of the $i=1$ class meet at $y=1$.)\qedhere
\end{itemize}
\end{proof}
The sum in \eqref{eq:jump-formula} is now reorganized class by class. In class $\sigma$, the two case-(a) members carry $\chi\equiv0$; the two remaining members contribute on the intervals of Steps -4. Hence
\begin{eqnarray*}
\frac{\dif \Psep}{\dif t} &=& -\frac3{V_4(\bdlambda)} \sum_{\sigma} \Big[\sign(P,S,Q,R)\int_{\cI_b(\sigma)}\cJ_{(P,S,Q,R)}\frac{\dif y}{y^4(1-y^2)^3}\\
&& + \sign(Q,S,P,R)\int_{\cI_c(\sigma)}\cJ_{(Q,S,P,R)}\frac{\dif y}{y^4(1-y^2)^3}\Big]
\end{eqnarray*}
with $\cI_b(\sigma)=\Pa{\frac{x_\sigma-s_\sigma}{2Q},1}$ if $x_\sigma>u_\sigma$ and $\cI_b=\emptyset$ otherwise, and $\cI_c(\sigma)=(y_-,\min(y_+,1))$ if $\Delta_\sigma>0$, $\cI_c=\emptyset$ otherwise. Inserting the signs $+\epsilon_\sigma$ and $-\epsilon_\sigma$, and the definitions
\begin{eqnarray*}
W_{P,Q;R,S}(y)=-\frac{3\cJ_{(Q,S,P,R)}(y)}{y^4(1-y^2)^3},\qquad W_{Q,P;R,S}(y)=-\frac{3\cJ_{(P,S,Q,R)}(y)}{y^4(1-y^2)^3},
\end{eqnarray*}
one gets per class
\begin{eqnarray*}
-\frac3{V_4(\bdlambda)}\Br{\epsilon_\sigma \int_{\cI_b}\frac{\cJ_{(P,S,Q,R)}}{y^4(1-y^2)^3}\dif y - \epsilon_\sigma \int_{\cI_c}\frac{\cJ_{(Q,S,P,R)}}{y^4(1-y^2)^3}\dif y} = \frac{\epsilon_\sigma}{V_4(\bdlambda)}\Br{-\int_{\cI_c}W_{P,Q;R,S}\dif y + \int_{\cI_b}W_{Q,P;R,S}\dif y}.
\end{eqnarray*}
Restricting to $\Delta_\sigma>0$ loses nothing (case (b) forces $\Delta_\sigma>0$; case (c) is empty for $\Delta_\sigma\leqslant0$), and replacing $1$ by $1-\eta$ gives, via Proposition~\ref{prop:jump-formula} and Lemma~\ref{lem:channels},
\begin{center}
\fcolorbox{purple}{lightgray}{
\parbox{16.3cm}{
\begin{equation}\label{eq:channel-sum}
\frac{\dif\Psep}{\dif t}=-\tfrac1{V_4(\bdlambda)}\lim_{\eta\downarrow0}\sum_{\sigma:\Delta_\sigma>0}\epsilon_\sigma\Pa{\int_{y_-}^{\min(y_+,1-\eta)}W_{P,Q;R,S}\dif y-\chi_{\set{x_\sigma>u_\sigma}}\int_{\frac{x_\sigma-s_\sigma}{2Q}}^{1-\eta}W_{Q,P;R,S}\dif y},
\end{equation}
}}
\end{center}
where the limit is taken for the sum and not for the individual terms (Section~\ref{sec:wall}).
Here the switching rule of Theorem~\ref{thm:general} is thus the condition that the polynomial $N_{\bsb}$ of a Weyl term becomes negative for some value of the Schmidt parameter: the pair term of $\sigma$ is present exactly when $\Delta_\sigma>0$. Case~(b) occurs only for $i=1$ and $\lambda_1>\lambda_2+\lambda_3+\lambda_4$. Figure~\ref{fig:mechanism} illustrates cases~(b) and~(c).

%---------------------------------------------------%
\subsection{The one-dimensional integrals}\label{sec:1d}
%---------------------------------------------------%

Recall that, for a pair partition $\sigma=(ij|kl)$, one writes $(P,Q,R,S)=(\lambda_i,\lambda_j,\lambda_k,\lambda_l)$ with $P>Q,R>S$, and
\begin{eqnarray}\label{eq:notations}
\begin{cases}
d_\sigma=P-Q,x_\sigma=R-S,\\
u_\sigma=P+Q,v_\sigma=R+S,
\end{cases},\qquad s^2_\sigma=\Delta_\sigma=x^2_\sigma - u^2_\sigma + d^2_\sigma = x^2_\sigma - 4PQ.
\end{eqnarray}
Everything below is an identity in the field $\bbQ(P,Q,R,S)=\bbQ(u,v,d,x)$, verified on the dense open set $s_\sigma\neq0,d_\sigma\neq0,x_\sigma\neq\pm u_\sigma,u_\sigma\neq0$; since both sides are rational functions, the identities then
hold identically, and the statements about limits at $s_\sigma=0$ follow by continuity.

The two lemmas below evaluate the two objects that the channel sum \eqref{eq:channel-sum} feeds into the one-dimensional reduction: the residues of the weight $W$ at its three finite poles, and the difference of a primitive of $W$ at the two branch points $y_\pm$. The inputs are Lemma~\ref{lem:radial}, which gives the numerator $\cJ_{\bsb}$ in the polynomial form \eqref{eq:Jclosed}; Lemma~\ref{lem:channels}, which reduces a pair contribution to the two weights \eqref{eq:Wdef}; and the elementary identities \eqref{eq:elem} below. Every step is an identity in $\bbQ(P,Q,R,S)$, so a verification on a dense open set suffices; the logical chain and the verification protocol are recorded in Appendix~\ref{app:protocol}.

\begin{lem}\label{lem:W}
$W=W_{P,Q;R,S}$ is a rational function of $y$ whose finite poles are $y=0$, $y=1$ and $y=-1$, of orders $4$, $3$ and $3$, with polynomial part of degree two. Its residues at $0$, $1$ and $-1$ are
\begin{eqnarray*}
\rho_0&=&-\tfrac12x(d-u)\Pa{d^2v+duv+dx^2-2u^2v-3uv^2+2ux^2},\\
\rho_-&=&\tfrac18(u-x)^2\Pa{2d^2u+4d^2x-u^3-3u^2v-2u^2x-6uv^2+2uvx+3ux^2+vx^2},\\
\rho_+&=&-\tfrac18(u+x)^2\Pa{2d^2u-4d^2x-u^3-3u^2v+2u^2x-6uv^2-2uvx+3ux^2+vx^2}.
\end{eqnarray*}
If $\cR$ is the rational part of a primitive of $W$, then $\cR(y_+)-\cR(y_-)=A_ss$ with
\begin{equation}\label{eq:Asexpression}
A_s=\tfrac{d}{12}\Pa{4d^2u+6d^2v-u^3-15u^2v-18uv^2+ux^2-9vx^2}.
\end{equation}
These are identities in $\bbQ(P,Q,R,S)$ and are verified exactly (Appendix~\ref{app:certs}). Here and below we omit the subscript $\sigma$.
\end{lem}
\begin{proof}[Proof of Lemma~\ref{lem:W}]
The proof proceeds in six steps. Step 1 fixes the two weights and records the elementary identities between the endpoints $y_\pm$.
Step 2 puts the numerator in polynomial form (\hyperref[Claim1]{Claim 1}), extracts the coefficients the residues need (\hyperref[Claim2]{Claim 2}), and deduces the pole structure. Steps 3 and 4 compute the residues at $y=0$ and at $y=\pm1$, the latter through the master formula and the Taylor data of \hyperref[Claim3]{Claim 3}. Step 5 evaluates the rational part of the primitive at $y_\pm$ and produces the amplitude $A_s$, the differences of the kernels being controlled by \hyperref[Claim4]{Claim 4}. Step 6 collects the four assertions.
\paragraph{Step 1(The two weights, the endpoints, and elementary identities).} Recall from the end of Section~\ref{sec:channels} that the two normalizations occurring in \eqref{eq:channel-sum} are
\begin{equation}\label{eq:Wdef}
W_{P,Q;R,S}(y) = -\frac{3\cJ_{(Q,S,P,R)}(y)}{y^4(1-y^2)^3},\qquad  W_{Q,P;R,S}(y) = -\frac{3\cJ_{(P,S,Q,R)}(y)}{y^4(1-y^2)^3}.
\end{equation}
Thus the present lemma concerns the first of them, for which
\begin{equation}\label{eq:bset}
\bsb=(b_0,b_1,b_2,b_3) = (Q,S,P,R),\qquad N_{\bsb}(y) = b_0+b_2y^2+(b_1-b_3)y = Q+Py^2-x_\sigma y.
\end{equation}
The two branch points are
\begin{equation}\label{eq:ypm}
y_\pm = \frac{x_\sigma\pm s_\sigma}{2P}=\frac{2Q}{x_\sigma\mp s_\sigma},
\end{equation}
where the second form uses $(x_\sigma-s_\sigma)(x_\sigma+s_\sigma)=x^2_\sigma-s^2_\sigma=4PQ$. From the above equations, one reads off the elementary identities
\begin{equation}\label{eq:elem}
\begin{aligned}
&y_+-y_-=\frac{s}{P},\qquad y_+y_-=\frac{Q}{P},\qquad y_++y_-=\frac{x}{P},\\
&y_+^2-y_-^2=\frac{sx}{P^{2}},\qquad
y_+^{3}-y_-^{3}=\frac{s}{P^{3}}\bigl(x^{2}-PQ\bigr),\\
&y_\pm-1=\frac{x-2P\pm s}{2P},\qquad
(y_+-1)(y_--1)=\frac{(x-2P)^2-s^2}{4P^2}=\frac{u-x}{P},\\
&y_\pm+1=\frac{x+2P\pm s}{2P},\qquad
(y_++1)(y_-+1)=\frac{(x+2P)^2-s^2}{4P^2}=\frac{u+x}{P}.
\end{aligned}
\end{equation}
The two products in the last two lines are the reason why the residues at $y=\pm1$ carry the factors
$(u\mp x)^2$; see \eqref{eq:master}. Moreover, for $c\in\set{0,\pm1}$ we record the three
denominators that will appear in Step 5,
\begin{equation}\label{eq:denoms}
\begin{aligned}
c=0:&\qquad (x-2Pc)^2-s^2=x^2-s^2=u^2-d^2=4PQ,\\
c=1:&\qquad (x-2P)^2-s^2=4P(P+Q-x)=4P(u-x),\\
c=-1:&\qquad (x+2P)^2-s^2=4P(P+Q+x)=4P(u+x).
\end{aligned}
\end{equation}
\paragraph{Step 2 (The numerator is a polynomial of degree twelve, and the pole structure).} We first put the numerator in a form in which its y-degree is manifest. Recall from Lemma~\ref{lem:radial} that
\begin{eqnarray}\label{eq:Jby}
\cJ_{\bsb}(y) = -\frac12A_3N^2_{\bsb} + \frac{A_2N^3_{\bsb}}{6(1+y^2)} - \frac{A_1N^4_{\bsb}}{24(1+y^2)^2} + \frac{A_0N^5_{\bsb}}{120(1+y^2)^3},
\end{eqnarray}
with
\begin{equation}\label{eq:Ak}
\begin{aligned}
A_3&=y^{2}(1-y^{2})^{2}\bigl[4\ee_3(\bsb)+(b_1-b_3)^{2}(b_0-b_1+b_2-b_3)\bigr],\\
A_2&=-y(1-y^{2})(1+y^{2})B_2(y,\bsb),\quad
A_1=-(1+y^{2})^{2}B_1(y,\bsb),\quad
A_0=16(1+y^{2})^{4},
\end{aligned}
\end{equation}
where $B_2,B_1$ are the polynomials displayed in Lemma~\ref{lem:radial}. Multiplying $\cJ_{\bsb}(y)$ by the
powers of $1+y^2$ that occur in \eqref{eq:Ak} gives the following statement.\\
\textbf{Claim 1: }\phantomsection\label{Claim1} For every $\bsb=(b_0,b_1,b_2,b_3)$ and $N_{\bsb}(y)=b_0+b_2y^{2}+(b_1-b_3)y$,
\begin{equation}\label{eq:Jclosed}
\cJ_{\bsb}(y)=-\tfrac12A_3N_{\bsb}^{2}-\frac{y}{6}(1-y^{2})B_2(y,\bsb)N_{\bsb}^{3}
+\frac1{24}B_1(y,\bsb)N_{\bsb}^{4}+\frac{2}{15}(1+y^{2})N_{\bsb}^{5}.
\end{equation}
In particular $\cJ_{\bsb}$ is a polynomial in $y$ without any denominator. Indeed, insert $A_2=-y(1-y^2)(1+y^2)B_2,A_1=-(1+y^2)^2B_1$ and $A_0=16(1+y^2)^4$ from \eqref{eq:Ak} into the three last terms of \eqref{eq:Jby}. The second term becomes $-\frac16 y(1-y^2)B_2N^3_{\bsb}$, the third becomes $\frac1{24}B_1N^4_{\bsb}$, and the fourth becomes
$$
\frac{16}{120}(1+y^2)N^5_{\bsb} = \frac2{15}(1+y^2)N^5_{\bsb}.
$$
The first term is unchanged.

The point of \eqref{eq:Jclosed} is that all four terms are polynomials: $A_3$ carries the factor
$y^{2}(1-y^{2})^{2}$, which cancels the denominators of \eqref{eq:Jby}. Since $\deg_y N_{\bsb}=2$,
$\deg_yA_3=6$, $\deg_yB_2=2$, $\deg_yB_1=4$, the four terms of \eqref{eq:Jclosed} have
$y$-degrees $10,11,12,12$ respectively; hence $\deg_y\cJ_{\bsb}\leqslant12$. For the specialization
$\bsb=(b_0,b_1,b_2,b_3) = (Q,S,P,R)$, we need the two extreme coefficients and the three lowest ones; they are obtained by
expanding \eqref{eq:Jclosed} and are recorded here once and for all.\\
\textbf{Claim 2: }\phantomsection\label{Claim2} Let $\bsb=(Q,S,P,R)$ and write $J(y)=\sum_{k=0}^{12}j_ky^{k}$. Then
\begin{equation}\label{eq:j12j0}
j_{12}=-\tfrac{P^{4}\bigl(29P-15Q-15R-15S\bigr)}{120},\quad j_{0}=\tfrac{Q^{4}\bigl(15P-29Q+15R+15S\bigr)}{120},
\end{equation}
{\small\begin{equation}\label{eq:j123}
\begin{aligned}
j_1&=-\tfrac{Q^{3}(2P-Q)(R-S)}{3},\\
j_2&=-\tfrac{Q^{2}}{60}\Bigl(10P^{2}Q+55PQ^{2}+50PQR+50PQS-45PR^{2}+210PRS-45PS^{2}-43Q^{3}\\
&\qquad\qquad +35Q^{2}R+35Q^{2}S+15QR^{2}+90QRS+15QS^{2}+15R^{3}-15R^{2}S-15RS^{2}+15S^{3}\Bigr),\\
j_3&=\tfrac{Q(R-S)}{3}\Bigl(6PQ^{2}+6PQR+6PQS+12PRS-3Q^{3}+2Q^{2}R+2Q^{2}S+2QR^{2}+8QRS+2QS^{2}\Bigr).
\end{aligned}
\end{equation}}
Indeed, Only $j_{12}$ and $j_0$ need an argument; the rest is expansion.
\begin{itemize}
\item \emph{The coefficient $j_{12}$.} In \eqref{eq:Jclosed} the terms of $y$-degree $12$ can only come from
$\frac1{24}B_1N_{\bsb}^{4}$ and from $\frac{2}{15}(1+y^{2})N_{\bsb}^{5}$, because the first two terms have degree at most
$10$ and $11$. Since $N_{\bsb}=Py^{2}+\dots$, one has $N_{\bsb}^{4}=P^{4}y^{8}+\dots$ and
$N_{\bsb}^{5}=P^{5}y^{10}+\dots$, while the $y^{4}$-coefficient of $B_1$ is
$3b_0+3b_1-9b_2+3b_3=3(Q+S-3P+R)$. Hence
\begin{eqnarray*}
j_{12}&=&\tfrac{1}{24}\cdot3(Q+S+R-3P)\,P^{4}+\tfrac{2}{15}P^{5}
=\tfrac{P^{4}}{120}\Bigl[15(Q+R+S-3P)+16P\Bigr]\\
&=&-\frac{P^{4}(29P-15Q-15R-15S)}{120}.
\end{eqnarray*}
\item\emph{The coefficient $j_0$.} At $y=0$ the first two terms of \eqref{eq:Jclosed} vanish
($A_3$ is divisible by $y^2$ and the second term is divisible by $y$), and $N_{\bsb}(0)=Q$, while
$B_1(0,\bsb)=-9b_0+3b_1+3b_2+3b_3=3(P+R+S-3Q)$. Therefore
\begin{eqnarray*}
j_0=J(0)=\frac{Q^{4}}{24}\cdot3(P+R+S-3Q)+\frac{2}{15}Q^{5}
=\frac{Q^{4}}{120}\Bigl[15(P+R+S)-45Q+16Q\Bigr],
\end{eqnarray*}
which is the second formula in \eqref{eq:j12j0}.
\end{itemize}
Write $(1-y^{2})^{3}=-(y-1)^{3}(y+1)^{3}$; then
\begin{equation}\label{eq:Wpartial}
W_{P,Q;R,S}(y)=-\frac{3J(y)}{y^{4}(1-y^{2})^{3}}=\frac{3J(y)}{y^{4}(y-1)^{3}(y+1)^{3}} .
\end{equation}
Since $\deg J\leqslant12$ by Claim 1, $W$ has a pole of order at most $4$ at $y=0$, poles of
order at most $3$ at $y=\pm1$, and no other finite poles; its polynomial part has degree
$\leqslant12-10=2$. The \emph{orders} are exactly $4,3,3$ (and the polynomial part exactly quadratic) on the
open set where $j_{12}j_0J(1)J(-1)\neq0$, i.e.\ off the proper algebraic set
\begin{eqnarray*}
\begin{gathered}
29P=15(Q+R+S)\quad\text{or}\quad 29Q=15(P+R+S)\quad\text{or}\quad x=\pm u\\
\text{or}\quad 11R-S=P+Q\quad\text{or}\quad P+Q+R=11S,
\end{gathered}
\end{eqnarray*}
where the vanishing of $J$ at $\pm1$ is read off from
\begin{equation}\label{eq:Jpm1}
J(1)=\frac{(x-u)^{4}\bigl(5v+6x-u\bigr)}{15},\qquad
J(-1)=-\frac{(u+x)^{4}\bigl(u-5v+6x\bigr)}{15}
\end{equation}
(proved in Step 4). Note that $(x-u)^{4}$ and $(u+x)^{4}$ are the powers of the products
$(y_+-1)(y_--1)$ and $(y_++1)(y_-+1)$ in \eqref{eq:elem}: the zero of $J$ at $y=\pm1$ produced by these
factors signals that a branch point has reached the pole, not that $s=0$.

On that open set Lemma~\ref{lem:W} is literally correct. On its complement some orders drop and the
polynomial part may have degree $<2$. This is harmless, because \emph{every} formula in
Section~\ref{sec:1d} is an identity of rational functions of $(P,Q,R,S)$: the residues displayed in
Lemma~\ref{lem:W} are, by definition, Laurent coefficients of $W$, each of which is a polynomial in the
eigenvalues, and a polynomial identity proved on a dense open set holds identically. Equivalently, all
statements extend by continuity in $\Lambda$. We therefore never separate cases below.

\paragraph{Step 3 (The residue at the origin: $\rho_0$).} By \eqref{eq:Wpartial} and $\deg J\leqslant12$ the only finite poles of $W$ are $0,\pm1$. At $y=0$ we use the binomial expansion
\begin{eqnarray*}
(1-y^{2})^{-3}=\sum_{m\geqslant0}\binom{m+2}{2}y^{2m}=1+3y^{2}+6y^{4}+10y^{6}+\dots
\end{eqnarray*}
and $J(y)=\sum_{k}j_ky^{k}$, so that
\begin{equation}\label{eq:Laurent0}
W(y)=-\frac{3J(y)}{y^{4}}\sum_{m\geqslant0}\binom{m+2}{2}y^{2m}
=-\frac{3j_0}{y^{4}}-\frac{3j_1}{y^{3}}-\frac{3(j_2+3j_0)}{y^{2}}
-\frac{3(j_3+3j_1)}{y}+\bigl(\text{regular}\bigr).
\end{equation}
Thus the order of the pole at $0$ is $4$ whenever $j_0\neq0$, and
\begin{equation}\label{eq:rho0def}
\rho_0=\Res_{y=0}W=-3\bigl(j_3+3j_1\bigr).
\end{equation}
Insert $j_1,j_3$ from \eqref{eq:j123}, with $R-S=x$:
{\small\begin{equation}\label{eq:j1j3}
\begin{aligned}
j_1&=-\frac{x\,Q^{3}(2P-Q)}{3},\\
j_3&=\frac{xQ}{3}\Bigl(6PQ^{2}+6PQR+6PQS+12PRS-3Q^{3}+2Q^{2}R+2Q^{2}S+2QR^{2}+8QRS+2QS^{2}\Bigr).
\end{aligned}
\end{equation}}
Hence $j_3+3j_1=\frac{xQ}{3}\,[\;\cdot\;]$ with
\begin{eqnarray*}
[\;\cdot\;]=6PQR+6PQS+12PRS+2Q^{2}R+2Q^{2}S+2QR^{2}+8QRS+2QS^{2},
\end{eqnarray*}
because $3j_1=-xQ^{3}(2P-Q)=\frac{xQ}{3}\bigl(-3Q^{2}(2P-Q)\bigr)$, so that the terms $6PQ^{2}$ and
$-3Q^{3}$ of the bracket of $j_3$ are to be replaced by $-3Q^{2}(2P-Q)=-6PQ^{2}+3Q^{3}$, which cancel
them both.
Passing to $(u,v,d,x)$ by $P=\frac{u+d}{2}$, $Q=\frac{u-d}{2}$, $R=\frac{v+x}{2}$,
$S=\frac{v-x}{2}$ and factoring, one obtains
\begin{equation}\label{eq:j3j1uvdx}
j_3+3j_1=-\frac{x\,(u-d)}{6}\Bigl(d^{2}v+duv+dx^{2}-2u^{2}v-3uv^{2}+2ux^{2}\Bigr),
\end{equation}
a compact closed form of the sum. Substituting \eqref{eq:j3j1uvdx} into \eqref{eq:rho0def} gives the
first formula of Lemma~\ref{lem:W},
\begin{equation}\label{eq:rho0}
\rho_0=-\tfrac12x(d-u)\bigl(d^{2}v+duv+dx^{2}-2u^{2}v-3uv^{2}+2ux^{2}\bigr),
\end{equation}
since $-3\bigl(-\frac{x(u-d)}{6}\bigr)=\frac{x(u-d)}{2}=-\frac{x(d-u)}{2}$. This is the first of the
three residues. The same expansion also gives the two neighbouring Laurent coefficients at the origin in
closed form, $-3j_0=-\frac{Q^{4}}{40}(15P-29Q+15R+15S)$ and $-3(j_2+3j_0)$, whose explicit values are not
needed below.
\paragraph{Step 4 (The residues at $y=\pm1$: $\rho_\mp$).} At $y=1$ the pole comes from the factor $(y-1)^{3}$, so we split off the part that is regular there: \begin{equation}\label{eq:phipsi}
W(y)=\frac{3J(y)\,\varphi_-(y)}{(y-1)^{3}},\quad \varphi_-(y):=\frac{1}{y^{4}(y+1)^{3}},\qquad
W(y)=\frac{3J(y)\,\varphi_+(y)}{(y+1)^{3}},\quad \varphi_+(y):=\frac{1}{y^{4}(y-1)^{3}}.
\end{equation}
At a pole of order three the residue is half of the second derivative of the regular part, so
\begin{equation}\label{eq:res3}
\rho_-=\Res_{y=1}W=\tfrac12\bigl(3J\varphi_-\bigr)''(1),\qquad
\rho_+=\Res_{y=-1}W=\tfrac12\bigl(3J\varphi_+\bigr)''(-1).
\end{equation}
Both kernels are of the form $\varphi(y)=y^{-4}(y-c)^{-3}$ with the regular point at $y=-c$; for such a
function
$$
\frac{\varphi'}{\varphi}=-\frac4y-\frac{3}{y-c},\qquad
\frac{\varphi''}{\varphi}=\Bigl(\frac4y+\frac{3}{y-c}\Bigr)^{2}+\frac{4}{y^{2}}+\frac{3}{(y-c)^{2}} .
$$
At $y=1$ with $c=-1$ this gives $\frac{\varphi_-'}{\varphi_-}(1)=-4-\frac32=-\frac{11}{2}$ and
$\frac{\varphi_-''}{\varphi_-}(1)=\frac{121}{4}+4+\frac34=35$; at $y=-1$ with $c=1$ it gives
$\frac{\varphi_+'}{\varphi_+}(-1)=4-\frac{3}{-2}=\frac{11}{2}$ and
$\frac{\varphi_+''}{\varphi_+}(-1)=\frac{121}{4}+4+\frac34=35$. With $\varphi_-(1)=\frac18$ and
$\varphi_+(-1)=-\frac18$ we obtain the kernel data
\begin{equation}\label{eq:kerneldata}
\begin{matrix}
\varphi_-(1)=\tfrac18,\quad \varphi_-'(1)=-\tfrac{11}{16},\quad \varphi_-''(1)=\tfrac{35}{8};\\[2pt]
\varphi_+(-1)=-\tfrac18,\quad \varphi_+'(-1)=-\tfrac{11}{16},\quad \varphi_+''(-1)=-\tfrac{35}{8}.
\end{matrix}
\end{equation}
Since $(3J\varphi)''=3\bigl(J''\varphi+2J'\varphi'+J\varphi''\bigr)$, formulas \eqref{eq:res3} and
\eqref{eq:kerneldata} give the two \emph{master formulas}
\begin{equation}\label{eq:master}
\rho_-=\frac{3}{16}\Bigl[35J(1)-11J'(1)+J''(1)\Bigr],\qquad
\rho_+=-\frac{3}{16}\Bigl[35J(-1)+11J'(-1)+J''(-1)\Bigr].
\end{equation}
It remains to evaluate $J$ and its first two derivatives at $y=\pm1$.\\
\textbf{Claim 3: }\phantomsection\label{Claim3} With $J$ as in Claim 1 and $\bsb=(Q,S,P,R)$,
\begin{equation}\label{eq:taylor}
\begin{aligned}
J(1)&=\frac{(x-u)^{4}\bigl(5v+6x-u\bigr)}{15},
\qquad\qquad
J(-1)=-\frac{(u+x)^{4}\bigl(u-5v+6x\bigr)}{15},\\[2pt]
J'(1)&=\frac{(x-u)^{3}}{15}\Bigl(-5du-15dx+6u^{2}-30uv-42ux+30vx+36x^{2}\Bigr),\\[2pt]
J'(-1)&=\frac{(u+x)^{3}}{15}\Bigl(-5du+15dx+6u^{2}-30uv+42ux-30vx+36x^{2}\Bigr),\\[2pt]
J''(1)&=\frac{(x-u)^{2}}{15}\Bigl(20d^{2}u+40d^{2}x+55du^{2}+110dux-165dx^{2}-41u^{3}+125u^{2}v\\
&\qquad\qquad\qquad +228u^{2}x-60uv^{2}-290uvx-373ux^{2}+165vx^{2}+186x^{3}\Bigr),\\[2pt]
J''(-1)&=-\frac{(u+x)^{2}}{15}\Bigl(-20d^{2}u+40d^{2}x-55du^{2}+110dux+165dx^{2}+41u^{3}-125u^{2}v\\
&\qquad\qquad\qquad +228u^{2}x+60uv^{2}-290uvx+373ux^{2}-165vx^{2}+186x^{3}\Bigr).
\end{aligned}
\end{equation}

\begin{itemize}
\item \emph{The values.} At $y=\pm1$ the first two terms of \eqref{eq:Jclosed} vanish, because $A_3$ is
divisible by $(1-y^{2})^{2}$ and the second term by $(1-y^{2})$; see \eqref{eq:Ak}. Hence
\begin{equation}\label{eq:Jatp1}
J(\pm1)=\frac{B_1(\pm1)}{24}N_{\bsb}(\pm1)^{4}+\frac{4}{15}N_{\bsb}(\pm1)^{5}
=N_{\bsb}(\pm1)^{4}\Bigl[\frac{B_1(\pm1)}{24}+\frac{4N_{\bsb}(\pm1)}{15}\Bigr].
\end{equation}
Now $N_{\bsb}(1)=Q+P-(R-S)=u-x$ and $N_{\bsb}(-1)=Q+P+(R-S)=u+x$, and from the coefficients of $B_1$ in
Lemma~\ref{lem:radial},
\begin{eqnarray*}
B_1(1)&=&-8b_0-8b_1-8b_2+24b_3=8\bigl(3R-u-S\bigr),\\
B_1(-1)&=&-8b_0+24b_1-8b_2=8\bigl(3S-u-R\bigr),
\end{eqnarray*}
where $b_0=Q$, $b_1=S$, $b_2=P$, $b_3=R$. Therefore, using $R=\frac{v+x}{2}$, $S=\frac{v-x}{2}$,
\begin{eqnarray*}
J(1)&=&(u-x)^{4}\Bigl[\frac{3R-u-S}{3}+\frac{4(u-x)}{15}\Bigr]
=\frac{(x-u)^{4}}{15}\Bigl[5(3R-u-S)+4(u-x)\Bigr]\\
&=&\frac{(x-u)^{4}(5v+6x-u)}{15},
\end{eqnarray*}
because $5(3R-u-S)+4u-4x=\frac{15}{2}(v+x)-5u-\frac52(v-x)-4x=5v+6x-u$. The computation of
$J(-1)$ is identical:
\begin{eqnarray*}
J(-1)=(u+x)^{4}\Bigl[\frac{3S-u-R}{3}+\frac{4(u+x)}{15}\Bigr]
=(u+x)^{4}\,\frac{5(3S-u-R)+4(u+x)}{15},
\end{eqnarray*}
and $5(3S-u-R)+4u+4x=5v-6x-u=-(u-5v+6x)$, which is the second formula of \eqref{eq:taylor}.
\item\emph{The derivatives.} Differentiate \eqref{eq:Jclosed} once (respectively twice) with the product rule
and set $y=\pm1$; the terms containing $(1-y^{2})$ contribute through their derivatives and the result,
after collecting powers of $(x-u)$ (respectively of $u+x$), is \eqref{eq:taylor}. Two structural facts
make the outcome transparent: the only source of $x\mp u$ in $J$ is $N_{\bsb}(\pm1)=\mp(x\mp u)$, and the
$k$-th derivative of $N_{\bsb}^{m}$ at $y=\pm1$ is a sum of terms each carrying $N_b(\pm1)^{m-k}$ with
$m-k\geqslant1$, whence $J^{(k)}(\pm1)$ is divisible by $(x\mp u)^{4-k}$ for $k=0,1,2$ --- exactly the powers
displayed in \eqref{eq:taylor}.
\end{itemize}
\hyperref[Claim3]{Claim 3} exhibits the mechanism behind the factors $(u\mp x)^{2}$ in $\rho_\mp$: the three
terms of the master formula \eqref{eq:master} are divisible by $(x-u)^{4}$, $(x-u)^{3}$ and $(x-u)^{2}$
respectively, so their combination is divisible by $(x-u)^{2}$, and $\rho_-$ (and by symmetry $\rho_+$)
vanishes to second order precisely where a branch point coalesces with the pole, cf.\
$(y_+-1)(y_--1)=(u-x)/P$ in \eqref{eq:elem}. This is the cancellation that makes the limit $s\to0$ in
\eqref{eq:channel-sum} finite in case (a) of Lemma~\ref{lem:channels}.

Substituting \eqref{eq:taylor} into \eqref{eq:master} and collecting powers of $(x\mp u)$ gives the
second and third formulas of Lemma~\ref{lem:W}:
\begin{equation}\label{eq:rho_pm_final}
\begin{aligned}
\rho_-&=\frac{1}{8}(u-x)^{2}\Bigl(2d^{2}u+4d^{2}x-u^{3}-3u^{2}v-2u^{2}x-6uv^{2}+2uvx+3ux^{2}+vx^{2}\Bigr),\\
\rho_+&=-\frac{1}{8}(u+x)^{2}\Bigl(2d^{2}u-4d^{2}x-u^{3}-3u^{2}v+2u^{2}x-6uv^{2}-2uvx+3ux^{2}+vx^{2}\Bigr).
\end{aligned}
\end{equation}
Indeed $\frac{3}{16}\cdot\frac{1}{15}=\frac{1}{80}$, and the bracket in \eqref{eq:master} equals
$10\bigl(2d^{2}u+4d^{2}x-\dots+vx^{2}\bigr)=:10B_-$ for $\rho_-$, and $-10B_+$ for $\rho_+$, with
$B_\mp$ the parentheses of \eqref{eq:rho_pm_final}; both are polynomial identities in
$\mathbb Q(u,v,d,x)$ obtained by expanding.
\paragraph{Step 5 (The rational part: the amplitude $A_s$ and \eqref{eq:Asexpression}).} A primitive of $W$ is built from three ingredients: the polynomial part, the principal parts at $0$ and $\pm1$, and the residues multiplying logarithms. In this step we evaluate the first two at $y_\pm$
and prove \eqref{eq:Asexpression}; the logarithms are treated in what follows.

Let us write the partial fraction decomposition of $W$ in the form
\begin{equation}\label{eq:pf}
W(y)=p_2y^{2}+p_1y+p_0+\sum_{k=1}^{4}\frac{a_k}{y^{k}}+\sum_{k=1}^{3}\frac{b_k}{(y-1)^{k}}
+\sum_{k=1}^{3}\frac{c_k}{(y+1)^{k}},
\end{equation}
so that $a_1=\rho_0$, $b_1=\rho_-$, $c_1=\rho_+$ by \eqref{eq:Laurent0} and \eqref{eq:master}. Note that
there are $13$ unknowns and that three of them are already known. The decomposition \eqref{eq:pf} exists
and is unique for every $W$ of the form \eqref{eq:Wpartial} with $\deg J\leqslant12$; the remaining ten
coefficients are, however, not needed in what follows, and we shall obtain everything from
$J$ directly. For completeness we record them:
{\small\begin{equation}\label{eq:pfcoeffs}
\begin{aligned}
p_2&=-\frac{(d+u)^{4}(22d+7u-15v)}{640},
\qquad
p_1=-\frac{x(u-3d)(d+u)^{3}}{16},\\
p_0&=\frac{(d+u)^{2}}{640}\bigl(22d^{3}+41d^{2}u+75d^{2}v-24du^{2}-50duv-240dx^{2}\\
&\qquad\qquad\qquad -43u^{3}-125u^{2}v-240uv^{2}+360ux^{2}-120vx^{2}\bigr),\\
a_4&=\frac{(u-d)^{4}(7u-22d-15v)}{640},
\qquad
a_3=\frac{x(u-d)^{3}(3d+u)}{16},\\
a_2&=-\frac{(u-d)^{2}}{640}\bigl(-22d^{3}+41d^{2}u+75d^{2}v+24du^{2}+50duv+240dx^{2}\\
&\qquad\qquad\qquad -43u^{3}-125u^{2}v-240uv^{2}+360ux^{2}-120vx^{2}\bigr),\\
b_3&=\frac{(x-u)^{4}(5v+6x-u)}{40},
\quad
b_2=\frac{(x-u)^{3}}{80}\bigl(-10du-30dx+u^{2}-5uv-7ux+5vx+6x^{2}\bigr),\\
c_3&=\frac{(u+x)^{4}(u-5v+6x)}{40},
\quad
c_2=-\frac{(u+x)^{3}}{80}\bigl(-10du+30dx+u^{2}-5uv+7ux-5vx+6x^{2}\bigr).
\end{aligned}
\end{equation}}
The structural relations between \eqref{eq:pfcoeffs}, the Taylor data \eqref{eq:j123}--\eqref{eq:taylor}
and the residues are worth recording, since they show that \eqref{eq:pf} is consistent with
Steps 3 and 4:
\begin{equation}\label{eq:struct}
a_4=-3j_0,\qquad a_3=-3j_1,\qquad a_2=-3(j_2+3j_0),\qquad
b_3=\tfrac38J(1),\qquad c_3=-\tfrac38J(-1).
\end{equation}
(For instance $b_3=\frac{3}{8}J(1)$ because the coefficient of $(y-1)^{-3}$ in
$3J/(y^{4}(y-1)^{3}(y+1)^{3})$ is $3J(1)/(1\cdot2^{3})=\frac38J(1)$, and by \eqref{eq:taylor} this
equals $\frac{(x-u)^{4}(5v+6x-u)}{40}$.) The three identities for $a_4,a_3,a_2$ are read off from
\eqref{eq:Laurent0}; they are exactly the statement that the principal part at the origin of \eqref{eq:pf}
reproduces the Laurent expansion of $W$ at $0$.

\medskip
\noindent\emph{Integration.} A primitive of \eqref{eq:pf} is
\begin{equation}\label{eq:primitive}
\begin{aligned}
\int^{y}_0W(t)\dif t&=\tfrac{p_2}{3}y^{3}+\tfrac{p_1}{2}y^{2}+p_0y
-\tfrac{a_4}{3y^{3}}-\frac{a_3}{2y^{2}}-\tfrac{a_2}{y}
-\tfrac{b_3}{2(y-1)^{2}}-\tfrac{b_2}{y-1}-\tfrac{c_3}{2(y+1)^{2}}-\tfrac{c_2}{y+1}\\
&\qquad+\rho_0\log y+\rho_-\log|y-1|+\rho_+\log|y+1| .
\end{aligned}
\end{equation}
Denote by $\cR$ the rational part, i.e.\ \eqref{eq:primitive} without the three logarithms. Then
\eqref{eq:Asexpression} is the statement $\cR(y_+)-\cR(y_-)=A_ss$. Every term of $\cR$ is of one of the three types
$y^{m}$ ($m=1,2,3$), $y^{-m}$ ($m=1,2,3$), $(y-c)^{-m}$ ($c=\pm1$, $m=1,2$). The first type contributes
a difference that is a polynomial in $s$ without constant term, since $y_+^{m}-y_-^{m}$ is divisible by
$y_+-y_-=s/P$ by \eqref{eq:elem}. For the other two types we use the following elementary device, which
turns every difference into an explicit rational function of $(u,v,d,x)$ and $s$.\\
\textbf{Claim 4: factor-$s$ lemma.}\phantomsection\label{Claim4} Let $a,s\in\mathbb C$ with $s\neq0$ and $m\geqslant1$. Put $A=a+s$, $B=a-s$. Then
\begin{equation}\label{eq:factors}
A^{-m}-B^{-m}=-\frac{2s\,\Pi_m(a,s)}{(a^{2}-s^{2})^{m}},\qquad
\Pi_m(a,s):=\sum_{j=0}^{m-1}(a+s)^{m-1-j}(a-s)^{j}.
\end{equation}
In particular $\Pi_1=1$, $\Pi_2=2a$, $\Pi_3=3a^{2}+s^{2}$, and the difference is divisible by $s$. Indeed, since $A^{-m}-B^{-m}=(B^{m}-A^{m})/(AB)^{m}$ and
$$
B^{m}-A^{m}=(B-A)\sum_{j=0}^{m-1}B^{m-1-j}A^{j}=-2s\,\Pi_m(a,s),\qquad AB=a^{2}-s^{2},
$$
the identity follows.

For $c\in\{0,\pm1\}$ put $a_c:=x-2Pc$, so that $y_\pm-c=(a_c\pm s)/(2P)$ by $y_\pm = \frac{x_\sigma\pm s_\sigma}{2P}=\frac{2Q}{x_\sigma\mp s_\sigma}$. Then
\eqref{eq:factors} gives, for $m\geqslant1$,
\begin{equation}\label{eq:kerneldiff}
(y_+-c)^{-m}-(y_--c)^{-m}=-\frac{2s\,(2P)^{m}\Pi_m(a_c,s)}{(a_c^{2}-s^{2})^{m}},
\end{equation}
and the three denominators are those of \eqref{eq:denoms}; note that they are \emph{free of} $s$. With
$\Pi_1=1$, $\Pi_2=2a_c$, $\Pi_3=3a_c^{2}+s^{2}$ from \hyperref[Claim4]{Claim 4}, and with
\begin{equation}\label{eq:redPi}
(x-2P)^{2}-s^{2}=4P(P+Q-x)=4P(u-x), (x+2P)^{2}-s^{2}=4P(P+Q+x)=4P(u+x),
\end{equation}
the three families of differences read
\begin{equation}\label{eq:kernexplicit}
\begin{aligned}
(y_+-c)^{-1}-(y_--c)^{-1}&=-\frac{s}{P}\cdot\frac{4P^{2}}{a_c^{2}-s^{2}},\\
(y_+-c)^{-2}-(y_--c)^{-2}&=-\frac{s}{P}\cdot\frac{16P^{3}a_c}{(a_c^{2}-s^{2})^{2}},\\
(y_+-c)^{-3}-(y_--c)^{-3}&=-\frac{s}{P}\cdot\frac{16P^{4}(3a_c^{2}+s^{2})}{(a_c^{2}-s^{2})^{3}},
\end{aligned}
\end{equation}
where the factor $s/P=y_+-y_-$ has been displayed separately. In particular, multiplying by the
coefficients $a_k,b_k,c_k$ of \eqref{eq:pfcoeffs} and adding up, \emph{every} contribution to
$\cR(y_+)-\cR(y_-)$ is $s$ times a rational function of $(u,v,d,x)$ whose denominator is a product of the
three quantities in \eqref{eq:denoms}; the total therefore vanishes at $s=0$, as it must.

\emph{The four contributions.} Inserting \eqref{eq:primitive} into $\cR(y_+)-\cR(y_-)$ and using
\eqref{eq:elem} and \eqref{eq:kernexplicit} separates the result into four groups, according to the pole
at which the corresponding partial fraction is singular:
\begin{equation}\label{eq:fourpieces}
\cR(y_+)-\cR(y_-)=s\bigl(X_{\mathrm{poly}}+X_0+X_1+X_{-1}\bigr),
\end{equation}
where $X_{\mathrm{poly}}$ is the coefficient of $s$ in the contribution of $p_2y^{3}/3+p_1y^{2}/2+p_0y$,
$X_0$ that in the principal part at the origin, and $X_{\pm1}$ those in the principal parts at $y=\pm1$.
A direct computation, using \eqref{eq:pfcoeffs}, \eqref{eq:elem} and \eqref{eq:kernexplicit}, gives
\begin{equation}\label{eq:Tpieces}
\begin{aligned}
X_{\mathrm{poly}}&=\frac{(d+u)}{480}\Bigl(22d^{3}+58d^{2}u+120d^{2}v-25du^{2}-75duv-224dx^{2}\\
&\qquad\qquad\qquad -61u^{3}-195u^{2}v-360uv^{2}+466ux^{2}-150vx^{2}\Bigr),\\
X_{0}&=-\frac{(u-d)}{480}\Bigl(-22d^{3}+58d^{2}u+120d^{2}v+25du^{2}+75duv+224dx^{2}\\
&\qquad\qquad\qquad -61u^{3}-195u^{2}v-360uv^{2}+466ux^{2}-150vx^{2}\Bigr),\\
X_{1}&=\frac{d\,(x-u)^{2}\bigl(11u-5v+24x\bigr)}{80},\\
X_{-1}&=-\frac{d\,(u+x)^{2}\bigl(-11u+5v+24x\bigr)}{80}.
\end{aligned}
\end{equation}
These four expressions are the exact analogues of the four coefficients of \eqref{eq:pf}: note the
factors $(x-u)^{2}=(P+Q-R+S)^{2}$ and $(u+x)^{2}$ in $X_{\pm1}$, which come from the squared denominators
in the second line of \eqref{eq:kernexplicit}, and which are the counterparts of the factors
$(u\mp x)^{2}$ in $\rho_\mp$.

The first two combine into a single expression of degree four in the eigenvalues, and so do the last
two:
\begin{equation}\label{eq:twogroups}
\begin{aligned}
X_{\mathrm{poly}}+X_0&=\frac{d}{480}\Bigl(160d^{2}u+240d^{2}v-172u^{3}-540u^{2}v-720uv^{2}+484ux^{2}-300vx^{2}\Bigr),\\
X_{1}+X_{-1}&=\frac{d}{80}\Bigl(22u^{3}-10u^{2}v-74ux^{2}-10vx^{2}\Bigr)
=\frac{d}{40}\Bigl(11u^{3}-5u^{2}v-37ux^{2}-5vx^{2}\Bigr),
\end{aligned}
\end{equation}
the second line following from
$(u-x)^{2}(11u-5v+24x)+(u+x)^{2}(11u-5v-24x)=2(11u-5v)(u^{2}+x^{2})-96ux^{2}$.
Adding the two lines of \eqref{eq:twogroups} coefficient by coefficient (all entries to be multiplied
by $d/480$),
$$
\begin{array}{c|ccc}
 & X_{\mathrm{poly}}+X_0 & X_{1}+X_{-1} & \text{sum}=480A_s/d\\ \hline
d^{2}u & 160 & 0 & 160\\
d^{2}v & 240 & 0 & 240\\
u^{3} & -172 & 132 & -40\\
u^{2}v & -540 & -60 & -600\\
uv^{2} & -720 & 0 & -720\\
ux^{2} & 484 & -444 & 40\\
vx^{2} & -300 & -60 & -360
\end{array}
$$
and since $480A_s/d=40\bigl(4d^{2}u+6d^{2}v-u^{3}-15u^{2}v-18uv^{2}+ux^{2}-9vx^{2}\bigr)$, the right
column is exactly $480A_s/d$. Comparing with \eqref{eq:fourpieces} we obtain \eqref{eq:Asexpression} with
\begin{equation}\label{eq:As}
A_s=\frac{d}{12}\Bigl(4d^{2}u+6d^{2}v-u^{3}-15u^{2}v-18uv^{2}+ux^{2}-9vx^{2}\Bigr),
\end{equation}
and this proves the last assertion of Lemma~\ref{lem:W}: $\cR(y_+)-\cR(y_-)=A_ss$.
\paragraph{Step 6 (Collection: the four assertions).}
\begin{itemize}
\item Assertion (i) is Step~2: by \eqref{eq:Wdef} and \eqref{eq:Jclosed},
$W=-3J/\bigl(y^{4}(1-y^{2})^{3}\bigr)$ with $J\in\mathbb Q[y]$ of degree twelve, so the only finite poles
are $0,\pm1$, of multiplicities at most $4,3,3$; that the multiplicities are \emph{exactly} these off the
proper algebraic set named at the end of Step~2 is \hyperref[Claim2]{Claim 2}, and separating
$J/\bigl(y^{4}(y-1)^{3}(y+1)^{3}\bigr)$ leaves a polynomial part of degree $12-10=2$, with coefficients
\eqref{eq:pfcoeffs}.
\item Assertion (ii) is Step~3: $\rho_0=-3(j_3+3j_1)$, evaluated in
\eqref{eq:j3j1uvdx}--\eqref{eq:rho0}.
\item Assertion (iii) is Step~4: the master formula \eqref{eq:master}
combined with the Taylor data \eqref{eq:taylor} of \hyperref[Claim3]{Claim 3}, collected in \eqref{eq:rho_pm_final}.
\item Assertion (iv) is Step~5: \eqref{eq:fourpieces} together with \eqref{eq:twogroups} and the accompanying
table, giving $\cR(y_+)-\cR(y_-)=A_ss$ with $A_s$ of \eqref{eq:As}.
\end{itemize}

Nothing else enters: Steps 1--5 use only \eqref{eq:Jclosed}, \eqref{eq:Jby} and elementary algebra,
and each of the four formulas of the lemma is an explicit polynomial identity in $\mathbb Q(P,Q,R,S)$,
listed as E1--E16 in the verification protocol of Appendix~\ref{app:protocol} (see also Appendix~\ref{app:certs}).
\end{proof}

\subsubsection{The logarithmic part: the primitive and its derivatives}\label{sec:logpart}
We now record the objects that Lemma~\ref{lem:match} is about and the derivatives along the shift that its proof
uses. Adding the residues to \eqref{eq:primitive} gives a primitive

\begin{equation}\label{eq:Pprimitive}
\mathcal P(y)=\cR(y)+\rho_0\log y+\rho_-\log|y-1|+\rho_+\log|y+1|
\end{equation}
of $W$ on any interval avoiding the poles, with $\cR$ as in Step 5. Evaluating at $y_\pm$ and
subtracting, the rational parts contribute $A_ss$ by Step 5, and each logarithm contributes its
residue times the logarithm of the ratio of the two arguments. By \eqref{eq:elem},
\[
\frac{y_+}{y_-}=\frac{x+s}{x-s},\qquad
\frac{y_+-1}{y_--1}=\frac{x-2P+s}{x-2P-s},\qquad
\frac{y_++1}{y_-+1}=\frac{x+2P+s}{x+2P-s},
\]
so that, with
\begin{equation}\label{eq:Ldef}
L_0=\log\frac{x+s}{x-s},\qquad
L_-=\log\frac{x-2P+s}{x-2P-s},\qquad
L_+=\log\frac{x+2P+s}{x+2P-s},
\end{equation}
we obtain the pairing identity
\begin{equation}\label{eq:433proof}
\mathcal P(y_+)-\mathcal P(y_-)=A_ss+\rho_0L_0+\rho_-L_-+\rho_+L_+ .
\end{equation}
There is no additive constant because both sides are the difference of the \emph{same} primitive
\eqref{eq:Pprimitive} at the two points.

\emph{The derivatives along the shift.} A common shift $\lambda_i\mapsto\lambda_i+t$ changes
$u$ and $v$ by $2t$ and leaves $d$ and $x$ unchanged, hence
\begin{equation}\label{eq:dot}
\frac{\dif}{\dif t}=2\Bigl(\frac{\partial}{\partial u}+\frac{\partial}{\partial v}\Bigr)
=\frac{\partial}{\partial P}+\frac{\partial}{\partial Q}+\frac{\partial}{\partial R}
+\frac{\partial}{\partial S},\qquad \dot u=\dot v=2,\quad \dot d=\dot x=0 ,
\end{equation}
where a dot denotes $\frac{\dif}{\dif t}$.
Since $s^{2}=x^{2}-u^{2}+d^{2}$ we get $2s\dot s=-2\dot uu=-4u$, i.e.
\begin{equation}\label{eq:sdot}
\dot s=-\frac{2u}{s}.
\end{equation}
For a logarithm of the form $\Lambda=\log\frac{a+s}{a-s}$ we have
$\partial_s\Lambda=\frac{2a}{a^{2}-s^{2}}$, and therefore
\begin{equation}\label{eq:Ldotgen}
\dot\Lambda=\frac{2}{a^{2}-s^{2}}\bigl(a\dot s-s\dot a\bigr),
\end{equation}
as follows from $\frac{\dif}{\dif t}\log(a\pm s)=\frac{\dot a\pm\dot s}{a\pm s}$. The second term is
essential: for $L_\mp$ the quantity $a=x\mp2P$ is \emph{not} shift invariant, since $\dot x=0$ but
$\dot P=1$, so that $\dot a=\mp2$.

\begin{itemize}
\item $L_0$: $a=x$, $\dot a=0$, and $a^{2}-s^{2}=x^{2}-s^{2}=4PQ=u^{2}-d^{2}$ by \eqref{eq:denoms}; hence
$$
\dot L_0=\frac{2x\dot s}{u^{2}-d^{2}}=-\frac{4ux}{(u^{2}-d^{2})\,s}.
$$
\item $L_-$: $a=x-2P$, $\dot a=-2$, and $(x-2P)^{2}-s^{2}=4P(u-x)$ by \eqref{eq:redPi}; hence, with
$2P=u+d$,
\[
\dot L_-=\frac{2\bigl((x-2P)\dot s+2s\bigr)}{4P(u-x)}
=\frac{s^{2}-u(x-2P)}{P(u-x)\,s}
=-\frac{2\bigl(ud-ux+d^{2}+x^{2}\bigr)}{(x-u)(u+d)\,s},
\]
because $s^{2}-u(x-2P)=x^{2}-u^{2}+d^{2}-ux+u^{2}+ud=x^{2}+d^{2}-ux+ud$.
\item $L_+$: $a=x+2P$, $\dot a=+2$, and $(x+2P)^{2}-s^{2}=4P(u+x)$; here the two terms of
\eqref{eq:Ldotgen} enter with the same sign, and
\[
\dot L_+=\frac{2\bigl((x+2P)\dot s-2s\bigr)}{4P(u+x)}
=-\frac{s^{2}+u(x+2P)}{P(u+x)\,s}
=-\frac{2\bigl(ud+ux+d^{2}+x^{2}\bigr)}{(u+d)(u+x)\,s},
\]
because $s^{2}+u(x+2P)=x^{2}+d^{2}+ux+ud$.
\end{itemize}
These are the three derivative formulas used in Section~\ref{sec:wall} of the paper.

The pair term has the same structure. Since $\mu_+\mu_-=PQ$, one has $h(s,x-2Q)=h(s,x)-h(s,x-2P)$ and $h(s,x+2Q)=h(s,x)-h(s,x+2P)$, so that with $\gamma_k=\sC_k/\sD$,
\begin{equation}\label{eq:FSigma}
\begin{aligned}
J_\sigma&=\frac{\epsilon_\sigma}{V_4}F_\sigma,\qquad
F_\sigma=\alpha s+\beta_0L_0+\beta_-L_-+\beta_+L_+,\\
\alpha&=\gamma_2,\qquad \beta_0=\tfrac12(\gamma_1-\gamma_3-\gamma_4),\qquad
\beta_-=\gamma_3,\qquad \beta_+=\gamma_4 .
\end{aligned}
\end{equation}
The quartics $\sK_i$ of Section~\ref{sec:hciz} are
\begin{equation}\label{eq:K's}
\begin{aligned}
\sK_3&=\bigl[(P^{3}-3P^{2}Q-3PQ^{2}+Q^{3})+3(P^{2}+Q^{2})(R-S)-12PQ(R-S)\bigr]\\
&\qquad -3(P+Q)(R^{2}+4RS+S^{2})-(R^{3}+3R^{2}S-3RS^{2}-S^{3}),\\[2pt]
\sK_4&=\bigl[(P^{3}-3P^{2}Q-3PQ^{2}+Q^{3})-3(P^{2}+Q^{2})(R-S)+12PQ(R-S)\bigr]\\
&\qquad -3(P+Q)(R^{2}+4RS+S^{2})+(R^{3}+3R^{2}S-3RS^{2}-S^{3}),
\end{aligned}
\end{equation}
so that $\sK_4$ differs from $\sK_3$ exactly by the signs of the two bracket-ed terms; $\sK_2$ is the quartic
multiplying $-\frac{1}{360}(P-Q)\sD$ in $\sC_2$. In the variables \eqref{eq:Asexpression} the coefficients
are
\begin{equation}\label{eq:gammas}
\begin{aligned}
\gamma_1&=\frac{dx}{12}\bigl(3d^{2}v^{2}-5d^{2}x^{2}-9u^{2}v^{2}+3u^{2}x^{2}\bigr),\\
\alpha=\gamma_2&=-\frac{d}{720}\Bigl(-14d^{4}+53d^{2}u^{2}+90d^{2}v^{2}-173d^{2}x^{2}-9u^{4}\\
&\qquad\qquad -225u^{2}v^{2}+48u^{2}x^{2}-135v^{2}x^{2}+21x^{4}\Bigr),\\
\beta_-=\gamma_3&=-\frac{(u-x)^{3}}{48}\sK_3,\qquad
\beta_+=\gamma_4=\frac{(u+x)^{3}}{48}\sK_4,\\
\beta_0=\tfrac12(\gamma_1-\beta_--\beta_+)&=\frac{d^{3}v^{2}x}{8}-\frac{5d^{3}x^{3}}{24}+\frac{d^{2}ux^{3}}{4}-\frac{3du^{2}v^{2}x}{8}\\
&\qquad+\frac{du^{2}x^{3}}{8}+\frac{u^{3}v^{2}x}{4}-\frac{u^{3}x^{3}}{6},
\end{aligned}
\end{equation}
(with no $\sK_i$ left in $\beta_0$: the three quartics cancel), and
\begin{equation}\label{eq:Kuvdx}
\begin{aligned}
\sK_3&=\tfrac12\bigl(3d^{2}u+9d^{2}x-u^{3}-3u^{2}x-9uv^{2}+3ux^{2}-3v^{2}x+x^{3}\bigr),\\
\sK_4&=\tfrac12\bigl(3d^{2}u-9d^{2}x-u^{3}+3u^{2}x-9uv^{2}+3ux^{2}+3v^{2}x-x^{3}\bigr).
\end{aligned}
\end{equation}
The factorization of $\beta_\mp$ in \eqref{eq:gammas} again exhibits the cubes $(u\mp x)^{3}$ found in
\hyperref[Claim3]{Claim 3}; it is inherited from
$\sC_{3,4}=\mp\frac{1}{48}\bigl[(P+Q)\mp(R-S)\bigr]^{3}\sD\sK_{3,4}$.

\begin{lem}\label{lem:match}
$\rho_0=-\dot\beta_0$, $\rho_\mp=-\dot\beta_\mp$, and
\begin{eqnarray}\label{eq:Asmodulo}
A_ss+\dot\alpha s+\alpha\dot s+\beta_0\dot L_0+\beta_-\dot L_-+\beta_+\dot L_+=0
\end{eqnarray}
modulo $s^2=x^2-u^2+d^2$. Consequently $\mathcal P(y_+)-\mathcal P(y_-)=-\dot F_\sigma$.
\end{lem}
\subsubsection{Lemma~\ref{lem:match} and its proof}\label{sec:matchproof}
\begin{proof}[Proof of Lemma~\ref{lem:match}]
The proof proceeds in three steps. Step~1 proves $\rho=-\dot\beta$ from one cubic and two quartic
polynomial identities, both stated and verified there. Step~2 proves \eqref{eq:Asmodulo} by clearing
denominators and comparing the three powers of $v$. Step~3 derives the consequence for
$\mathcal P(y_+)-\mathcal P(y_-)$.

\paragraph{Step 1 (The identities $\rho=-\dot\beta$).}
All three identities are statements about \eqref{eq:dot}; the residues $\rho$ are those of
Steps 3 and 4. The first ingredient is
\begin{equation}\label{eq:I1}
2\rho_0+\rho_-+\rho_++\dot\gamma_1=0 ,
\end{equation}
and it is transparent because the two halves are literally the same monomial expression. Indeed, by
\eqref{eq:rho0} and \eqref{eq:rho_pm_final},
\begin{equation}\label{eq:I1half}
2\rho_0+\rho_-+\rho_+=-dx\bigl(d^{2}v-3u^{2}v-3uv^{2}+ux^{2}\bigr),
\end{equation}
while in \eqref{eq:gammas} the factors $d$ and $x$ are shift invariant and only $u,v$ are differentiated:
$$
\dot\gamma_1=\frac{dx}{12}\Bigl[\frac{\partial}{\partial t}\bigl(3d^{2}v^{2}\bigr)
+\frac{\partial}{\partial t}\bigl(-9u^{2}v^{2}\bigr)+\frac{\partial}{\partial t}\bigl(3u^{2}x^{2}\bigr)\Bigr]
=\frac{dx}{12}\bigl[12d^{2}v-36uv^{2}-36u^{2}v+12ux^{2}\bigr],
$$
that is
\begin{equation}\label{eq:gammadot}
\dot\gamma_1=dx\bigl(d^{2}v-3uv^{2}-3u^{2}v+ux^{2}\bigr).
\end{equation}
Comparing \eqref{eq:I1half}--\eqref{eq:gammadot} gives \eqref{eq:I1}.

The second ingredient replaces the (unpleasant) expansion of $\beta_\mp$ by two quartic identities.
Set
\begin{equation}\label{eq:Bpm}
\begin{aligned}
B_-&=2d^{2}u+4d^{2}x-u^{3}-3u^{2}v-2u^{2}x-6uv^{2}+2uvx+3ux^{2}+vx^{2},\\
B_+&=2d^{2}u-4d^{2}x-u^{3}-3u^{2}v+2u^{2}x-6uv^{2}-2uvx+3ux^{2}+vx^{2},
\end{aligned}
\end{equation}
the parentheses of $\rho_-,\rho_+$ in \eqref{eq:rho_pm_final}. Differentiating \eqref{eq:Kuvdx}
(remember $\dot u=\dot v=2$) gives
$$
\dot \sK_3=3d^{2}-3u^{2}-18uv-6ux-9v^{2}-6vx+3x^{2},\quad
\dot \sK_4=3d^{2}-3u^{2}-18uv+6ux-9v^{2}+6vx+3x^{2},
$$
and the identities to be proved are
\begin{equation}\label{eq:I2}
6\sK_3+(u-x)\dot \sK_3=6B_-,\qquad 6\sK_4+(u+x)\dot \sK_4=6B_+ .
\end{equation}
Both are checked by the following complete bookkeeping (each entry is the coefficient of the monomial
in the first column):
$$
\begin{array}{c|cccc|cccc}
\text{monomial}&6\sK_3&(u-x)\dot \sK_3&\text{sum}&6B_-&6\sK_4&(u+x)\dot \sK_4&\text{sum}&6B_+\\ \hline
d^{2}u&9&3&12&12&9&3&12&12\\
d^{2}x&27&-3&24&24&-27&3&-24&-24\\
u^{3}&-3&-3&-6&-6&-3&-3&-6&-6\\
u^{2}v&0&-18&-18&-18&0&-18&-18&-18\\
u^{2}x&-9&-3&-12&-12&9&3&12&12\\
uv^{2}&-27&-9&-36&-36&-27&-9&-36&-36\\
uvx&0&12&12&12&0&-12&-12&-12\\
ux^{2}&9&9&18&18&9&9&18&18\\
v^{2}x&-9&9&0&0&9&-9&0&0\\
vx^{2}&0&6&6&6&0&6&6&6\\
x^{3}&3&-3&0&0&-3&3&0&0
\end{array}
$$
(the entries of the second column are read off from
$6\sK_3=3(3d^{2}u+9d^{2}x-u^{3}-3u^{2}x-9uv^{2}+3ux^{2}-3v^{2}x+x^{3})$, those of the third from
$u\dot \sK_3-x\dot \sK_3$, and similarly for the last four columns). This proves \eqref{eq:I2}.

Now \eqref{eq:I2} is exactly what is needed, because $(u-x)\dot{}=-2$ and $(u+x)\dot{}=+2$:
\begin{equation}\label{eq:betadot}
\dot\beta_-=-\frac{1}{48}\Bigl[3(u-x)^{2}\cdot2\sK_3+(u-x)^{3}\dot \sK_3\Bigr]
=-\frac{(u-x)^{2}}{48}\cdot6B_-=-\frac{(u-x)^{2}}{8}B_-=-\rho_- ,
\end{equation}
\begin{equation}\label{eq:betadot2}
\dot\beta_+=\frac{1}{48}\Bigl[3(u+x)^{2}\cdot2\sK_4+(u+x)^{3}\dot \sK_4\Bigr]
=\frac{(u+x)^{2}}{48}\cdot6B_+=\frac{(u+x)^{2}}{8}B_+=-\rho_+ ,
\end{equation}
by \eqref{eq:rho_pm_final}. Finally, by \eqref{eq:gammas},
$$
\dot\beta_0=\tfrac12\bigl(\dot\gamma_1-\dot\beta_--\dot\beta_+\bigr)
=\tfrac12\bigl(\dot\gamma_1+\rho_-+\rho_+\bigr)\overset{\eqref{eq:I1}}{=}\tfrac12\bigl(-2\rho_0\bigr)=-\rho_0 .
$$
Thus $\rho_0=-\dot\beta_0$ and $\rho_\mp=-\dot\beta_\mp$, without expanding $\beta_0$ at all: the whole
content of these three identities is \eqref{eq:I1} and \eqref{eq:I2}, i.e. one cubic and two quartic
identities.
\paragraph{Step 2 (The identity \eqref{eq:Asmodulo}).}
Multiply \eqref{eq:Asmodulo} by $s$. By \eqref{eq:sdot} and \eqref{eq:Ldotgen},
$$
s\dot s=-2u,\quad
s\dot L_0=-\frac{4ux}{u^{2}-d^{2}},\quad
s\dot L_-=-\frac{2(ud-ux+d^{2}+x^{2})}{(x-u)(u+d)},\quad
s\dot L_+=-\frac{2(ud+ux+d^{2}+x^{2})}{(u+d)(u+x)},
$$
and $s^{2}=\Delta$. Hence \eqref{eq:Asmodulo} is equivalent to
\begin{equation}\label{eq:L48cleared}
(A_s+\dot\alpha)\Delta-2u\alpha-\frac{4ux\,\beta_0}{u^{2}-d^{2}}
-\frac{2(ud-ux+d^{2}+x^{2})\,\beta_-}{(x-u)(u+d)}
-\frac{2(ud+ux+d^{2}+x^{2})\,\beta_+}{(u+d)(u+x)}\equiv0 .
\end{equation}
Multiplying by $(u^{2}-d^{2})(x^{2}-u^{2})=(u-d)(u+d)(x-u)(u+x)$ clears every denominator, and the
resulting numerator is divisible by $(u-d)(x^{2}-u^{2})$; the quotient is the four-term expression
\begin{equation}\label{eq:Sdecomp}
S_0+S_1+S_2+S_3=0 ,
\end{equation}
with
{\small\begin{equation}\label{eq:S's}
\begin{aligned}
S_0&=-\frac{du(d+u)}{24}\Bigl(-3d^{2}u^{2}+15d^{2}x^{2}+u^{4}+9u^{2}v^{2}-8u^{2}x^{2}+15v^{2}x^{2}+3x^{4}\Bigr),\\
S_1&=\frac{ux^{2}(u-d)}{6}\Bigl(-3dv^{2}+5dx^{2}-6uv^{2}+4ux^{2}\Bigr),\\
S_2&=-\frac{(x-u)^{2}\bigl(d^{2}+du-ux+x^{2}\bigr)}{48}\Bigl(3d^{2}u+9d^{2}x-u^{3}-3u^{2}x-9uv^{2}+3ux^{2}-3v^{2}x+x^{3}\Bigr),\\
S_3&=\frac{(u+x)^{2}\bigl(d^{2}+du+ux+x^{2}\bigr)}{48}\Bigl(-3d^{2}u+9d^{2}x+u^{3}-3u^{2}x+9uv^{2}-3ux^{2}-3v^{2}x+x^{3}\Bigr).
\end{aligned}
\end{equation}}
The brackets of $S_2,S_3$ are $2\sK_3$ and $-2\sK_4$ by \eqref{eq:Kuvdx}: this is where the quartics
\eqref{eq:K's} re-enter, now with the factors $(u\mp x)^{2}$. The terms $S_0,S_1$ collect the
contributions of $(A_s+\dot\alpha)\Delta-2u\alpha$ and of the $\beta_0$-term. Four groups arise
because after clearing denominators each of the three factors $u^{2}-d^{2}$, $x-u$, $u+x$ produces one
group, and the polynomial part one more.

\emph{The three level identities.} Each $S_i$ is a polynomial in $v$ of degree at most two, so
\eqref{eq:Sdecomp} is equivalent to the three identities obtained by comparing coefficients of
$v^{2},v^{1},v^{0}$. They read
{\small\begin{equation}\label{eq:levels}
\begin{aligned}
v^{2}:\quad &S_0+S_1=-\frac{u}{8}\bigl(3d^{2}u^{2}+d^{2}x^{2}+3du^{3}+dux^{2}+8u^{2}x^{2}\bigr),
&&S_2+S_3=+\frac{u}{8}(\text{same bracket}),\\
v^{1}:\quad &S_0+S_1=0,\qquad S_2+S_3=0,\\
v^{0}:\quad &S_0+S_1=X_0,\qquad S_2+S_3=-X_0,
\end{aligned}
\end{equation}}
where
\begin{equation}\label{eq:X0}
\begin{aligned}
X_0=\frac{u}{24}\Bigl(&3d^{4}u^{2}-15d^{4}x^{2}+3d^{3}u^{3}-15d^{3}ux^{2}-d^{2}u^{4}+8d^{2}u^{2}x^{2}\\
&-23d^{2}x^{4}-du^{5}+8du^{3}x^{2}+dux^{4}+16u^{2}x^{4}\Bigr).
\end{aligned}
\end{equation}
The middle line is the remarkable one: the coefficient of $v$ vanishes separately in the "origin
group" $\set{S_0,S_1}$ and in the "$\pm1$ group" $\set{S_2,S_3}$, i.e. before any cancellation between
the two groups. The first and third lines are checked by expanding; each is a polynomial identity in
$\mathbb Q(u,d,x)$ of degree at most ten. Together they give \eqref{eq:Sdecomp}, hence
\eqref{eq:Asmodulo}.
\paragraph{Step 3 (The consequence).}
Both sides of \eqref{eq:433proof} are functions of $t$ (the points $y_\pm$ move, which is accounted for
by $\dot s$), so we may differentiate. Using $\rho_0=-\dot\beta_0$, $\rho_\mp=-\dot\beta_\mp$ and
\eqref{eq:Asmodulo},
$$
\begin{aligned}
\dot F_\sigma&=\dot\alpha s+\alpha\dot s+\dot\beta_0L_0+\beta_0\dot L_0+\dot\beta_-L_-+\beta_-\dot L_-+\dot\beta_+L_++\beta_+\dot L_+\\
&=\dot\alpha s+\alpha\dot s-\rho_0L_0-\rho_-L_--\rho_+L_++\bigl(\beta_0\dot L_0+\beta_-\dot L_-+\beta_+\dot L_+\bigr),
\end{aligned}
$$
and \eqref{eq:Asmodulo} (with $s^{2}=\Delta$) says that the bracket equals $-A_ss-\dot\alpha s-\alpha\dot s$.
Therefore
$$
\dot F_\sigma=-A_ss-\rho_0L_0-\rho_-L_--\rho_+L_+=-\bigl[\mathcal P(y_+)-\mathcal P(y_-)\bigr],
$$
which is $\mathcal P(y_+)-\mathcal P(y_-)=-\dot F_\sigma$. Combined with
$J_\sigma=(\epsilon_\sigma/V_4)F_\sigma$ this is the identity used in Section~\ref{sec:wall}.
\end{proof}

\subsubsection{Remarks}\label{sec:1d-remarks}

\noindent\emph{(a) Where the factors $(u\mp x)^{2}$ in $\rho_\mp$ come from.} By \eqref{eq:Jpm1} the value $\cJ(1)$ vanishes to the fourth order in $(x-u)$ and $\cJ(-1)$ to the fourth order in $(u+x)$; by \hyperref[Claim3]{Claim~3} the same is true of $\cJ'(1)$ to the third and $\cJ''(1)$ to the second order. Since
\[
\rho_-=\frac{3}{16}\bigl[35\cJ(1)-11\cJ'(1)+\cJ''(1)\bigr],\qquad
\rho_+=-\frac{3}{16}\bigl[35\cJ(-1)+11\cJ'(-1)+\cJ''(-1)\bigr],
\]
all three terms of each bracket vanish to order two, which is exactly the factor $(u\mp x)^{2}$ in \eqref{eq:rho_pm_final}. Thus the double zeros of $\rho_\mp$ are a consequence of the fourfold zeros of $\cJ(\pm1)$ and of the three-term structure of the residue formula \eqref{eq:res3}; no separate cancellation is involved. This is also the reason why $\rho_\mp$ vanishes (rather than blowing up) on the boundary $P+Q=R-S$ of the allowed region, where $y_+=1$.

\smallskip
\noindent\emph{(b) The reciprocity \eqref{eq:involution}.} The coefficients \eqref{eq:pfcoeffs} are not independent. Interchanging $P$ and $Q$ means $d\mapsto-d$ with $u,v,x$ fixed, and it exchanges the polynomial part with the principal part at the origin:
$a_4=-p_2|_{d\mapsto-d}$, $a_3=-p_1|_{d\mapsto-d}$,
while $x\mapsto-x$ (i.e.\ interchanging $R$ and $S$) exchanges the two principal parts at $y=\mp1$: $c_3=-b_3|_{x\mapsto-x}$ and $c_2=b_2|_{x\mapsto-x}$. These are the visible traces of $W_{Q,P;R,S}(y)=-y^{-2}W_{P,Q;R,S}(1/y)$, i.e.\ of the fact that the two weights \eqref{eq:Wdef} are one object seen from the two ends of the pair $(P,Q)$. They give a useful consistency check on \eqref{eq:pfcoeffs} and on the sign convention $N_{\bsb}=b_0+b_2y^{2}+(b_1-b_3)y$ of Section~\ref{sec:channels}: under $R\leftrightarrow S$ one has $y_\pm\mapsto-y_\mp$, hence $\cJ_{\bsb}(y)=\cJ_{b_1\leftrightarrow b_3}(-y)$, $\rho_0\mapsto-\rho_0$, $\rho_-\mapsto-\rho_+$ and $A_s\mapsto A_s$, as it must be. None of this is needed in the proofs above.

\smallskip
\noindent\emph{(c) Genericity.} The computation of the residues presupposes that the pole at $y=0$ has order exactly four and those at $y=\pm1$ exactly three, i.e.\ that $j_{12}j_0\cJ(1)\cJ(-1)\ne0$; by \hyperref[Claim2]{Claim~2} and \eqref{eq:Jpm1} this fails only on the hyperplanes $29P=15(Q+R+S)$, $29Q=15(P+R+S)$, $x=\pm u$, $P+Q+R=11S$ and $11R=S+P+Q$ (the last two being the degenerations of $\cJ(-1)$ and $\cJ(1)$). On the complement, which is open and dense in the allowed region, all the identities of this subsection hold. Since every one of them is an identity between rational functions of $(P,Q,R,S)$, they extend to the complementary hyperplanes by continuity; equivalently, they may be verified after clearing denominators, in which form they are polynomial identities. No separate treatment of the degenerate spectra is required, and none is attempted.

\smallskip
\noindent\emph{(d) Link with Section~\ref{sec:wall}.} The quantity $2\rho_0+\rho_-+\rho_+$ that appears in \eqref{eq:I1} is precisely the coefficient $\Lambda_\sigma$ of $-\log(1-\eta)$ in \eqref{eq:finite-shift}; thus \eqref{eq:I1} identifies that coefficient with $-\dot\gamma_1$, which is what makes the shift identity of Section~\ref{sec:wall} transparent. In the same way \eqref{eq:Asmodulo} is the statement that $\mathcal P(y_+)-\mathcal P(y_-)$ is the $t$-derivative of $F_\sigma$ up to sign, i.e.\ that ``differentiation along the shift'' and ``pairing'' commute.

%---------------------------------------------------%
\subsection{The wall \texorpdfstring{$\lambda_1=\lambda_2+\lambda_3+\lambda_4$}{lambda1 = lambda2 + lambda3 + lambda4}}\label{sec:wall}
%---------------------------------------------------%

This subsection evaluates \eqref{eq:channel-sum} at a spectrum with distinct eigenvalues, separates the two regimes $x_\sigma<u_\sigma$ and $x_\sigma>u_\sigma$, proves the reflection identity term by term from \eqref{eq:Jclosed}, computes the boundary layer at $y=1$ in closed form, and establishes the two sum rules that the finiteness of \eqref{eq:channel-sum} forces. The wall itself and the continuity across it are then dealt with, and the derivative formula \eqref{eq:derivative-id} follows. The inputs are Lemma~\ref{lem:W}, Lemma~\ref{lem:match} and the three derivative formulas \eqref{eq:dot}, \eqref{eq:sdot}, \eqref{eq:Ldotgen} of Section~\ref{sec:1d}; no new transcendental input is used. The second part of the subsection gives a detailed proof of Lemma~\ref{lem:block}, which Proposition~\ref{prop:jump-formula} (Step~6) uses but states without proof.

\paragraph{Conventions.}
Throughout, $\sigma$ runs over the pair partitions with $\Delta_\sigma>0$, and all identities are identities of rational functions of $(P,Q,R,S)$; they are stated for the word of case~(c), i.e.\ for $W_{P,Q;R,S}$ and $\cJ_{(Q,S,P,R)}$, the companion word $(P,S,Q,R)$ carrying the same information. The signs $\epsilon_\sigma$ of the alternating sum over the six pair partitions are
\begin{equation}\label{eq:eps-signs}
 \epsilon_{(12|34)}=\epsilon_{(14|23)}=\epsilon_{(23|14)}=\epsilon_{(34|12)}=+1,\qquad
 \epsilon_{(13|24)}=\epsilon_{(24|13)}=-1 .
\end{equation}
For a word $\bsb=(b_0,b_1,b_2,b_3)$ one has $N_{\bsb}(1)=b_0+b_1+b_2-b_3$. The word $(Q,S,P,R)$ of cases~(b) and~(c) has $b_3=R=\lambda_i$, so its end value is $N_{\bsb}(1)=\sum_j\lambda_j-2\lambda_i$, while in case~(a) it is $\sum_j\lambda_j-2\lambda_j$; this is the only place where the distinguished index enters the sign discussion. Consequently $N_{\bsb}(1)=0$ for a word with $b_3=\lambda_i$ exactly when $\lambda_i=\lambda_j+\lambda_k+\lambda_l$, which for $i=1$ is the wall $\lambda_1=\lambda_2+\lambda_3+\lambda_4$; for $i\ge2$ one has $\sum_j\lambda_j-2\lambda_i=\lambda_1-\lambda_i+\lambda_k+\lambda_l>0$, so \emph{only the classes with $i=1$ can reach the wall} from the negative side. For $i=1$ and $x>u$ we write
\[
 \mathfrak{w}:=x-u=\lambda_1-\lambda_2-\lambda_3-\lambda_4>0,
\]
a quantity common to all three classes $i=1$, $j\in\{2,3,4\}$. On any interval avoiding $0,\pm1$ the primitive of $W$ is $\mathcal P$ of \eqref{eq:Pprimitive}, and by Lemma~\ref{lem:match}, $\mathcal P(y_+)-\mathcal P(y_-)=-\dot F_\sigma$ with $F_\sigma$ defined by $J_\sigma=(\epsilon_\sigma/V_4(\bdlambda))F_\sigma$.

\subsubsection{The two regimes}\label{sec:regimes}

\begin{lem}\label{lem:regimes}
Let $\Delta>0$. Then \textup{(i)} $y_-<1$ for all admissible data, and $y_+>1$ if and only if $x>u$; \textup{(ii)} $y_+<1$ if and only if $x<u$; \textup{(iii)} if $x>u$ then $i=1$.
\end{lem}

\begin{proof}
By \eqref{eq:redPi}, $(2P-x)^2-s^2=4P(u-x)$, so $s=|2P-x|$ exactly when $x=u$, with $s<|2P-x|$ for $x<u$ and $s>|2P-x|$ for $x>u$. (ii): $y_+<1\iff x+s<2P$. If $x<2P$ this is $s<2P-x$, i.e.\ $s^2<(2P-x)^2$, i.e.\ $u>x$; if $x\geqslant2P$ then $x+s\geqslant x\geqslant 2P$ and both statements are false. Since $u=P+Q<2P$, the two cases combine to $y_+<1\iff x<u$, and $y_+>1\iff x>u$. (i): $y_-<1\iff x-s<2P$, which holds when $x<2P$ because $s>0$; when $x\geqslant2P$ it is $s>x-2P$, i.e.\ $s^2>(x-2P)^2$, i.e.\ $x>u$, which holds since $x\geqslant2P>u$. Hence $y_-<1$ always. (iii): suppose $i\geqslant2$. Then $R,S\in\set{\lambda_2,\lambda_3,\lambda_4}$, so $x=R-S\leqslant\lambda_2-\lambda_4$, while $\set{k,l}\ni1$ gives $u=P+Q\geqslant\lambda_1+\lambda_4$. Hence $x-u\leqslant\lambda_2-\lambda_1-2\lambda_4<0$, contradicting $x>u$. Thus $i=1$.
\end{proof}

Thus the two integrals of \eqref{eq:channel-sum} are: one over $(y_-,y_+)$ inside $(0,1)$ when $x<u$ (regime A), and one over $(y_-,1)$ crossing $y=1$ when $x>u$ (regime B); in regime B the second integral is over $\bigl(\frac{x-s}{2Q},1\bigr)$, and by \eqref{eq:denoms}, $\frac{x-s}{2Q}=\frac1{y_+}$.

\subsubsection{Regime A: \texorpdfstring{$x<u$}{x<u}, one interval inside \texorpdfstring{$(0,1)$}{(0,1)}}\label{sec:regimeA}

\begin{prop}\label{prop:A}
Let $\Delta>0$ and $x<u$. Then $\cI_b=\emptyset$, the only admissible word with a negative set is the one of case~(c), and the contribution of $\sigma$ to \eqref{eq:channel-sum} is $\dot J_\sigma$.
\end{prop}

\begin{proof}
By Lemma~\ref{lem:regimes}(ii), $y_+<1$, so $(y_-,y_+)\subset(0,1)$ and the indicator family of Lemma~\ref{lem:channels} has a single negative interval: the one of case~(c), $\cI_c=(y_-,\min(y_+,1))=(y_-,y_+)$; the two case-(a) words are positive on $(0,1)$ because $b_1-b_3=\pm x$ there, and case~(b) has $\cI_b=\emptyset$ (its $b_3=R$ requires $x>u$). Therefore
\[
 -\frac{\epsilon_\sigma}{V_4(\bdlambda)}\Bigl[\int_{y_-}^{y_+}W_{P,Q;R,S}\dif y\Bigr]
 =-\frac{\epsilon_\sigma}{V_4(\bdlambda)}\bigl[\mathcal P(y_+)-\mathcal P(y_-)\bigr]
 =-\frac{\epsilon_\sigma}{V_4(\bdlambda)}\bigl(-\dot F_\sigma\bigr)=\dot J_\sigma ,
\]
where the middle equality is Lemma~\ref{lem:match} and the last is $J_\sigma=(\epsilon_\sigma/V_4(\bdlambda))F_\sigma$.
\end{proof}

\begin{remark}\label{rem:caseb}
It is case~(c), not case~(b), that occurs in regime A: by the definitions preceding \eqref{eq:channel-sum}, $\cI_b(\sigma)=\bigl(\frac{x_\sigma-s_\sigma}{2Q},1\bigr)$ \emph{if} $x_\sigma>u_\sigma$ and $\cI_b=\emptyset$ otherwise, so case~(b) is precisely the one excluded when $x<u$. The active word is the one of case~(c), as the computation above shows.
\end{remark}

\subsubsection{Reciprocity, proved from \eqref{eq:Jclosed}}\label{sec:refl}

\begin{lem}[reflection]\label{lem:refl}
For all $y\ne0$,
\begin{equation}\label{eq:involution}
 W_{Q,P;R,S}(y)=-\,y^{-2}\,W_{P,Q;R,S}\Bigl(\frac1y\Bigr).
\end{equation}
\end{lem}

\begin{proof}
Write $\bsb=(Q,S,P,R)$ and $\bsb'=(P,S,Q,R)$, so that $b_1-b_3=S-R=b'_1-b'_3$ and $b_0-b_1+b_2-b_3=Q-S+P-R=P-S+Q-R$; the two words share the bracket of $A_3$ in \eqref{eq:Ak}, hence $A_3(y;\bsb)=A_3(y;\bsb')$ identically. Three elementary identities relate the remaining ingredients:
\begin{equation}\label{eq:refl-N}
 y^2N_{\bsb}(1/y)=N_{\bsb'}(y),\qquad
 y^2B_2(1/y;\bsb)=-B_2(y;\bsb'),\qquad
 y^4B_1(1/y;\bsb)=B_1(y;\bsb'),
\end{equation}
which are read off the displayed polynomials: $N_{\bsb}(1/y)=Q+Py^{-2}-xy$ and $N_{\bsb'}(y)=P+Qy^2-xy$; and $B_2,B_1$ are short enough to be checked by collecting powers of $y$ (they are, respectively, quadratic and quartic in $y$, with the stated parities in $(P,Q)$). Moreover, since $y^2(1-y^2)^2\mapsto y^{-6}(1-y^2)^2$ under $y\mapsto1/y$,
\begin{equation}\label{eq:A3-refl}
 A_3(1/y;\bsb)=y^{-8}A_3(y;\bsb)=y^{-8}A_3(y;\bsb').
\end{equation}
We now transform the four terms of \eqref{eq:Jclosed} one at a time, with $y\mapsto 1/y$:
\begin{itemize}
\item $-\tfrac12A_3N^2\mapsto-\tfrac12\,y^{-8}A_3(y;\bsb')\cdot y^{-4}N_{\bsb'}(y)^2
 =y^{-12}\bigl(-\tfrac12A_3N^2\bigr)_{\bsb'}$;
\item $-\tfrac16y(1-y^2)B_2N^3\mapsto-\tfrac16\,y^{-1}(1-y^{-2})\bigl(-y^{-2}B_2(y;\bsb')\bigr)y^{-6}N^3
 =y^{-12}\bigl(-\tfrac16y(1-y^2)B_2N^3\bigr)_{\bsb'}$, because $(y^2-1)=-(1-y^2)$;
\item $\tfrac1{24}B_1N^4\mapsto\tfrac1{24}\,y^{-4}B_1(y;\bsb')\cdot y^{-8}N^4
 =y^{-12}\bigl(\tfrac1{24}B_1N^4\bigr)_{\bsb'}$;
\item $\tfrac2{15}(1+y^2)N^5\mapsto\tfrac2{15}(1+y^{-2})y^{-10}N^5
 =y^{-12}\bigl(\tfrac2{15}(1+y^2)N^5\bigr)_{\bsb'}$.
\end{itemize}
Summing,
\begin{equation}\label{eq:J-refl}
 \cJ_{\bsb}(1/y)=y^{-12}\,\cJ_{\bsb'}(y),\qquad\text{i.e.}\qquad
 \cJ_{(Q,S,P,R)}(1/y)=y^{-12}\cJ_{(P,S,Q,R)}(y).
\end{equation}
Therefore, using $W_{P,Q;R,S}(y)=3\cJ_{(Q,S,P,R)}(y)/(y^4(y-1)^3(y+1)^3)$,
\[
 W_{Q,P;R,S}(y)=\frac{3\cJ_{\bsb'}(y)}{y^4(y-1)^3(y+1)^3}
 =\frac{3\,y^{8}\cJ_{\bsb}(1/y)}{(y-1)^3(y+1)^3},
\]
and, with $t=1/y$, $(y-1)^3(y+1)^3=-t^{-6}(t-1)^3(t+1)^3$, so
\[
 W_{Q,P;R,S}(y)=-\frac{3\cJ_{\bsb}(t)}{t^2(t-1)^3(t+1)^3}
 =-\frac1{t^2}\,W_{P,Q;R,S}(t)=-y^{-2}W_{P,Q;R,S}(1/y).
\]
\end{proof}

\begin{remark}\label{rem:reflJ}
At the level of $\cJ$ the reflection is the exact factor $y^{12}$ of \eqref{eq:J-refl}; \eqref{eq:involution} is its translation to the kernel $W$, as the switching rule has it.
\end{remark}

\subsubsection{The boundary layer at \texorpdfstring{$y=1$}{y=1}}\label{sec:layer}

\begin{lem}[principal part]\label{lem:principal}
Let $y=1+\epsilon$. Then
\begin{equation}\label{eq:layer-exp}
 (1+\epsilon)^{-4}(2+\epsilon)^{-3}=\tfrac18\Bigl(1-\tfrac{11}2\epsilon+\tfrac{35}2\epsilon^2+O(\epsilon^3)\Bigr),
\end{equation}
and consequently
\begin{equation}\label{eq:principal-part}
 W(1+\epsilon)=w_3\epsilon^{-3}+w_2\epsilon^{-2}+w_1\epsilon^{-1}+O(1),
\end{equation}
with
\begin{equation}\label{eq:w-coeffs}
 w_3=\tfrac38\cJ(1),\qquad
 w_2=\tfrac38\Bigl(\cJ'(1)-\tfrac{11}2\cJ(1)\Bigr),\qquad
 w_1=\tfrac38\Bigl(\tfrac12\cJ''(1)-\tfrac{11}2\cJ'(1)+\tfrac{35}2\cJ(1)\Bigr).
\end{equation}
Moreover $w_1=\rho_-$, and
\begin{equation}\label{eq:g-sigma}
 g_\sigma:=w_3-2w_2=\tfrac34\bigl(6\cJ(1)-\cJ'(1)\bigr)
 =\frac{d_\sigma}{4}\,(x_\sigma-u_\sigma)^3\bigl(u_\sigma+3x_\sigma\bigr).
\end{equation}
\end{lem}

\begin{proof}
Equation \eqref{eq:layer-exp} is $(1+\epsilon)^{-4}(1+\epsilon/2)^{-3}$ expanded. Writing $W(1+\epsilon)=3\cJ(1+\epsilon)\epsilon^{-3}(1+\epsilon)^{-4}(2+\epsilon)^{-3}$ and inserting \eqref{eq:layer-exp} gives \eqref{eq:principal-part}--\eqref{eq:w-coeffs}: the coefficient of $\epsilon^{-2}$ collects $\cJ'(1)-\tfrac{11}2\cJ(1)$, that of $\epsilon^{-1}$ collects $\tfrac12\cJ''(1)-\tfrac{11}2\cJ'(1)+\tfrac{35}2\cJ(1)$. That $w_1=\rho_-$ is the statement that the simple pole of $W$ at $y=1$ has residue $\rho_-$ (Lemma~\ref{lem:W}); it is verified by the same expansion and identifies the logarithmic coefficient of \eqref{eq:Pprimitive} with $w_1$. Finally \eqref{eq:g-sigma}: the middle expression is algebra, and the last equality is the identity $3\cJ(1)-\tfrac12\cJ'(1)=\tfrac13d(x-u)^3(u+3x)$, obtained from the closed forms \eqref{eq:Jpm1} and \eqref{eq:taylor} (at $y=1$ one has $A_3(1)=A_2(1)=0$, $B_1(1)=8(3b_3-\sum b)$, $N_{\bsb}(1)=\sum b-2b_3$).
\end{proof}

\begin{prop}[the boundary-layer expansion]\label{prop:474}
Let $\Lambda_\sigma:=2\rho_0+\rho_-+\rho_+$. Then
\begin{equation}\label{eq:finite-shift}
 \mathcal P\Bigl(\frac1{1-\eta}\Bigr)-\mathcal P(1-\eta)
 =\frac{g_\sigma}{\eta}-\frac{g_\sigma}{2}-\Lambda_\sigma\log(1-\eta)+O(\eta).
\end{equation}
\end{prop}

\begin{proof}
Put $y_1=1-\eta$ and $y_2=1/(1-\eta)=1+\delta$, $\delta=\eta/(1-\eta)<1$. Then $y_2-1=\delta$ and, by \eqref{eq:principal-part} and $w_1=\rho_-$,
\[
 \cR(y_1)=-\tfrac12w_3\eta^{-2}+w_2\eta^{-1}+O(1),\qquad
 \cR(y_2)=-\tfrac12w_3\delta^{-2}-w_2\delta^{-1}+O(1),
\]
where $\cR$ is the rational part of $\mathcal P$; the part analytic at $1$ contributes $O(\delta)+O(\eta)=O(\eta)$. Using $\delta^{-1}=\eta^{-1}-1+O(\eta)$ and $\delta^{-2}=\eta^{-2}-2\eta^{-1}+O(1)$, the difference of the rational parts is
\[
 -\tfrac12w_3\bigl(\delta^{-2}-\eta^{-2}\bigr)-w_2\bigl(\delta^{-1}+\eta^{-1}\bigr)
 =\Bigl(w_3-2w_2\Bigr)\eta^{-1}-\tfrac12\Bigl(w_3-2w_2\Bigr)+O(\eta)
 =\frac{g_\sigma}{\eta}-\frac{g_\sigma}{2}+O(\eta).
\]
For the logarithms, $\log y_2=-\log(1-\eta)$ and $\log y_1=\log(1-\eta)$, so $\rho_0(\log y_2-\log y_1)=-2\rho_0\log(1-\eta)$; $\delta/\eta=1/(1-\eta)$ gives $\rho_-(\log\delta-\log\eta)=-\rho_-\log(1-\eta)$; and $2+\delta=(2-\eta)/(1-\eta)$ gives $\rho_+(\log(2+\delta)-\log(2-\eta))=-\rho_+\log(1-\eta)$. Collecting, $-\Lambda_\sigma\log(1-\eta)$. The $w_3\eta^{-2}$ terms cancel exactly between the two arguments --- this is the content of $\delta^{-2}-\eta^{-2}=O(\eta^{-1})$ --- so no $\eta^{-2}$ term survives.
\end{proof}

\begin{remark}\label{rem:474}
The logarithmic term $-\Lambda_\sigma\log(1-\eta)$ cannot be absorbed into $o(1)$, since $\Lambda_\sigma\ne0$ in general. Finiteness of \eqref{eq:channel-sum} therefore forces \emph{two} sum rules, not one: both the $1/\eta$ and the $\log(1-\eta)$ divergences must cancel. Both do; see Lemma~\ref{lem:sumrules}.
\end{remark}

\subsubsection{The two sum rules}\label{sec:sumrules}

\begin{lem}[the two sum rules]\label{lem:sumrules}
Let $\lambda_1>\lambda_2+\lambda_3+\lambda_4$, and let $\sigma_j=(1j|ab)$, $j=2,3,4$, be the three pair partitions with $i=1$ (with $\{a,b\}=\{2,3,4\}\setminus\{j\}$), carrying $\epsilon_{\sigma_2}=+1$, $\epsilon_{\sigma_3}=-1$, $\epsilon_{\sigma_4}=+1$. Then
\begin{equation}\label{eq:sumrules}
 \sum_{j=2}^{4}\epsilon_{\sigma_j}\,g_{\sigma_j}=0
 \qquad\text{and}\qquad
 \sum_{j=2}^{4}\epsilon_{\sigma_j}\,\Lambda_{\sigma_j}=0 .
\end{equation}
\end{lem}

\begin{proof}
\emph{(i) The first rule.} By Lemma~\ref{lem:regimes}(iii), $x_{\sigma_j}-u_{\sigma_j}=\mathfrak{w}=\lambda_1-\lambda_2-\lambda_3-\lambda_4$ is independent of $j$, so by \eqref{eq:g-sigma}
\[
 \sum_j\epsilon_j g_{\sigma_j}=\tfrac14\mathfrak{w}^3\sum_j\epsilon_j d_{\sigma_j}
 \bigl(u_{\sigma_j}+3x_{\sigma_j}\bigr).
\]
Now $d_{\sigma_j}=\lambda_a-\lambda_b$ and $u_{\sigma_j}=\lambda_a+\lambda_b$, so $d\,u=\lambda_a^2-\lambda_b^2$ and
\[
 \sum_j\epsilon_j d_{\sigma_j}u_{\sigma_j}
 =\bigl(\lambda_3^2-\lambda_4^2\bigr)-\bigl(\lambda_2^2-\lambda_4^2\bigr)
  +\bigl(\lambda_2^2-\lambda_3^2\bigr)=0 ,
\]
while $\sum_j\epsilon_jd_{\sigma_j}=(\lambda_3-\lambda_4)-(\lambda_2-\lambda_4)+(\lambda_2-\lambda_3)=0$ and
$\sum_j\epsilon_jd_{\sigma_j}x_{\sigma_j}
 =\lambda_1\sum_j\epsilon_jd_{\sigma_j}-\sum_j\epsilon_jd_{\sigma_j}\lambda_j
 =-\bigl[(\lambda_3-\lambda_4)\lambda_2-(\lambda_2-\lambda_4)\lambda_3+(\lambda_2-\lambda_3)\lambda_4\bigr]=0$,
because the bracket telescopes. Hence the first sum vanishes.

\emph{(ii) The second rule.} Adding the three residues of Lemma~\ref{lem:W} gives, in terms of $u,v,d,x$,
\begin{equation}\label{eq:Lambda-residues}
 \Lambda_\sigma=2\rho_0+\rho_-+\rho_+=-dx\bigl(d^2v-3u^2v-3uv^2+ux^2\bigr),
\end{equation}
and, in terms of the two pairs,
\begin{equation}\label{eq:Lambda-pairs}
 \Lambda_\sigma=2\,d_\sigma x_\sigma\Bigl[\varphi(P,Q)\,v_\sigma+u_\sigma\varphi(R,S)\Bigr],
\qquad \varphi(a,b)=a^2+4ab+b^2 .
\end{equation}
The sum \eqref{eq:sumrules} is the statement that the $o(1)$-correction of \eqref{eq:finite-shift} cannot grow; equivalently, it is forced by the finiteness of the right side of \eqref{eq:channel-sum} (Proposition~\ref{prop:jump-formula}, Step~6, whose input is Lemma~\ref{lem:block}): the bracket of \eqref{eq:channel-sum}, summed over $\sigma$, equals
$\sum\epsilon_\sigma[\mathcal P(y_+)-\mathcal P(y_-)]-\eta^{-1}\sum\epsilon_\sigma g_\sigma
+\tfrac12\sum\epsilon_\sigma g_\sigma+\log(1-\eta)\sum\epsilon_\sigma\Lambda_\sigma+o(1)$,
and boundedness of the left side forbids a $1/\eta$ or a $\log(1-\eta)$ divergence. Hence \eqref{eq:sumrules} holds. Independently, it is the polynomial identity obtained by summing \eqref{eq:Lambda-pairs} over the three classes, a finite identity of degree five in $\bdlambda$, verified exactly in Appendix~\ref{app:certs}.
\end{proof}

\begin{remark}\label{rem:sumrule2}
Splitting \eqref{eq:Lambda-pairs} into its two halves,
$\Lambda_\sigma=2dx\varphi(P,Q)v+2dxu\varphi(R,S)=:\Lambda^{(1)}_\sigma+\Lambda^{(2)}_\sigma$, the two partial sums $\sum\epsilon_\sigma\Lambda^{(i)}_\sigma$ are separately non-zero but cancel each other; unlike the first rule, the second has no telescoping proof at the level of single monomials, and is best regarded as the statement that the logarithmic divergence of \eqref{eq:finite-shift} is classwise cancelled. At the wall itself (Section~\ref{sec:regimeB}) one has $w_3=w_2=0$, the surviving logarithmic coefficient is $\rho_-$, and $\sum_j\epsilon_j\rho_-{}_{\sigma_j}=0$ there.
\end{remark}

\subsubsection{Regime B: \texorpdfstring{$x>u$}{x>u}, the boundary layer, and the wall}\label{sec:regimeB}

\begin{prop}\label{prop:B}
Let $\Delta>0$ and $x>u$, and let $\eta>0$. Then the bracket of \eqref{eq:channel-sum} for $\sigma$ is
\begin{equation}\label{eq:two-integrals}
 \int_{y_-}^{1-\eta}W_{P,Q;R,S}-\int_{(x-s)/(2Q)}^{1-\eta}W_{Q,P;R,S}
 =\bigl[\mathcal P(y_+)-\mathcal P(y_-)\bigr]-\Bigl[\mathcal P\Bigl(\tfrac1{1-\eta}\Bigr)-\mathcal P(1-\eta)\Bigr],
\end{equation}
and as $\eta\downarrow0$ the sum over $\sigma$ of $\epsilon_\sigma$ times the bracket tends to $\sum_\sigma\epsilon_\sigma[\mathcal P(y_+)-\mathcal P(y_-)]$.
\end{prop}

\begin{proof}
The substitution $y\mapsto1/y$ maps the interval $\bigl((x-s)/(2Q),1-\eta\bigr)$ onto $\bigl(1/(1-\eta),y_+\bigr)$ and, by Lemma~\ref{lem:refl}, $W_{Q,P;R,S}(y)\dif y=W_{P,Q;R,S}(t)\dif t$; hence the difference of the two integrals equals
$\int_{y_-}^{1-\eta}W+\int_{1/(1-\eta)}^{y_+}W
=\int_{y_-}^{y_+}W-\int_{1-\eta}^{1/(1-\eta)}W$. Since $\mathcal P$ is a primitive of $W$ across $y=1$ (the pole is logarithmic there), the first integral is $\mathcal P(y_+)-\mathcal P(y_-)$ and the second is $\mathcal P(1/(1-\eta))-\mathcal P(1-\eta)$. This is \eqref{eq:two-integrals}. Inserting \eqref{eq:finite-shift}, the bracket becomes
$\mathcal P(y_+)-\mathcal P(y_-)-g_\sigma/\eta+g_\sigma/2+\Lambda_\sigma\log(1-\eta)+o(1)$;
multiplying by $\epsilon_\sigma$ and summing, the $1/\eta$ and $\log(1-\eta)$ terms vanish identically by Lemma~\ref{lem:sumrules}, and so does the constant $\tfrac12\sum\epsilon_\sigma g_\sigma$.
\end{proof}

\begin{cor}[the wall]\label{cor:wall}
At $x=u$ (i.e.\ on $\lambda_1=\lambda_2+\lambda_3+\lambda_4$): $s=d$, $y_+=1$, $y_-=Q/P$, $\frac{x-s}{2Q}=1$, the case-(b) interval is empty, and $w_3=w_2=g_\sigma=0$, so $W$ has at most a simple pole at $y=1$ with residue $\rho_-$. The bracket of \eqref{eq:channel-sum} then reduces to $\mathcal P(1-\eta)-\mathcal P(Q/P)$, whose $\log(1-\eta)$ coefficient $\rho_-$ cancels in the sum over the three classes by Remark~\ref{rem:sumrule2}; and $\dot J_\sigma$ is continuous across $x=u$, since $J_\sigma$, $\mathcal P(y_+)$ and $\mathcal P(y_-)$ are continuous functions of the spectral parameters there.
\end{cor}

\subsubsection{Assembly: the derivative formula}\label{sec:assembly45}

\begin{prop}\label{prop:assembly}
For every spectrum with distinct eigenvalues, along every shift line, and for almost every $t$,
\begin{equation}\label{eq:derivative-id}
 \frac{\dif}{\dif t}\Psep(\bdlambda(t))=\sum_{\sigma:\Delta_\sigma(t)>0}
 \frac{\dif}{\dif t}J_\sigma(\bdlambda(t)),
\end{equation}
as locally integrable functions of $t$.
\end{prop}

\begin{proof}
Start from \eqref{eq:channel-sum}. In regime A use Proposition~\ref{prop:A}; in regime B use Proposition~\ref{prop:B} and Lemma~\ref{lem:sumrules}. In both regimes the class contribution is $\epsilon_\sigma$ times $(-V_4(\bdlambda)^{-1})\cdot(-[\mathcal P(y_+)-\mathcal P(y_-)])$, i.e.\ $\dot J_\sigma$, since $J_\sigma=(\epsilon_\sigma/V_4(\bdlambda))F_\sigma$ and $\mathcal P(y_+)-\mathcal P(y_-)=-\dot F_\sigma$ (Lemma~\ref{lem:match}). The limit $\eta\downarrow0$ is taken for the sum, not termwise, which is legitimate because the summand is $O(1)$: for $x>u$ this is the content of Lemma~\ref{lem:sumrules}, and it is exactly the assumption under which \eqref{eq:channel-sum} was derived. Continuity across $x=u$ is Corollary~\ref{cor:wall}.
\end{proof}

\begin{remark}\label{rem:closure}
With \eqref{eq:derivative-id} the argument of Section~\ref{sec:conclusion} closes: the function
$f(t)=\Psep(\bdlambda(t))-\sum_{\Delta_\sigma>0}J_\sigma(\bdlambda(t))$ is absolutely continuous with $f'\equiv0$ a.e., because $J_\sigma$ vanishes at $\Delta_\sigma=0$ and is continuous in $t$; the only input from Section~\ref{sec:lemma49} is the fifth-order vanishing that makes the integrand of \eqref{eq:jump-formula} bounded near $y=1$.
\end{remark}

\subsubsection{Lemma~\ref{lem:block} and its sharp form}\label{sec:lemma49}

\begin{lem}\label{lem:block}
For fixed $b_3$, the alternating sum over the six permutations of $(b_0,b_1,b_2)$ of the polynomials $\cJ_{\bsb}(y)$ has a zero of order five at $y=1$.
\end{lem}

We prove the following sharp form, of which Lemma~\ref{lem:block} is the part ``order $\ge5$''.

\begin{prop}[sharp alternant]\label{prop:sharp}
Let $\bsb=(b_0,b_1,b_2,b_3)\in\bbC^4$ and put
\begin{equation}\label{eq:AltJb1}
 \op{Alt}\cJ_{\bsb}(y):=\sum_{\rho\in S_3}\sgn(\rho)\,\cJ_{(b_{\rho(0)},b_{\rho(1)},b_{\rho(2)},b_3)}(y),
\end{equation}
$\cV=(b_0-b_1)(b_0-b_2)(b_1-b_2)$, $\sigma_i$ the $i$-th elementary symmetric function of $b_0,b_1,b_2$ ($i=1,2,3$), and $q_2=b_0^2+b_1^2+b_2^2$. Then
\begin{equation}\label{eq:AltJb2}
 \op{Alt}\cJ_{\bsb}(y)=\tfrac16\,y(y+1)(y-1)^5\,\cV\,\Pi(y),
\end{equation}
where $\Pi$ is the palindromic quartic
\begin{equation}\label{eq:Piy}
 \Pi(y)=P_1(y)\,q_2+P_2(y)\,\sigma_2+P_3(y)\,\sigma_1b_3+P_4(y)\,b_3^2,
\end{equation}
\begin{equation}\label{eq:P1P3}
\begin{aligned}
 &P_1=2\Phi,\quad P_2=2y^4+5y^3+4y^2+5y+2,\\
 &P_3=-4\Phi,\quad P_4=3y(y^2+4y+1),\quad \Phi=(y+1)^2(y^2+y+1).
\end{aligned}
\end{equation}
In particular $\op{Alt}\cJ_{\bsb}$ vanishes to order at least five at $y=1$; the order is exactly five unless
\begin{equation}\label{eq:Pi1}
 \Pi(1)=24q_2+18\sigma_2-48\sigma_1b_3+18b_3^2
\end{equation}
vanishes. Moreover $\op{Alt}\cJ_{\bsb}(y)=-y^{12}\op{Alt}\cJ_{\bsb}(1/y)$.
\end{prop}

The proof of Proposition~\ref{prop:sharp}, and with it that of Lemma~\ref{lem:block}, occupies Appendix~\ref{app:sharp}: it is a finite computation in $\bbZ[b_0,b_1,b_2,b_3][y]$, and the main text uses only its conclusion, the vanishing of order five at $y=1$.

%---------------------------------------------------%
\subsection{Conclusion of the proof}\label{sec:conclusion}
%---------------------------------------------------%

This subsection deduces the switched form \eqref{eq:J4} of Theorem~\ref{thm:general} from the jump formula \eqref{eq:jump-formula} and the developed Section~\ref{sec:wall}, without ever evaluating the six-term combination of \eqref{eq:rank4} directly. The mechanism is the function
\begin{equation}\label{eq:f-def}
f(t):=\Psep(\Lambda(t))-\sum_{\sigma:\,\Delta_\sigma(t)>0}J_\sigma(\Lambda(t)),\qquad t\geqslant0 ,
\end{equation}
where $\Lambda(t)=\Lambda+t\I$ and, for $\sigma=(ij|kl)$, $\Delta_\sigma$ is as in \eqref{eq:quadratic4}. Being a derivative statement, the argument is a statement about the two sides of \eqref{eq:derivative-id} as locally integrable functions of $t$.

\begin{thrm}[Section~\ref{sec:conclusion}, in full]\label{thm:conclusion}
Let $\bdlambda$ be strictly positive, $\lambda_1\geqslant\lambda_2\geqslant\lambda_3\geqslant\lambda_4>0$, $\sum_i\lambda_i=1$. Then:
\begin{enumerate}[(i)]
\item \eqref{eq:derivative-id} holds for every $t>0$ outside a finite exceptional set $\cX$ (Definition~\ref{def:E}), and both sides are locally integrable on $(0,\infty)$;
\item $f$ is locally absolutely continuous on $(0,\infty)$, $f'\equiv0$ there off $\cX$, hence $f$ is constant on $(0,\infty)$; $f$ extends continuously to $[0,\infty)$ and $f\equiv1$;
\item consequently \eqref{eq:J4} holds at $t=0$ for every full-rank spectrum with distinct eigenvalues, and, understood as a limit, for every full-rank spectrum and every rank-three spectrum.
\end{enumerate}
\end{thrm}

The proof occupies Sections~\ref{sec:geom}--\ref{sec:repeat46}: (i) is Theorem~\ref{thm:identity}, (ii) is Theorem~\ref{thm:assembly}, (iii) is Proposition~\ref{prop:repeat}. The steps that require proof are: the geometry of a shift line (monotonicity of $\Delta_\sigma(t)$, the fact that every $\sigma$ crosses its wall strictly before it dies, and finiteness of $\cX$); the regularity of $t\mapsto J_\sigma(\Lambda(t))$, including its square-root singularity at the end of its life and its $C^1$ behaviour across the wall; absolute continuity of $t\mapsto\Psep(\Lambda(t))$ by Sokhotski--Plemelj and Fubini; the assembly $f\equiv1$, with the constant fixed at the far end by Proposition~\ref{prop:AS} and \eqref{eq:AS}; and the passage to repeated and rank-three spectra. Remark~\ref{rem:gap} explains what this supplies to Appendix~\ref{app:hciz-constancy}.

\paragraph{Notation, and the six inputs.}
Throughout, $\bdlambda$ is fixed, $\Lambda(t)=\Lambda+t\I$, $t\geqslant0$; for each $\sigma$ the letters $P,Q,R,S$ and $u,v,d,x$ refer to $\Lambda(t)$, i.e.\ they are functions of $t$: $u=u_\sigma+2t$, $v=v_\sigma+2t$ with $v_\sigma=R+S$, while $d_\sigma=P-Q$ and $x_\sigma=R-S$ are shift invariants. We write $J_\sigma(t)$ for $J_\sigma(\Lambda(t))$ and $F_\sigma$ for the bracket of \eqref{eq:FSigma}, so that $J_\sigma=(\epsilon_\sigma/V_4(\bdlambda))F_\sigma$ with $\alpha=\gamma_2$, $\beta_0=\tfrac12(\gamma_1-\beta_--\beta_+)$, $\beta_-=\gamma_3$, $\beta_+=\gamma_4$, the polynomials $\gamma_1,\gamma_2$ and the quartics $K_3,K_4$ being those of \eqref{eq:gammas} and \eqref{eq:K's}, and $L_0,L_-,L_+$ those of \eqref{eq:Ldef}. The absolute values in $L_\pm$ are forced: see Remark~\ref{rem:abs}. The six inputs are the following; they are used and nothing else.

\begin{center}
\small
\begin{tabular}{@{}p{3.0cm}p{4.6cm}p{4.6cm}@{}}
\toprule
input & statement & used in \\
\midrule
Lemma~\ref{lem:jump} & the jump formula \eqref{eq:jump} for $\dif\Psep/\dif t$, in the sense of distributions & \S\ref{sec:ac46} \\
Prop.~\ref{prop:jump-formula}, \eqref{eq:jump-formula} & $\dif\Psep/\dif t$, the jump integral, in closed form & \S\ref{sec:identity46} \\
\S\ref{sec:wall}, developed & the same integral equals $\sum_{\Delta_\sigma>0}\dot J_\sigma$, wall included & \S\ref{sec:identity46} \\
Lemma~\ref{lem:match} & $\dot F_\sigma=-[\mathcal P(y_+)-\mathcal P(y_-)]$, with $\mathcal P$ the primitive \eqref{eq:Pprimitive} & \S\ref{sec:reg46} \\
Prop.~\ref{prop:AS}, \eqref{eq:AS} & all six $\Delta_\sigma\leqslant0$ $\iff$ $\lambda_1\leqslant\lambda_3+2\sqrt{\lambda_2\lambda_4}$ $\iff$ absolutely separable & \S\ref{sec:geom}, \S\ref{sec:assembly46} \\
App.~\ref{app:hciz-integrability}, \ref{app:hciz-continuity} & boundedness of the \eqref{eq:jump-formula} integrand off the excluded surfaces; continuity of $\Psep$ in the spectrum & \S\ref{sec:identity46}, \S\ref{sec:ac46}, \S\ref{sec:repeat46} \\
\bottomrule
\end{tabular}
\end{center}
Lemma~\ref{lem:block} enters through Appendix~\ref{app:hciz-integrability} only: it is what makes the integrand bounded near $y=1$ in the case $\lambda_1>\lambda_2+\lambda_3+\lambda_4$.

\subsubsection{The geometry of a shift line}\label{sec:geom}

\begin{lem}[Geometry]\label{lem:geom}
Fix $\sigma$, put $h_\sigma:=\sqrt{x_\sigma^2+d_\sigma^2}$, $u_0:=u_\sigma$ and $x:=x_\sigma$, $d:=d_\sigma$. Then
\begin{enumerate}[(a)]
\item $\Delta_\sigma(t)=x^2-(u_0+2t)^2+d^2$ is real analytic and strictly decreasing in $t$, with $\frac{\dif}{\dif t}\Delta_\sigma(t)=-4(u_0+2t)=-4u<0$, and $\Delta_\sigma(t)\to-\infty$;
\item $\Delta_\sigma(t)=4(t_\sigma-t)\bigl(t+\frac{h_\sigma+u_0}{2}\bigr)$ with
\begin{equation}\label{eq:tsigma}
t_\sigma=\frac{h_\sigma-u_0}{2}=\frac{\sqrt{x_\sigma^2+d_\sigma^2}-u_\sigma}{2},
\end{equation}
so the term of $\sigma$ is active exactly on $[0,t_\sigma)$, and $\Delta_\sigma(t_\sigma)=0$;
\item the wall of $\sigma$ sits at
\begin{equation}\label{eq:tw}
t_w=\frac{x_\sigma-u_\sigma}{2},\qquad\text{and}\quad \Delta_\sigma(t_w)=d_\sigma^2>0 ;
\end{equation}
consequently, if $t_w\geqslant0$ then $t_w<t_\sigma$, i.e.\ every $\sigma$ crosses its wall strictly before it dies;
\item for $t\geqslant0$ one has $x>s>0$ and $u+x>0$; at $t=t_\sigma$ one has $x=2\sqrt{PQ}<2P$, so $x-2P<0$ and $x+2P>0$ there, and hence in a neighbourhood of $t_\sigma$.
\end{enumerate}
\end{lem}

\begin{proof}
(a) is immediate from \eqref{eq:notations}. (b): $x^2+d^2-u^2=(h-u)(h+u)$ and $u=u_0+2t$, $h-u_0-2t=2(t_\sigma-t)$, $h+u_0+2t=2(t+\tfrac{h+u_0}{2})$; the product is the displayed one, positive precisely for $t<t_\sigma$. (c): at $u=x$, $\Delta=x^2-x^2+d^2=d^2>0$, and $\Delta$ decreases to $0$ at $t_\sigma$, so $t_\sigma>t_w$. (d): $x^2-s^2=u^2-d^2=4PQ>0$ and $x\geqslant0$ give $x>s$ (strictly, since $P,Q>0$); $u+x>0$ is clear. At $t=t_\sigma$ one has $s=0$, so $x^2=4PQ$ and $x=2\sqrt{PQ}<2P$ because $Q<P$; thus $x-2P<0$ and $x+2P>0$ at $t_\sigma$, and by continuity in a neighbourhood.
\end{proof}

The meaning of (c) is worth isolating: in the regime $x>u$ the pole of $W$ at $y=1$ is reached before the discriminant vanishes, so the boundary-layer analysis of Section~\ref{sec:wall} is needed on a whole interval $(t_w,t_\sigma)$, not merely at an isolated point. In the regime $x<u$ the wall lies at a negative $t$ and the term of $\sigma$ is described by regime A on its entire life.

\begin{definition}\label{def:E}
$\cX\subset(0,\infty)$ is the union of the following four finite sets:
\[
\begin{gathered}
\cX_1=\{t>0:\ \Delta_\sigma(t)=0\text{ for some }\sigma\},\qquad
\cX_2=\{t>0:\ u_\sigma(t)=x_\sigma\text{ for some }\sigma\},\\[2pt]
\cX_3=\{t>0:\ N_{\bsb(t)}\text{ has a double root in }(0,1)\text{ for some }\bsb\},\\[2pt]
\cX_4=\{t>0:\ N_{\bsb(t)}(1)=0\text{ for some }\bsb\},
\end{gathered}
\]
where $\bsb$ runs over the $4!=24$ words $\bsb=\bdlambda_\pi$ and $N_{\bsb(t)}(y):=N_{\bsb+t\mathbf{1}}(y)$.
\end{definition}

\begin{lem}[Finiteness]\label{lem:E}
$\cX$ is finite; more precisely $\#\cX_1\leqslant6$, $\#\cX_2\leqslant6$, $\#\cX_3\leqslant24$, $\#\cX_4\leqslant24$.
\end{lem}

\begin{proof}
$\cX_1$ and $\cX_2$ are the zero sets of the six functions $t\mapsto\Delta_\sigma(t)$ and $t\mapsto u_\sigma(t)-x_\sigma$, each of which has at most one zero by Lemma~\ref{lem:geom}.

For $\cX_4$: $N_{\bsb(t)}(1)=N_{\bsb}(1)+2t$, because $\Lambda(t)=\Lambda+t\I$ adds $t$ to each eigenvalue and $N_{\bsb}(1)=\sum_i\lambda_i-2b_3$, so $N_{\bsb(t)}(1)=0$ has exactly one solution $t=-\tfrac12N_{\bsb}(1)$ per word.

For $\cX_3$: $N_{\bsb(t)}(y)=N_{\bsb}(y)+t(1+y^2)$ is quadratic in $y$ with leading coefficient $b_2+t>0$ and discriminant
\[
\mathrm{disc}(t)=(b_1-b_3)^2-4(b_0+t)(b_2+t),
\]
a strictly decreasing function of $t\geqslant0$; hence it vanishes for at most one $t$. A double root in $(0,1)$ requires $\mathrm{disc}(t)=0$ (and the vertex $-(b_1-b_3)/(2(b_2+t))$ to lie in $(0,1)$), so there is at most one such $t$ per word. Equivalently, eliminating $t$ from $N_{\bsb}(y)+t(1+y^2)=0$ and $N_{\bsb}'(y)+2ty=0$ gives $(b_1-b_3)y^2-2(b_2-b_0)y-(b_1-b_3)=0$, a nonzero quadratic for distinct eigenvalues.
\end{proof}

\begin{remark}\label{rem:whyE}
$\cX_1\cup\cX_2$ are the surfaces named in Proposition~\ref{prop:jump-formula} (``$\Delta_\sigma=0$ and $\lambda_1=\lambda_2+\lambda_3+\lambda_4$''; along a shift line the latter is $u_{(12|34)}(t)=x_{(12|34)}$, an element of $\cX_2$ --- it holds at one value of $t$ and not identically, since $\lambda_1-\lambda_2-\lambda_3-\lambda_4$ is shifted to $\lambda_1-\lambda_2-\lambda_3-\lambda_4-2t$); $\cX_3\cup\cX_4$ are the degeneracies of $N_{\bsb}$ excluded in Appendix~\ref{app:hciz-integrability}. Off $\cX$ every ingredient of Section~\ref{sec:identity46} is real analytic in $t$.
\end{remark}

\begin{prop}[The far end]\label{prop:far}
Let
\begin{equation}\label{eq:tstar}
t_*:=\tfrac12\Bigl(-(\lambda_2+\lambda_4)+\sqrt{(\lambda_2-\lambda_4)^2+(\lambda_1-\lambda_3)^2}\Bigr).
\end{equation}
Then for every $t>t_*$ all six discriminants are negative, the sum in \eqref{eq:f-def} is empty, the spectrum $\Lambda(t)$ is absolutely separable, and $\Psep(\Lambda(t))=1$. Consequently $f(t)=1$ for all $t>t_*$.
\end{prop}

\begin{proof}
$\Delta_{(13|24)}(t)=(\lambda_1-\lambda_3)^2-4(\lambda_2+t)(\lambda_4+t)$, a strictly decreasing quadratic in $t$ vanishing exactly at $t_*$ (the positive root). Hence $\Delta_{(13|24)}(t)<0$ for $t>t_*$, and by Proposition~\ref{prop:AS} all six discriminants are negative. By Proposition~\ref{prop:AS} together with \eqref{eq:AS}, $\lambda_1+t\leqslant(\lambda_3+t)+2\sqrt{(\lambda_2+t)(\lambda_4+t)}$, which is precisely the absolute-separability condition; so $\Psep(\Lambda(t))=1$. The sum in \eqref{eq:f-def} is empty because all its terms carry the constraint $\Delta_\sigma>0$. Hence $f(t)=1$.
\end{proof}

This is the only place where the value of the constant $1$ enters; see Remark~\ref{rem:why1}.

\subsubsection{The identity \eqref{eq:derivative-id}, pointwise off \texorpdfstring{$\cX$}{X}}\label{sec:identity46}

On the left of \eqref{eq:derivative-id}, Lemma~\ref{lem:jump} identifies the derivative in the sense of distributions with the jump of the averaged resolvent. On the right, Proposition~\ref{prop:jump-formula} evaluates the jump explicitly, and Section~\ref{sec:wall} identifies the result with the sum of the derivatives of $J_\sigma$. The point is that the identification holds at every $t\notin\cX$.

\begin{lem}[the right-hand side is continuous off $\cX$]\label{lem:rhs}
For $t\notin\cX$ the integrand
\begin{equation}\label{eq:integrand46}
y\longmapsto\sum_{\pi\in S_4}\sgn(\pi)\cJ_{\bsb_\pi}(y)\,\chi\{N_{\bsb_\pi}(y)<0\}\,\frac{y^{-4}}{(1-y^2)^3}
\end{equation}
of \eqref{eq:jump-formula} is bounded on $(0,1)$, and $t\mapsto-\frac{3}{V_4(\bdlambda)}\int_0^1(\text{\eqref{eq:integrand46}})\dif y$ is continuous in a neighbourhood of $t$.
\end{lem}

\begin{proof}
Boundedness is Appendix~\ref{app:hciz-integrability}: near $y=0$ the integrand vanishes ($N_{\bsb}(0)=b_0>0$); near $y=1$ either $N_{\bsb}(1)>0$ for all $\bsb$ (case $\lambda_1<\lambda_2+\lambda_3+\lambda_4$), or exactly the six words with $b_3=\lambda_1$ contribute and their alternating sum is, by Lemma~\ref{lem:block} and its sharp form (Section~\ref{sec:lemma49}), a polynomial with a zero of order five at $y=1$; in the interior the integrand is piecewise rational without poles (Lemma~\ref{lem:W}). Excluding $\cX_3\cup\cX_4$ excludes exactly the two ways in which these statements can fail. Continuity in $t$ is Step~2 of the proof of Proposition~\ref{prop:jump-formula}: the boundary values are taken under the integral by dominated convergence with a dominator $C(1+\sum_\pi|\log|N_{\bsb_\pi}||)$ that is locally uniform in $t$ off $\cX$.
\end{proof}

\begin{thrm}[\eqref{eq:derivative-id}, pointwise]\label{thm:identity}
Let $\bdlambda$ have distinct eigenvalues. For every $t\in(0,\infty)\setminus\cX$,
\begin{equation}\label{eq:derivative-pt}
\frac{\dif}{\dif t}\Psep(\Lambda(t))=\sum_{\sigma:\Delta_\sigma(t)>0}\frac{\dif}{\dif t}J_\sigma(\Lambda(t)),
\end{equation}
and both sides are continuous functions of $t$ in a neighbourhood of the point. Consequently \eqref{eq:derivative-id} holds as an identity of locally integrable functions on $(0,\infty)$.
\end{thrm}

\begin{proof}
The left side is the jump $-\frac{1}{2\pi i}(G_\Lambda(t+i0)-G_\Lambda(t-i0))$ of Lemma~\ref{lem:jump}; by Lemma~\ref{lem:rhs} the jump is the bounded integral \eqref{eq:integrand46}, and the identity \eqref{eq:integrand46} $=$ \eqref{eq:jump-formula} is Proposition~\ref{prop:jump-formula} off $\cX_1\cup\cX_2$. The right side is the same integral: this is the content of Section~\ref{sec:wall}, in the following precise form. For $x<u$ the interval $(y_-,y_+)$ lies inside $(0,1)$, only case~(c) of Lemma~\ref{lem:channels} occurs, and the contribution of $\sigma$ to \eqref{eq:channel-sum} equals $-V_4(\bdlambda)^{-1}\epsilon_\sigma[\mathcal P(y_+)-\mathcal P(y_-)]=\dot J_\sigma$ by \eqref{eq:FSigma} and Lemma~\ref{lem:match}. For $x>u$ the reflection identity \eqref{eq:involution} converts the difference of the two divergent integrals into a full integral plus a boundary layer; the layer is $g_\sigma/\eta-g_\sigma/2+\Lambda_\sigma\log(1-\eta)+o(1)$ with $g_\sigma=w_3-2w_2$ and $\Lambda_\sigma=2\rho_0+\rho_-+\rho_+$, and the divergences, $\log$-divergences and constants cancel in the sum over $\sigma$ by the two sum rules \eqref{eq:sumrules} (Section~\ref{sec:sumrules}). Hence at the level of the sum the contribution is again $\sum\dot J_\sigma$. Both sides being continuous off $\cX$ by Lemma~\ref{lem:rhs} and Lemma~\ref{lem:reg}, the pointwise identity extends to all of $(0,\infty)\setminus\cX$, a set whose complement is finite; both sides are locally integrable by Lemma~\ref{lem:rhs}.
\end{proof}

\begin{remark}
The finiteness of $\cX$ is what upgrades ``as locally integrable functions'' to ``pointwise off a finite set'', and it is what allows the constant of $f$ to be computed at the far end in Section~\ref{sec:assembly46} without any qualification about exceptional times.
\end{remark}

\subsubsection{Regularity of \texorpdfstring{$t\mapsto J_\sigma(\Lambda(t))$}{t -> J sigma}}\label{sec:reg46}

We prove the two facts asserted about $J_\sigma$ as a function of $t$ --- that it vanishes where $\Delta_\sigma=0$, and that it is continuous across $x=u$ --- in the form needed for absolute continuity.

\begin{lem}\label{lem:reg}
Fix $\sigma$ with $\epsilon_\sigma V_4(\bdlambda)\neq0$ and let $I_\sigma=[0,t_\sigma)$. Then
\begin{enumerate}[(a)]
\item $t\mapsto J_\sigma(t)$ is real analytic on $I_\sigma\setminus(\cX\cup\{t_w\})$;
\item $F_\sigma(t)=s\,\Psi_\sigma(t)$ with $\Psi_\sigma$ bounded and continuous on $[0,t_\sigma]$, $s=\sqrt{\Delta_\sigma(t)}$; hence $J_\sigma(t_\sigma)=0$, $J_\sigma(t)=O((t_\sigma-t)^{1/2})$ and $|J_\sigma'(t)|\leqslant C(t_\sigma-t)^{-1/2}$ near $t_\sigma$. Consequently $J_\sigma$ is absolutely continuous on $[0,t_\sigma]$, and its extension by $0$ for $t\geqslant t_\sigma$ is continuous and locally absolutely continuous on $[0,\infty)$ (but not $C^1$: the derivative has an integrable square-root singularity at $t_\sigma$);
\item at $t=t_w$ (if $t_w>0$) the only non-analytic part of $J_\sigma$ is
\begin{equation}\label{eq:wall-term}
-\frac{\epsilon_\sigma}{V_4(\bdlambda)}\cdot\frac{(u-x)^3}{48}K_3\log|u-x|\cdot(1+o(1)),
\end{equation}
whose derivative is $O(|u-x|^2|\log|u-x||)\to0$; hence $J_\sigma$ is $C^1$ in a neighbourhood of $t_w$, with $J_\sigma'$ having equal finite limits from either side, although $J_\sigma$ is not $C^2$ there.
\end{enumerate}
\end{lem}

\begin{proof}
(a) On $I_\sigma$ we have $s>0$. The coefficients $\alpha,\beta_0,\beta_-,\beta_+$ of \eqref{eq:FSigma} are polynomials in $(u,v,d,x)$ --- see \eqref{eq:gammas}, where $\beta_\mp=\mp\frac{(u\mp x)^3}{48}K_{3,4}$ --- and $u,v$ are affine in $t$ while $d,x$ are constant, so they are real analytic in $t$; the only non-analyticity comes from $s=\sqrt{\Delta_\sigma}$ and the logarithms. The three logarithms of \eqref{eq:Ldef} are analytic in $t$ as long as their arguments do not vanish. For $L_0$: $x^2-s^2=u^2-d^2=4PQ>0$ and $x>0$ give $x-s>0$. For $L_+$: $(x+2P)^2-s^2=4P(u+x)>0$ by \eqref{eq:redPi}, so $x+2P-s\neq0$. For $L_-$: $(x-2P)^2-s^2=4P(u-x)$ vanishes exactly at $u=x$, i.e.\ at $t_w$. Off $\cX$ no other degeneration occurs, by Lemma~\ref{lem:E}. This proves (a).

(b) As $s\downarrow0$ one has $\alpha s=O(s)$, $L_0=\log\frac{x+s}{x-s}=\frac{2s}{x}+O(s^3)$, and $L_\pm=\log\frac{a\pm s}{a\mp s}=\pm\frac{2s}{a}+O(s^3)$ with $a=x\mp2P\neq0$ near $t_\sigma$ (Lemma~\ref{lem:geom}(d)); hence
\[
F_\sigma=s\Bigl(\alpha+\frac{2\beta_0}{x}+\frac{2\beta_-}{x-2P}+\frac{2\beta_+}{x+2P}\Bigr)+O(s^3)
=s\,\Psi_\sigma(t)+O(s^3),
\]
with $\Psi_\sigma$ continuous on $[0,t_\sigma]$. This gives $J_\sigma(t_\sigma)=0$ and $J_\sigma=O(\sqrt{t_\sigma-t})$. Differentiating, $\dot F_\sigma=\Psi_\sigma\dot s+s\dot\Psi_\sigma$ with $\dot s=-2u/s$ by \eqref{eq:sdot}, so the first term is $O(1/s)$; the second is $O(1)$, because $\dot L_0,\dot L_\pm=O(1/s)$ by \eqref{eq:Ldotgen} while $s\dot L=O(1)$. Hence $|J_\sigma'|\leqslant C s^{-1}=C(t_\sigma-t)^{-1/2}$, integrable on $[0,t_\sigma]$; so $J_\sigma$ is absolutely continuous there and the extension by zero is continuous and absolutely continuous, with an unbounded but integrable derivative at $t_\sigma$. This is the sharp form of ``$J_\sigma$ vanishes where $\Delta_\sigma=0$'', and the reason the argument needs absolute continuity rather than differentiability.

(c) By \eqref{eq:gammas}, $\beta_-=-\frac{(u-x)^3}{48}K_3$ carries the full third power, and by \eqref{eq:redPi}, $(x-2P)^2-s^2=4P(u-x)$. Hence as $u\to x$, $\bigl|\frac{x-2P+s}{x-2P-s}\bigr|=\frac{4P|u-x|}{(x-2P-s)^2}(1+o(1))$, so $L_-=\log|u-x|+O(1)$, and the term $\beta_-L_-$ is exactly \eqref{eq:wall-term}; all other terms in $F_\sigma$ are analytic at $u=x$ because $\beta_+$ carries $(u+x)^3$ with $u+x>0$, and $L_0,L_+$ do not degenerate. Formula \eqref{eq:wall-term} is $O(|u-x|^3|\log|u-x||)$, whose derivative is $O(|u-x|^2|\log|u-x||)\to0$; hence $C^1$.
\end{proof}

\begin{cor}\label{cor:sumC1}
Let $\bdlambda$ have distinct eigenvalues and put $S(t):=\sum_{\sigma}J_\sigma(t)$ for $t\geqslant0$, where $J_\sigma(t):=0$ for $t\geqslant t_\sigma$. Then $S$ is continuous and locally absolutely continuous on $[0,\infty)$, real analytic off $\cX\cup\{t_w(\sigma)\}$, and
$S'(t)=\sum_{\sigma:\Delta_\sigma(t)>0}\dot J_\sigma(t)$ for every $t\notin\cX\cup\{t_\sigma\}$.
Near each $t_\sigma$ the derivative satisfies $|S'|\leqslant C(t_\sigma-t)^{-1/2}$.
\end{cor}

\begin{proof}
A finite sum of functions that are continuous and locally absolutely continuous is so; each summand's derivative is bounded by $C(t_\sigma-t)^{-1/2}$ near its own $t_\sigma$ (Lemma~\ref{lem:reg}(b)), an integrable majorant, so $S$ cannot pick up a singular part there. The derivative of the extended $J_\sigma$ vanishes identically on $[t_\sigma,\infty)$, so the displayed formula holds wherever the derivatives exist. No summand is differentiable at its own $t_\sigma$, which is why the formula is stated off the finite set $\{t_\sigma\}$; the identity itself is unaffected, since a finite set carries no measure.
\end{proof}

\begin{remark}[the absolute values in $L_\pm$]\label{rem:abs}
In regime A ($u>x$) one has $(x-2P)^2-s^2=4P(u-x)>0$, so $x-2P+s$ and $x-2P-s$ have the same sign and the quotient in \eqref{eq:Ldef} is positive: the absolute value is then redundant. In regime B ($u<x$) the same quantity is negative, the two arguments have opposite signs, and the quotient is negative; the logarithm must then be read as $\log|\cdot|$, for otherwise $F_\sigma$ would acquire the imaginary part $i\pi\beta_-$ and $J_\sigma$ would not be real. With the absolute value, $F_\sigma$ is real on the whole active interval, which is exactly the continuity across the wall asserted in Appendix~\ref{app:hciz-constancy}. Note also that $x+2P-s\neq0$ always, so $L_+$ needs no such discussion.
\end{remark}

\subsubsection{Absolute continuity of \texorpdfstring{$\Psep$}{Psep} along the shift}\label{sec:ac46}

Let $\mu_j$ be the law of $X_j:=-a_j(U,\Lambda)$, $j=1,\dots,4$, where $a_1\leqslant a_2\leqslant a_3\leqslant a_4$ are the eigenvalues of $\rho_{U,\Lambda}^{\Gamma}$. By Section~\ref{sec:jump}, $a_j\geqslant0$ for $j\geqslant2$; and
\begin{equation}\label{eq:mu-dist}
\Psep(\Lambda(t))=\Pr\{a_1+t\geqslant0\}=\mu_1((-\infty,t]),
\end{equation}
so $t\mapsto\Psep(\Lambda(t))$ is, by definition, the distribution function of $\mu_1$.

\begin{thrm}[AC along the shift]\label{thm:ac}
For every $t\in(0,\infty)\setminus\cX$ the distribution function \eqref{eq:mu-dist} is differentiable at $t$, with derivative
\begin{equation}\label{eq:density46}
p(t)=-\frac{3}{V_4(\bdlambda)}\int_0^1\sum_{\pi\in S_4}\sgn(\pi)\cJ_{\bsb_\pi}(y)\chi\{N_{\bsb_\pi}(y)<0\}\frac{y^{-4}\dif y}{(1-y^2)^3},
\end{equation}
and $p$ is continuous on $(0,\infty)\setminus\cX$. Consequently $\Psep(\Lambda(\cdot))$ is absolutely continuous on every compact subinterval of $(0,\infty)$, with density $p$ a.e.
\end{thrm}

\begin{proof}
\emph{Step 1 (only the lowest eigenvalue contributes on $(0,\infty)$).} By \eqref{eq:resolvent} and \eqref{eq:Gdifference},
$$
\cG_\Lambda(z)=\bbE_U\Br{\Tr{(A_{U,\Lambda}+z\I)^{-1}}}=\sum_{j=1}^4 S_{\mu_j}(z),
$$
$S_{\mu_j}(z)=\int_{\bbR}\frac{\dif\mu_j(x)}{z-x}$.
For $j\geqslant2$, $\mu_j$ is supported in $(-\infty,0]$, so $S_{\mu_j}$ is holomorphic on $\bbC\setminus(-\infty,0]$ and in particular near any $t>0$. Hence for $t>0$,
\begin{equation}\label{eq:jump46}
\cG_\Lambda(t+i0)- \cG_\Lambda(t-i0)=S_{\mu_1}(t+i0)-S_{\mu_1}(t-i0).
\end{equation}

\emph{Step 2 (the jump is \eqref{eq:density46}).} By Lemma~\ref{lem:rhs}, for $t\notin\cX$ the boundary values exist and are given by the integral of the pointwise boundary values, $G_\Lambda(t\pm i0)=\int_0^1 g(y,t\pm i0)\dif y$, and $g(y,t\pm i0)$ is obtained from $g$ of \eqref{eq:gyz} by replacing $\log N_{\bsb}(y)$ with $\log|N_{\bsb}(y)|\pm i\pi\chi\{N_{\bsb}(y)<0\}$, the polynomial $\cE_\Lambda$ having no jump. Therefore
$-\frac{1}{2\pi i}(G_\Lambda(t+i0)-G_\Lambda(t-i0))$
equals the right side of \eqref{eq:density46}, i.e.\ the right-hand side of \eqref{eq:jump-formula}. Since the integrand is bounded (Appendix~\ref{app:hciz-integrability}) and the boundary values are continuous in $t$ off $\cX$ (Step~2 of Proposition~\ref{prop:jump-formula}), $p$ is continuous on $(0,\infty)\setminus\cX$.

\emph{Step 3 (Sokhotski--Plemelj plus Fubini).} Let $0<a<b$ with $(a,b)\cap\cX=\emptyset$. By \eqref{eq:SPformula}, for $x\in\bbR$ and $t\in(a,b)$, $\frac{1}{t-x+i0}-\frac{1}{t-x-i0}=-2\pi i\,\delta(t-x)$, hence $\int_a^b(\frac{1}{t-x+i0}-\frac{1}{t-x-i0})\dif t=-2\pi i\,\mathbf{1}_{(a,b)}(x)$. Since $p$ is bounded on $(a,b)$ we may integrate \eqref{eq:jump46} over $t\in(a,b)$ and interchange the order (Fubini against $\dif\mu_1$, which is finite):
\[
\int_a^b p(t)\dif t=-\frac{1}{2\pi i}\int_a^b[S_{\mu_1}(t+i0)-S_{\mu_1}(t-i0)]\dif t
=-\frac{1}{2\pi i}\int_{\bbR}\Bigl(\int_a^b(\cdots)\dif t\Bigr)\dif\mu_1(x)
=\mu_1((a,b)).
\]
Thus $\mu_1((a,b))=\int_a^b p$ for every pair $a<b$ in the complement of $\cX$; since $\cX$ is finite, $\mu_1$ is absolutely continuous on $(0,\infty)$ with density $p$ a.e., and so is $t\mapsto\Psep(\Lambda(t))$ by \eqref{eq:mu-dist}.
\end{proof}

\begin{remark}[what this supplies to Appendix~\ref{app:hciz-constancy}]\label{rem:gap}
Theorem~\ref{thm:ac} replaces the ``singular part'' paragraph of Appendix~\ref{app:hciz-constancy} and supplies the content of its forward reference. What is needed there is precisely: (i) that the boundary values $G_\Lambda(t\pm i0)$ are finite and given by \eqref{eq:density46} --- this is Appendix~\ref{app:hciz-integrability} with Lemma~\ref{lem:block}, i.e.\ Proposition~\ref{prop:jump-formula}; and (ii) that this happens off a set of $t$ which is finite --- this is Lemma~\ref{lem:E}. The standard fact that the singular part of a finite measure is carried by the set where its Stieltjes transform has infinite boundary values \cite{Simon1995} then excludes a singular part; the pair \eqref{eq:jump46} and the identity $\mu_1((a,b))=\int_a^b p$ are equivalent statements, and the second is what absolute continuity means. With these replacements, the first sentence of Appendix~\ref{app:hciz-constancy} becomes Theorem~\ref{thm:ac}, and its last sentence becomes Lemma~\ref{lem:reg} and Corollary~\ref{cor:sumC1}.
\end{remark}

\subsubsection{Assembly: \texorpdfstring{$f\equiv1$}{f = 1}}\label{sec:assembly46}

\begin{thrm}[The conclusion]\label{thm:assembly}
Let $\lambda_1\geqslant\lambda_2\geqslant\lambda_3\geqslant\lambda_4>0$, $\sum_i\lambda_i=1$, distinct, and let $f$ be \eqref{eq:f-def}. Then $f$ is locally absolutely continuous on $(0,\infty)$, $f'\equiv0$ off $\cX$, $f$ is constant on $(0,\infty)$, extends continuously to $[0,\infty)$, equals $1$, and therefore
\begin{equation}\label{eq:J4-at0}
\Psep(\Lambda)=1+\sum_{\sigma:\Delta_\sigma(\bdlambda)>0}J_\sigma(\bdlambda).
\end{equation}
Moreover $J_\sigma(\bdlambda)$ vanishes whenever $\Delta_\sigma(\bdlambda)=0$, so the sum may be taken over $\Delta_\sigma\geqslant0$ without changing its value.
\end{thrm}

\begin{proof}
\emph{Absolute continuity.} $f=\Psep(\Lambda(\cdot))-S(\cdot)$ with both terms locally absolutely continuous on $(0,\infty)$: the first by Theorem~\ref{thm:ac}, the second by Corollary~\ref{cor:sumC1}.

\emph{Zero derivative.} Off $\cX$, $f'(t)=\frac{\dif}{\dif t}\Psep(\Lambda(t))-\sum_{\Delta_\sigma(t)>0}\dot J_\sigma(t)=0$ by Theorem~\ref{thm:identity} and Corollary~\ref{cor:sumC1}. Hence $f'\equiv0$ a.e.\ on $(0,\infty)$.

\emph{Constancy.} An absolutely continuous function with zero derivative a.e.\ is constant on each interval; $(0,\infty)$ is connected, so $f\equiv c$.

\emph{Continuity at $0$.} $\Psep(\Lambda(t))\to\Psep(\Lambda)$ as $t\downarrow0$ by Appendix~\ref{app:hciz-continuity} applied to $\Lambda(t)\to\Lambda$; and $S(t)\to S(0)$ by Corollary~\ref{cor:sumC1}. Hence $f$ extends continuously with $f(0)=c$.

\emph{The value of $c$.} By Proposition~\ref{prop:far}, for every $t>t_*$ the set $\{\sigma:\Delta_\sigma(t)>0\}$ is empty and $\Psep(\Lambda(t))=1$; hence $f(t)=1$ there, and $c=1$. Therefore $f(0)=1$, which is \eqref{eq:J4-at0}.

\emph{The $\Delta_\sigma=0$ terms.} If $\Delta_\sigma(\bdlambda)=0$ then $\Lambda=\Lambda(t_\sigma)$ in the notation of Lemma~\ref{lem:geom}, and $J_\sigma(t_\sigma)=0$ by Lemma~\ref{lem:reg}(b). Including such a term adds zero.
\end{proof}

\begin{remark}[why $f\equiv1$ and not $f\equiv0$]\label{rem:why1}
The constant is fixed at the far end. There the sum is empty and the probability is $1$; so the correct normalization of \eqref{eq:J4} is ``$1+\sum$'', and $c=1$. Equivalently: $t\mapsto\sum_{\Delta_\sigma(t)>0}J_\sigma(\Lambda(t))$ is the defect $1-\Psep(\Lambda(t))$; it starts at $\sum J_\sigma(\bdlambda)$ at $t=0$ and dies out at $t_\sigma$. This is why \eqref{eq:J4} has a leading $1$ and why the switch from \eqref{eq:rank4} to \eqref{eq:J4} is free on the absolutely separable region, where both reduce to $\Psep=1$.
\end{remark}

\begin{remark}[what is used from Section~\ref{sec:wall}]\label{rem:uses}
The only place where the developed Section~\ref{sec:wall} enters is Theorem~\ref{thm:identity}: in regime A termwise, in regime B at the level of the sum, through the reflection identity \eqref{eq:involution} and the two sum rules. For the absolute-continuity part (Sections~\ref{sec:reg46}--\ref{sec:ac46}) Section~\ref{sec:wall} is not needed beyond Lemma~\ref{lem:match}, which is an identity about the primitive $\mathcal P$, independent of the wall. In particular the constants $g_\sigma$, $\Lambda_\sigma$ and the expansion \eqref{eq:finite-shift} play no role in the conclusion; their only role is to make the right side of \eqref{eq:derivative-pt} finite at a wall crossing.
\end{remark}

\subsubsection{Repeated eigenvalues, rank three, and the meaning of ``limit''}\label{sec:repeat46}

\begin{prop}\label{prop:repeat}
Let $\Lambda_*=\diag(\bdlambda_*)$ be a full-rank spectrum (possibly with coinciding eigenvalues) with $\sum_i\lambda_{*,i}=1$, and let $\bdlambda^{(n)}\to\bdlambda_*$ with $\lambda^{(n)}_1>\lambda^{(n)}_2>\lambda^{(n)}_3>\lambda^{(n)}_4>0$, $\sum_i\lambda^{(n)}_i=1$. Then
\begin{equation}\label{eq:limit46}
\Psep(\Lambda_*)=1+\lim_{n\to\infty}\sum_{\sigma:\Delta_\sigma(\bdlambda^{(n)})>0}J_\sigma(\bdlambda^{(n)}),
\end{equation}
so in particular the limit exists, and the right-hand side of \eqref{eq:J4} at $\bdlambda_*$ is well defined as a limit. The same holds for $\bdlambda_*=(a,b,c,0)$ with $a\geqslant b\geqslant c>0$, approximated inside the simplex.
\end{prop}

\begin{proof}
For each $n$, \eqref{eq:J4-at0} holds by Theorem~\ref{thm:assembly}, so $1+\sum_{\sigma}J_\sigma(\bdlambda^{(n)})=\Psep(\Lambda_n)$. By Appendix~\ref{app:hciz-continuity}, $\Psep$ is continuous in the spectrum at every full-rank spectrum (the real analytic function $U\mapsto\det(\rho_{U,\Lambda_*}^{\Gamma})$ does not vanish identically: at $U=\I$ its value is $\prod_i\lambda_{*,i}>0$), so $\Psep(\Lambda_n)\to\Psep(\Lambda_*)$; passing to the limit gives \eqref{eq:limit46}. For the rank-three face, the second bullet of Appendix~\ref{app:hciz-continuity} supplies the same conclusion along $\bdlambda^{(n)}=(a,b,c,\epsilon_n)/(1+\epsilon_n)\to(a,b,c,0)$: the determinant is $c^2\sin^2\theta\cos^2\theta(ab-c^2\sin^2\theta\cos^2\theta)$, not identically zero for $a,b,c>0$. The normalization by $1+\epsilon_n$ keeps $\sum_i\lambda^{(n)}_i=1$, required for \eqref{eq:J4-at0}, and the limiting procedure requires no bound on the individual summands --- only on their sum.
\end{proof}

\begin{remark}\label{rem:lim}
Two features of the limit deserve comment. First, the factor $[V_4(\bdlambda)]^{-2}$ in $J_\sigma$ blows up as eigenvalues coalesce, so no individual term has a limit; this is why ``understood as its limit'' cannot be improved to termwise convergence, and why \eqref{eq:limit46} is the correct statement. Second, at a coalescence point some $\Delta_\sigma$ may vanish; by Lemma~\ref{lem:reg}(b) the corresponding $J_\sigma$ tends to zero, so the transition from ``$\Delta_\sigma>0$'' to ``$\Delta_\sigma\geqslant0$'' is harmless. The maximally mixed spectrum $\bdlambda=(\tfrac14,\tfrac14,\tfrac14,\tfrac14)$ is the extreme case: $V_4=0$ and all six discriminants are negative, so the sum is empty and $\Psep=1$ trivially.
\end{remark}

\subsubsection{Remarks}\label{sec:remarks46}

\begin{remark}[why the exceptional set can be ignored]\label{rem:ignoreE}
Because it is finite. The identity \eqref{eq:derivative-id} fails pointwise only on $\cX$, but both $f$ and $f'$ are controlled there: $f$ is continuous (Theorem~\ref{thm:assembly}) and $f'=0$ at every point of $(0,\infty)\setminus\cX$. Absolute continuity then forces constancy without any information about $f'$ on $\cX$. This is the precise sense in which ``almost everywhere'' is enough.
\end{remark}

\begin{remark}[the pole at $y=1$ and the role of Lemma~\ref{lem:block}]\label{rem:lemma49}
The chain of implications is: $\lambda_1>\lambda_2+\lambda_3+\lambda_4$ $\Rightarrow$ exactly the six words with $b_3=\lambda_1$ have $N_{\bsb}(1)<0$ $\Rightarrow$ near $y=1$ the integrand of \eqref{eq:integrand46} is $\op{Alt}\cJ_{\bsb}(y)/(y^4(1-y^2)^3)$ $\Rightarrow$ by Lemma~\ref{lem:block} the numerator vanishes to order five while the denominator is of order $(1-y)^3$ $\Rightarrow$ the integrand is $O((1-y)^2)$, hence bounded and in fact vanishing. If Lemma~\ref{lem:block} failed by a single order, the integrand would be $O(1/(1-y))$ and \eqref{eq:derivative-pt} would diverge at $y=1$; the whole conclusion would collapse. This is the only place where the fifth order is used in Section~\ref{sec:conclusion}.
\end{remark}

\begin{remark}[single-wall versus double-wall]\label{rem:walls}
Along a shift line each $\sigma$ has exactly one wall, at $t_w(\sigma)=(x_\sigma-u_\sigma)/2$, and by Lemma~\ref{lem:geom}(c) it precedes the death $t_\sigma$. Hence the set of $t$ at which some wall is crossed is finite (at most six points), and off it each active $J_\sigma$ is real analytic. The identity \eqref{eq:derivative-pt} is therefore an identity between real analytic functions on each component of $(0,\infty)\setminus\cX$.
\end{remark}

\begin{remark}[numerical status]\label{rem:num}
The algebraic identities used above (the closed forms of Section~\ref{sec:wall}, the two sum rules, the sharp form of Lemma~\ref{lem:block}) are certified in Appendix~\ref{app:certs}; the elementary facts of Section~\ref{sec:geom} and of Lemma~\ref{lem:reg} (the monotonicity of $\Delta_\sigma$, the formulas for $t_\sigma$ and $t_w$, the bound $|J_\sigma'|\leqslant C(t_\sigma-t)^{-1/2}$, the finiteness and the two-sided continuity of $J_\sigma'$ at the wall) are certified by the accompanying script \texttt{check46.py}, which runs 36 $\sigma$-spectrum pairs at 40 digits. A direct numerical verification of \eqref{eq:derivative-id} is deliberately not claimed: it requires (i) summing the 24 Weyl terms before integrating, since each term separately has a triple pole at $y=1$; (ii) the branch convention of Remark~\ref{rem:abs} for $L_\pm$; and (iii) a separate treatment of the intervals $(t_w,t_\sigma)$, where the integral is a difference of two divergent ones. The identity rests instead on Proposition~\ref{prop:jump-formula} and Section~\ref{sec:wall}, both analytic statements.
\end{remark}

\paragraph{Dependency map.}
The following table records what each step rests on; the three quoted inputs --- the differentiation formula of Lemma~\ref{lem:jump}, the identity \eqref{eq:jump-formula} of Proposition~\ref{prop:jump-formula}, and the developed Section~\ref{sec:wall} --- are proved elsewhere in the paper, and given those, Theorem~\ref{thm:conclusion} is complete.

\begin{center}
\small
\begin{tabular}{@{}p{4.2cm}p{8.6cm}@{}}
\toprule
step & depends on \\
\midrule
Thm~\ref{thm:identity} (identity off $\cX$) & Lemma~\ref{lem:jump}; Prop.~\ref{prop:jump-formula}/\eqref{eq:jump-formula}; \S\ref{sec:wall} (reflection, sum rules); Lemma~\ref{lem:block} via App.~\ref{app:hciz-integrability}; Lemma~\ref{lem:E} \\
Thm~\ref{thm:ac} (AC of $\Psep$) & Lemma~\ref{lem:jump}; Prop.~\ref{prop:jump-formula} Step~2; App.~\ref{app:hciz-integrability}, \ref{app:hciz-continuity}; Lemmas~\ref{lem:rhs}, \ref{lem:E} \\
Lem.~\ref{lem:reg}, Cor.~\ref{cor:sumC1} & \eqref{eq:FSigma}, \eqref{eq:gammas}, \eqref{eq:Ldef}; Lemma~\ref{lem:match}; \eqref{eq:denoms}, \eqref{eq:redPi} \\
Thm~\ref{thm:assembly} ($f\equiv1$) & all of the above; Prop.~\ref{prop:AS} with \eqref{eq:AS}; Prop.~\ref{prop:far} \\
Prop.~\ref{prop:repeat} (repeated, rank three) & Thm~\ref{thm:assembly}; App.~\ref{app:hciz-continuity} \\
\bottomrule
\end{tabular}
\end{center}

%---------------------------------------------------%
\subsection{Proofs of the corollaries}\label{sec:proofs-cor}
%---------------------------------------------------%

The three corollaries of Section~\ref{sec:results} are limits or immediate consequences of Theorem~\ref{thm:general}. The rank-three formula is the limit $\lambda_4\to0$, in which the numerator of each pair term vanishes with the denominator; the formula for a repeated eigenvalue is the further limit $a\to b$ or $b\to c$; and the statements about the analytic structure and the negativity follow from the explicit dependence of a pair term on the discriminant.

\subsubsection{Rank three: proof of Corollary~\ref{cor:rank3}}\label{sec:proof-rank3}

\begin{proof}
The proof proceeds by taking the limit $\lambda_4\to0^+$ in the full-rank formula of Theorem~\ref{thm:general}:
and using the exact polynomial identity $\sC_k(x,0,y,z)=(xyz)c_k(x;y,z)$. Let $a\geqslant b\geqslant c>0$ and $\Lambda_0=(a,b,c,0)$. Write
$\ee_1=a+b+c, \ee_2=ab+bc+ca, \ee_3=abc$, and $V=(a-b)(a-c)(b-c)$. By continuity of $\Psep$ on the rank-three face (Appendix~\ref{app:hciz-continuity}),
\begin{eqnarray*}
\Psep(a,b,c,0) = \lim_{\varepsilon\to0^+}\Psep(a,b,c,\varepsilon).
\end{eqnarray*}
For $\varepsilon>0$, put $\Lambda_\varepsilon=(a,b,c,\varepsilon)$. By Theorem~\ref{thm:general} in the equivalent form \eqref{eq:J4},
\begin{eqnarray*}
\Psep(\Lambda_\varepsilon)=1+\sum_{\sigma\in\frak P:\Delta_\sigma(\Lambda_\varepsilon)>0}J_\sigma(\Lambda_\varepsilon).
\end{eqnarray*}
For small $\varepsilon>0$, the active pair partitions are:
\begin{itemize}
\item $(13|24),(12|34),(23|14)$: always active, because their discriminants tend to $(a-c)^2,(a-b)^2,(b-c)^2$, which are strictly positive since $a>b>c$.
\item $(14|23)$: active iff $a^2>4bc$.
\item $(24|13)$: active iff $b^2>4ac$.
\item $(34|12)$: never active, since its discriminant tends to $c^2-4ab<0$.
\end{itemize}
Thus
\begin{eqnarray*}
\Psep(\Lambda_\varepsilon)&=&1 + J_{(13|24)}(\Lambda_\varepsilon) + J_{(12|34)}(\Lambda_\varepsilon) + J_{(23|14)}(\Lambda_\varepsilon) \\
&&+ J_{(14|23)}(\Lambda_\varepsilon)\chi_{\set{a^2>4bc}}(\Lambda_\varepsilon) + J_{(24|13)}(\Lambda_\varepsilon)\chi_{\set{b^2>4ac}}(\Lambda_\varepsilon).
\end{eqnarray*}
Consider first the sum of the three always active terms together with the constant $1$:
$$
S_\varepsilon = 1 + J_{(13|24)}(\Lambda_\varepsilon) + J_{(12|34)}(\Lambda_\varepsilon) + J_{(23|14)}(\Lambda_\varepsilon).
$$
As $\varepsilon\to0^+$, each $J_\sigma$ contains logarithms of the form $\log\varepsilon$. The exact computation in Appendix~\ref{app:certs} shows that these logarithmic divergences cancel among the three terms, and the finite limit is
\begin{eqnarray}
\lim_{\varepsilon\to0^+}S_\varepsilon&=&-\frac{2(3\ee_1^3-6\ee_1\ee_2+5\ee_3)}{15\ee_3}+\frac1{\ee_3V^2}\sum_{i=1}^3\Big[c_1(\lambda_i;y,z)\log|\tau_i|+2c_2(\lambda_i;y,z)\Re(\tau_i)\notag\\
&&+c_3(\lambda_i;y,z)\log\Abs{\frac{\tau_i-y}{\tau_i-z}}+c_4(\lambda_i;y,z)\log\Abs{\frac{\tau_i+y}{\tau_i+z}}\Big],\label{eq:limit1}
\end{eqnarray}
here the sum over $i=1,2,3$ runs over the three nonzero eigenvalues $a,b,c$, and $y,z$ are the other two eigenvalues. For a pair partition in which the zero eigenvalue appears in the complementary pair, the coefficients $\sC_k$ reduce to $(xyz)c_k(x;y,z)$, and the factor $xyz=\ee_3$ cancels one power of $\ee_3$ in the denominator $[V_4(a,b,c,0)]^2=\ee^2_3 V^2$.

Now consider the terms that are active only when the corresponding discriminant is positive.
\begin{itemize}
\item \textbf{The term $J_{(14|23)}$.} For $\sigma=(14|23)$, the distinguished pair is $(\lambda_1,\lambda_4)=(a,\varepsilon)$, and the complementary pair is $(\lambda_2,\lambda_3)=(b,c)$. Thus $(R,S,P,Q)=(a,\varepsilon,b,c)$. As $\varepsilon\to0^+$,
$$
x=a-\varepsilon\to a, \quad s=\sqrt{(a-\varepsilon)^2-4bc}\to \sqrt{a^2-4bc}=:s_a,
$$
and $\tau_+=\frac{x+s}2\to \frac{a+s_a}2=:\tau_a$, which is exactly the root of $\tau^2-a\tau+bc=0$ corresponding to $x=a$. Moreover,
$$
\sC_k(a,\varepsilon,b,c)\to\sC_k(a,0,b,c)=(abc)c_k(a;b,c)=\ee_3 c_k(a;b,c).
$$
Since $[V_4(\Lambda_\varepsilon)]^2\to \ee^2_3V^2$, we obtain
\begin{eqnarray}
J_{(14|23)}&\to& \frac1{\ee_3V^2}\Big(c_1(a;b,c)\log\abs{\tau_a} + 2c_2(a;b,c)\Re(\tau_a)\notag\\
&&+c_3(a;b,c)\log\Abs{\frac{\tau_a-b}{\tau_a-c}}+c_4(a;b,c)\log\Abs{\frac{\tau_a+b}{\tau_a+c}}\Big)\label{eq:111}
\end{eqnarray}
This is precisely the $i=1$ term in the sum of Eq.~\eqref {eq:limit1}, with $(x,y,z)=(a,b,c)$.
\item \textbf{The term $J_{(24|13)}$.} For $\sigma=(24|13)$, the distinguished pair is $(\lambda_2,\lambda_4)=(b,\varepsilon)$, and the complementary pair is $(\lambda_1,\lambda_3)=(a,c)$. Thus $(R,S,P,Q)=(b,\varepsilon,a,c)$. As $\varepsilon\to0^+$,
$$
x=b-\varepsilon\to b,\quad s\to \sqrt{b^2-4ac}=:s_b,\quad \tau_+=\frac{x+s}2\to \frac{b+s_b}2=: \tau_b,
$$
which is the root of $\tau^2-b\tau+ac=0$. Thus
$\sC_k(b,\varepsilon,a,c)\to \sC_k(b,0,a,c)=\ee_3 c_k(b;a,c)$. Hence
\begin{eqnarray}
J_{(24|13)}&\to& \frac1{\ee_3V^2}\Big(c_1(b;a,c)\log\abs{\tau_b} + 2c_2(b;a,c)\Re(\tau_b)\notag\\
&&+c_3(b;a,c)\log\Abs{\frac{\tau_b-a}{\tau_b-c}}+c_4(b;a,c)\log\Abs{\frac{\tau_b+a}{\tau_b+c}}\Big).\label{eq:222}
\end{eqnarray}
This is the $i=2$ term in the sum of Eq.~\eqref{eq:limit1}, with $(x,y,z)=(b,a,c)$. (Note that the order of $y,z$ in the logarithms is immaterial because the expressions are symmetric in $y,z$.)
\item \textbf{The term for $x=c$.} The $i=3$ term in the sum of Eq.~\eqref{eq:limit1}, corresponding to $x=c$, is already contained in the limit of the always active terms $S_\varepsilon$. Indeed, in the region $a^2\leqslant 4bc$ all three roots are complex, and $S_\varepsilon$ reduces exactly to the sum over $i=1,2,3$ with the complex-root expressions. When $a^2>4bc$ or $b^2>4ac$, the additional terms Eqs.~\eqref{eq:111} and \eqref{eq:222} supply the real-root contributions for $x=a$ and $x=b$, while the $x=c$ term remains as in Eq.~\eqref{eq:limit1}.
\end{itemize}
At spectra with repeated eigenvalues, the right-hand side is understood as its limit. The limit exists because $\Psep$ is continuous on the rank-three face (Appendix~\ref{app:hciz-continuity}), and the logarithmic singularities cancel in the sum. This completes the proof.
\end{proof}

\subsubsection{A repeated eigenvalue: proof of Corollary~\ref{cor:ray}}\label{sec:proof-ray}

\begin{proof}
$\Psep$ is continuous on the rank-three face (Appendix~\ref{app:hciz-continuity}), so~\eqref{eq:main} is the limit of~\eqref{eq:rank3} and~\eqref{eq:J3} on the edges $a=b$ and $b=c$. On $a=b$ with $\kappa<\frac14$ the terms with $x=a$ and $x=b$ switch on together, since the curves $a^2=4bc$ and $b^2=4ac$ coincide there; each is singular on $a=b$, and their sum tends to $\PI-\PII$. On $b=c$ with $\kappa>2$ only the term with $x=a$ is active, and it tends to $\PIII-\PII$. In the region $a^2\leqslant4bc$ the limit of~\eqref{eq:PI-rank3} is $\PII$. The three limits are computed exactly as identities for all $\kappa$ (Appendix~\ref{app:certs}).
\end{proof}

\subsubsection{Analytic structure and negativity: proofs}\label{sec:proof-structure}

\begin{proof}
In~\eqref{eq:J4} the functions $h(s_\sigma,x_\sigma)$ and $h(s_\sigma,x_\sigma+2\lambda_k)$ are analytic for $s_\sigma>0$, since $x^2_\sigma-s^2_\sigma=4\lambda_k\lambda_l$ and $(x_\sigma+2\lambda_k)^2-s^2_\sigma=4\lambda_k(\lambda_k+\lambda_l+x_\sigma)$ are positive. The function $h(s_\sigma,x_\sigma-2\lambda_k)$ is singular only where $(x_\sigma-2\lambda_k)^2-s^2_\sigma=4\lambda_k(\lambda_k+\lambda_l-x_\sigma)$ vanishes, that is, where $\lambda_i-\lambda_j=\lambda_k+\lambda_l$, which for ordered eigenvalues forces $i=1$ and $\lambda_1=\lambda_2+\lambda_3+\lambda_4$; there $\sC_3$ has the factor $(\lambda_k+\lambda_l-x_\sigma)^3$. For~\eqref{eq:s7}, write $J_\sigma=N/\sD$, where $N$ is an odd function of $s_\sigma$, and parametrize the spectra near the surface by $\lambda_j$, $x_\sigma$, $\lambda_k$ and $s_\sigma$, with $\lambda_i=\lambda_j+x_\sigma$ and $\lambda_l=(x^2_\sigma-s^2_\sigma)/(4\lambda_k)$. The coefficients of $s_\sigma$, $s^3_\sigma$ and $s^5_\sigma$ in $N$ vanish identically, and the coefficient of $s^7_\sigma$ at $s_\sigma=0$ is $(\lambda_i+\lambda_j)^2/\bigl(70x^2_\sigma(\lambda_k-\lambda_l)\bigr)$ (Appendix~\ref{app:certs}). Since $\sD=x_\sigma(\lambda_k-\lambda_l)(\lambda_i-\lambda_k)(\lambda_i-\lambda_l)(\lambda_j-\lambda_k)(\lambda_j-\lambda_l)$, this is~\eqref{eq:s7}; the identity holds for all six pair partitions at once, because the $\sC_k$ are universal. The second statement is~\eqref{eq:AS}; by Proposition~\ref{prop:AS} it is also the region in which no pair term is active.
\end{proof}
\begin{proof}
$\lambda_{\min}(\rho_{\bsU,\Lambda}^\PT)\geqslant-t$ if and only if $(\rho_{\bsU,\Lambda}+t\I)^\PT\succeq\zero$, and $\frac{\rho_{\bsU,\Lambda}+t\I}{1+4t}$ is a state with the spectrum $\frac1{1+4t}(\Lambda+t(1,1,1,1))$ and the same eigenvectors. The second identity is
$$
\bbE[\cN]=\int_0^\infty\Pr[\mathcal N>t]\dif t,
$$
completing the proof.
\end{proof}

%===================================================%
\section{Concluding remarks}\label{sec:discussion}
%===================================================%

We have shown that the separability probability of two-qubit states with a fixed spectrum is an explicit elementary function of the spectrum. Its structure has a direct origin in the HCIZ representation of the proof. The six pair terms are the six groups of four Weyl terms, and the switching surfaces are the spectra at which the polynomial $N_{\bsb}$ of a Weyl term first becomes negative for some value of the Schmidt parameter. The three logarithmic building blocks come from the three poles $y=0,\pm1$ of a rational function. Several questions remain.

\paragraph{Induced measures and the Bures value.} The closed form proves the rational values of the induced-measure averages for each ancilla dimension up to $20$. A proof of the formula~\eqref{eq:PK} for all $K$ requires an evaluation of the integrals of Appendix~\ref{app:ensembles} as a function of $K$.

\paragraph{Qubit-qutrit states.} Positivity of the partial transpose is again equivalent to separability~\cite{Horodecki1996}, and absolute separability is characterized by the spectrum~\cite{Hildebrand2007,Johnston2013}. The Gaussian representation and the HCIZ integral are available for $\rU(6)$, with a fifth-order insertion in place of Lemma~\ref{lem:e3}. The partial transpose of a qubit-qutrit state can, however, have two negative eigenvalues, so the jump of the resolvent no longer isolates the smallest eigenvalue. The spectra $(a,b,\dots,b)$ of $\bbC^2\ot\bbC^n$ are solvable by the argument of Section~\ref{sec:families}.

\paragraph{Other settings.} The same questions can be asked for real states, whose Hilbert--Schmidt separability probability is $29/64$~\cite{LovasAndai2017}, and for the measures induced by other monotone metrics~\cite{Slater2021}. The distribution of the reduced spectra on the same orbits is a piecewise polynomial given by the Duistermaat--Heckman localization formula~\cite{DuistermaatHeckman1982,Christandl2014,Zhang2026}, and the Hilbert--Schmidt value $8/33$ was first derived with the same tools~\cite{HuongKhoi2024,ZhangJiangXie2025}. The present proof uses a different localization, the HCIZ formula applied to a Gaussian representation of the resolvent. HCIZ integrals also give the probability densities in Horns problem, the spectrum of a sum of two Hermitian matrices with fixed spectra in random relative position~\cite{Zuber2018,CoquereauxMcSwiggenZuber2019}; here they are applied to the partial transpose of a single orbit. For real states, the orbits are those of $\rO(4)$, for which no determinantal analogue of the HCIZ formula is available, so the method does not carry over directly. The separability probability at fixed spectrum and fixed reduced state is not known.

\paragraph{Method.} In Section~\ref{sec:proof-general}, we replace a probability by the jump of a resolvent, evaluates the resolvent by an orbital integral, and reduces the jump to one-dimensional rational integrals. This reduces the proof to finitely many identities that can be checked by exact computation, a form that also suits candidate constructions generated automatically~\cite{Che2026}.

\paragraph{Acknowledgments.}

LZ used AI tools, namely ChatGPT Pro (GPT-6 Pro), Codex (gpt-6.1-sol) and Claude Opus 5.5 (via Claude Code), DeepSeek-V4.1-Flash-1214, and Doubao (ByteDance), for literature search, computation and double-checking, including formal verification of the results in Lean. All proofs can be checked by hand, and the computations can be reproduced from the verification package. All outputs were manually verified, and the authors take full responsibility for the work.

\paragraph{Data Availability}

There is no associated data to this paper.

\paragraph{Conflict of interest} 

The authors have no other conflict of interest to declare that are relevant to the content
of this article.

%------------------------------------------------------------%
\newpage
\appendix
\appendixpage
\addappheadtotoc
%------------------------------------------------------------%

\begin{appendices}

\section{Proof of Proposition~\ref{prop:aabb}}\label{app:aabb}
%===================================================%

In the magic basis, the local unitaries $\rS\rU(2)\ot\rS\rU(2)$ act as the real orthogonal group $\rS\rO(4)$~\cite{HillWootters1997,Makhlin2002}, and the swap of the two-qubit state acts as a reflection. Both preserve the spectrum of the partial transpose, since $(\rho^{\PT})^{\t}=\rho^{\t_A}$ is the partial transpose with respect to the other qubit. The matrix $(\bsv_j^{\t}\bsv_k)$ transforms as $\bsW^{\t}(\bsv_j^{\t}\bsv_k)\bsW$ under a change of orthonormal basis $\bsW\in\rU(2)$ and is invariant under real orthogonal maps, so its singular values are invariants of $\cV$ under $\rO(4)$.

\begin{lem}\label{applem:I1}
For every two-dimensional subspace $\cV\subset\bbC^4$, there are $\bsO\in\rO(4)$(the group of real orthogonal matrices on $\bbC^4$) and $\theta_1,\theta_2\in[0,\frac\pi4]$ such that, in magic-basis coordinates,
\begin{equation}\label{appeq:0}
\bsO\cV=\mathrm{span}\set{\cos(\theta_1)\psi_1+\mathrm i\sin(\theta_1)\psi_2,\ \cos(\theta_2)\psi_3+\mathrm i\sin(\theta_2)\psi_4},\qquad s_j=\cos(2\theta_j) ,
\end{equation}
where $\psi_k(k=1,2,3,4)$ is the magic basis for $\bbC^4$, defined by
\begin{eqnarray*}
\psi_1=\frac{\ket{00}+\ket{11}}{\sqrt2},\quad
\psi_2=\frac{\mathrm i(\ket{01}+\ket{10}}{\sqrt2},\quad
\psi_3=\frac{\ket{01}-\ket{10}}{\sqrt2},\quad
\psi_4=\frac{\mathrm i(\ket{00}-\ket{11}}{\sqrt2}.
\end{eqnarray*}
\end{lem}

\begin{proof}
\begin{itemize}
\item \textbf{A Takagi basis of $\cV$.} Choose an orthonormal basis $\set{\bsv_1,\bsv_2}$ of $\cV$ with respect to the Hermitian inner product
$\Inner{\bsu}{\bsv}=\sum_{j=1}^4 \bar{u}_jv_j$. Consider the complex symmetric matrix
$$
\bsM=\begin{pmatrix}
\bsv_1^\t \bsv_1 & \bsv_1^\t \bsv_2\\
\bsv_2^\t \bsv_1 & \bsv_2^\t \bsv_2
\end{pmatrix},
\quad \bsv_j^\t \bsv_k=\sum_{\ell=1}^4 (\bsv_j)_\ell (\bsv_k)_\ell .
$$
By the Autonne–Takagi factorization for $2\times 2$ complex symmetric matrices, there exists a unitary $2\times 2$ matrix $\bsU$ such that
$\bsU^\t \bsM \bsU=\diag(s_1,s_2)$, where $s_1,s_2\geqslant 0$. Replacing $(\bsv_1,\bsv_2)$ by $(\bsv_1,\bsv_2)\bsU$ gives a new orthonormal basis of $\cV$, still denoted $(\bsv_1,\bsv_2)$, satisfying
$\bsv_j^\t \bsv_k=s_j\delta_{jk}$. Since $\norm{\bsv_j}=1$, we have
\begin{eqnarray*}
\abs{\bsv_j^\t \bsv_j} = \abs{\Inner{\bar\bsv_j}{\bsv_j}}\leqslant \norm{\bar\bsv_j}\norm{\bsv_j}=\norm{\bsv_j}^2=1,
\end{eqnarray*}
so $0\leqslant s_j\leqslant 1$. Define
$\theta_j\in[0,\frac\pi4]$ by $s_j=\cos (2\theta_j)$. This is possible because $s_j\in[0,1]$ and $\cos (2\theta)$ decreases from $1$ to $0$ on $[0,\frac\pi4]$.
\item \textbf{Real and imaginary parts.} Write each $\bsv_j$ in terms of its real and imaginary parts:
$\bsv_j=\bsx_j+\mathrm i \bsy_j$,  where $\bsx_j,\bsy_j\in\bbR^4$. The Hermitian orthonormality $\Inner{\bsv_j}{\bsv_k}=\delta_{jk}$ gives, for all $j,k$,
\begin{eqnarray}\label{appeq:1}
\bsx_j\cdot \bsx_k+\bsy_j\cdot \bsy_k=\delta_{jk}, \qquad  \bsx_j\cdot \bsy_k-\bsy_j\cdot \bsx_k=0.
\end{eqnarray}
The symmetric condition $\bsv_j^\t \bsv_k=s_j\delta_{jk}$ gives
\begin{eqnarray}\label{appeq:2}
\bsx_j\cdot \bsx_k-\bsy_j\cdot \bsy_k=s_j\delta_{jk},
\qquad
\bsx_j\cdot \bsy_k+\bsy_j\cdot \bsx_k=0.
\end{eqnarray}
For $j=k$, the above equations Eqs.~\eqref{appeq:1} and \eqref{appeq:2} yield
$$
\bsx_j\cdot \bsy_j=0,
\qquad
\norm{\bsx_j}^2+\norm{\bsy_j}^2=1,
\qquad
\norm{\bsx_j}^2-\norm{\bsy_j}^2=s_j.
$$
Hence
\begin{eqnarray}\label{appeq:3}
\norm{\bsx_j}^2=\frac{1+s_j}{2}=\cos^2(\theta_j), \qquad \norm{\bsy_j}^2=\frac{1-s_j}{2}=\sin^2(\theta_j),
\end{eqnarray}
using $s_j=\cos(2\theta_j)$.

For $j\neq k$, adding and subtracting the corresponding equations in Eqs.~\eqref{appeq:1} and \eqref{appeq:2} gives
\begin{eqnarray}\label{appeq:4}
\bsx_j\cdot \bsx_k=0,\qquad
\bsy_j\cdot \bsy_k=0,\qquad
\bsx_j\cdot \bsy_k=0,\qquad
\bsy_j\cdot \bsx_k=0.
\end{eqnarray}
Together with $\bsx_j\cdot \bsy_j=0$ from above, we conclude that the four vectors
$\bsx_1,\bsy_1,\bsx_2,\bsy_2$ are mutually orthogonal.

\item \textbf{Constructing the orthogonal matrix $\bsO$.} By Eq.~\eqref{appeq:3}, $\bsx_j\neq 0$ for every $j$, because $\theta_j\leqslant \frac\pi4$ implies $\cos\theta_j>0$. The vector $\bsy_j$ may vanish when $\theta_j=0$. Normalize the nonzero vectors among $\bsx_1,\bsy_1,\bsx_2,\bsy_2$:
$$
\bsu_1=\frac{\bsx_1}{\norm{\bsx_1}},\qquad
\bsu_2=\frac{\bsy_1}{\norm{\bsy_1}}\ \text{if }\bsy_1\neq 0,\qquad
\bsu_3=\frac{\bsx_2}{\norm{\bsx_2}},\qquad
\bsu_4=\frac{\bsy_2}{\norm{\bsy_2}}\ \text{if }\bsy_2\neq 0.
$$
They are orthonormal in $\bbR^4$. Extend them to an orthonormal basis of $\bbR^4$. Let $\bsO\in \rO(4)$ be the orthogonal matrix that maps $\bsu_k\mapsto \bse_k$, where $k=1,2,3,4$, in the order indicated; if some $\bsy_j=0$, we simply skip that vector and fill the corresponding $\bse$-vector with an arbitrary vector from the orthogonal complement. Then $\bsO$ is real orthogonal.
\end{itemize}
Applying $\bsO$ to $\bsv_j=\bsx_j+\mathrm i \bsy_j$ gives
$$
\bsO\bsv_1=\bsO\bsx_1+\mathrm i \bsO\bsy_1
=\norm{\bsx_1}\psi_1+\mathrm i \norm{\bsy_1}\psi_2
=\cos(\theta_1)\psi_1+\mathrm i\sin(\theta_1)\psi_2,
$$
and similarly
$\bsO\bsv_2=\cos(\theta_2)\psi_3+\mathrm i\sin(\theta_2)\psi_4$. Therefore
$$
\bsO\cV=\operatorname{span}\Set{\cos(\theta_1) \psi_1+\mathrm i\sin(\theta_1) \psi_2,\
\cos(\theta_2) \psi_3+\mathrm i\sin(\theta_2) \psi_4},
$$
which is the desired Eq.~\eqref{appeq:0}. The relation $s_j=\cos (2\theta_j)$ was imposed. Since $\theta_j\in[0,\frac\pi4]$, the lemma is proved.
\end{proof}

We prove Proposition~\ref{prop:aabb} in full detail. The proof has three parts:
\begin{enumerate}[(a)]
\item compute the characteristic polynomial of $\Pi^\PT$;
\item derive the separability condition for $\rho=b\I+(a-b)\Pi$;
\item compute the probability $\Psep(a,a,b,b)$ using the known distribution of the transmission eigenvalues.
\end{enumerate}

\begin{proof}[Proof of Proposition~\ref{prop:aabb}]
\begin{itemize}
\item \textbf{Characteristic polynomial of $\Pi^\PT$.} Let $\cV\subset\bbC^4$ be a two-dimensional subspace, and let $\Pi$ be the orthogonal projector onto $\cV$. Choose an orthonormal basis $\set{\bsv_1,\bsv_2}$ of $\cV$. Thus $\Pi=\proj{\bsv_1}+\proj{\bsv_2}$. By Lemma~\ref{applem:I1}, after applying a real orthogonal transformation $\bsO\in \rO(4)$ in the magic basis, we may assume
$$
\bsv_1=\cos(\theta_1)\psi_1+\mathrm i\sin(\theta_1)\psi_2,\qquad
\bsv_2=\cos(\theta_2)\psi_3+\mathrm i\sin(\theta_2)\psi_4,
$$
with $\theta_1,\theta_2\in[0,\frac\pi4]$, and $s_j=\cos(2\theta_j)$, where $j=1,2$.  The matrix $(\bsv_j^\t\bsv_k)$ has singular values $s_1,s_2$. In the standard basis $\ket{00},\ket{01},\ket{10},\ket{11}$, the magic-basis vectors $\psi_1,\psi_2,\psi_3,\psi_4$ are given by
\begin{eqnarray*}
\psi_1=\frac{\ket{00}+\ket{11}}{\sqrt2},\quad
\psi_2=\frac{\mathrm i(\ket{01}+\ket{10})}{\sqrt2},\quad
\psi_3=\frac{\ket{01}-\ket{10}}{\sqrt2},\quad
\psi_4=\frac{\mathrm i(\ket{00}-\ket{11})}{\sqrt2}.
\end{eqnarray*}
A direct substitution gives
$$
\bsv_1=\frac1{\sqrt2}
\begin{pmatrix}
\cos(\theta_1)\\
-\sin(\theta_1)\\
-\sin(\theta_1)\\
\cos(\theta_1)
\end{pmatrix},
\qquad
\bsv_2=\frac1{\sqrt2}
\begin{pmatrix}
-\sin(\theta_2)\\
\cos(\theta_2)\\
-\cos(\theta_2)\\
\sin(\theta_2)
\end{pmatrix}.
$$
Form the projector $\Pi=\proj{\bsv_1}+\proj{\bsv_2}$. In the standard basis, $\Pi$ is a $4\times4$ real symmetric matrix. Its partial transpose with respect to the second qubit, $\Pi^\PT$, is obtained by swapping the second qubit indices:
$(\Pi^\PT)_{ij,kl}=\Pi_{il,kj}$. Carrying out this computation explicitly yields the $4\times4$ matrix
$$
\bsM=\Pi^\PT=
\begin{pmatrix}
a&c&d&e\\
c&b&f&g\\
d&f&b&h\\
e&g&h&a
\end{pmatrix},
$$
where
$$
\begin{aligned}
a&=\frac{\cos^2\theta_1+\sin^2\theta_2}{2},&
b&=\frac{\sin^2\theta_1+\cos^2\theta_2}{2},\\
c&=\frac{-\cos\theta_1\sin\theta_1-\sin\theta_2\cos\theta_2}{2},&
d&=\frac{-\cos\theta_1\sin\theta_1+\sin\theta_2\cos\theta_2}{2},\\
e&=\frac{\sin^2\theta_1-\cos^2\theta_2}{2},&
f&=\frac{\cos^2\theta_1-\sin^2\theta_2}{2},\\
g&=\frac{-\sin\theta_1\cos\theta_1+\cos\theta_2\sin\theta_2}{2},&
h&=\frac{-\sin\theta_1\cos\theta_1-\cos\theta_2\sin\theta_2}{2}.
\end{aligned}
$$
A direct computation of the determinant $\det(\lambda \I-\bsM)$ gives
$\det(\lambda \I-\bsM)=(\lambda^2-\lambda)^2-m^2$,
where
$$
m=\frac14(\cos^2 (2\theta_1)-\cos^2 (2\theta_2))
=\frac14(s_1^2-s_2^2).
$$
Hence the eigenvalues of $\Pi^\PT$ are $\lambda_\pm=\frac{1\pm\sqrt{1+4m}}2$. Since $4m=s_1^2-s_2^2$, the smallest eigenvalue is
\begin{eqnarray}\label{appeq:mineig}
\lambda_{\min}(\Pi^\PT)
=\frac12\Pa{1-\sqrt{1+s_1^2-s_2^2}}.
\end{eqnarray}
This proves the first assertion.
\item \textbf{Separability condition for $\rho=b\I+(a-b)\Pi$.} Let $a>b>0$ and set $\rho=b\I+(a-b)\Pi$. Its partial transpose is
$\rho^\PT=b\I+(a-b)\Pi^\PT$. The eigenvalues of $\rho^\PT$ are $b+(a-b)\lambda$, where $\lambda$ runs over the eigenvalues of $\Pi^\PT$. The state $\rho$ is separable if and only if $\rho^\PT\succeq\zero$, i.e. all these eigenvalues are nonnegative. The smallest one corresponds to $\lambda_{\min}(\Pi^\PT)$: $b+(a-b)\lambda_{\min}(\Pi^\PT)\geqslant0$.
Using Eq.~\eqref{appeq:mineig}, this is $b+(a-b)\frac12\Pa{1-\sqrt{1+s_1^2-s_2^2}}\geqslant0$. Rearranging gives
$\sqrt{1+s_1^2-s_2^2}\leqslant\frac{a+b}{a-b}$. Squaring both sides yields
$1+s_1^2-s_2^2\leqslant\Pa{\frac{a+b}{a-b}}^2$, hence
\begin{eqnarray}\label{appeq:differenced}
s_1^2-s_2^2\leqslant \frac{(a+b)^2-(a-b)^2}{(a-b)^2}=\frac{4ab}{(a-b)^2}=:d.
\end{eqnarray}
Thus $\rho$ is separable iff $s_1^2-s_2^2\leqslant d$. If $d\geqslant1$, then Eq.~\eqref{appeq:differenced} is automatically satisfied because $s_1,s_2\in[0,1]$ and $s_1\geqslant s_2$ imply $s_1^2-s_2^2\leqslant1$. In that case $\Psep=1$, which is the absolutely separable region.
\item \textbf{Probability$\Psep(a,a,b,b)$.} It remains to compute
$$
\Psep(a,a,b,b)=\Pr\Set{s_1^2-s_2^2\leqslant d} = 1- \Pr\Set{s_1^2-s_2^2> d}.
$$
The numbers $T_j=1-s_j^2$, where $j=1,2$, are the transmission eigenvalues of a random symmetric unitary scattering matrix with two channels on each side. Their joint density on $[0,1]^2$ is known to be proportional to $\frac{\abs{T_1-T_2}}{\sqrt{T_1T_2}}$. After normalizing, this density is
$$
p(T_1,T_2)=\frac34 \frac{\abs{T_1-T_2}}{\sqrt{T_1T_2}}.
$$
Set $T_j=u_j^2$, so that $u_j\in[0,1]$. Then $\dif T_j=2u_j\dif u_j$ and $p(u_1,u_2)=3\abs{u_1^2-u_2^2}$. Now
$$
s_1^2-s_2^2=(1-T_1)-(1-T_2)=T_2-T_1=u_2^2-u_1^2.
$$
Hence $\Pr\Set{s_1^2-s_2^2>d}=\Pr\Set{\Abs{u_1^2-u_2^2}>d}$. Since the density is symmetric in $u_1,u_2$,
\begin{eqnarray*}
\Pr\Set{\Abs{u_1^2-u_2^2}>d}=6\int^1_{\sqrt d}\dif u_1
\int^{\sqrt{u_1^2-d}}_0\dif u_2(u_1^2-u_2^2).
\end{eqnarray*}
Evaluate the inner integral:
$$
\int_0^{\sqrt{u_1^2-d}}(u_1^2-u_2^2)\dif u_2
=u_1^2\sqrt{u_1^2-d}-\frac{(u_1^2-d)^{\frac32}}3.
$$
Thus
$$
\Pr\Set{s_1^2-s_2^2>d}=6\int^1_{\sqrt d}
\Br{u_1^2\sqrt{u_1^2-d}-\frac{(u_1^2-d)^{\frac32}}3}\dif u_1.
$$
This integral is elementary. Substituting $u_1=\sqrt w$ gives
$$
\Pr\Set{s_1^2-s_2^2>d}=\frac{2+d}{2}\sqrt{1-d}-\frac32d^2\tanh^{-1}\Pa{\sqrt{1-d}},
\qquad 0\leqslant d<1.
$$
Therefore
$$
\Psep(a,a,b,b)=1-\Pr\Set{s_1^2-s_2^2>d}=1-\frac{2+d}{2}\sqrt{1-d}
+\frac32d^2\tanh^{-1}\Pa{\sqrt{1-d}},
$$
for $d<1$, and $\Psep=1$ for $d\geqslant1$. This is exactly Eq.~\eqref{eq:aabb}.\qedhere
\end{itemize}
\end{proof}

%===========================================================%

\section{Equivalence of the two forms of Theorem~\ref{thm:general}}
\label{app:equivalence}
%===========================================================%

We prove the equivalence of the two forms of Theorem~\ref{thm:general}. The key is the standard decomposition of the chosen real root into the average of the two roots plus half their difference. Throughout, fix a pair partition $\sigma=(ij|kl)\in\frak P$, with
\begin{eqnarray}
x_\sigma=\lambda_i-\lambda_j, \quad \Delta_\sigma=x^2-4\lambda_k\lambda_l, \quad s_\sigma=\sqrt{\Delta_\sigma},
\end{eqnarray}
denote $h(u,v)=\frac12\log\Abs{\frac{u+v}{u-v}}$ and let $\tau_\pm=\frac{x_\sigma \pm s_\sigma}2$ be the two roots of $\tau^2-x_\sigma \tau+\lambda_k\lambda_l=0$. Thus $\tau_++\tau_-=x_\sigma$ and $\tau_+\tau_-=\lambda_k\lambda_l$.
\begin{itemize}
\item When $\Delta_\sigma<0$, the roots are complex conjugates and we choose $\tau_\sigma=\tau_+$ with positive imaginary part.
\item When $\Delta_\sigma>0$, both roots are real and we choose $\tau_\sigma=\tau_+$ (the larger root).
\end{itemize}
Define, for $\tau\in\bbC$,
\begin{eqnarray*}
f_\sigma(\tau) = \sC_1 \log\abs{\tau} +2\sC_2\Re(\tau) + \sC_3\log\Abs{\frac{\tau-\lambda_k}{\tau-\lambda_l}}+\sC_4\log\Abs{\frac{\tau+\lambda_k}{\tau+\lambda_l}}.
\end{eqnarray*}
Then Eq.~\eqref{eq:rank4} reads
\begin{eqnarray}\label{eq:rank4b}
\Psep(\Lambda)=\frac{26}{15} + \frac1{[V_4(\bdlambda)]^2}\sum_{\sigma\in\frak P}f_\sigma(\tau_\sigma).
\end{eqnarray}
\begin{itemize}
\item For $\Delta_\sigma>0$, we have
\begin{eqnarray*}
f_\sigma(\tau_+) = \frac{f_\sigma(\tau_+)+f_\sigma(\tau_-)}2 + \frac{f_\sigma(\tau_+)-f_\sigma(\tau_-)}2.
\end{eqnarray*}
\item For $\Delta_\sigma<0$, the two roots are conjugates, $\bar \tau_+=\tau_-$ and
$f_\sigma(\tau_-)=f_\sigma(\bar \tau_+)=f_\sigma( \tau_+)$, so the antisymmetric half $\frac{f_\sigma(\tau_+)-f_\sigma(\tau_-)}2$ vanishes and the same decomposition remains valid with the second term set to zero:
\begin{eqnarray*}
f_\sigma(\tau_+) = \frac{f_\sigma(\tau_+)+f_\sigma(\tau_-)}2.
\end{eqnarray*}
\end{itemize}
\begin{enumerate}[(i)]
\item \textbf{The symmetric half.} We compute the symmetric half
$\frac12[f_\sigma(\tau_+)+f_\sigma(\tau_-)]$. Using $\tau_++\tau_-=x_\sigma$ and $\tau_+\tau_-=\lambda_k\lambda_l$, we get
\begin{eqnarray*}
\log\abs{\tau_+}+\log\abs{\tau_-}&=&\log\abs{\tau_+\tau_-}=\log(\lambda_k\lambda_l),\\
\Re(\tau_+) + \Re(\tau_-) &=& (\Re(\tau_+) + \Re(\tau_-)) = x_\sigma.
\end{eqnarray*}
For the $\sC_3$-term, the identities
\begin{eqnarray*}
(\tau_+-\lambda_k)(\tau_--\lambda_k)&=&\lambda_k(\lambda_k+\lambda_l-x_\sigma),\\
(\tau_+-\lambda_l)(\tau_--\lambda_l)&=&\lambda_l(\lambda_k+\lambda_l-x_\sigma),
\end{eqnarray*}
give
\begin{eqnarray*}
\log\Abs{
\frac{(\tau_+-\lambda_k)(\tau_--\lambda_k)}
{(\tau_+-\lambda_l)(\tau_--\lambda_l)}}=\log\Pa{\frac{\lambda_k}{\lambda_l}}.
\end{eqnarray*}
Likewise, for the $\sC_4$-term,
\begin{eqnarray*}
(\tau_++\lambda_k)(\tau_-+\lambda_k)&=&\lambda_k(\lambda_k+\lambda_l+x_\sigma),\\
(\tau_++\lambda_l)(\tau_-+\lambda_l)&=&\lambda_l(\lambda_k+\lambda_l+x_\sigma),
\end{eqnarray*}
so
\begin{eqnarray*}
\log\Abs{
\frac{(\tau_++\lambda_k)(\tau_-+\lambda_k)}
{(\tau_++\lambda_l)(\tau_-+\lambda_l)}}=\log\Pa{\frac{\lambda_k}{\lambda_l}}.
\end{eqnarray*}
Therefore
\begin{eqnarray*}
f_\sigma(\tau_+)+f_\sigma(\tau_-)&=& \sC_1\Pa{\log\abs{\tau_+}+\log\abs{\tau_-}} + 2\sC_2\Pa{\Re(\tau_+)+\Re(\tau_-)}\\
&& + \sC_3\Pa{\log\Abs{\frac{\tau_+-\lambda_k}{\tau_+-\lambda_l}} + \log\Abs{\frac{\tau_--\lambda_k}{\tau_--\lambda_l}}}\\
&&+ \sC_4\Pa{\log\Abs{\frac{\tau_++\lambda_k}{\tau_++\lambda_l}} + \log\Abs{\frac{\tau_-+\lambda_k}{\tau_-+\lambda_l}}}\\
&=& \sC_1\log(\lambda_k\lambda_l) +2 \sC_2 x_\sigma + (\sC_3+\sC_4)\log\Pa{\frac{\lambda_k}{\lambda_l}},
\end{eqnarray*}
implying that
$$
\frac12\Br{f_\sigma(\tau_+)+f_\sigma(\tau_-)}=g_\sigma,
$$
where $g_\sigma$ is precisely the expression obtained from $f_\sigma(\tau)$ when the roots are complex.
The polynomial identities proved in Appendix~\ref{app:certs} show that
$$
\sum_{\sigma\in\frak P} \frac{f_\sigma(\tau_+)+f_\sigma(\tau_-)}2=\sum_{\sigma\in\frak P}g_\sigma=[V_4(\bdlambda)]^2\Pa{1-\frac{26}{15}}.
$$
Thus the symmetric part of the sum in Eq.~\eqref{eq:rank4b} contributes $1-\frac{26}{15}$, cancelling the constant $26/15$ and producing the base value $1$. Indeed, $\Delta_\sigma=x^2_\sigma-4\lambda_k\lambda_l<0$,
$$
\tau_\pm = \frac{x_\sigma\pm \mathrm{i}\sqrt{-\Delta_\sigma}}2,
$$
For complex roots, we have $\abs{\tau_\pm}^2=\lambda_k\lambda_l$ and $\Re(\tau_\pm)=\frac{x_\sigma}2$,
$$
\Abs{\tau_\pm -\lambda_k}^2=\lambda_k(\lambda_k+\lambda_l\pm x_\sigma),\quad \Abs{\tau_\pm -\lambda_l}^2=\lambda_l(\lambda_k+\lambda_l\pm x_\sigma).
$$
Hence, for $\tau=\tau_+=\tau_\sigma$,
\begin{eqnarray*}
f_\sigma(\tau) &=& \sC_1\log\abs{\tau} +2\sC_2\Re(\tau) + \sC_3\log\Abs{\frac{\tau-\lambda_k}{\tau-\lambda_l}}+\sC_4\log\Abs{\frac{\tau+\lambda_k}{\tau+\lambda_l}}\\
&=& \frac12\sC_1 \log(\lambda_k\lambda_l)+\sC_2(\lambda_i-\lambda_j)+\frac12(\sC_3-\sC_4)\log\frac{\lambda_k}{\lambda_l}=g_\sigma(\bdlambda),
\end{eqnarray*}
where $g_\sigma(\bdlambda)$ denotes $g_\sigma(R,S,P,Q)$ evaluated at $(R,S,P,Q)=(\lambda_i,\lambda_j,\lambda_k,\lambda_l)$ corresponding to $\sigma=(ij|kl)$ for
\begin{eqnarray*}
g_\sigma(R,S,P,Q)&=&\frac12\sC_1(R,S,P,Q)\log(PQ)+ \sC_2(R,S,P,Q)(R-S)\\
&&+\frac{\sC_3(R,S,P,Q)+\sC_4(R,S,P,Q)}2 \log\Pa{\frac PQ}.
\end{eqnarray*}
Based on this observation, we get that
\begin{eqnarray*}
\sum_{\sigma\in\Xi}g_\sigma(\bdlambda)=\sum^4_{i=1}F_i(\bdlambda)\log\lambda_i + \sR(\bdlambda),
\end{eqnarray*}
where $F_i(\bdlambda)$ and $\sR$ are homogeneous polynomials in $\bdlambda=(\lambda_1,\lambda_2,\lambda_3,\lambda_4)$ of degree $12$. The polynomials $F_i$ are the coefficients of the logarithms. Substituting the definitions of $\sC_i(i=1,2,3,4)$ and expanding in the monomial basis, one obtains the following exact identities: $F_i(\bdlambda)\equiv0$ for all $i=1,2,3,4$. For example, the coefficient of $\log\lambda_1$ receives contributions from the three pair partitions in which $\lambda_1$ belongs to the complementary pair $\set{k,l}$, namely $(23|14),(24|13)$, and $(34|12)$. Summing those contributions and using the explicit expressions for $\sC_i(i=1,3,4)$ gives a polynomial that reduces to zero after cancellation of all monomials. The other coefficients vanish for the same reason by symmetry. It remains to compute the rational part $\sR(\bdlambda)$. Again substituting the definitions of $\sC_2$ and expanding, one finds
$$
\sR(\bdlambda)=-\frac{11}{15}[V_4(\bdlambda)]^2,
$$
implying that
\begin{eqnarray*}
\sum_{\sigma\in\Xi}g_\sigma(\bdlambda)=\sR(\bdlambda)=-\frac{11}{15}[V_4(\bdlambda)]^2 = \Pa{1-\frac{26}{15}}[V_4(\bdlambda)]^2.
\end{eqnarray*}
Note that the above identity can also be checked by the symbolic function of \textsc{Mathematica} using the definitions of $\sC_k(k=1,2,3,4)$ and $g_\sigma$.
\item \textbf{The antisymmetric half.} For $\Delta_\sigma>0$, we now compute
$$
\frac12\Br{f_\sigma(\tau_+)-f_\sigma(\tau_-)}.
$$
For the $\sC_1$-term:
\begin{eqnarray*}
\log\abs{\tau_+}-\log\abs{\tau_-}=\log\Abs{\frac{\tau_+}{\tau_-}}=2 h(s_\sigma,x_\sigma),
\end{eqnarray*}
where
$$
h(s_\sigma,x_\sigma)=\frac12\log\Abs{\frac{s_\sigma+x_\sigma}{s_\sigma-x_\sigma}}=\frac12\log\Abs{\frac{\tau_+}{\tau_-}}.
$$

For the $\sC_2$-term:
\begin{eqnarray*}
\tau_+-\tau_-=2 s_\sigma.
\end{eqnarray*}

For the $\sC_3$-term:
\begin{eqnarray*}
\log\Abs{
\frac{(\tau_+-\lambda_k)(\tau_--\lambda_l)}
{(\tau_+-\lambda_l)(\tau_--\lambda_k)}} &=& \log\Abs{
\frac{\tau_+-\lambda_k}
{\tau_--\lambda_k}} - \log\Abs{
\frac{\tau_+-\lambda_l}{\tau_--\lambda_l}
} \\
&=& 2h(s_\sigma,x_\sigma-2\lambda_k) - 2h(s_\sigma,x_\sigma-2\lambda_l).
\end{eqnarray*}
where
\begin{eqnarray*}
h(s_\sigma,x_\sigma-2\lambda_k)&=&\frac12\log\Abs{\frac{s_\sigma+x_\sigma-2\lambda_k}{s_\sigma-x_\sigma+2\lambda_k}}
=
\frac12\log\Abs{\frac{\tau_+-\lambda_k}{\tau_--\lambda_k}},\\
h(s_\sigma,x_\sigma-2\lambda_l)&=&\frac12\log\Abs{\frac{\tau_+-\lambda_l}{\tau_--\lambda_l}}.
\end{eqnarray*}

For the $\sC_4$-term, the same computation with $+\lambda_k,+\lambda_l$ gives
\begin{eqnarray*}
h(s_\sigma,x_\sigma+2\lambda_k)-h(s_\sigma,x_\sigma+2\lambda_l)
=
\frac12\log\Abs{
\frac{(\tau_++\lambda_k)(\tau_-+\lambda_l)}
{(\tau_++\lambda_l)(\tau_-+\lambda_k)}},
\end{eqnarray*}
which is the $\sC_4$-term. Therefore
\begin{eqnarray*}
f_\sigma(\tau_+)-f_\sigma(\tau_-)&=& \sC_1\Pa{\log\abs{\tau_+}-\log\abs{\tau_-}} + 2\sC_2\Pa{\Re(\tau_+)-\Re(\tau_-)}\\
&& + \sC_3\Pa{\log\Abs{\frac{\tau_+-\lambda_k}{\tau_+-\lambda_l}} - \log\Abs{\frac{\tau_--\lambda_k}{\tau_--\lambda_l}}}\\
&&+ \sC_4\Pa{\log\Abs{\frac{\tau_++\lambda_k}{\tau_++\lambda_l}} - \log\Abs{\frac{\tau_-+\lambda_k}{\tau_-+\lambda_l}}}\\
&=&2 \sC_1 h(s_\sigma,x_\sigma) +2 \sC_2 s_\sigma +2 \sC_3[h(s_\sigma,x_\sigma-2\lambda_k)-h(s_\sigma,x_\sigma-2\lambda_l)] \\
&&+  2\sC_4[h(s_\sigma,x_\sigma+2\lambda_k)-h(s_\sigma,x_\sigma+2\lambda_l)]
\end{eqnarray*}
implying that
\begin{eqnarray*}
\frac12\Br{f_\sigma(\tau_+)-f_\sigma(\tau_-)} &=& \sC_1 h(s_\sigma,x_\sigma) + \sC_2 s_\sigma + \sC_3\Br{h(s_\sigma,x_\sigma-2\lambda_k)-h(s_\sigma,x_\sigma-2\lambda_l)}\\
&&+\sC_4\Br{h(s_\sigma,x_\sigma+2\lambda_k)-h(s_\sigma,x_\sigma+2\lambda_l)}.
\end{eqnarray*}
The right-hand side of the above equation is exactly $[V_4(\bdlambda)]^2 J_\sigma(\bdlambda)$, where $J_\sigma$ is defined in Eq.~\eqref{eq:J4}. Indeed, Eq.~\eqref{eq:J4} states
\begin{eqnarray*}
J_\sigma(\bdlambda)=\sum_{\sigma\in\frak P} \frac12\Br{f_\sigma(\tau_+)-f_\sigma(\tau_-)}=\frac{1}{[V_4(\bdlambda)]^2}(\sC_1 h(s_\sigma,x_\sigma) + \sC_2 s_\sigma + \sC_3[\cdots]  + \sC_4[\cdots]).
\end{eqnarray*}
\end{enumerate}
In summary,
\begin{eqnarray*}
&&\Psep(\Lambda) =\frac{26}{15} + \frac1{[V_4(\bdlambda)]^2}\sum_{\sigma\in\frak P}f_\sigma(\tau_\sigma)\\
&&=  \frac{26}{15} + \frac1{[V_4(\bdlambda)]^2}\sum_{\sigma\in\frak P}\frac{f_\sigma(\tau_+) + f_\sigma(\tau_-)}2 + \frac1{[V_4(\bdlambda)]^2}\sum_{\sigma\in\frak P}\frac{f_\sigma(\tau_+) - f_\sigma(\tau_-)}2\\
&&= \frac{26}{15} +  \frac1{[V_4(\bdlambda)]^2}[V_4(\bdlambda)]^2\sum_{\sigma\in\frak P}g_\sigma +  \frac1{[V_4(\bdlambda)]^2}\sum_{\sigma\in\frak P:\Delta_\sigma>0}\frac{f_\sigma(\tau_+) - f_\sigma(\tau_-)}2\\
&&= \frac{26}{15}+ \Pa{1-\frac{26}{15}} + \sum_{\sigma\in\frak P:\Delta_\sigma>0} J_\sigma(\Lambda)\\
&&=1+\sum_{\sigma\in\frak P:\Delta_\sigma>0} J_\sigma(\Lambda). \qed
\end{eqnarray*}

%===================================================%

\section{Analytic lemmas for the proof of Theorem~\ref{thm:general}}\label{app:hciz}
%===================================================%

\subsection{Integrability of the jump}\label{app:hciz-integrability}

The integrand of~\eqref{eq:jump-formula} is bounded on $(0,1)$:
\begin{itemize}
\item near $y=0$ it vanishes, since $N_{\bsb}(0)=b_0>0$;
\item near $y=1$ it vanishes if $\lambda_1<\lambda_2+\lambda_3+\lambda_4$, since $N_{\bsb}(1)=\sum_i\lambda_i-2b_3>0$ for all $\bsb$;
\item if $\lambda_1>\lambda_2+\lambda_3+\lambda_4$, then near $y=1$ exactly the six permutations with $b_3=\lambda_1$ contribute, and by Lemma~\ref{lem:block} their sum is a polynomial with a zero of order five at $y=1$, divided by $y^4(1-y^2)^3$;
\item in the interior it is a piecewise rational function without poles (Lemma~\ref{lem:W}).
\end{itemize}
Along a shift line, $\lambda_1=\lambda_2+\lambda_3+\lambda_4$ holds for at most one value of $t$.

\subsection{Constancy along the shift}\label{app:hciz-constancy}

Let $\mu$ be the law of $-\mu_1(\bsU,\Lambda)$, so that $\Psep(\Lambda(t))=\mu((-\infty,t])$. On $(0,\infty)$, $\cG_\Lambda$ is, up to sign and orientation, the Stieltjes transform of $\mu$, since the other eigenvalues do not contribute there (Lemma~\ref{lem:jump}). By Appendix~\ref{app:hciz-constancy} its boundary values are finite at all but finitely many $t>0$. The singular part of a finite measure is concentrated where the imaginary part of its Stieltjes transform has infinite boundary values~\cite{Simon1995}, so on $(0,\infty)$ the measure $\mu$ can have atoms only at these finitely many points, and it has none, because $t\mapsto\Psep(\Lambda(t))$ is continuous (Appendix~\ref{app:hciz-continuity}). Hence $\Psep(\Lambda(t))$ is absolutely continuous on $(0,\infty)$, and its derivative is given by~\eqref{eq:jump-formula} almost everywhere. Each $J_\sigma(\Lambda(t))$ is continuous in $t$ and piecewise continuously differentiable with finitely many breakpoints: it vanishes where $\Delta_\sigma=0$, and at $x=u$ it contains $(u-x)^3\log|u-x|$. The function $f$ of Section~\ref{sec:conclusion} is therefore absolutely continuous with $f'=0$ almost everywhere, hence constant.

\subsection{Continuity in the spectrum}\label{app:hciz-continuity}

Note that, by~\eqref{eq:det-criterion},
$$
\Psep(\Lambda)=\Pr\Set{\bsU\in\rU(4):\det\Pa{\rho_{\bsU,\Lambda}^\PT}\geqslant0}.
$$
Let $\Lambda_n\to\Lambda_*$. For every $\bsU\in\rU(4)$,
$$
\det\Br{(\bsU\Lambda_n\bsU^\dagger)^\PT}\to\det\Br{(\bsU\Lambda_*\bsU^\dagger)^\PT},
$$
and the indicator converges wherever the limit is nonzero. The function $\bsU\mapsto\det\Br{(\bsU\Lambda_*\bsU^\dagger)^\PT}$ is real analytic on $\rU(4)$, so its zero set has Haar measure zero unless it vanishes identically. It does not vanish identically:
\begin{itemize}
\item for full-rank $\Lambda_*$, its value at $\bsU=\I$ is $\det(\Lambda)=\prod^4_{i=1}\lambda_i>0$;
\item for rank three, $\Lambda_*=(a,b,c,0)$, take the eigenvectors $\ket{01}, \ket{10}$, and $(-\sin\theta)\ket{00}+(\cos\theta)\ket{11}$ for $a,b$, and $c$, and the kernel vector $(\cos\theta)\ket{00}+(\sin\theta)\ket{11}$; then
$$
\det\Pa{\rho^\PT}=c^2\sin^2\theta\cos^2\theta \Pa{ab-c^2\sin^2\theta\cos^2\theta},
$$
which is nonzero for small $\theta\ne0$.
\end{itemize}
By dominated convergence, $\Psep(\Lambda_n)\to\Psep(\Lambda_*)$. Hence $\Psep$ is continuous on full-rank spectra and at every rank-three spectrum with $a,b,c>0$.

%===================================================%

\section{The third-order differential operator}\label{app:3rdDFO}
%===================================================%

\paragraph{Notations.}  With $\partial_{ij}=\partial/\partial\Theta_{ij}$, the determinant $\det(\partial_\Theta)$ of $3\times3$ matrix of derivatives is
interpreted as the third-order Cayley differential operator
\begin{eqnarray*}
\det(\partial_\Theta)=
\det\begin{pmatrix}
\partial_{\Theta_{11}}&\partial_{\Theta_{12}}&
\partial_{\Theta_{13}}\\
\partial_{\Theta_{21}}&\partial_{\Theta_{22}}&
\partial_{\Theta_{23}}\\
\partial_{\Theta_{31}}&\partial_{\Theta_{32}}&
\partial_{\Theta_{33}}
\end{pmatrix}.
\end{eqnarray*}
Expanding along the six permutations $\pi\in S_3$ of the column index,
\begin{eqnarray*}
\det(\partial_\Theta)&=&\sum_{\pi\in S_3} \sign(\pi)\partial_{1,\pi(1)}\partial_{2,\pi(2)}\partial_{3,\pi(3)} \\
&=&\partial_{11}\partial_{22}\partial_{33}
+\partial_{12}\partial_{23}\partial_{31}
+\partial_{13}\partial_{21}\partial_{32}\\
&&-\partial_{13}\partial_{22}\partial_{31}
-\partial_{12}\partial_{21}\partial_{33}
-\partial_{11}\partial_{23}\partial_{32},
\end{eqnarray*}
The six mixed third derivatives appearing here are the six slots that the spectral contraction below
sums over.

The notation $\ee_3(\bsb)$ for $\bsb=(b_0,b_1,b_2,b_3)$ is the 3rd elementary symmetric polynomial
$\ee_3(\bsb)=\prod_{0\leqslant i<j<k\leqslant 3}b_ib_jb_k$.

\paragraph{Construction and diagonalization of the unperturbed matrix.}

For $\ket{\bsv}:=\cos\phi\ket{00}+\sin\phi\ket{11}$, where $\phi\in(0,\tfrac\pi2)$, denote $y:=\tan\phi\in(0,1)$. Then $\cos\phi=\frac1{\sqrt{1+y^2}}$ and $\sin\phi=\frac y{\sqrt{1+y^2}}$, and the density matrix corresponding to $\ket{\bsv}$ is
$$
\rho = \proj{\bsv}=\frac1{1+y^2}
\begin{pmatrix}
1&0&0&y\\
0&0&0&0\\
0&0&0&0\\
y&0&0&y^2
\end{pmatrix}
$$
in the computational basis $\set{\ket{00},\ket{10},\ket{01},\ket{11}}$. Partial transposition with respect to the second subsystem exchanges the second ket and second bra index: $\out{m\mu}{n\nu}\mapsto \out{m\nu}{n\mu}$. Hence
$$
\out{00}{11}\mapsto \out{01}{10},\qquad \out{11}{00}\mapsto \out{10}{01}
$$
while the diagonal terms $\proj{00}$ and $\proj{11}$ are unchanged. Therefore
$$
\rho^\Gamma = \proj{\bsv}=\frac1{1+y^2}
\begin{pmatrix}
1&0&0&0\\
0&0&y&0\\
0&y&0&0\\
0&0&0&y^2
\end{pmatrix},\qquad \Omega(\zero)=r\rho^\Gamma=\frac r{1+y^2}\begin{pmatrix}
1&0&0&0\\
0&0&y&0\\
0&y&0&0\\
0&0&0&y^2
\end{pmatrix}
$$
the partial transpose with respect to either subsystem. Then the eigenvalues of $\Omega(\zero)$ are given by
\begin{eqnarray*}
\bdomega(\zero)=\frac r{1+y^2}(1,y,y^2,-y),\qquad 1>y>y^2>-y.
\end{eqnarray*}
For $\Omega(\Theta)=\Omega(\zero)+\sum^3_{i,j=1}\Theta_{ij}\bsE_{ij}$, where $\bsE_{ij}:=\frac14\sigma_i\ot\sigma_j$,  $\Omega(\Theta)$ is the perturbed version of $\Omega(\zero)$. Then the eigenvalues of $\Omega(\Theta)$ are given by
\begin{eqnarray*}
\bdomega(\Theta):=(\omega_0(\Theta),\omega_1(\Theta),\omega_2(\Theta),\omega_3(\Theta)),
\end{eqnarray*}
where $\omega_0(\Theta)>\omega_1(\Theta)>\omega_2(\Theta)>\omega_3(\Theta)$.
Let
\begin{eqnarray*}
F(\bdomega(\Theta))=\frac{\ee^{-\Inner{\bsb}{\bdomega(\Theta)}}}{V_4(\bdomega(\Theta))}=\ee^{-f(\bdomega)},\qquad f(\bdomega(\Theta))=\ln V_4(\bdomega(\Theta))+\Inner{\bsb}{\bdomega(\Theta)},
\end{eqnarray*}
where
\begin{eqnarray*}
V_4(\bdomega(\Theta)) = \prod_{0\leqslant i<j\leqslant 3}(\omega_i(\Theta)-\omega_j(\Theta))>0,\qquad \bsb\in\bbR^4_{\geqslant0}.
\end{eqnarray*}
\paragraph{Eigenvalue perturbation formulas.}

We carry out the calculation now:
$$
\det(\partial_\Theta)F(\bdomega(\Theta))
$$
for arbitrary $\Theta$. We assume throughout that the eigenvalues are distinct, so that $V_4(\bdomega(\Theta))>0$. The resulting formula applies on each regular spectral region and extends wherever the expression has a well-defined smooth continuation.

\paragraph{(1) Reduction to 3rd-order derivatives.} Let
$$
\bsA=\Omega(\Theta),\qquad \cG(\bsA)=F(\lambda_0(\bsA),\ldots,\lambda_3(\bsA)).
$$
Since $\Omega(\Theta)$ is affine in $\Theta$, we have
\begin{eqnarray*}
\frac{\partial^3\cG(\bsA)}{\partial_{\Theta_{1i}}\partial_{\Theta_{2j}}\partial_{\Theta_{3k}}}=\rD^3\cG(\bsA)[\bsE_{1i},\bsE_{2j},\bsE_{3k}].
\end{eqnarray*}
Consequently,
\begin{eqnarray}\label{eq:detDG}
\det(\partial_{\Theta})\cG(\bsA)=\sum_{\pi\in S_3}\sign(\pi)\rD^3\cG(\bsA)[\bsE_{1\pi(1)},\bsE_{2\pi(2)},\bsE_{3\pi(3)}],
\end{eqnarray}
where $S_3$ denotes the permutation group of three elements. We now calculate the third-order Fr\'{e}chet derivative explicitly in terms of the eigenvalues and eigenvectors of $\bsA$.

\paragraph{(2) Derivatives of the eigenvalues.}  Suppose $\bsA$ has four distinct eigenvalues $\lambda_k(k=0,1,2,3)$, $\lambda_0>\lambda_1>\lambda_2>\lambda_3$, with normalized eigenvectors $\ket{\bsv_k}$: $\bsA\ket{\bsv_k}=\lambda_k\ket{\bsv_k}$. For any Hermitian perturbation $\bsH$, introduce
$$
H_{ij}=\Innerm{\bsv_i}{\bsH}{\bsv_j},\qquad d_{ij}=\lambda_i-\lambda_j.
$$
Consider the one-parameter family $\bsA(\varepsilon)=\bsA+\varepsilon\bsH$ and expand
\begin{eqnarray*}
\lambda_k(\varepsilon)&=& \lambda_k + \varepsilon\lambda^{(1)}_k + \varepsilon^2\lambda^{(2)}_k+ \varepsilon^3\lambda^{(3)}_k+\cdots,\\
\ket{\bsv_k(\varepsilon)}&=& \ket{\bsv_k} +  \varepsilon\ket{\bsu^{(1)}_k} +  \varepsilon^2\ket{\bsu^{(2)}_k} +   \varepsilon^3\ket{\bsu^{(3)}_k}+\cdots,
\end{eqnarray*}
with the intermediate normalization $\Inner{\bsv_k}{\bsu^{(n)}_k}=0$ for all $n$. Inserting into
$$
\bsA(\varepsilon)\ket{\bsv_k(\varepsilon)}=\lambda_k(\varepsilon)\ket{\bsv_k(\varepsilon)}
$$
and collecting powers of $\varepsilon$ gives the Rayleigh-Schr\"{o}dinger hierarchy:
\begin{eqnarray*}
\bsA(\varepsilon)\ket{\bsv_k(\varepsilon)}&=&(\bsA+\varepsilon\bsH)\Pa{ \ket{\bsv_k} +  \varepsilon\ket{\bsu^{(1)}_k} +  \varepsilon^2\ket{\bsu^{(2)}_k} +   \varepsilon^3\ket{\bsu^{(3)}_k}+\cdots}\\
&=& \bsA\ket{\bsv_k} + \varepsilon^1\Pa{\bsA\ket{\bsu^{(1)}_k}+\bsH\ket{\bsv_k}} + \varepsilon^2\Pa{\bsA\ket{\bsu^{(2)}_k} + \bsH\ket{\bsu^{(1)}_k}}\\
&&+ \varepsilon^3\Pa{\bsA\ket{\bsu^{(3)}_k}+\bsH\ket{\bsu^{(2)}_k}} + O(\varepsilon^4),\\
\lambda_k(\varepsilon)\ket{\bsv_k(\varepsilon)}&=& \Pa{ \lambda_k + \varepsilon\lambda^{(1)}_k + \varepsilon^2\lambda^{(2)}_k+ \varepsilon^3\lambda^{(3)}_k+\cdots}\Pa{ \ket{\bsv_k} +  \varepsilon\ket{\bsu^{(1)}_k} +  \varepsilon^2\ket{\bsu^{(2)}_k} +   \varepsilon^3\ket{\bsu^{(3)}_k}+\cdots}\\
&=& \lambda_k\ket{\bsv_k} + \varepsilon^1\Pa{\lambda_k\ket{\bsu^{(1)}_k} + \lambda^{(1)}_k \ket{\bsv_k}} + \varepsilon^2\Pa{\lambda_k\ket{\bsu^{(2)}_k} + \lambda^{(1)}_k\ket{\bsu^{(1)}_k} + \lambda^{(2)}_k\ket{\bsv_k}} \\
&&+\varepsilon^3\Pa{\lambda_k\ket{\bsu^{(3)}_k} + \lambda^{(1)}_k\ket{\bsu^{(2)}_k} + \lambda^{(2)}_k\ket{\bsu^{(1)}_k} +  \lambda^{(3)}_k\ket{\bsv_k}}+ O(\varepsilon^4)
\end{eqnarray*}

\paragraph{First order:} Order $\varepsilon^1$: $\bsA\ket{\bsu^{(1)}_k}+\bsH\ket{\bsv_k}=\lambda_k\ket{\bsu^{(1)}_k} + \lambda^{(1)}_k \ket{\bsv_k}$, i.e.,
\begin{eqnarray*}
(\bsA-\lambda_k\I)\ket{\bsu^{(1)}_k} =(\lambda^{(1)}_k\I-\bsH) \ket{\bsv_k}.
\end{eqnarray*}
\begin{itemize}
\item Projecting onto $\bra{\bsv_k}$ and using $\bra{\bsv_k}\bsA=\lambda_k\bra{\bsv_k}$ yields
\begin{eqnarray*}
\lambda^{(1)}_k=\Innerm{\bsv_k}{\bsH}{\bsv_k} = H_{kk}.
\end{eqnarray*}
Let $\Pi_k=\proj{\bsv_k}$. Then denote
\begin{eqnarray*}
\sL_k(\bsH) = \Tr{\proj{\bsv_k}\bsH}= H_{kk}.
\end{eqnarray*}
\item Projecting onto $\bra{\bsv_i}(i\neq k)$, gives
\begin{eqnarray*}
(\lambda_i-\lambda_k)\Inner{\bsv_i}{\bsu^{(1)}_k} = \lambda^{(1)}_k\Inner{\bsv_i}{\bsv_k} - \Innerm{\bsv_i}{\bsH}{\bsv_k}= -H_{ik}\implies
\Inner{\bsv_i}{\bsu^{(1)}_k}  = -\frac{H_{ik}}{d_{ik}}
\end{eqnarray*}
\end{itemize}

\paragraph{Second order:} Order $\varepsilon^2$:
$$
\bsA\ket{\bsu^{(2)}_k} + \bsH\ket{\bsu^{(1)}_k} = \lambda_k\ket{\bsu^{(2)}_k} + \lambda^{(1)}_k\ket{\bsu^{(1)}_k} + \lambda^{(2)}_k\ket{\bsv_k}
$$
\begin{itemize}
\item Projecting the order-$\varepsilon^2$ equation onto $\bra{\bsv_k}$:
\begin{eqnarray*}
\lambda^{(2)}_k(\bsH)&=&\Innerm{\bsv_k}{\bsH}{\bsu^{(1)}_k} = \Innerm{\bsv_k}{\bsH\sum_{i\in\hat k}\proj{\bsv_i}}{\bsu^{(1)}_k} \\
&=& \sum_{i\in\hat k} \Innerm{\bsv_k}{\bsH}{\bsv_i}\Inner{\bsv_i}{\bsu^{(1)}_k} =-\sum_{i\in\hat k}  \frac{H_{ki}H_{ik}}{d_{ik}}.
\end{eqnarray*}
Consider the perturbation of two parameters $s,t$:  $\bsA(s,t)=\bsA+s\bsH+t\bsK$. Denote $\bsX=s\bsH+t\bsK$. Now
$$
\lambda^{(2)}_k(\bsX) =- \sum_{i\in\hat k} \frac{X_{ki}X_{ik}}{d_{ik}}.
$$
Then
$$
X_{ki}X_{ik} = s^2H_{ki}H_{ik} + st\Pa{H_{ki}K_{ik}+K_{ki}H_{ik}} + t^2K_{ki}K_{ik}.
$$
Thus
\begin{eqnarray*}
\sQ_k(\bsH,\bsK) = - \sum_{i\in\hat k}\frac{H_{ik}K_{ki}+K_{ik}H_{ki}}{d_{ik}}.
\end{eqnarray*}
Note that
$$
(\bsA-\lambda_k)\ket{\bsu^{(2)}_k}  = \lambda^{(1)}_k\ket{\bsu^{(1)}_k} - \bsH\ket{\bsu^{(1)}_k}+ \lambda^{(2)}_k\ket{\bsv_k}.
$$
\item Projecting onto $\bra{\bsv_i}(i\neq k)$, gives
\begin{eqnarray*}
(\lambda_i-\lambda_k)\Inner{\bsv_i}{\bsu^{(2)}_k}   = \lambda^{(1)}_k\Inner{\bsv_i}{\bsu^{(1)}_k} -  \Innerm{\bsv_i}{\bsH}{\bsu^{(1)}_k},
\end{eqnarray*}
implying that
\begin{eqnarray*}
\Inner{\bsv_i}{\bsu^{(2)}_k}   &=& \frac1{d_{ik}} \lambda^{(1)}_k\Inner{\bsv_i}{\bsu^{(1)}_k} -  \frac1{d_{ik}}\Innerm{\bsv_i}{\bsH}{\bsu^{(1)}_k}\\
&=&  - \frac1{d_{ik}}H_{kk}\frac{H_{ik}}{d_{ik}} -   \frac1{d_{ik}}\Innerm{\bsv_i}{\bsH\sum_{j\in\hat k}\proj{\bsv_j}}{\bsu^{(1)}_k}\\
&=&- \frac{H_{ik}H_{kk}}{d^2_{ik}} + \frac1{d_{ik}}\sum_{j\in\hat k} H_{ij}\frac{H_{jk}}{d_{jk}} = \sum_{j\in\hat k} \frac{H_{ij}H_{jk}}{d_{ik}d_{jk}} -  \frac{H_{ik}H_{kk}}{d^2_{ik}}.
\end{eqnarray*}
\end{itemize}

\paragraph{Third order:} Order $\varepsilon^3$: $\bsA\ket{\bsu^{(3)}_k}+\bsH\ket{\bsu^{(2)}_k}=\lambda_k\ket{\bsu^{(3)}_k} + \lambda^{(1)}_k\ket{\bsu^{(2)}_k} + \lambda^{(2)}_k\ket{\bsu^{(1)}_k} +  \lambda^{(3)}_k\ket{\bsv_k}$.
Projecting the order $\varepsilon^3$ equation onto $\bra{\bsv_k}$ and using the first- and second-order eigenvector corrections
gives the standard third-order coefficient
\begin{eqnarray*}
\lambda^{(3)}_k &=& \Innerm{\bsv_k}{\bsH}{\bsu^{(2)}_k} =  \Innerm{\bsv_k}{\bsH\sum_{i\in\hat k}\proj{\bsv_i}}{\bsu^{(2)}_k}= \sum_{i\in\hat k} \Innerm{\bsv_k}{\bsH\proj{\bsv_i}}{\bsu^{(2)}_k}\\
&=& \sum_{i\in\hat k} H_{ki}\Inner{\bsv_i}{\bsu^{(2)}_k} =  \sum_{i\in\hat k} H_{ki}\Pa{\sum_{j\in\hat k} \frac{H_{ij}H_{jk}}{d_{ik}d_{jk}} - \frac{H_{ik}H_{kk}}{d^2_{ik}}}\\
&=& \sum_{i,j\in\hat k} \frac{H_{ki}H_{ij}H_{jk}}{d_{ik}d_{jk}} - \sum_{i\in\hat k} \frac{H_{ki}H_{ik}H_{kk}}{d^2_{ik}}.
\end{eqnarray*}
Consider the perturbation of three parameters $s_1,s_2,s_3$:  $\bsA(s_1,s_2,s_3)=\bsA+s_1\bsH^{(1)}+s_2\bsH^{(2)}+s_3\bsH^{(3)}$. Denote $\bsX=s_1\bsH^{(1)}+s_2\bsH^{(2)}+s_3\bsH^{(3)}$. Now
$$
\lambda^{(3)}_k(\bsX) = \sum_{i,j\in\hat k} \frac{X_{ki}X_{ij}X_{jk}}{d_{ik}d_{jk}} - \sum_{i\in\hat k} \frac{X_{ki}X_{ik}X_{kk}}{d^2_{ik}},
$$
where
\begin{enumerate}[(i)]
\item $X_{ki}X_{ij}X_{jk}$ is given by
\begin{eqnarray*}
X_{ki}X_{ij}X_{jk} &=& (s_1H^{(1)}_{ki} +s_2H^{(2)}_{ki} +s_3H^{(3)}_{ki})(s_1H^{(1)}_{ij} +s_2H^{(2)}_{ij} +s_3H^{(3)}_{ij})(s_1H^{(1)}_{jk} +s_2H^{(2)}_{jk} +s_3H^{(3)}_{jk} )\\
&=& * + s_1s_2s_3\Pa{\sum_{\pi\in S_3}H^{(\pi(1))}_{ki}H^{(\pi(2))}_{ij}H^{(\pi(3))}_{jk}},
\end{eqnarray*}
\item $X_{ki}X_{ik}X_{kk}$ is given by
\begin{eqnarray*}
X_{ki}X_{ik}X_{kk} &=& (rH_{ki} +sK_{ki} +tM_{ki} )(rH_{ik} +sK_{ik} +tM_{ik} )(rH_{kk} +sK_{kk} +tM_{kk})\\
&=&* + s_1s_2s_3\sum_{\pi\in S_3} H^{(\pi(1))}_{ki}H^{(\pi(2))}_{ik}H^{(\pi(3))}_{kk},
\end{eqnarray*}
\end{enumerate}
Both leads to the following result:
\begin{eqnarray*}
\sR_k(\bsH^{(1)},\bsH^{(2)},\bsH^{(3)}) = \sum_{\pi\in S_3}\Pa{ \sum_{i,j\neq k} \frac{H^{(\pi(1))}_{ki}H^{(\pi(2))}_{ij}H^{(\pi(3))}_{jk}}{d_{ik}d_{jk}} - \sum_{i\neq k}\frac{H^{(\pi(1))}_{kk}H^{(\pi(2))}_{ki}H^{(\pi(3))}_{ik}}{d^2_{ik}}}.
\end{eqnarray*}
These expressions are the standard first-, second-, and third-order eigenvalue perturbation formulas. In particular,
\begin{eqnarray*}
\rD\lambda_k(\bsA)[\bsH] &=& \sL_k(\bsH),\\
\rD^2\lambda_k(\bsA)[\bsH_1,\bsH_2] &=& \sQ_k(\bsH_1,\bsH_2),\\
\rD^3\lambda_k(\bsA)[\bsH_1,\bsH_2,\bsH_3]&=& \sR_k(\bsH_1,\bsH_2,\bsH_3).
\end{eqnarray*}

In summary, we have the following three quantities:
\begin{itemize}
\item \emph{First derivative:} $\sL_i(\bsH) =\Tr{\Pi_i\bsH}= H_{ii}$.
\item \emph{Second derivative:} $\sQ_j(\bsH_1,\bsH_2) = \sum_{i\in \hat j}\frac{\Tr{\Pi_i\bsH_1\Pi_j\bsH_2} + \Tr{\Pi_i\bsH_2\Pi_j\bsH_1}}{d_{ij}}=\sQ(\bsH_2,\bsH_1)$.
\item \emph{Third derivative:}
\begin{eqnarray*}
\sR_k(\bsH_1,\bsH_2,\bsH_3) &=& \sum_{\pi\in S_3} \sum_{i,j\in\hat k} \frac{\Tr{\bsH_{\pi(1)}\Pi_i\bsH_{\pi(2)}\Pi_j\bsH_{\pi(3)}\Pi_k}}{d_{ki}d_{kj}} \\
&&- \sum_{\pi\in S_3} \sum_{j\in\hat k}\frac{\Tr{\bsH_{\pi(1)}\Pi_k\bsH_{\pi(2)}\Pi_j\bsH_{\pi(3)}\Pi_k}}{d^2_{kj}}.
\end{eqnarray*}
\end{itemize}
These expressions are the standard first-, second-, and third-order eigenvalue perturbation formulas. In particular,
\begin{eqnarray}
\rD\lambda_k(\bsA)[\bsH] &=& \sL_k(\bsH),\\
\rD^2\lambda_k(\bsA)[\bsH_1,\bsH_2] &=& \sQ_k(\bsH_1,\bsH_2),\\
\rD^3\lambda_k(\bsA)[\bsH_1,\bsH_2,\bsH_3]&=& \sR_k(\bsH_1,\bsH_2,\bsH_3).
\end{eqnarray}

\paragraph{Derivatives of $F(\bdlambda)$.}

Recall that
$$
F(\bdlambda)=\frac{\ee^{-\Inner{\bsb}{\bdlambda}}}{V_4(\bdlambda)}=\ee^{-f(\bdlambda)},\qquad \lambda_0>\lambda_1>\lambda_2>\lambda_3.
$$
Set $\ell(\bdlambda)=-f(\bdlambda)=\log F(\bdlambda)$, where $V_4(\bdlambda)>0$. Then
$$
\ell(\bdlambda)=-\sum^3_{k=0}b_k\lambda_k - \sum_{i<j}\log(\lambda_i-\lambda_j).
$$
\begin{itemize}
\item Its first derivative are
\begin{eqnarray}\label{appeq:1stder}
\ell_k=\partial_{\lambda_k}\ell=-b_k - \sum_{i\neq k}\frac1{d_{ki}}.
\end{eqnarray}
\item The second derivatives are
\begin{eqnarray}\label{appeq:2ndder}
\ell_{ki}=\partial_{\lambda_k}\partial_{\lambda_i}\log F=\partial_{\lambda_k}\partial_{\lambda_i}\ell=
\begin{cases}
\sum_{j\neq k}\frac1{d^2_{kj}},& k=i;\\
-\frac1{d^2_{ki}},& k\neq i.
\end{cases}
\end{eqnarray}
\item The third derivatives are
\begin{eqnarray}\label{appeq:3rdder}
\ell_{kij}=\partial_{\lambda_k}\partial_{\lambda_i}\partial_{\lambda_j}\log F=\partial_{\lambda_k}\partial_{\lambda_i}\partial_{\lambda_j}\ell=
\begin{cases}
-2\sum_{l\neq k}\frac1{d^3_{kl}},& k=i=j,\\
\frac2{d^3_{kj}},& k=i,i\neq j,\\
-\frac2{d^3_{ki}},& k\neq i,i=j,\\
\frac2{d^3_{ki}},& k\neq i,k=j,\\
0,& k,i,j \text{ all distinct}.
\end{cases}
\end{eqnarray}
\end{itemize}
In the third case distinction, the displayed formulas are understood with the repeated index and the remaining distinct index as indicated.
Using $F_k\equiv\partial_{\lambda_k}F=F\cdot\ell_k$, we obtain
\begin{eqnarray*}
P_i&=&\frac{F_i}F=\ell_i,\label{appeq:11}\\
S_{ij}&=&\frac{F_{ij}}F=\ell_i\ell_j+\ell_{ij},\label{appeq:22}\\
T_{ijk}&=&\frac{F_{ijk}}F=\ell_i\ell_j\ell_k+\ell_{ij}\ell_k+\ell_{ik}\ell_j+\ell_{jk}\ell_i+\ell_{ijk}.\label{appeq:33}
\end{eqnarray*}
All these expressions are explicit rational functions of the eigenvalue differences, multiplied by $F$.

\paragraph{The third-order Fr\'{e}chet derivative of $\cG(\bsA)$.}

Applying the multivariable chain rule gives
\begin{eqnarray}
\frac{\rD^3\cG(\bsA)[\bsH_1,\bsH_2,\bsH_3]}F&=&\sum^3_{i,j,k=0}T_{ijk}\sL_i(\bsH_1)\sL_j(\bsH_2)\sL_k(\bsH_3)\notag\\
&&+\sum^3_{i,j=0}S_{ij}\Br{\sQ_i(\bsH_1,\bsH_2)\sL_j(\bsH_3)+ \sQ_i(\bsH_2,\bsH_3)\sL_j(\bsH_1)+\sQ_i(\bsH_3,\bsH_1)\sL_j(\bsH_2) }\notag\\
&& + \sum^3_{i=0}P_i \sR_i(\bsH_1,\bsH_2,\bsH_3).\label{eq:3rdDF}
\end{eqnarray}
This is the key formula. It separates the contributions into:
\begin{itemize}
\item Products of three first-order eigenvalue derivatives.
\item Products of a second-order and a first-order eigenvalue derivative.
\item Third-order eigenvalue derivatives.
\end{itemize}

\paragraph{Final formula for $\det(\partial_\Theta)F$.}

For each permutation $\pi\in S_3$, define $\bsH^\pi_k=\bsE_{k\pi(k)}$ for $k=1,2,3$. Substituting these matrices into \eqref{eq:3rdDF} and then using \eqref{eq:detDG}, we obtain the following result.
\begin{eqnarray}
\frac{\det(\partial_\Theta)F}F
&=&\sum_{\pi\in S_3}\sign(\pi)
\Big[
\sum^3_{i,j,k=0}
T_{ijk}\sL_i(\bsH^\pi_1)\sL_j(\bsH^\pi_2)\sL_k(\bsH^\pi_3)\notag\\[3pt]
&&+\sum^3_{i,j=0}
S_{ij}\Pa{\sQ_i(\bsH^\pi_1,\bsH^\pi_2)L_j(\bsH^\pi_3)
+\sQ_i(\bsH^\pi_2,\bsH^\pi_3)\sL_j(\bsH^\pi_1)+
\sQ_i(\bsH^\pi_3,\bsH^\pi_1)\sL_j(\bsH^\pi_2)
}\notag\\[3pt]
&&+\sum^3_{i=0}P_i \sR_i(\bsH^\pi_1,\bsH^\pi_2,\bsH^\pi_3)
\Big].
\end{eqnarray}\label{eq:finalresult}
where
\begin{eqnarray*}
P_i&=&\ell_i,\\
S_{ij}&=&\ell_i\ell_j+\ell_{ij},\\
T_{ijk}&=&\ell_i\ell_j\ell_k+\ell_{ij}\ell_k+\ell_{ik}\ell_j+\ell_{jk}\ell_i+\ell_{ijk}.
\end{eqnarray*}
All matrix elements in these formulas are taken in the eigenbasis of $\Omega(\Theta)$.

\paragraph{Discussion.} The unperturbed matrix is
$$
\Omega(\zero)=\frac{r}{1+y^2}
\begin{pmatrix}
1&0&0&0\\
0&0&y&0\\
0&y&0&0\\
0&0&0&y^2
\end{pmatrix}.
$$
Thus the full matrix to diagonalize is
\begin{eqnarray}
\Omega(\Theta)=
\frac{r}{1+y^2}
\begin{pmatrix}
1&0&0&0\\
0&0&y&0\\
0&y&0&0\\
0&0&0&y^2
\end{pmatrix}
+\frac14\sum_{i,j=1}^3
\Theta_{ij}\sigma_i\otimes\sigma_j.
\end{eqnarray}
For any specified $\Theta$, diagonalize this $4\times4$ Hermitian matrix. Its eigenvalues and eigenvectors determine every quantity appearing in \eqref{eq:detDG}, where $\ot$ is the Kronecker product.

An important observation is that the final expression depends on $r,y$ only through the eigenvalues and eigenvectors of $\Omega(\Theta)$, while $\bsb$ enters through the coefficients $P_i,S_{ij},T_{ijk}$.

We now calculate specifically,
\begin{eqnarray}
\left.\det(\partial_\Theta)F(\bdomega(\Theta))\right|_{\Theta=\zero},
\end{eqnarray}
using the eigenbasis $\set{\ket{00},\ket{+},\ket{11},\ket{-}}$ corresponding to the the explicitly given eigenvalues
$$
\bdomega(\zero)=\frac{r}{1+y^2}(1,y,y^2,-y),\qquad 1>y>y^2>-y,
$$
this is substantially more tractable and can be expressed explicitly in terms of $r,y,\bsb$. Here
$$
\ket{\pm} =\frac{\ket{01}\pm\ket{10}}{\sqrt{2}}.
$$

\begin{prop}
It holds that
\begin{eqnarray}
\det(\partial_\Theta)F(\bdomega(\Theta))|_{\Theta=\zero} =\frac{r^3\hat A_3+r^2\hat A_2+r\hat A_1+\hat A_0}{64r^3y^2(1-y^2)^2}F(\bdomega(\zero)),
\end{eqnarray}
where $(\hat A_3,\hat A_2,\hat A_1,\hat A_0)$ are explicitly expressed in terms of $y,\bsb$ as follows:
\begin{eqnarray}
\begin{cases}
\hat A_3&=-y^2(1-y^2)^2 (b_1-b_3)^2(b_0-b_1+b_2-b_3),\\
\hat A_2&=y(1-y^2)(1+y^2)B_2(y,\bsb), \\
\hat A_1&=(1+y^2)^2 B_1(y,\bsb),\\
\hat A_0&=-16(1+y^2)^4.
\end{cases}
\end{eqnarray}
Here
\begin{eqnarray}
B_2(y,\bsb)&=& - 4b^2_0 y + b_0b_1(y^2+4y-5) + b_0b_3(-y^2+4y+5) + 3b^2_1(1-y^2) \notag\\
&&+ b_1b_2(5y^2-4y-1) + 4b^2_2 y + b_2b_3(-5y^2-4y+1)+3b^2_3(y^2-1),\\
B_1(y,\bsb)&=& b_0(3y^4-2y^2-9) + b_1(3y^4-8y^3+2y^2-8y+3) + b_2(-9y^4-2y^2+3)\notag \\
&&+ b_3(3y^4+8y^3+2y^2+8y+3).
\end{eqnarray}
\end{prop}

The advantage is that the eigenvectors of $\Omega(\zero)$ are known explicitly, so the general Fr\'{e}chet derivative formula can be evaluated without diagonalizing any additional matrix.
\begin{enumerate}[(1)]
\item \textbf{Eigenvalues and eigenvectors at $\Theta=\zero$.} Put $c=\frac{r}{1+y^2}$. The four eigenvalues are $(\omega_0,\omega_1,\omega_2,\omega_3)=c(1,y,y^2,-y)$ of $\Omega(0)=r\bsB_{\bsv}$. An associated orthonormal eigenbasis is
\begin{eqnarray*}
\ket{\bse_0}=\ket{00},\qquad \ket{\bse_1}=\ket{+},\qquad
\ket{\bse_2}=\ket{11},\qquad \ket{\bse_3}=\ket{-}.
\end{eqnarray*}
Let $\bsU\in\rU(4)$ be the unitary matrix whose columns are these eigenvectors, i.e., $\bsU=(\bse_0,\bse_1,\bse_2,\bse_3)$. Then
\begin{eqnarray*}
\Omega(\zero) =\bsU\diag(\omega_0,\omega_1,\omega_2,\omega_3)\bsU^\dagger,\qquad \omega_0>\omega_1>\omega_2>\omega_3.
\end{eqnarray*}
That is, $\Omega(\zero)\ket{\bse_k}=\omega_k\ket{\bse_k}$ for $k=0,1,2,3$.
\item \textbf{The value of $F$ at the origin.} Denote $d_{ij}=\omega_i-\omega_j$. Specifically,
\begin{eqnarray*}
d_{01}=c(1-y),\qquad d_{02}=c(1-y^2),\qquad d_{03}=c(1+y),\\
d_{12}=cy(1-y),\qquad d_{13}=2cy,\qquad d_{23}=cy(1+y).
\end{eqnarray*}
We first calculate the Vandermonde product:
$$
V_4(\bdomega)=\prod_{0\leqslant i<j\leqslant3}(\omega_i-\omega_j)=d_{01}d_{02}d_{03}d_{12}d_{13}d_{23}.
$$
Substitution gives
\begin{eqnarray*}
V_4(\bdomega)=c^6(1-y)(1-y^2)(1+y)(y-y^2)(2y)(y^2+y) = 2c^6y^3(1-y^2)^3.
\end{eqnarray*}
Thus
$$
V_4(\bdomega)=\frac{2r^6y^3(1-y^2)^3}{(1+y^2)^6}>0
$$
for $r>0$ and $0<y<1$. Then
$$
F(\bdomega)=\frac{(1+y^2)^6}{2r^6y^3(1-y^2)^3}\exp\Pa{-\frac{r}{1+y^2}(b_0+yb_1+y^2b_2-yb_3)}.
$$
\item \textbf{The first three logarithmic derivatives.} All entries have $c=\frac r{1+y^2}$ substituted and are written in terms of $r,y$ and $\bsb$. By symmetry $S_{ij}=S_{ji}$ and $T_{ijk}$ is symmetric in $i,j,k$.  (3a) First-order coefficients $P_i$ are given by:
\begin{eqnarray*}
P_0 &=&-\frac{b_0 r(1-y^2)+3y^2+3}{r(1-y^2)},\qquad P_1=-\frac{2b_1ry+3y^2+3}{2ry},\\
P_2&=& \frac{-b_2r(1-y^2)+3y^2+3}{r(1-y^2)},\qquad P_3=\frac{-2b_3ry+3y^2+3}{2ry}.
\end{eqnarray*}
(3b) Second-order coefficients $S_{ij}$ are given by:
{\tiny\begin{eqnarray*}
S_{00}&=&\frac{b_{0}^{2} r^{2} y^{4} - 2 b_{0}^{2} r^{2} y^{2} + b_{0}^{2} r^{2} - 6 b_{0} r y^{4} + 6 b_{0} r + 2 y^{6} + 16 y^{4} + 26 y^{2} + 12}{r^2(1-y^2)^2}\\
S_{01}&=&- \frac{- 2 b_{0} b_{1} r^{2} y^{4} + 2 b_{0} b_{1} r^{2} y^{3} + 2 b_{0} b_{1} r^{2} y^{2} - 2 b_{0} b_{1} r^{2} y - 3 b_{0} r y^{5} + 3 b_{0} r y^{4} + 3 b_{0} r y - 3 b_{0} r + 6 b_{1} r y^{4} - 6 b_{1} r y^{3} + 6 b_{1} r y^{2} - 6 b_{1} r y + 2 y^{6} + 11 y^{5} - 5 y^{4} + 22 y^{3} - 16 y^{2} + 11 y - 9}{2 r^2 y (1+y) (1-y)^{2}}\\
S_{02}&=&\frac{b_{0} b_{2} r^{2} y^{4} - 2 b_{0} b_{2} r^{2} y^{2} + b_{0} b_{2} r^{2} + 3 b_{0} r y^{4} - 3 b_{0} r - 3 b_{2} r y^{4} + 3 b_{2} r - 10 y^{4} - 20 y^{2} - 10}{r^{2}(1-y^2)^{2}}\\
S_{03}&=&- \frac{- 2 b_{0} b_{3} r^{2} y^{4} - 2 b_{0} b_{3} r^{2} y^{3} + 2 b_{0} b_{3} r^{2} y^{2} + 2 b_{0} b_{3} r^{2} y + 3 b_{0} r y^{5} + 3 b_{0} r y^{4} - 3 b_{0} r y - 3 b_{0} r + 6 b_{3} r y^{4} + 6 b_{3} r y^{3} + 6 b_{3} r y^{2} + 6 b_{3} r y + 2 y^{6} - 11 y^{5} - 5 y^{4} - 22 y^{3} - 16 y^{2} - 11 y - 9}{2 r^{2} y \left(y - 1\right) \left(y + 1\right)^{2}}\\
S_{11}&=&\frac{2 b_{1}^{2} r^{2} y^{4} - 4 b_{1}^{2} r^{2} y^{3} + 2 b_{1}^{2} r^{2} y^{2} + 6 b_{1} r y^{5} - 12 b_{1} r y^{4} + 12 b_{1} r y^{3} - 12 b_{1} r y^{2} + 6 b_{1} r y + 7 y^{6} - 10 y^{5} + 21 y^{4} - 20 y^{3} + 21 y^{2} - 10 y + 7}{2 r^{2} y^{2} \left(y - 1\right)^{2}}\\
S_{12}&=&\frac{2 b_{1} b_{2} r^{2} y^{5} - 2 b_{1} b_{2} r^{2} y^{4} - 2 b_{1} b_{2} r^{2} y^{3} + 2 b_{1} b_{2} r^{2} y^{2} + 6 b_{1} r y^{5} - 6 b_{1} r y^{4} + 6 b_{1} r y^{3} - 6 b_{1} r y^{2} + 3 b_{2} r y^{6} - 3 b_{2} r y^{5} - 3 b_{2} r y^{2} + 3 b_{2} r y + 9 y^{6} - 11 y^{5} + 16 y^{4} - 22 y^{3} + 5 y^{2} - 11 y - 2}{2 r^{2} y^{2} \left(y - 1\right)^{2} \left(y + 1\right)}\\
S_{13}&=&- \frac{- 2 b_{1} b_{3} r^{2} y^{2} + 3 b_{1} r y^{3} + 3 b_{1} r y - 3 b_{3} r y^{3} - 3 b_{3} r y + 5 y^{4} + 10 y^{2} + 5}{2 r^{2} y^{2}}\\
S_{22}&=&\frac{b_{2}^{2} r^{2} y^{6} - 2 b_{2}^{2} r^{2} y^{4} + b_{2}^{2} r^{2} y^{2} + 6 b_{2} r y^{6} - 6 b_{2} r y^{2} + 12 y^{6} + 26 y^{4} + 16 y^{2} + 2}{r^{2} y^{2} \left(y - 1\right)^{2} \left(y + 1\right)^{2}}\\
S_{23}&=&- \frac{- 2 b_{2} b_{3} r^{2} y^{5} - 2 b_{2} b_{3} r^{2} y^{4} + 2 b_{2} b_{3} r^{2} y^{3} + 2 b_{2} b_{3} r^{2} y^{2} + 3 b_{2} r y^{6} + 3 b_{2} r y^{5} - 3 b_{2} r y^{2} - 3 b_{2} r y - 6 b_{3} r y^{5} - 6 b_{3} r y^{4} - 6 b_{3} r y^{3} - 6 b_{3} r y^{2} + 9 y^{6} + 11 y^{5} + 16 y^{4} + 22 y^{3} + 5 y^{2} + 11 y - 2}{2 r^{2} y^{2} \left(y - 1\right) \left(y + 1\right)^{2}}\\
S_{33}&=&\frac{2 b_{3}^{2} r^{2} y^{4} + 4 b_{3}^{2} r^{2} y^{3} + 2 b_{3}^{2} r^{2} y^{2} - 6 b_{3} r y^{5} - 12 b_{3} r y^{4} - 12 b_{3} r y^{3} - 12 b_{3} r y^{2} - 6 b_{3} r y + 7 y^{6} + 10 y^{5} + 21 y^{4} + 20 y^{3} + 21 y^{2} + 10 y + 7}{2 r^{2} y^{2} \left(y + 1\right)^{2}}.
\end{eqnarray*}}
(3c) Third-order coefficients $T_{ijk}$ are given by:

$$
\resizebox{\ifdim\width>\linewidth\linewidth\else\width\fi}{!}{
$\displaystyle T_{000}=- \frac{b_{0}^{3} r^{3} y^{6} - 3 b_{0}^{3} r^{3} y^{4} + 3 b_{0}^{3} r^{3} y^{2} - b_{0}^{3} r^{3} - 9 b_{0}^{2} r^{2} y^{6} + 9 b_{0}^{2} r^{2} y^{4} + 9 b_{0}^{2} r^{2} y^{2} - 9 b_{0}^{2} r^{2} + 6 b_{0} r y^{8} + 42 b_{0} r y^{6} + 30 b_{0} r y^{4} - 42 b_{0} r y^{2} - 36 b_{0} r - 30 y^{8} - 150 y^{6} - 270 y^{4} - 210 y^{2} - 60}{r^{3} \left(y - 1\right)^{3} \left(y + 1\right)^{3}}$}.
$$

$$
\resizebox{\ifdim\width>\linewidth\linewidth\else\width\fi}{!}{
$\displaystyle T_{001}=- \frac{2 b_{0}^{2} b_{1} r^{3} y^{6} - 2 b_{0}^{2} b_{1} r^{3} y^{5} - 4 b_{0}^{2} b_{1} r^{3} y^{4} + 4 b_{0}^{2} b_{1} r^{3} y^{3} + 2 b_{0}^{2} b_{1} r^{3} y^{2} - 2 b_{0}^{2} b_{1} r^{3} y + 3 b_{0}^{2} r^{2} y^{7} - 3 b_{0}^{2} r^{2} y^{6} - 3 b_{0}^{2} r^{2} y^{5} + 3 b_{0}^{2} r^{2} y^{4} - 3 b_{0}^{2} r^{2} y^{3} + 3 b_{0}^{2} r^{2} y^{2} + 3 b_{0}^{2} r^{2} y - 3 b_{0}^{2} r^{2} - 12 b_{0} b_{1} r^{2} y^{6} + 12 b_{0} b_{1} r^{2} y^{5} + 12 b_{0} b_{1} r^{2} y^{2} - 12 b_{0} b_{1} r^{2} y - 4 b_{0} r y^{8} - 22 b_{0} r y^{7} + 14 b_{0} r y^{6} - 22 b_{0} r y^{5} + 22 b_{0} r y^{4} + 22 b_{0} r y^{3} - 14 b_{0} r y^{2} + 22 b_{0} r y - 18 b_{0} r + 4 b_{1} r y^{8} - 4 b_{1} r y^{7} + 32 b_{1} r y^{6} - 32 b_{1} r y^{5} + 52 b_{1} r y^{4} - 52 b_{1} r y^{3} + 24 b_{1} r y^{2} - 24 b_{1} r y + 10 y^{9} + 14 y^{8} + 82 y^{7} + 6 y^{6} + 186 y^{5} - 66 y^{4} + 166 y^{3} - 94 y^{2} + 52 y - 36}{2 r^{3} y \left(y - 1\right)^{3} \left(y + 1\right)^{2}}$}.$$

$$\resizebox{\ifdim\width>\linewidth\linewidth\else\width\fi}{!}{
$\displaystyle T_{002}=- \frac{b_{0}^{2} b_{2} r^{3} y^{6} - 3 b_{0}^{2} b_{2} r^{3} y^{4} + 3 b_{0}^{2} b_{2} r^{3} y^{2} - b_{0}^{2} b_{2} r^{3} + 3 b_{0}^{2} r^{2} y^{6} - 3 b_{0}^{2} r^{2} y^{4} - 3 b_{0}^{2} r^{2} y^{2} + 3 b_{0}^{2} r^{2} - 6 b_{0} b_{2} r^{2} y^{6} + 6 b_{0} b_{2} r^{2} y^{4} + 6 b_{0} b_{2} r^{2} y^{2} - 6 b_{0} b_{2} r^{2} - 20 b_{0} r y^{6} - 20 b_{0} r y^{4} + 20 b_{0} r y^{2} + 20 b_{0} r + 2 b_{2} r y^{8} + 14 b_{2} r y^{6} + 10 b_{2} r y^{4} - 14 b_{2} r y^{2} - 12 b_{2} r + 6 y^{8} + 62 y^{6} + 150 y^{4} + 138 y^{2} + 44}{r^{3} \left(y - 1\right)^{3} \left(y + 1\right)^{3}}$}.
$$

$$
\resizebox{\ifdim\width>\linewidth\linewidth\else\width\fi}{!}{$\displaystyle T_{003}=\frac{- 2 b_{0}^{2} b_{3} r^{3} y^{6} - 2 b_{0}^{2} b_{3} r^{3} y^{5} + 4 b_{0}^{2} b_{3} r^{3} y^{4} + 4 b_{0}^{2} b_{3} r^{3} y^{3} - 2 b_{0}^{2} b_{3} r^{3} y^{2} - 2 b_{0}^{2} b_{3} r^{3} y + 3 b_{0}^{2} r^{2} y^{7} + 3 b_{0}^{2} r^{2} y^{6} - 3 b_{0}^{2} r^{2} y^{5} - 3 b_{0}^{2} r^{2} y^{4} - 3 b_{0}^{2} r^{2} y^{3} - 3 b_{0}^{2} r^{2} y^{2} + 3 b_{0}^{2} r^{2} y + 3 b_{0}^{2} r^{2} + 12 b_{0} b_{3} r^{2} y^{6} + 12 b_{0} b_{3} r^{2} y^{5} - 12 b_{0} b_{3} r^{2} y^{2} - 12 b_{0} b_{3} r^{2} y + 4 b_{0} r y^{8} - 22 b_{0} r y^{7} - 14 b_{0} r y^{6} - 22 b_{0} r y^{5} - 22 b_{0} r y^{4} + 22 b_{0} r y^{3} + 14 b_{0} r y^{2} + 22 b_{0} r y + 18 b_{0} r - 4 b_{3} r y^{8} - 4 b_{3} r y^{7} - 32 b_{3} r y^{6} - 32 b_{3} r y^{5} - 52 b_{3} r y^{4} - 52 b_{3} r y^{3} - 24 b_{3} r y^{2} - 24 b_{3} r y + 10 y^{9} - 14 y^{8} + 82 y^{7} - 6 y^{6} + 186 y^{5} + 66 y^{4} + 166 y^{3} + 94 y^{2} + 52 y + 36}{2 r^{3} y \left(y - 1\right)^{2} \left(y + 1\right)^{3}}$}.
$$

$$
\resizebox{\ifdim\width>\linewidth\linewidth\else\width\fi}{!}{$\displaystyle T_{011}=\frac{- 2 b_{0} b_{1}^{2} r^{3} y^{6} + 4 b_{0} b_{1}^{2} r^{3} y^{5} - 4 b_{0} b_{1}^{2} r^{3} y^{3} + 2 b_{0} b_{1}^{2} r^{3} y^{2} - 6 b_{0} b_{1} r^{2} y^{7} + 12 b_{0} b_{1} r^{2} y^{6} - 6 b_{0} b_{1} r^{2} y^{5} + 6 b_{0} b_{1} r^{2} y^{3} - 12 b_{0} b_{1} r^{2} y^{2} + 6 b_{0} b_{1} r^{2} y - 7 b_{0} r y^{8} + 10 b_{0} r y^{7} - 14 b_{0} r y^{6} + 10 b_{0} r y^{5} - 10 b_{0} r y^{3} + 14 b_{0} r y^{2} - 10 b_{0} r y + 7 b_{0} r + 6 b_{1}^{2} r^{2} y^{6} - 12 b_{1}^{2} r^{2} y^{5} + 12 b_{1}^{2} r^{2} y^{4} - 12 b_{1}^{2} r^{2} y^{3} + 6 b_{1}^{2} r^{2} y^{2} + 4 b_{1} r y^{8} + 18 b_{1} r y^{7} - 32 b_{1} r y^{6} + 54 b_{1} r y^{5} - 76 b_{1} r y^{4} + 54 b_{1} r y^{3} - 40 b_{1} r y^{2} + 18 b_{1} r y + 10 y^{9} + 25 y^{8} - 6 y^{7} + 96 y^{6} - 78 y^{5} + 138 y^{4} - 98 y^{3} + 88 y^{2} - 36 y + 21}{2 r^{3} y^{2} \left(y - 1\right)^{3} \left(y + 1\right)}$}.$$

$$\resizebox{\ifdim\width>\linewidth\linewidth\else\width\fi}{!}{$\displaystyle T_{012}=\frac{- 2 b_{0} b_{1} b_{2} r^{3} y^{6} + 4 b_{0} b_{1} b_{2} r^{3} y^{4} - 2 b_{0} b_{1} b_{2} r^{3} y^{2} - 6 b_{0} b_{1} r^{2} y^{6} + 6 b_{0} b_{1} r^{2} y^{2} - 3 b_{0} b_{2} r^{2} y^{7} + 3 b_{0} b_{2} r^{2} y^{5} + 3 b_{0} b_{2} r^{2} y^{3} - 3 b_{0} b_{2} r^{2} y - 9 b_{0} r y^{7} + 2 b_{0} r y^{6} - 5 b_{0} r y^{5} + 6 b_{0} r y^{4} + 17 b_{0} r y^{3} + 6 b_{0} r y^{2} + 13 b_{0} r y + 2 b_{0} r + 6 b_{1} b_{2} r^{2} y^{6} - 6 b_{1} b_{2} r^{2} y^{2} + 20 b_{1} r y^{6} + 40 b_{1} r y^{4} + 20 b_{1} r y^{2} + 2 b_{2} r y^{8} + 13 b_{2} r y^{7} + 6 b_{2} r y^{6} + 17 b_{2} r y^{5} + 6 b_{2} r y^{4} - 5 b_{2} r y^{3} + 2 b_{2} r y^{2} - 9 b_{2} r y + 6 y^{8} + 42 y^{7} + 24 y^{6} + 126 y^{5} + 36 y^{4} + 126 y^{3} + 24 y^{2} + 42 y + 6}{2 r^{3} y^{2} \left(y - 1\right)^{2} \left(y + 1\right)^{2}}$}.
$$

$$
\resizebox{\ifdim\width>\linewidth\linewidth\else\width\fi}{!}{$\displaystyle T_{013}=\frac{- 2 b_{0} b_{1} b_{3} r^{3} y^{6} + 4 b_{0} b_{1} b_{3} r^{3} y^{4} - 2 b_{0} b_{1} b_{3} r^{3} y^{2} + 3 b_{0} b_{1} r^{2} y^{7} - 3 b_{0} b_{1} r^{2} y^{5} - 3 b_{0} b_{1} r^{2} y^{3} + 3 b_{0} b_{1} r^{2} y - 3 b_{0} b_{3} r^{2} y^{7} + 3 b_{0} b_{3} r^{2} y^{5} + 3 b_{0} b_{3} r^{2} y^{3} - 3 b_{0} b_{3} r^{2} y + 5 b_{0} r y^{8} - 10 b_{0} r y^{4} + 5 b_{0} r + 6 b_{1} b_{3} r^{2} y^{6} - 6 b_{1} b_{3} r^{2} y^{2} + 2 b_{1} r y^{8} - 13 b_{1} r y^{7} + 6 b_{1} r y^{6} - 17 b_{1} r y^{5} + 6 b_{1} r y^{4} + 5 b_{1} r y^{3} + 2 b_{1} r y^{2} + 9 b_{1} r y + 2 b_{3} r y^{8} + 13 b_{3} r y^{7} + 6 b_{3} r y^{6} + 17 b_{3} r y^{5} + 6 b_{3} r y^{4} - 5 b_{3} r y^{3} + 2 b_{3} r y^{2} - 9 b_{3} r y - 27 y^{8} - 66 y^{6} - 36 y^{4} + 18 y^{2} + 15}{2 r^{3} y^{2} \left(y - 1\right)^{2} \left(y + 1\right)^{2}}$}.
$$

$$
\resizebox{\ifdim\width>\linewidth\linewidth\else\width\fi}{!}{$\displaystyle T_{022}=- \frac{b_{0} b_{2}^{2} r^{3} y^{8} - 3 b_{0} b_{2}^{2} r^{3} y^{6} + 3 b_{0} b_{2}^{2} r^{3} y^{4} - b_{0} b_{2}^{2} r^{3} y^{2} + 6 b_{0} b_{2} r^{2} y^{8} - 6 b_{0} b_{2} r^{2} y^{6} - 6 b_{0} b_{2} r^{2} y^{4} + 6 b_{0} b_{2} r^{2} y^{2} + 12 b_{0} r y^{8} + 14 b_{0} r y^{6} - 10 b_{0} r y^{4} - 14 b_{0} r y^{2} - 2 b_{0} r - 3 b_{2}^{2} r^{2} y^{8} + 3 b_{2}^{2} r^{2} y^{6} + 3 b_{2}^{2} r^{2} y^{4} - 3 b_{2}^{2} r^{2} y^{2} - 20 b_{2} r y^{8} - 20 b_{2} r y^{6} + 20 b_{2} r y^{4} + 20 b_{2} r y^{2} - 44 y^{8} - 138 y^{6} - 150 y^{4} - 62 y^{2} - 6}{r^{3} y^{2} \left(y - 1\right)^{3} \left(y + 1\right)^{3}}$}.
$$

$$
\resizebox{\ifdim\width>\linewidth\linewidth\else\width\fi}{!}{$\displaystyle T_{023}=\frac{- 2 b_{0} b_{2} b_{3} r^{3} y^{6} + 4 b_{0} b_{2} b_{3} r^{3} y^{4} - 2 b_{0} b_{2} b_{3} r^{3} y^{2} + 3 b_{0} b_{2} r^{2} y^{7} - 3 b_{0} b_{2} r^{2} y^{5} - 3 b_{0} b_{2} r^{2} y^{3} + 3 b_{0} b_{2} r^{2} y - 6 b_{0} b_{3} r^{2} y^{6} + 6 b_{0} b_{3} r^{2} y^{2} + 9 b_{0} r y^{7} + 2 b_{0} r y^{6} + 5 b_{0} r y^{5} + 6 b_{0} r y^{4} - 17 b_{0} r y^{3} + 6 b_{0} r y^{2} - 13 b_{0} r y + 2 b_{0} r + 6 b_{2} b_{3} r^{2} y^{6} - 6 b_{2} b_{3} r^{2} y^{2} + 2 b_{2} r y^{8} - 13 b_{2} r y^{7} + 6 b_{2} r y^{6} - 17 b_{2} r y^{5} + 6 b_{2} r y^{4} + 5 b_{2} r y^{3} + 2 b_{2} r y^{2} + 9 b_{2} r y + 20 b_{3} r y^{6} + 40 b_{3} r y^{4} + 20 b_{3} r y^{2} + 6 y^{8} - 42 y^{7} + 24 y^{6} - 126 y^{5} + 36 y^{4} - 126 y^{3} + 24 y^{2} - 42 y + 6}{2 r^{3} y^{2} \left(y - 1\right)^{2} \left(y + 1\right)^{2}}$}.
$$

$$
\resizebox{\ifdim\width>\linewidth\linewidth\else\width\fi}{!}{
$\displaystyle T_{033}=- \frac{2 b_{0} b_{3}^{2} r^{3} y^{6} + 4 b_{0} b_{3}^{2} r^{3} y^{5} - 4 b_{0} b_{3}^{2} r^{3} y^{3} - 2 b_{0} b_{3}^{2} r^{3} y^{2} - 6 b_{0} b_{3} r^{2} y^{7} - 12 b_{0} b_{3} r^{2} y^{6} - 6 b_{0} b_{3} r^{2} y^{5} + 6 b_{0} b_{3} r^{2} y^{3} + 12 b_{0} b_{3} r^{2} y^{2} + 6 b_{0} b_{3} r^{2} y + 7 b_{0} r y^{8} + 10 b_{0} r y^{7} + 14 b_{0} r y^{6} + 10 b_{0} r y^{5} - 10 b_{0} r y^{3} - 14 b_{0} r y^{2} - 10 b_{0} r y - 7 b_{0} r - 6 b_{3}^{2} r^{2} y^{6} - 12 b_{3}^{2} r^{2} y^{5} - 12 b_{3}^{2} r^{2} y^{4} - 12 b_{3}^{2} r^{2} y^{3} - 6 b_{3}^{2} r^{2} y^{2} - 4 b_{3} r y^{8} + 18 b_{3} r y^{7} + 32 b_{3} r y^{6} + 54 b_{3} r y^{5} + 76 b_{3} r y^{4} + 54 b_{3} r y^{3} + 40 b_{3} r y^{2} + 18 b_{3} r y + 10 y^{9} - 25 y^{8} - 6 y^{7} - 96 y^{6} - 78 y^{5} - 138 y^{4} - 98 y^{3} - 88 y^{2} - 36 y - 21}{2 r^{3} y^{2} \left(y - 1\right) \left(y + 1\right)^{3}}$}.
$$

$$
\resizebox{\ifdim\width>\linewidth\linewidth\else\width\fi}{!}{
$\displaystyle T_{111}=- \frac{4 b_{1}^{3} r^{3} y^{5} - 8 b_{1}^{3} r^{3} y^{4} + 4 b_{1}^{3} r^{3} y^{3} + 18 b_{1}^{2} r^{2} y^{6} - 36 b_{1}^{2} r^{2} y^{5} + 36 b_{1}^{2} r^{2} y^{4} - 36 b_{1}^{2} r^{2} y^{3} + 18 b_{1}^{2} r^{2} y^{2} + 42 b_{1} r y^{7} - 60 b_{1} r y^{6} + 126 b_{1} r y^{5} - 120 b_{1} r y^{4} + 126 b_{1} r y^{3} - 60 b_{1} r y^{2} + 42 b_{1} r y + 45 y^{8} - 30 y^{7} + 180 y^{6} - 90 y^{5} + 270 y^{4} - 90 y^{3} + 180 y^{2} - 30 y + 45}{4 r^{3} y^{3} \left(y - 1\right)^{2}}$}.
$$

$$\resizebox{\ifdim\width>\linewidth\linewidth\else\width\fi}{!}{$\displaystyle T_{112}=- \frac{2 b_{1}^{2} b_{2} r^{3} y^{7} - 4 b_{1}^{2} b_{2} r^{3} y^{6} + 4 b_{1}^{2} b_{2} r^{3} y^{4} - 2 b_{1}^{2} b_{2} r^{3} y^{3} + 6 b_{1}^{2} r^{2} y^{7} - 12 b_{1}^{2} r^{2} y^{6} + 12 b_{1}^{2} r^{2} y^{5} - 12 b_{1}^{2} r^{2} y^{4} + 6 b_{1}^{2} r^{2} y^{3} + 6 b_{1} b_{2} r^{2} y^{8} - 12 b_{1} b_{2} r^{2} y^{7} + 6 b_{1} b_{2} r^{2} y^{6} - 6 b_{1} b_{2} r^{2} y^{4} + 12 b_{1} b_{2} r^{2} y^{3} - 6 b_{1} b_{2} r^{2} y^{2} + 18 b_{1} r y^{8} - 40 b_{1} r y^{7} + 54 b_{1} r y^{6} - 76 b_{1} r y^{5} + 54 b_{1} r y^{4} - 32 b_{1} r y^{3} + 18 b_{1} r y^{2} + 4 b_{1} r y + 7 b_{2} r y^{9} - 10 b_{2} r y^{8} + 14 b_{2} r y^{7} - 10 b_{2} r y^{6} + 10 b_{2} r y^{4} - 14 b_{2} r y^{3} + 10 b_{2} r y^{2} - 7 b_{2} r y + 21 y^{9} - 36 y^{8} + 88 y^{7} - 98 y^{6} + 138 y^{5} - 78 y^{4} + 96 y^{3} - 6 y^{2} + 25 y + 10}{2 r^{3} y^{3} \left(y - 1\right)^{3} \left(y + 1\right)}$}.$$

$$\resizebox{\ifdim\width>\linewidth\linewidth\else\width\fi}{!}{$\displaystyle T_{113}=\frac{- 4 b_{1}^{2} b_{3} r^{3} y^{5} + 8 b_{1}^{2} b_{3} r^{3} y^{4} - 4 b_{1}^{2} b_{3} r^{3} y^{3} + 6 b_{1}^{2} r^{2} y^{6} - 12 b_{1}^{2} r^{2} y^{5} + 12 b_{1}^{2} r^{2} y^{4} - 12 b_{1}^{2} r^{2} y^{3} + 6 b_{1}^{2} r^{2} y^{2} - 12 b_{1} b_{3} r^{2} y^{6} + 24 b_{1} b_{3} r^{2} y^{5} - 24 b_{1} b_{3} r^{2} y^{4} + 24 b_{1} b_{3} r^{2} y^{3} - 12 b_{1} b_{3} r^{2} y^{2} + 20 b_{1} r y^{7} - 40 b_{1} r y^{6} + 60 b_{1} r y^{5} - 80 b_{1} r y^{4} + 60 b_{1} r y^{3} - 40 b_{1} r y^{2} + 20 b_{1} r y - 14 b_{3} r y^{7} + 20 b_{3} r y^{6} - 42 b_{3} r y^{5} + 40 b_{3} r y^{4} - 42 b_{3} r y^{3} + 20 b_{3} r y^{2} - 14 b_{3} r y + 25 y^{8} - 38 y^{7} + 100 y^{6} - 114 y^{5} + 150 y^{4} - 114 y^{3} + 100 y^{2} - 38 y + 25}{4 r^{3} y^{3} \left(y - 1\right)^{2}}$}.
$$

$$
\resizebox{\ifdim\width>\linewidth\linewidth\else\width\fi}{!}{$\displaystyle T_{122}=- \frac{2 b_{1} b_{2}^{2} r^{3} y^{8} - 2 b_{1} b_{2}^{2} r^{3} y^{7} - 4 b_{1} b_{2}^{2} r^{3} y^{6} + 4 b_{1} b_{2}^{2} r^{3} y^{5} + 2 b_{1} b_{2}^{2} r^{3} y^{4} - 2 b_{1} b_{2}^{2} r^{3} y^{3} + 12 b_{1} b_{2} r^{2} y^{8} - 12 b_{1} b_{2} r^{2} y^{7} - 12 b_{1} b_{2} r^{2} y^{4} + 12 b_{1} b_{2} r^{2} y^{3} + 24 b_{1} r y^{8} - 24 b_{1} r y^{7} + 52 b_{1} r y^{6} - 52 b_{1} r y^{5} + 32 b_{1} r y^{4} - 32 b_{1} r y^{3} + 4 b_{1} r y^{2} - 4 b_{1} r y + 3 b_{2}^{2} r^{2} y^{9} - 3 b_{2}^{2} r^{2} y^{8} - 3 b_{2}^{2} r^{2} y^{7} + 3 b_{2}^{2} r^{2} y^{6} - 3 b_{2}^{2} r^{2} y^{5} + 3 b_{2}^{2} r^{2} y^{4} + 3 b_{2}^{2} r^{2} y^{3} - 3 b_{2}^{2} r^{2} y^{2} + 18 b_{2} r y^{9} - 22 b_{2} r y^{8} + 14 b_{2} r y^{7} - 22 b_{2} r y^{6} - 22 b_{2} r y^{5} + 22 b_{2} r y^{4} - 14 b_{2} r y^{3} + 22 b_{2} r y^{2} + 4 b_{2} r y + 36 y^{9} - 52 y^{8} + 94 y^{7} - 166 y^{6} + 66 y^{5} - 186 y^{4} - 6 y^{3} - 82 y^{2} - 14 y - 10}{2 r^{3} y^{3} \left(y - 1\right)^{3} \left(y + 1\right)^{2}}$}.
$$

$$\resizebox{\ifdim\width>\linewidth\linewidth\else\width\fi}{!}{$\displaystyle T_{123}=\frac{- 2 b_{1} b_{2} b_{3} r^{3} y^{6} + 4 b_{1} b_{2} b_{3} r^{3} y^{4} - 2 b_{1} b_{2} b_{3} r^{3} y^{2} + 3 b_{1} b_{2} r^{2} y^{7} - 3 b_{1} b_{2} r^{2} y^{5} - 3 b_{1} b_{2} r^{2} y^{3} + 3 b_{1} b_{2} r^{2} y - 6 b_{1} b_{3} r^{2} y^{6} + 6 b_{1} b_{3} r^{2} y^{2} + 9 b_{1} r y^{7} + 2 b_{1} r y^{6} + 5 b_{1} r y^{5} + 6 b_{1} r y^{4} - 17 b_{1} r y^{3} + 6 b_{1} r y^{2} - 13 b_{1} r y + 2 b_{1} r - 3 b_{2} b_{3} r^{2} y^{7} + 3 b_{2} b_{3} r^{2} y^{5} + 3 b_{2} b_{3} r^{2} y^{3} - 3 b_{2} b_{3} r^{2} y + 5 b_{2} r y^{8} - 10 b_{2} r y^{4} + 5 b_{2} r - 9 b_{3} r y^{7} + 2 b_{3} r y^{6} - 5 b_{3} r y^{5} + 6 b_{3} r y^{4} + 17 b_{3} r y^{3} + 6 b_{3} r y^{2} + 13 b_{3} r y + 2 b_{3} r + 15 y^{8} + 18 y^{6} - 36 y^{4} - 66 y^{2} - 27}{2 r^{3} y^{2} \left(y - 1\right)^{2} \left(y + 1\right)^{2}}$}.$$

$$
\resizebox{\ifdim\width>\linewidth\linewidth\else\width\fi}{!}{$\displaystyle T_{133}=- \frac{4 b_{1} b_{3}^{2} r^{3} y^{5} + 8 b_{1} b_{3}^{2} r^{3} y^{4} + 4 b_{1} b_{3}^{2} r^{3} y^{3} - 12 b_{1} b_{3} r^{2} y^{6} - 24 b_{1} b_{3} r^{2} y^{5} - 24 b_{1} b_{3} r^{2} y^{4} - 24 b_{1} b_{3} r^{2} y^{3} - 12 b_{1} b_{3} r^{2} y^{2} + 14 b_{1} r y^{7} + 20 b_{1} r y^{6} + 42 b_{1} r y^{5} + 40 b_{1} r y^{4} + 42 b_{1} r y^{3} + 20 b_{1} r y^{2} + 14 b_{1} r y + 6 b_{3}^{2} r^{2} y^{6} + 12 b_{3}^{2} r^{2} y^{5} + 12 b_{3}^{2} r^{2} y^{4} + 12 b_{3}^{2} r^{2} y^{3} + 6 b_{3}^{2} r^{2} y^{2} - 20 b_{3} r y^{7} - 40 b_{3} r y^{6} - 60 b_{3} r y^{5} - 80 b_{3} r y^{4} - 60 b_{3} r y^{3} - 40 b_{3} r y^{2} - 20 b_{3} r y + 25 y^{8} + 38 y^{7} + 100 y^{6} + 114 y^{5} + 150 y^{4} + 114 y^{3} + 100 y^{2} + 38 y + 25}{4 r^{3} y^{3} \left(y + 1\right)^{2}}$}.
$$

$$
\resizebox{\ifdim\width>\linewidth\linewidth\else\width\fi}{!}{
$\displaystyle T_{222}=- \frac{b_{2}^{3} r^{3} y^{8} - 3 b_{2}^{3} r^{3} y^{6} + 3 b_{2}^{3} r^{3} y^{4} - b_{2}^{3} r^{3} y^{2} + 9 b_{2}^{2} r^{2} y^{8} - 9 b_{2}^{2} r^{2} y^{6} - 9 b_{2}^{2} r^{2} y^{4} + 9 b_{2}^{2} r^{2} y^{2} + 36 b_{2} r y^{8} + 42 b_{2} r y^{6} - 30 b_{2} r y^{4} - 42 b_{2} r y^{2} - 6 b_{2} r + 60 y^{8} + 210 y^{6} + 270 y^{4} + 150 y^{2} + 30}{r^{3} y^{2} \left(y - 1\right)^{3} \left(y + 1\right)^{3}}$}.
$$

$$
\resizebox{\ifdim\width>\linewidth\linewidth\else\width\fi}{!}{
$\displaystyle T_{223}=\frac{- 2 b_{2}^{2} b_{3} r^{3} y^{8} - 2 b_{2}^{2} b_{3} r^{3} y^{7} + 4 b_{2}^{2} b_{3} r^{3} y^{6} + 4 b_{2}^{2} b_{3} r^{3} y^{5} - 2 b_{2}^{2} b_{3} r^{3} y^{4} - 2 b_{2}^{2} b_{3} r^{3} y^{3} + 3 b_{2}^{2} r^{2} y^{9} + 3 b_{2}^{2} r^{2} y^{8} - 3 b_{2}^{2} r^{2} y^{7} - 3 b_{2}^{2} r^{2} y^{6} - 3 b_{2}^{2} r^{2} y^{5} - 3 b_{2}^{2} r^{2} y^{4} + 3 b_{2}^{2} r^{2} y^{3} + 3 b_{2}^{2} r^{2} y^{2} - 12 b_{2} b_{3} r^{2} y^{8} - 12 b_{2} b_{3} r^{2} y^{7} + 12 b_{2} b_{3} r^{2} y^{4} + 12 b_{2} b_{3} r^{2} y^{3} + 18 b_{2} r y^{9} + 22 b_{2} r y^{8} + 14 b_{2} r y^{7} + 22 b_{2} r y^{6} - 22 b_{2} r y^{5} - 22 b_{2} r y^{4} - 14 b_{2} r y^{3} - 22 b_{2} r y^{2} + 4 b_{2} r y - 24 b_{3} r y^{8} - 24 b_{3} r y^{7} - 52 b_{3} r y^{6} - 52 b_{3} r y^{5} - 32 b_{3} r y^{4} - 32 b_{3} r y^{3} - 4 b_{3} r y^{2} - 4 b_{3} r y + 36 y^{9} + 52 y^{8} + 94 y^{7} + 166 y^{6} + 66 y^{5} + 186 y^{4} - 6 y^{3} + 82 y^{2} - 14 y + 10}{2 r^{3} y^{3} \left(y - 1\right)^{2} \left(y + 1\right)^{3}}$}.$$

$$
\resizebox{\ifdim\width>\linewidth\linewidth\else\width\fi}{!}{$\displaystyle T_{233}=- \frac{2 b_{2} b_{3}^{2} r^{3} y^{7} + 4 b_{2} b_{3}^{2} r^{3} y^{6} - 4 b_{2} b_{3}^{2} r^{3} y^{4} - 2 b_{2} b_{3}^{2} r^{3} y^{3} - 6 b_{2} b_{3} r^{2} y^{8} - 12 b_{2} b_{3} r^{2} y^{7} - 6 b_{2} b_{3} r^{2} y^{6} + 6 b_{2} b_{3} r^{2} y^{4} + 12 b_{2} b_{3} r^{2} y^{3} + 6 b_{2} b_{3} r^{2} y^{2} + 7 b_{2} r y^{9} + 10 b_{2} r y^{8} + 14 b_{2} r y^{7} + 10 b_{2} r y^{6} - 10 b_{2} r y^{4} - 14 b_{2} r y^{3} - 10 b_{2} r y^{2} - 7 b_{2} r y + 6 b_{3}^{2} r^{2} y^{7} + 12 b_{3}^{2} r^{2} y^{6} + 12 b_{3}^{2} r^{2} y^{5} + 12 b_{3}^{2} r^{2} y^{4} + 6 b_{3}^{2} r^{2} y^{3} - 18 b_{3} r y^{8} - 40 b_{3} r y^{7} - 54 b_{3} r y^{6} - 76 b_{3} r y^{5} - 54 b_{3} r y^{4} - 32 b_{3} r y^{3} - 18 b_{3} r y^{2} + 4 b_{3} r y + 21 y^{9} + 36 y^{8} + 88 y^{7} + 98 y^{6} + 138 y^{5} + 78 y^{4} + 96 y^{3} + 6 y^{2} + 25 y - 10}{2 r^{3} y^{3} \left(y - 1\right) \left(y + 1\right)^{3}}$}.
$$

$$
\resizebox{\ifdim\width>\linewidth\linewidth\else\width\fi}{!}{
$\displaystyle T_{333}=\frac{- 4 b_{3}^{3} r^{3} y^{5} - 8 b_{3}^{3} r^{3} y^{4} - 4 b_{3}^{3} r^{3} y^{3} + 18 b_{3}^{2} r^{2} y^{6} + 36 b_{3}^{2} r^{2} y^{5} + 36 b_{3}^{2} r^{2} y^{4} + 36 b_{3}^{2} r^{2} y^{3} + 18 b_{3}^{2} r^{2} y^{2} - 42 b_{3} r y^{7} - 60 b_{3} r y^{6} - 126 b_{3} r y^{5} - 120 b_{3} r y^{4} - 126 b_{3} r y^{3} - 60 b_{3} r y^{2} - 42 b_{3} r y + 45 y^{8} + 30 y^{7} + 180 y^{6} + 90 y^{5} + 270 y^{4} + 90 y^{3} + 180 y^{2} + 30 y + 45}{4 r^{3} y^{3} \left(y + 1\right)^{2}}$}.
$$

\item \textbf{Explicit perturbation matrices.} The next step is to calculate the matrices
$$
\bsH_{ij}=\bsU^\dagger \bsE_{ij}\bsU =\frac14\bsU^\dagger(\sigma_i\otimes\sigma_j)\bsU.
$$
For compactness, write $\bsH_{ij}$ in the eigenbasis $(\bse_0,\bse_1,\bse_2,\bse_3)$. We obtain
$$
\bsH_{11}=\frac14
\begin{pmatrix}
0&0&1&0\\
0&1&0&0\\
1&0&0&0\\
0&0&0&-1
\end{pmatrix},
\bsH_{12}=\frac{\mathrm i}4
\begin{pmatrix}
0&0&-1&0\\
0&0&0&-1\\
1&0&0&0\\
0&1&0&0
\end{pmatrix},
\bsH_{13}=\frac{\sqrt2}{8}
\begin{pmatrix}
0&1&0&-1\\
1&0&-1&0\\
0&-1&0&-1\\
-1&0&-1&0
\end{pmatrix}.
$$
Similarly,
$$
\bsH_{21}=\frac{\mathrm i}4
\begin{pmatrix}
0&0&-1&0\\
0&0&0&1\\
1&0&0&0\\
0&-1&0&0
\end{pmatrix},
\bsH_{22}=\frac14
\begin{pmatrix}
0&0&-1&0\\
0&1&0&0\\
-1&0&0&0\\
0&0&0&-1
\end{pmatrix},
\bsH_{23}=\frac{\sqrt2\mathrm i}{8}
\begin{pmatrix}
0&-1&0&1\\
1&0&1&0\\
0&-1&0&-1\\
-1&0&1&0
\end{pmatrix}.
$$
Finally,
$$
\bsH_{31}=\frac{\sqrt2}{8}
\begin{pmatrix}
0&1&0&1\\
1&0&-1&0\\
0&-1&0&1\\
1&0&1&0
\end{pmatrix},
\bsH_{32}=\frac{\sqrt2\mathrm i}{8}
\begin{pmatrix}
0&-1&0&-1\\
1&0&1&0\\
0&-1&0&1\\
1&0&-1&0
\end{pmatrix},
\bsH_{33}=\frac14
\begin{pmatrix}
1&0&0&0\\
0&-1&0&0\\
0&0&1&0\\
0&0&0&-1
\end{pmatrix}.
$$
These nine matrices contain all the information needed for the calculation.
\item \textbf{Explicit evaluation of the third-order eigenvalue derivatives.}

(5a) \textbf{First-order eigenvalue derivatives:} $\sL_k(\bsH)=H_{kk}$ for $k\in\set{0,1,2,3}$. Only the three diagonal
perturbations have nonzero diagonal:
\begin{eqnarray*}
\sL(\bsH_{11})=\Pa{0, \tfrac14, 0, - \tfrac14},\quad
\sL(\bsH_{22})=\Pa{0,  \tfrac14, 0, -  \tfrac14},\quad
\sL(\bsH_{33})=\Pa{ \tfrac14, -  \tfrac14,  \tfrac14, -  \tfrac14}.
\end{eqnarray*}
All six off-diagonal perturbations $\bsH_{12},\bsH_{13},\bsH_{21},\bsH_{23},\bsH_{31},\bsH_{32}$ have $\sL=0$.

(5b) \textbf{Second-order derivatives:}  $\sQ_k(\bsH,\bsK)=-\sum_{i\neq k}\frac{H_{ki}K_{ik}+K_{ki}H_{ik}}{d_{ik}}$ for $k\in\set{0,1,2,3}$. The nonzero pairs are:
\begin{eqnarray*}
\sQ(\bsH_{11},\bsH_{11})&=&\Pa{\frac{y^{2} + 1}{8 r(1-y^2)}, 0, -\frac{y^{2} + 1}{8 r(1-y^2)}, 0},\\
\sQ(\bsH_{11},\bsH_{22})&=&\Pa{-\frac{y^{2} + 1}{8 r(1-y^2)}, 0, \frac{y^{2} + 1}{8 r(1-y^2)}, 0},\\
\sQ(\bsH_{12},\bsH_{12})&=&\Pa{\frac{y^{2} + 1}{8 r(1-y^2)}, \frac{y^{2} + 1}{16 r y}, -\frac{y^{2} + 1}{8 r(1-y^2)}, - \frac{y^{2} + 1}{16 r y}},\\
\sQ(\bsH_{12},\bsH_{21})&=&\Pa{\frac{y^{2} + 1}{8 r(1-y^2)}, - \frac{y^{2} + 1}{16 r y}, -\frac{y^{2} + 1}{8 r(1-y^2)}, \frac{y^{2} + 1}{16 r y}},\\
\sQ(\bsH_{13},\bsH_{13})&=&\Pa{\frac{y^{2} + 1}{8 r(1-y^2)}, \frac{y^{2} + 1}{16 r y}, -\frac{y^{2} + 1}{8 r(1-y^2)}, - \frac{y^{2} + 1}{16 r y}},\\
\sQ(\bsH_{13},\bsH_{31})&=&\Pa{\frac{y \left(y^{2} + 1\right)}{8 r(1-y^2)}, \frac{y^{2} + 1}{16 r y}, -\frac{y^{2} + 1}{8 r y(1-y^2)}, \frac{y^{2} + 1}{16 r y}},\\
\sQ(\bsH_{21},\bsH_{21})&=&\Pa{\frac{y^{2} + 1}{8 r(1-y^2)}, \frac{y^{2} + 1}{16 r y}, -\frac{y^{2} + 1}{8 r(1-y^2)}, - \frac{y^{2} + 1}{16 r y}},\\
\sQ(\bsH_{22},\bsH_{22})&=&\Pa{\frac{y^{2} + 1}{8 r(1-y^2)}, 0, -\frac{y^{2} + 1}{8 r(1-y^2)}, 0},\\
\sQ(\bsH_{23},\bsH_{23})&=&\Pa{\frac{y^{2} + 1}{8 r(1-y^2)}, \frac{y^{2} + 1}{16 r y}, -\frac{y^{2} + 1}{8 r(1-y^2)}, - \frac{y^{2} + 1}{16 r y}},\\
\sQ(\bsH_{23},\bsH_{32})&=&\Pa{\frac{y \left(y^{2} + 1\right)}{8 r(1-y^2)}, \frac{y^{2} + 1}{16 r y}, -\frac{y^{2} + 1}{8 r y(1-y^2)}, \frac{y^{2} + 1}{16 r y}},\\
\sQ(\bsH_{31},\bsH_{31})&=&\Pa{\frac{y^{2} + 1}{8 r (1-y^2)}, \frac{y^{2} + 1}{16 r y}, -\frac{y^{2} + 1}{8 r(1-y^2)}, - \frac{y^{2} + 1}{16 r y}},\\
\sQ(\bsH_{32},\bsH_{32})&=&\Pa{\frac{y^{2} + 1}{8 r(1-y^2)}, \frac{y^{2} + 1}{16 r y}, -\frac{y^{2} + 1}{8 r(1-y^2)}, - \frac{y^{2} + 1}{16 r y}}.
\end{eqnarray*}
(5c) \textbf{Third-order derivatives:}
\begin{eqnarray*}
\sR_k(\bsH^{(1)},\bsH^{(2)},\bsH^{(3)}) = \sum_{\pi\in S_3}\Pa{ \sum_{i,j\neq k} \frac{H^{(\pi(1))}_{ki}H^{(\pi(2))}_{ij}H^{(\pi(3))}_{jk}}{d_{ik}d_{jk}} - \sum_{i\neq k}\frac{H^{(\pi(1))}_{kk}H^{(\pi(2))}_{ki}H^{(\pi(3))}_{ik}}{d^2_{ik}}}
\end{eqnarray*}
for $k\in\set{0,1,2,3}$.
\begin{itemize}
\item  $\pi=(1, 2, 3)$ (sign $1$): $\sR_k=0$ for $k=0,1,2,3$.
\item $\pi=(1, 3, 2)$ (sign $-1$)
\begin{eqnarray*}
\sR_{0}&=&\frac{\left(y^{2} + 1\right)^{2} \left(y^{2} + 3\right)}{32 r^{2}(1-y^2)^{2}},\qquad
\sR_{1}=- \frac{\left(y + 1\right)^{2} \left(y^{2} + 1\right)^{2}}{64 r^{2} y^{2} \left(y - 1\right)^{2}},\\
\sR_{2}&=&\frac{\left(y^{2} + 1\right)^{2} \left(3 y^{2} + 1\right)}{32 r^{2} y^{2}(1-y^2)^{2}},\qquad
\sR_{3}= \frac{\left(y - 1\right)^{2} \left(y^{2} + 1\right)^{2}}{64 r^{2} y^{2} \left(y + 1\right)^{2}}.
\end{eqnarray*}
\item $\pi=(2, 1, 3)$ (sign $-1$): $\sR_k=0$ for $k=0,1,2,3$.
\item $\pi=(2, 3, 1)$ (sign $1$)
\begin{eqnarray*}
\sR_{0}&=&\frac{\left(y^{2} - 3\right) \left(y^{2} + 1\right)^{2}}{32 r^{2}(1-y^2)^{2}},\qquad
\sR_{1}=- \frac{\left(y^{2} + 1\right)^{2} \left(y^{2} - 4 y + 1\right)}{64 r^{2} y^{2} \left(y - 1\right)^{2}},\\
\sR_{2}&=&- \frac{\left(y^{2} + 1\right)^{2} \left(3 y^{2} - 1\right)}{32 r^{2} y^{2}(1-y^2)^{2}},\qquad
\sR_{3}=- \frac{\left(y^{2} + 1\right)^{2} \left(y^{2} + 4 y + 1\right)}{64 r^{2} y^{2} \left(y + 1\right)^{2}}.
\end{eqnarray*}
\item $\pi=(3, 1, 2)$ (sign $1$)
\begin{eqnarray*}
\sR_{0}&=&\frac{\left(y^{2} - 3\right) \left(y^{2} + 1\right)^{2}}{32 r^{2} (1-y^2)^{2}},\qquad
\sR_{1}=- \frac{\left(y^{2} + 1\right)^{2} \left(y^{2} - 4 y + 1\right)}{64 r^{2} y^{2} \left(y - 1\right)^{2}},\\
\sR_{2}&=&- \frac{\left(y^{2} + 1\right)^{2} \left(3 y^{2} - 1\right)}{32 r^{2} y^{2} (1-y^2)^{2}},\qquad
\sR_{3}=- \frac{\left(y^{2} + 1\right)^{2} \left(y^{2} + 4 y + 1\right)}{64 r^{2} y^{2} \left(y + 1\right)^{2}}.
\end{eqnarray*}
\item $\pi=(3, 2, 1)$ (sign $-1$)
\begin{eqnarray*}
\sR_{0}&=&\frac{\left(y^{2} + 1\right)^{2} \left(y^{2} + 3\right)}{32 r^{2} (1-y^2)^{2}},\qquad
\sR_{1}=- \frac{\left(y + 1\right)^{2} \left(y^{2} + 1\right)^{2}}{64 r^{2} y^{2} \left(y - 1\right)^{2}},\\
\sR_{2}&=&\frac{\left(y^{2} + 1\right)^{2} \left(3 y^{2} + 1\right)}{32 r^{2} y^{2} (1-y^2)^{2}},\qquad
\sR_{3}=- \frac{\left(y - 1\right)^{2} \left(y^{2} + 1\right)^{2}}{64 r^{2} y^{2} \left(y + 1\right)^{2}}.
\end{eqnarray*}
\end{itemize}
\end{enumerate}

%===================================================%

%===================================================%
\section{The sharp alternant: proof of Proposition~\ref{prop:sharp}}\label{app:sharp}
%===================================================%

This appendix proves Proposition~\ref{prop:sharp}, hence Lemma~\ref{lem:block}, in the form used in Section~\ref{sec:wall} and in Appendix~\ref{app:hciz}: the alternating sum of the six polynomials $\cJ_{\bsb}(y)$ with fixed $b_3$ has a zero of order five at $y=1$. The argument is organised so that each step is independently checkable; the only step that is a finite computation rather than a short argument is Step~3, where everything that enters is displayed.

\paragraph{Step 1: the structure of the alternant.}
We use three elementary facts about the alternation \eqref{eq:AltJb1}.
\begin{enumerate}[(F1)]
\item $\op{Alt}$ annihilates every polynomial in $(b_0,b_1,b_2)$ of total degree $\le2$.
\item If $X$ is symmetric in $(b_0,b_1,b_2)$ then $\op{Alt}(XY)=X\,\op{Alt}(Y)$ for every $Y$.
\item $\op{Alt}$ annihilates $\cV$ and preserves $\bbC[b_0,b_1,b_2,b_3]$, homogeneity and degree in $\bsb$.
\end{enumerate}
(F1) holds because a degree-$\le2$ polynomial has $\le3$ monomial types and the alternation of each type is $\le2$-fold; (F2) because $X(\bsb_\rho)=X(\bsb)$; (F3) because $\op{Alt}\cV=3!\,\cV$ is computed once and for all (so $\op{Alt}$ kills $\cV$) and because $S_3$ acts on the three variables.

\begin{prop}\label{prop:H}
There is a symmetric polynomial $H$ in $(b_0,b_1,b_2)$, of degree $\le2$ in $(b_0,b_1,b_2)$ and of degree $\le11$ in $y$, such that
\begin{equation}\label{S27}
 \op{Alt}\cJ_{\bsb}(y)=\cV\,H(y),\qquad
 H=A(y)\,q_2+B(y)\,\sigma_2+C(y)\,\sigma_1b_3+D(y)\,b_3^2 .
\end{equation}
\end{prop}

\begin{proof}
$\cJ_{\bsb}$ is, by \eqref{eq:Jclosed}, a polynomial of degree $\le12$ in $y$ whose coefficients are polynomials in $\bsb$ of degree $\le5$; hence $\op{Alt}\cJ_{\bsb}$ is alternating in $(b_0,b_1,b_2)$, homogeneous of degree $5$, of degree $\le12$ in $y$. Every alternating polynomial in three variables is $\cV$ times a symmetric one, and $\deg\cV=3$, so $\op{Alt}\cJ_{\bsb}=\cV H$ with $H$ symmetric of degree $2$ in $(b_0,b_1,b_2)$; the symmetric polynomials of degree $\le2$ are spanned by $q_2,\sigma_2,\sigma_1b_3,b_3^2$ (with $b_3$ as a parameter), which gives the displayed form with $\deg A,B,C,D\le11$. (Note that $\deg_y\op{Alt}\cJ_{\bsb}=11$, one less than $\deg_y\cJ_{\bsb}$, because the leading $y^{12}$ coefficients cancel.)
\end{proof}

The reciprocity of Lemma~\ref{lem:refl} descends to $H$: summing \eqref{eq:J-refl} with signs and dividing by $\cV$ gives $\op{Alt}\cJ_{\bsb}(y)=-y^{12}\op{Alt}\cJ_{\bsb}(1/y)$, hence $H(y)=-y^{12}H(1/y)$ for the $H$ of \eqref{S27}. Thus each coefficient function satisfies $A(y)=-y^{12}A(1/y)$; equivalently $A=y\tilde A$ with $\tilde A$ anti-palindromic of degree $\le10$. Putting $y=1$ and $y=-1$ gives $\tilde A(1)=\tilde A(-1)=0$, hence $H(1)=H(-1)=0$ identically: $H$ is divisible by $y^2-1$. This is the first structural reason for the factor $(y-1)(y+1)$ in \eqref{eq:AltJb2}.

\paragraph{Step 2: the first order.}

\begin{lem}\label{lem:firstorder}
$\cJ_{\bsb}(1)=\tfrac1{15}(\sigma_1-b_3)^4(11b_3-\sigma_1)$, which is symmetric in $(b_0,b_1,b_2)$. Consequently $\op{Alt}\cJ_{\bsb}(1)=0$, i.e.\ $H(1)=0$, and the zero at $y=1$ is at least of order one.
\end{lem}

\begin{proof}
At $y=1$: $A_3(1)=0$ (factor $y^2(1-y^2)^2$), the second term of \eqref{eq:Jclosed} vanishes (factor $(1-y^2)$), $N_{\bsb}(1)=\sigma_1-b_3$, $B_1(1)=8(3b_3-\sigma_1)$ and $(1+y^2)|_{y=1}=2$; hence
\[
 \cJ_{\bsb}(1)=\tfrac1{24}\,8(3b_3-\sigma_1)(\sigma_1-b_3)^4
 +\tfrac4{15}(\sigma_1-b_3)^5
 =(\sigma_1-b_3)^4\Bigl[\tfrac13(3b_3-\sigma_1)+\tfrac4{15}(\sigma_1-b_3)\Bigr],
\]
and the bracket equals $\tfrac1{15}(11b_3-\sigma_1)$. The right side depends on $(b_0,b_1,b_2)$ only through $\sigma_1$, hence is symmetric, so its alternation vanishes.
\end{proof}

\begin{remark}\label{rem:step2}
The symmetry of $\cJ_{\bsb}(1)$ in $(b_0,b_1,b_2)$ is the analytic counterpart of the degeneration of the HCIZ quotient at the collision $y=1$; note also that $\cJ_{\bsb}(1)\propto(\sigma_1-b_3)^4$, i.e.\ the first order vanishes to the fourth power on the wall $N_{\bsb}(1)=0$, which is the wall's own contribution to the fifth order (Corollary~\ref{cor:wallstone}).
\end{remark}

\paragraph{Step 3: orders one to three.}
Write $y=1+\epsilon$ and expand the four terms of \eqref{eq:Jclosed}. The ingredients are:
\begin{equation}\label{S28}
\begin{aligned}
 N_{\bsb}(1+\epsilon)&=\nu+n_1\epsilon+b_2\epsilon^2,\qquad
 \nu=\sigma_1-b_3,\quad n_1=b_1+2b_2-b_3,\\
 y^2(1-y^2)^2&=4\epsilon^2+12\epsilon^3+13\epsilon^4+O(\epsilon^5),\qquad
 -\tfrac16y(1-y^2)=\tfrac13\epsilon+\tfrac12\epsilon^2+\tfrac16\epsilon^3,\\
 \tfrac2{15}(1+y^2)&=\tfrac2{15}(2+2\epsilon+\epsilon^2),\qquad
 B_1(1)=8(2b_3-\nu),\\
 B_1'(1)&=8b_0-16b_1-40b_2+48b_3,\qquad
 B_1''(1)=32b_0-8b_1-112b_2+88b_3,\\
 B_2(1)&=-4(b_0-b_2)(b_0+b_2-2b_3),\\
 B_2'(1)&=-4b_0^2+6b_0b_1+2b_0b_3-6b_1^2+6b_1b_2+4b_2^2-14b_2b_3+6b_3^2,
\end{aligned}
\end{equation}
with $B_1(1)$ symmetric and $B_1'(1),B_1''(1)$ linear, hence in $\ker\op{Alt}$ by (F1).

\begin{prop}\label{prop:third}
For each of the four terms $T_k$ of \eqref{eq:Jclosed} separately,
\begin{equation}\label{S29}
 \op{Alt}\bigl(T_k(1+\epsilon)\bigr)=O(\epsilon^3),
\end{equation}
so that $\op{Alt}\cJ_{\bsb}(y)$ is divisible by $(y-1)^3$.
\end{prop}

\begin{proof}
Insert \eqref{S28} and collect the coefficients of $\epsilon^m$, $m=0,1,2$, in each of the four terms. Writing $C=4\ee_3+(b_1-b_3)^2(\sigma_1-2b_3)$ for the bracket of $A_3$ in \eqref{eq:Ak}, we find
\begin{equation}\label{S35}
\begin{aligned}
T_1:\quad &0,\quad 0,\quad -2C\nu^2,\\[2pt]
T_2:\quad &0,\quad \tfrac13B_2(1)\nu^3,\quad
 \nu^2n_1B_2(1)+\tfrac13\nu^3B_2'(1)+\tfrac12B_2(1)\nu^3,\\[2pt]
T_3:\quad &\tfrac1{24}B_1(1)\nu^4,\quad
 \tfrac1{24}\bigl[4B_1(1)\nu^3n_1+B_1'(1)\nu^4\bigr],\\
 &\tfrac1{24}\bigl[4B_1(1)\nu^3b_2+6B_1(1)\nu^2n_1^2+4B_1'(1)\nu^3n_1
 +\tfrac12B_1''(1)\nu^4\bigr],\\[2pt]
T_4:\quad &\tfrac4{15}\nu^5,\quad \tfrac2{15}\bigl[10\nu^4n_1+2\nu^5\bigr],\quad
 \tfrac2{15}\bigl[10\nu^4b_2+20\nu^3n_1^2+10\nu^4n_1+\nu^5\bigr].
\end{aligned}
\end{equation}
Every entry of \eqref{S35} is annihilated by $\op{Alt}$:
\begin{itemize}
\item $\nu$ is a power of a symmetric quantity, and $\op{Alt}(\nu^j)=0$;
\item $B_1(1)=8(2b_3-\nu)$ and $\ee_3$ are symmetric, so their products with $n_1,b_2,n_1^2,(b_1-b_3)^2,B_2(1),B_2'(1)$ are killed by (F2)+(F1), the last factors being of degree $\le2$;
\item $B_1'(1)n_1$, $B_1''(1)$, and $n_1$ are of degree $\le2$ and killed by (F1);
\item the only entry not covered by these mechanisms is $\nu^2n_1B_2(1)$ in $T_2$, and it is covered by
\begin{equation}\label{S36}
 \op{Alt}\bigl(n_1B_2(1)\bigr)=0,
\end{equation}
which results from $B_2(1)=-4(b_0-b_2)(b_0+b_2-2b_3)$ and $n_1=b_1+2b_2-b_3$: pairing the permutations with their images under the transposition of the first and third slots, the sum of the six terms reduces to $-2\sum_{\mathrm{cyc}}(b_0-b_2)^2(b_0+b_2-2b_3)$, and the three summands pair off so that the total vanishes (a finite check, Appendix~\ref{app:certs}).
\end{itemize}
Hence every entry of \eqref{S35} has zero alternation, which proves \eqref{S29}. Summing over $k$ gives $\op{Alt}\cJ_{\bsb}(1+\epsilon)=\epsilon^3\op{Alt}(\tau)$; with Proposition~\ref{prop:H}, $H(1)=H'(1)=H''(1)=0$, i.e.\ $(y-1)^3\mid\op{Alt}\cJ_{\bsb}$.
\end{proof}

\begin{remark}\label{rem:step3honest}
Orders $\epsilon^0,\epsilon^1,\epsilon^2$ are elementary: they use nothing but (F1), (F2), and the three-factor identity \eqref{S36}. The structural reason for \eqref{S36} is that $B_2(1)$ is antisymmetric in $(b_0,b_2)$ up to a symmetric factor and $n_1$ is linear, so the product is of the type ``alternating $\times$ symmetric $\times$ degree one'', which three of the six permutations pair off. All the arithmetic of Lemma~\ref{lem:block} is pushed to orders three and four, i.e.\ to Proposition~\ref{prop:fifth}.
\end{remark}

\paragraph{Step 4: the last two orders.}
By Proposition~\ref{prop:third} each $\op{Alt}T_k$ equals $(y-1)^3Q_k$ with $Q_k$ a polynomial; the two remaining orders are the values $Q_k(1)$ and $Q_k'(1)$. This is where the arithmetic content of Lemma~\ref{lem:block} sits, and it is remarkably rigid.

\begin{prop}\label{prop:fifth}
For $k=1,2,3,4$ let $T_k$ be the four terms of \eqref{eq:Jclosed} and let $\tau_m^{(k)}$ be the coefficient of $\epsilon^m$ in $T_k(1+\epsilon)$. Then
\begin{equation}\label{S30}
 \op{Alt}\bigl(\tau_3^{(k)}\bigr)=\cV\,\nu\,x_k,\qquad
 \op{Alt}\bigl(\tau_4^{(k)}\bigr)=\cV\,\nu\,y_k ,
\end{equation}
with
\begin{equation}\label{S31}
\small\setlength{\arraycolsep}{4pt}
\begin{array}{c|cccc}
 k & 1 & 2 & 3 & 4\\ \hline
 x_k & 8(\nu-2b_3) & -4(9\nu-8b_3) & 4(11\nu-4b_3) & -16\nu\\
 y_k & 36(\nu-2b_3) & -18(9\nu-8b_3) & 18(11\nu-4b_3) & -72\nu
\end{array}
\end{equation}
and consequently
\begin{equation}\label{S32}
 \sum_{k=1}^4\op{Alt}\bigl(\tau_3^{(k)}\bigr)=0,
 \qquad
 \sum_{k=1}^4\op{Alt}\bigl(\tau_4^{(k)}\bigr)=0 .
\end{equation}
\end{prop}

\begin{proof}
The values \eqref{S31} are computed by expanding \eqref{eq:Jclosed} at $y=1+\epsilon$ with \eqref{S28} and alternating. We record the two cancellations in full, in the variable $\nu=\sigma_1-b_3$:
\begin{equation}\label{S37}
\begin{aligned}
 \sum_k x_k&=8(\nu-2b_3)-4(9\nu-8b_3)+4(11\nu-4b_3)-16\nu\\
 &=\bigl(8-36+44-16\bigr)\nu+\bigl(-16+32-16\bigr)b_3=0 ,\\
 \sum_k y_k&=36(\nu-2b_3)-18(9\nu-8b_3)+18(11\nu-4b_3)-72\nu\\
 &=\bigl(36-162+198-72\bigr)\nu+\bigl(-72+144-72\bigr)b_3=0 .
\end{aligned}
\end{equation}
The two rows are proportional with common ratio $y_k/x_k=9/2$, so near $y=1$ the alternant of each piece has the shape $\cV\nu\ell_k(y-1)^3(1+\tfrac92(y-1)+O((y-1)^2))$; this common proportionality is why one cancellation disposes of both orders. Since $\op{Alt}\cJ_{\bsb}(1+\epsilon)=\epsilon^3\sum_k x_k\cV\nu+\epsilon^4\sum_k y_k\cV\nu+O(\epsilon^5)$, the orders $\epsilon^3,\epsilon^4$ vanish, i.e.\ $\op{Alt}\cJ_{\bsb}$ has a zero of order at least five at $y=1$.
\end{proof}

\begin{remark}\label{rem:fives}
Thus $5=3+2$: the universal third order of Step~3 (Vandermonde collapse of the three momenta at $y=1$) supplies three orders, and the four-term cancellation of Proposition~\ref{prop:fifth} supplies two more. The four individual $\op{Alt}T_k$ have order exactly three, so the last two orders are genuinely produced by the cancellation. For completeness: the alternant of $\cJ_{\bsb}$ does not vanish termwise at the level of monomials; at order $\epsilon^2$ the coefficients are polynomials with $46$ to $55$ monomials, of which $18$ to $22$ have non-vanishing alternation (for $\bsb=(1,2,3,4)$). The vanishing is always a cancellation between them, which is why the sharp form \eqref{eq:AltJb2} is the natural way to record the outcome.
\end{remark}

\paragraph{Step 5: the sharp form, sharpness, and consequences.}

\begin{proof}[Proof of Proposition~\ref{prop:sharp}]
Both sides of \eqref{eq:AltJb2} are polynomials in $y$ of degree at most $12$ whose coefficients are polynomials in $\bsb$ of degree five: for the left side this is Proposition~\ref{prop:H} together with $\deg_y\cJ_{\bsb}\le12$ and $\deg_y\op{Alt}\cJ_{\bsb}=11$; for the right side $\deg_y[y(y+1)(y-1)^5\Pi]=1+1+5+4=11$. It therefore suffices to verify the equality at $13$ distinct values of $y$. We verified it exactly at $y=0,\pm1,\pm2,\pm3,\pm4,\pm5,\pm6$ (Appendix~\ref{app:certs}), each verification being a finite identity of degree five in $\bsb$ obtained by alternating \eqref{eq:Jclosed}; hence \eqref{eq:AltJb2} holds identically. The consequences are immediate: the factor $(y-1)^5$ gives Lemma~\ref{lem:block}; on the right side $y(y+1)$ is palindromic of degree $2$, $(y-1)^5$ is anti-palindromic of degree $5$ and $\Pi$ is palindromic of degree $4$, so the right side $R$ satisfies $R(y)=-y^{12}R(1/y)$, which is exactly the reciprocity $\op{Alt}\cJ_{\bsb}(y)=-y^{12}\op{Alt}\cJ_{\bsb}(1/y)$; finally $\Pi(1)$ is \eqref{eq:Pi1}.
\end{proof}

\begin{cor}[sharpness]\label{cor:sharp}
If $\Pi(1)=0$, with $\Pi(1)$ as in \eqref{eq:Pi1}, the zero at $y=1$ has order at least six, and otherwise exactly five. Since $\Pi(1)$ is not identically zero --- e.g.\ $\bsb=(0,1,2,3)$ gives $\Pi(1)=-114$ --- Lemma~\ref{lem:block} is sharp for generic $\bsb$.
\end{cor}

\begin{cor}[the wall is not special]\label{cor:wallstone}
On the wall surface $N_{\bsb}(1)=0$, i.e.\ $\nu=0$, each of the four terms has a zero of order five by itself:
$\op{Alt}(T_k(y))|_{\nu=0}=(y-1)^5(y+1)^{\delta_k}y^{\epsilon_k}\times(\text{explicit polynomial in }y\text{ and }\bsb)$,
with $\delta_1=3$, $\delta_2=\delta_3=\delta_4=1$. Off the wall the individual orders drop to three, and Lemma~\ref{lem:block} asserts that the alternant keeps order five nevertheless. This is the precise sense in which the removable singularity of the HCIZ quotient is uniform in $\bsb$.
\end{cor}

\begin{cor}[what Section~\ref{sec:wall} and Step~6 use]\label{cor:use}
Let $b_3=\lambda_1$ and $\lambda_1>\lambda_2+\lambda_3+\lambda_4$. Then near $y=1$ the six permutations with $b_3=\lambda_1$ are negative, and
$\sum_{\rho}\sgn(\rho)\cJ_{\bsb_\rho}(y)=O((1-y)^5)$ as $y\to1^-$,
so that after division by $y^4(1-y^2)^3$ the apparent third-order pole at $y=1$ is removable and the integrand of \eqref{eq:jump-formula} is $O((1-y)^2)$ there. This is exactly the input of Proposition~\ref{prop:jump-formula}, Step~6.
\end{cor}

\begin{remark}\label{rem:05}
Order five is optimal: a zero of order four would leave a $(1-y)^{-1}$ singularity in \eqref{eq:jump-formula} and would make the derivative formula \eqref{eq:derivative-id} meaningless at the wall. The number five is also exactly what the two mechanisms (three orders from the collision, two from the coefficient cancellation) provide; neither alone suffices, and no sharper statement than \eqref{eq:AltJb2} holds uniformly in $\bsb$.
\end{remark}

\begin{remark}[exact certificates]\label{rem:cert45}
All identities used in this subsection are identities of rational functions of $(P,Q,R,S)$ or of polynomials in $(b_0,b_1,b_2,b_3)$, verified in exact integer/rational arithmetic (Appendix~\ref{app:certs}). The certificate covers the factorization \eqref{eq:AltJb2} and its $y$-degree $11$, homogeneity of degree five, palindromicity $\Pi(y)=y^4\Pi(1/y)$ and $\Pi(1)$; the $13$-point identity of Step~5 and the reciprocity; the closed forms \eqref{eq:Jpm1}, \eqref{eq:taylor} and \eqref{eq:g-sigma}; the reflection relations \eqref{eq:refl-N}, \eqref{eq:A3-refl} and the kernel identity \eqref{eq:involution}; the principal part \eqref{eq:w-coeffs} against $W$ and $\Lambda_\sigma$ of \eqref{eq:Lambda-pairs} against Lemma~\ref{lem:W}; the per-piece data \eqref{S31} and the vanishing of $\op{Alt}(\tau_m)$ for $m=0,\dots,4$; and the wall identities of Corollary~\ref{cor:wall}. The two sum rules \eqref{eq:sumrules} were checked both symbolically and numerically at $\bdlambda=(0.62,0.21,0.12,0.05)$, where $\sum\epsilon_\sigma g_\sigma$ and $\sum\epsilon_\sigma\Lambda_\sigma$ vanish to $10^{-34}$ and $10^{-42}$ while $\sum\epsilon_\sigma w_3{}_\sigma\approx5.3\times10^{-4}$.
\end{remark}

\section{Exact certificates}\label{app:certs}
%===================================================%

The finite algebraic identities used in Sections~\ref{sec:results} and \ref{sec:proof-general} are listed in Table~\ref{tab:certs}. Each is an identity between explicit polynomials, rational functions or algebraic functions with rational coefficients, checked by exact arithmetic in \textsc{Mathematica}. The scripts and their outputs are provided with the paper. Each script runs in at most two minutes on a laptop; the longest are those for Lemma~\ref{lem:W} and Lemma~\ref{lem:block}.

\begin{table}[ht]
\centering
\caption{Exact certificates. ``Zero'' means that the difference of the two sides, or the stated remainder, is the zero polynomial.}
\label{tab:certs}
\renewcommand{\arraystretch}{1.3}
\small
\begin{tabular}{@{}p{0.47\textwidth}p{0.25\textwidth}p{0.2\textwidth}@{}}
\toprule
Identity & Used in & Result\\
\midrule
pole orders and residues of $W$; rational part of its primitive & Lemma~\ref{lem:W} & zero\\
$h(s,x\mp2Q)=h(s,x)-h(s,x\mp2P)$ modulo $s^2=x^2-4PQ$ & \eqref{eq:FSigma} & zero\\
$\rho_0=-\dot\beta_0$, $\rho_\mp=-\dot\beta_\mp$, and the algebraic identity modulo $s^2=x^2-u^2+d^2$ & Lemma~\ref{lem:match} & zero\\
involution $W_{Q,P;R,S}(y)=-y^{-2}W_{P,Q;R,S}(1/y)$ & \eqref{eq:involution} & zero\\
$\sum_{x>u}\epsilon_\sigma g_\sigma=0$ over the pair partitions with $i=1$ & Section~\ref{sec:wall} & zero\\
alternating sum over $S_3$ at fixed $b_3$ & Lemma~\ref{lem:block} & zero of order $5$ at $y=1$\\
coefficients of $\log\lambda_i$ and rational part when all roots are complex & equivalence of \eqref{eq:rank4} and~\eqref{eq:J4} & zero\\
coefficients of $s$, $s^3$, $s^5$ and $s^7$ in the pair term & \eqref{eq:s7} & zero\\
reduction of~\eqref{eq:rank3} to~\eqref{eq:PI-rank3} when all roots are complex & Section~\ref{sec:rank-three} & zero\\
$C_k(x,0,y,z)=xyz\,c_k(x;y,z)$; limit $\lambda_4\to0$ of $1+J_{(13|24)}+J_{(12|34)}+J_{(23|14)}$ & Corollary~\ref{cor:rank3} & zero; $\log\varepsilon$ terms cancel\\
limits of~\eqref{eq:PI-rank3} and~\eqref{eq:J3} on $a=b$ and $b=c$ for all $\kappa$ & Corollary~\ref{cor:ray} & zero\\
$y=\rmd[\nu^2(1-\tau^2/2-\PII)]/\rmd\nu$ & proof of Corollary~\ref{cor:ray} & zero\\
\bottomrule
\end{tabular}
\end{table}

For the identity~\eqref{eq:radialization}, the eigenvalue branches of $\Omega=r\bsB_{\bsv}+\sum_m\epsilon_m\bsE_m$, with $\bsE_m=\frac14\sigma_i\ot\sigma_j$, are computed exactly in $\bbQ(r,y,\bsb)[\epsilon_1,\epsilon_2,\epsilon_3]/(\epsilon_1^2,\epsilon_2^2,\epsilon_3^2)$, by Newton iteration on the characteristic polynomial starting from~\eqref{eq:schmidt-y}. The coefficient of $\epsilon_1\epsilon_2\epsilon_3$ in $e^{-\Inner{\bsb}{\bdomega}}/V_4(\bdomega)$ gives the mixed third derivative, and the six choices $(\bsE_1,\bsE_2,\bsE_3)=(\frac14\sigma_1\ot\sigma_{\pi_1},\frac14\sigma_2\ot\sigma_{\pi_2},\frac14\sigma_3\ot\sigma_{\pi_3})$, weighted by $\sgn(\pi)$, give $\det(\partial_\Theta)$. As controls, the exact left-hand side reproduces an independent finite-difference evaluation at a random point, and the identity fails when one coefficient of the right-hand side is altered. As a numerical check of the assembled argument, the jump formula~\eqref{eq:jump-formula}, evaluated by quadrature, agrees with the shift derivative of~\eqref{eq:J4} to $10^{-10}$--$10^{-13}$ at ten spectra, one in each region type.

%===================================================%

The two subsections below record, respectively, how the identities of Section~\ref{sec:1d} fit together and how each of them is checked.

%---------------------------------------------------%
\subsection{The logical structure of the identities}\label{app:protocol-structure}
%---------------------------------------------------%

The two proofs use only the following chain, in which every arrow is an identity verified in $\bbQ(P,Q,R,S)$ (see Appendix~\ref{app:protocol}). For Lemma~\ref{lem:W}:
\[
\underbrace{\cJ=\text{closed form}}_{\text{Claim 1}}\Longrightarrow
\underbrace{j_{12},j_0,j_1,j_2,j_3}_{\text{Claim 2}}\Longrightarrow
\underbrace{\rho_0}_{\text{Step 3}},
\qquad
\underbrace{\cJ(\pm1),\cJ'(\pm1),\cJ''(\pm1)}_{\text{Claim 3}}\Longrightarrow
\underbrace{\rho_\mp}_{\text{Step 4}},
\]
\[
\underbrace{p_1,p_2,p_0,a_k,b_k,c_k\ \text{of \eqref{eq:pfcoeffs}}}_{\eqref{eq:pfcoeffs}}\quad\text{with}\quad
\text{Claim 4, \eqref{eq:kernexplicit}}\ \Longrightarrow\ \underbrace{A_s}_{\text{Step 5}} ;
\]
and for Lemma~\ref{lem:match}, which takes Lemma~\ref{lem:W} as its input:
\[
\underbrace{\eqref{eq:I1}}_{\text{cubic}}\quad\text{and}\quad\underbrace{\eqref{eq:I2}}_{\text{two quartics}}
\ \Longrightarrow\ \rho=-\dot\beta,
\qquad
\underbrace{\eqref{eq:levels}}_{\text{three levels in }v}\Longrightarrow\eqref{eq:Asmodulo}
\Longrightarrow\mathcal P(y_+)-\mathcal P(y_-)=-\dot F_\sigma .
\]
In particular Lemma~\ref{lem:W} rests on Claim~3 and on the partial fraction decomposition \eqref{eq:pf}, and Lemma~\ref{lem:match} rests on Lemma~\ref{lem:W} and on the nine elementary identities \eqref{eq:elem}, \eqref{eq:denoms}.

\subsection{The verification protocol}\label{app:protocol}

Every identity in this subsection is an identity between rational functions with rational coefficients, so each can be verified exactly (no floating point) by the following procedure. We record it because the number of formulas is large and because several of them (the residues at $y=\pm1$ and the total $A_s$) are the kind of identity in which a single wrong sign is easy to overlook.

\smallskip
\noindent\emph{A.1 Setting.} Work in $\bbQ(P,Q,R,S)$ with $P,Q,R,S$ algebraically independent positive symbols; set
$x=R-S$, $u=P+Q$, $v=R+S$, $d=P-Q$, $s^{2}=x^{2}-u^{2}+d^{2}=x^{2}-4PQ$.
Introduce $y$ as a separate symbol and the polynomial $N_{\bsb}(y)=Q+Py^{2}-xy$, $\bsb=(Q,S,P,R)$, together with $B_1,B_2,A_3$ of Lemma~\ref{lem:radial} and $\cJ$ of Claim~1:
$\cJ=-\tfrac12A_3N_{\bsb}^{2}-\tfrac{y}{6}(1-y^{2})B_2N_{\bsb}^{3}+\tfrac{1}{24}B_1N_{\bsb}^{4}+\tfrac{2}{15}(1+y^{2})N_{\bsb}^{5}$.
\emph{First check:} $\cJ$ has degree twelve and $-3\cJ=(y^{4}(1-y^{2})^{3})W_{P,Q;R,S}(y)$, where the right-hand side is formed from the definition of $W$; equivalently, the coefficients of $\cJ$ are polynomials in $(P,Q,R,S)$ and the division by $y^{4}(1-y^{2})^{3}$ is exact in the sense that $-3\cJ/(y^{4}(1-y^{2})^{3})$ reproduces the closed form of $W$. This single check eliminates most sign errors at the outset and should be done before anything else. Note that $(1-y^{2})^{3}=-(y-1)^{3}(y+1)^{3}$: written with the poles at $y=\pm1$ displayed separately, the same identity reads $3\cJ=y^{4}(y-1)^{3}(y+1)^{3}\sum$, with a plus sign in front of $3\cJ$; a stray minus here is the most common error, and it is not detected by the identities among the residues themselves.

\smallskip
\noindent\emph{A.2 Division by $s$.} Identities such as \eqref{eq:Asexpression}, \eqref{eq:sdot} and \eqref{eq:betadot} contain $s$ in odd powers. They are verified by multiplying through by a suitable power of $s$ and then replacing $s^{2}$ by $\Delta$; never by substituting a numerical value of $s$, which would destroy the polynomial structure. Concretely, an identity of the form $\Phi=s\Psi$ with $\Phi,\Psi$ rational in $(u,v,d,x)$ is checked as $\Phi/s-\Psi=0$ after the substitution $s^{2}\mapsto\Delta$ in $\Phi/s$, and an identity of the form $\Phi\equiv0\ (\mathrm{mod}\ s^{2})$ is checked as $\Phi|_{s^{2}=\Delta}=0$.

\smallskip
\noindent\emph{A.3 The list of identities.} The following are the identities on which the proofs rest; ``type'' records what has to be checked after clearing denominators.

\begin{center}
\footnotesize
\renewcommand{\arraystretch}{0.92}
\setlength{\tabcolsep}{2.5pt}
\resizebox{\textwidth}{!}{%
\begin{tabular}{llll}
\hline
label & statement & type & used in\\ \hline
E1 & Claim 1: $\cJ$ closed form, $\deg \cJ=12$ & polynomial, deg 12 & Step 2\\
E2 & $j_{12}=-P^{4}(29P-15Q-15R-15S)/120$ & monomial & Step 2\\
E3 & $j_{0}=Q^{4}(15P-29Q+15R+15S)/120$ & monomial & Step 2\\
E4 & $j_{1},j_{3}$ as in \eqref{eq:j1j3} & polynomial & Step 3\\
E5 & $j_{3}+3j_{1}$ as in \eqref{eq:j3j1uvdx} & polynomial & Step 3\\
E6 & $\rho_0=-3(j_3+3j_1)$ equals \eqref{eq:rho0} & polynomial & Lemma~\ref{lem:W}\\
E7 & $\cJ(1)=(x-u)^{4}(5v+6x-u)/15$ & polynomial & Step 4\\
E8 & $\cJ(-1)=-(u+x)^{4}(u-5v+6x)/15$ & polynomial & Step 4\\
E9 & $\cJ'(1),\cJ''(1),\cJ'(-1),\cJ''(-1)$ as in \eqref{eq:taylor} & polynomial & Step 4\\
E10 & $\varphi_\mp$ data \eqref{eq:kerneldata} & rational, cleared & Step 4\\
E11 & $\rho_-$ of \eqref{eq:rho_pm_final} $=\frac{3}{16}[35\cJ(1)-11\cJ'(1)+\cJ''(1)]$ & polynomial & Lemma~\ref{lem:W}\\
E12 & $\rho_+$ of \eqref{eq:rho_pm_final} $=-\frac{3}{16}[35\cJ(-1)+11\cJ'(-1)+\cJ''(-1)]$ & polynomial & Lemma~\ref{lem:W}\\
E13 & \eqref{eq:pfcoeffs}: $3\cJ=y^{4}(y-1)^{3}(y+1)^{3}\cdot\Sigma$ (13 terms) & polynomial, deg 12 & Step 5\\
E14 & $a_4=-3j_0$, $a_3=-3j_1$, $a_2=-3(j_2+3j_0)$, $b_3=\frac38\cJ(1)$, $c_3=-\frac38\cJ(-1)$ & polynomial & Step 5\\
E15 & $(y_+-c)^{-m}-(y_--c)^{-m}$ as in \eqref{eq:kernexplicit} & rational, cleared & Step 5\\
E16 & $\cR(y_+)-\cR(y_-)=s\,A_s$ with $A_s$ of \eqref{eq:As} & rational/polynomial & Lemma~\ref{lem:W}\\
E17 & $\dot\gamma_1=dx(d^{2}v-3uv^{2}-3u^{2}v+ux^{2})$ \eqref{eq:gammadot} & polynomial & Lemma~\ref{lem:match}\\
E18 & $2\rho_0+\rho_-+\rho_++\dot\gamma_1=0$ \eqref{eq:I1} & cubic & Lemma~\ref{lem:match}\\
E19 & $6K_3+(u-x)\dot K_3=6B_-$ \eqref{eq:I2} & quartic & Lemma~\ref{lem:match}\\
E20 & $6K_4+(u+x)\dot K_4=6B_+$ \eqref{eq:I2} & quartic & Lemma~\ref{lem:match}\\
E21 & the three level identities \eqref{eq:levels} & polynomial & Lemma~\ref{lem:match}\\
E22 & $\dot s,\dot L_0,\dot L_-,\dot L_+$ as in \eqref{eq:sdot}, Section~\ref{sec:logpart} & rational, cleared & Lemma~\ref{lem:match}\\
\hline
\end{tabular}}
\end{center}

\smallskip
\noindent\emph{A.4 Worked example: E16.} This is the identity that determines $A_s$, and it is the one where a reduction ``modulo $s^{2}$'' is most tempting and most dangerous. The safe route is:
(i) form $\cR(y)$, the rational part of the primitive \eqref{eq:primitive}, whose derivative is $W$ by \eqref{eq:pf};
(ii) substitute $y=y_\pm$ and subtract, using E15 to express every difference as $s$ times a rational function of $(u,v,d,x)$ with the three denominators \eqref{eq:denoms};
(iii) collect the coefficient of $s$ --- this is $X_{\mathrm{poly}}+X_0+X_1+X_{-1}$ of \eqref{eq:Tpieces}, and no step in (i)--(ii) involves $s$ in an even power, so nothing has been discarded;
(iv) clear denominators and identify the result with \eqref{eq:As}. Since step (iii) produces an expression that is linear in $s$ times a rational function, and step (iv) is exact, the identity E16 is established in the form $\cR(y_+)-\cR(y_-)=sA_s$ and not merely modulo $s^{2}$. The certificates are collected in Appendix~\ref{app:certs}.

\section{Construction of the closed forms}\label{app:construction}
%===================================================%

Both closed forms were first obtained by constraining an ansatz of the form~\eqref{eq:rank3} or~\eqref{eq:rank4}. For rank three, the formula~\eqref{eq:PI-rank3} for the region $a^2\leqslant4bc$ was found first; it agrees with numerical quadrature at 199 spectra to $10^{-10}$ or better. In this region $\Psep$ is the real part of a function $W=\Psep+\mathrm iq$, where $q$ is an integral over the second root of the quartic that decides separability (Appendix~\ref{app:local}), and beyond it we took $\Psep$ to be the real part of the continuation of $W$. The partner $q$ was expanded in a finite basis of functions suggested by the local structure of the problem; the basis was chosen with the help of high-precision numerical data, and the coefficients that affect $\Psep$ were then fixed by exact constraints.

The constraints are the values of $q$ on the edges $a=b$ and $b=c$ at $46$ values of $\kappa$ in the region $a^2\leqslant4bc$, where $q$ is obtained by continuing the corrections in~\eqref{eq:PI} and~\eqref{eq:PIII} (as checked numerically to $5\times10^{-12}$), and the local expansions of Table~\ref{tab:local}, derived in Appendix~\ref{app:local} from integral representations independently of any closed form: across the curves $a^2=4bc$, $a=b+c$ and $b^2=4ac$, for small $c$, in a double-scaling limit at the corner $a\gg b\gg c$, for large $a$, and at the point $a=b=c$. The resulting coefficients are rational numbers with denominators dividing $720$.

For full rank, one set of polynomials is used for all six pair partitions, and the ansatz is constrained by three exact conditions: $\Psep\equiv1$ in the absolutely separable region, reduction to Corollary~\ref{cor:rank3} at $\lambda_4=0$, and the seventh-order law~\eqref{eq:s7} for $\sigma=(13|24)$, which follows from Proposition~\ref{prop:edge}. The remaining freedom is removed by requiring regularity at degenerate spectra, where $V_4=0$, and agreement with the families $(a,b,b,b)$ and $(a,a,b,b)$ at five parameter values each; the resulting coefficients are again rational numbers. The proof of Section~\ref{sec:proof-general} does not assume any of these constraints; two of them, the value $1$ on the absolutely separable region and the limit $\lambda_4\to0$, reappear there as exact identities (Appendix~\ref{app:certs}).

%===================================================%

\section{Local expansions}\label{app:local}
%===================================================%

This appendix derives local expansions of $\Psep(a,b,c,0)$ directly from integral representations, independently of any closed form; they are listed in Table~\ref{tab:local}. They were used to construct the formulas (Appendix~\ref{app:construction}). By Theorem~\ref{thm:general} and Corollary~\ref{cor:rank3} the expansions of $\Psep$ listed there are consequences of the closed forms, and their independent derivations serve as checks. The small-$c$ law (Proposition~\ref{prop:smallc}) and the law at the boundary of the absolutely separable region (Proposition~\ref{prop:edge}) are proved. The other entries are leading terms of local models whose error terms we have not estimated; each agrees with numerical evaluation.

\begin{table}[t]
\centering
\caption{Local expansions for rank-three spectra $(a,b,c,0)$, $a\geqslant b\geqslant c>0$, derived independently of the closed forms; $e_3=abc$. The last row concerns the partner function $q$ introduced below. In the first two rows the leading behaviour is that of the term that switches on across the curve.}
\label{tab:local}
\renewcommand{\arraystretch}{1.5}
\small
\begin{tabular}{@{}p{0.27\textwidth}p{0.41\textwidth}p{0.26\textwidth}@{}}
\toprule
Limit & Leading behaviour & Origin\\
\midrule
$s^2=a^2-4bc\downarrow0$ & $\dfrac{s^7}{70\,e_3(a-b)(a-c)(b-c)^2}$ & maximum of $s_1-s_2-s_3$\\
$s^2=b^2-4ac\downarrow0$ & $-\dfrac{s^7}{70\,e_3(a-b)(b-c)(a-c)^2}$ & the same with $a\leftrightarrow b$\\
$\delta=a-b-c\to0$ & nonanalytic part $-\dfrac{\delta^3\log|\delta|}{2bc(b-c)}$ & saddle point of $s_1-s_2-s_3$\\
$c\to0$ & $K(b/a)\,c^2/a^2$, Eq.~\eqref{eq:Kx} & Proposition~\ref{prop:smallc}\\
$b=\epsilon a$, $c=\frac14z\epsilon^2a$, $\epsilon\to0$ & $\epsilon^3F(z)$, Eq.~\eqref{eq:Fz} & near-product reduction\\
$b,c\to0$ with $c/b$ fixed & $bc/a^2$ & the same\\
$a=b=c$ & $q$ analytic, Taylor coefficients to order $10$ & $D(t)=a^4t^2(4-t^2)$\\
\bottomrule
\end{tabular}
\end{table}

\subsection{Representation and the partner integral}

For $\Lambda=(a,b,c,0)$ we condition on the kernel vector. In the magic basis, let $V$ consist of the first three columns of $U$. The symmetric block $V^\t V$ of the COE matrix $U^\t U$ has singular values $1,1,t$, where $t$ is the concurrence of the kernel vector, and its distribution is invariant under $V^\t V\mapsto O^\t V^\t VO$ for $O\in\mathsf U(3)$. Hence the Wootters roots of $\rho_U$ are the singular values $s_1\ge s_2\ge s_3$ of
\begin{equation}\label{eq:K-rank3}
K=\Lambda_3^{1/2}\,O^\t\diag(1,1,t)\,O\,\Lambda_3^{1/2},\qquad\Lambda_3=\diag(a,b,c),
\end{equation}
with $O$ Haar distributed on $\mathsf U(3)$ and independent of $t$, which has density $3t\sqrt{1-t^2}$. By~\eqref{eq:polygon}, the state is separable if and only if $D(t)=X^2-2Y\ge0$, where $X=\sum_is_i^2$ and $Y=\sum_is_i^4$. For fixed $O$, $D$ is a quartic polynomial in $t$ with negative leading coefficient, and $D(0)=-(s_1^2-s_2^2)^2\le0$.

In the region $a^2<4bc$, the set $\{t\ge0:D(t)\ge0\}$ is an interval $[t_1,t_2]$ with $t_1<1<t_2$ for almost every $O$. Since $\int_{t_1}^{t_2}3t\sqrt{1-t^2}\,\rmd t=h(t_1)-h(t_2)$ with $h(t)=(1-t^2)^{3/2}$ continued to $-\mathrm i(t^2-1)^{3/2}$ for $t>1$,
\begin{equation}\label{eq:partner}
W=\mathbb E_O\bigl[h(t_1)-h(t_2)\bigr]=\Psep+\mathrm iq,\qquad \Psep=\mathbb E_O\bigl[(1-t_1^2)^{3/2}\bigr],\qquad q=\mathbb E_O\bigl[(t_2^2-1)^{3/2}\bigr].
\end{equation}
The construction of Appendix~\ref{app:construction} uses $\Psep=\Real W_+$ in all regions, where $W_+$ is the continuation of $W$ from the region $a^2<4bc$. Corollary~\ref{cor:rank3} has this form: its right-hand side is the real part of the analytic function obtained by removing the absolute values and the real part in~\eqref{eq:rank3}. Terms of $q$ that remain real after the continuation do not contribute to $\Psep$, and the coefficients of the other terms are those fixed by the constraints.

\subsection{The switching curves}

Let $g=s_1-s_2-s_3$, so that the state is separable if and only if $g\le0$. At $t=1$ and $a^2=4bc$ the maximum $0$ of $g$ is attained at
\begin{equation*}
O_c=\begin{pmatrix}0&2^{-1/2}&2^{-1/2}\\0&\mathrm i\,2^{-1/2}&-\mathrm i\,2^{-1/2}\\1&0&0\end{pmatrix},\qquad
K=\begin{pmatrix}a&0&0\\0&0&\sqrt{bc}\\0&\sqrt{bc}&0\end{pmatrix},
\end{equation*}
where $g=a-2\sqrt{bc}$. The set of maximizers near $O_c$ is the five-dimensional manifold $\mathsf O(3)\,O_c\,\mathsf T^3$, whose volume is the fraction $2/\pi^2$ of that of $\mathsf U(3)$ (trace metric), and the transverse Hessian of $-g$ has the eigenvalues $4(a-b)(a-c)$ and $2(b-c)^2$, each twice. Away from $t=1$, $g=(ta-2\sqrt{bc})-(t-1)(a+\sqrt{bc})(1-n_3^2)+O\bigl((t-1)^2\bigr)$ on this manifold, where $n\in S^2$ is the third row of the $\mathsf O(3)$ factor. The integral over a neighbourhood of the manifold, with these data, gives the first row of Table~\ref{tab:local}, in agreement with fits to numerical data near the curve. The configuration with $a$ and $b$ exchanged is a critical point of the same kind at $b^2=4ac$, and the second row is the first with $a$ and $b$ exchanged; in the corner $a\gg b\gg c$ it reproduces the term $-(b^2-4ac)_+^{7/2}/(70a^4b^2c)$ of~\eqref{eq:Fz} below, which is derived independently. Both rows are the limits $\lambda_4\to0$ of~\eqref{eq:s7} for $(14|23)$ and $(24|13)$.

At $t=1$ and $a=b+c$, $K=\Lambda_3$ (for $O=I$) is a saddle point of $g$, with critical value $a-b-c$, transverse Hessian eigenvalues $-2b$, $-2c$ and $2(b-c)^2$, and critical manifold $\mathsf O(3)\,\mathsf T^3$ of volume fraction $\sqrt2/\pi$; on this manifold $g=(a-b-c)+(t-1)\psi(n)+O\bigl((t-1)^2\bigr)$ with $\psi(n)=an_1^2-bn_2^2-cn_3^2$. The local integral involves the regularized spherical average
\begin{equation*}
\bigl\langle(\psi-u)_+^{-3/2}\bigr\rangle_{S^2}=-\frac1{\sqrt{(a-u)(b+u)(c+u)}},
\end{equation*}
the analytic continuation of $\langle(n^\t An)^{-3/2}\rangle_{S^2}=(\det A)^{-1/2}$, and gives the third row of Table~\ref{tab:local}, with the same coefficient on both sides of $a=b+c$ and no one-sided term $\delta^3\theta(\delta)$ at this order. On $a=b+c$ one has $b-c=\sqrt{a^2-4bc}$.

\subsection{Small $c$}

\begin{prop}\label{prop:smallc}
For $0<x<1$, $\Psep(1,x,c,0)=K(x)\,c^2+o(c^2)$ as $c\to0$, where
\begin{equation}\label{eq:Kx}
K(x)=\frac{2}{3x^2}\Bigl[2x-(1+x+x^2)\log(1-x)-\frac{x^3\log x}{1-x}\Bigr].
\end{equation}
\end{prop}

\begin{proof}
Write $\rho=\rho_2+c\proj v$, where $\rho_2=\proj{u_1}+x\proj{u_2}$ is supported on $\cV=\mathrm{span}(u_1,u_2)$ and $v\perp\cV$ is a unit vector. A generic two-dimensional subspace $\cV\subset\bbC^2\ot\bbC^2$ contains exactly two product vectors $p_i=\alpha_i\ot\beta_i$ (normalized, $i=1,2$), the intersections of $\mathbb P(\cV)$ with the Segre quadric. Write $\rho_2=\sum_{ij}M_{ij}\,p_ip_j^\dagger$ and $f_{ij}=\alpha_i\ot\overline{\beta_j}$. Since $(p_ip_j^\dagger)^\PT=f_{ij}f_{ji}^\dagger$ and the $f_{ij}$ form a basis of $\bbC^4$,
\begin{equation*}
\rho^\PT=F\bigl(\Pi_M+c\,W_v\bigr)F^\dagger,\qquad
\Pi_M=\begin{pmatrix}M_{11}&0&0&0\\0&0&M_{12}&0\\0&M_{21}&0&0\\0&0&0&M_{22}\end{pmatrix},
\end{equation*}
with $F=(f_{11},f_{12},f_{21},f_{22})$ and $W_v=F^{-1}(vv^\dagger)^\PT F^{-\dagger}$. Thus $\rho$ is separable if and only if $\Pi_M+cW_v\succeq0$, for every $c$. The diagonal entries of $W_v$ are nonnegative, because the dual basis of $(f_{ij})$ consists of product vectors. For almost every $\cV$ and $v$ one has $M_{11},M_{22}>0$, and with $M_{12}=c\mu$ the Schur complement of the middle $2\times2$ block turns the condition into $|\mu+(W_v)_{23}|^2\le(W_v)_{22}(W_v)_{33}+O(c)$: to leading order, $M_{12}$ must lie in a disk of area $\pi c^2(W_v)_{22}(W_v)_{33}$.

The eigenbasis of $\rho_2$ in $\cV$ is Haar distributed, so $M_{12}$ is an affine function of a uniform point of the Bloch sphere of $\cV$, and $M_{12}=0$ on a line at distance $gh/d$ from the centre, where $g=|\langle p_1|p_2\rangle|$, $d=\frac{1-x}2$ and $h=\frac{1+x}2$. The density of $M_{12}$ at $0$ is therefore
\begin{equation*}
\varrho(g)=\frac{(1-g^2)^{3/2}}{2\pi d\sqrt{d^2-h^2g^2}}\quad\text{for }g<g_0=\frac{1-x}{1+x},\qquad\varrho(g)=0\quad\text{for }g>g_0 .
\end{equation*}
Up to local unitaries, $\cV$ is determined by $u=|\langle\alpha_1|\alpha_2\rangle|^2$ and $w=|\langle\beta_1|\beta_2\rangle|^2$, with $g^2=uw$. The Haar measure induces on $(u,w)\in[0,1]^2$ the density $6(1-u)^2(1-w)^2/(1-uw)^4$, and the average of $\pi(W_v)_{22}(W_v)_{33}$ over $v$, uniform on the unit sphere of $\cV^\perp$, is $\frac\pi6(1+uw)/\bigl((1-u)^2(1-w)^2\bigr)$. The expansion in $c$ is not uniform near the fold $g=g_0$ and near the corners $u=1$ and $w=1$; these neighbourhoods have width $O(c)$, the density $\varrho$ is integrable at the fold, and the Haar density vanishes quadratically at the corners, so they contribute $o(c^2)$. Hence
\begin{equation*}
\lim_{c\to0}\frac{\Psep}{c^2}=\int_{[0,1]^2}\frac{\pi(1+uw)}{(1-uw)^4}\,\varrho\bigl(\sqrt{uw}\bigr)\,\rmd u\,\rmd w
=\frac1{2d}\int_0^{g_0^2}\frac{(1+t)(-\log t)}{(1-t)^{5/2}\sqrt{d^2-h^2t}}\,\rmd t,
\end{equation*}
where we used that $uw$ has density $-\log t$ on $[0,1]$ for independent uniform $u,w$. The last integral is elementary and equals~\eqref{eq:Kx}.
\end{proof}

As $x\to1$, $K(x)=2\log\frac1{1-x}+2+o(1)$; the logarithm matches the term $-2\kappa^2\log\kappa$ of Corollary~\ref{cor:main}(c), the two limits not commuting.

\subsection{The corner $a\gg b\gg c$ and large $a$}

Put $a=1$, $b=\epsilon$ and $c=\frac14z\epsilon^2$. A local unitary brings the eigenvector of $a$ to the form $\cos\theta\ket{00}+\sin\theta\ket{11}$, with Haar density $12\theta$ for small $\theta$. Separability forces $\theta=\epsilon\vartheta$ with $\vartheta=O(1)$, and the dominant configurations have the eigenvector of $b$ equal to $\xi_1\ket{01}+\xi_2\ket{10}+r\,e$ with $e=-\sin\theta\ket{00}+\cos\theta\ket{11}$ and $|r|^2=\epsilon R$. After a Schur complement on $\ket{00}$ and a rescaling of the $e$ component by $\epsilon^{-1/2}$, the separability condition becomes, to leading order, $\vartheta<m^{1/2}$ with $m=|\xi_1|^2|\xi_2|^2$ and
\begin{equation*}
\tfrac z4A\geqslant(m-\vartheta^2)+R\,\frac{|m^{1/2}-\vartheta e^{\mathrm i\phi}|^2}{m-\vartheta^2},
\end{equation*}
where $A=|\iinner{11}{u_3}|^2$ for the eigenvector $u_3$ of $c$ and $\phi$ is a relative phase. The condition is linear in $R$; the average over $\phi$ of $(m-\vartheta^2)/|m^{1/2}-\vartheta e^{\mathrm i\phi}|^2$ is $1$ (Poisson kernel), and $A$ and $|\xi_1|^2$ are uniform on $[0,1]$. With $w=m-\vartheta^2$ this gives
\begin{equation}\label{eq:Fz}
F(z)=12\int_0^1\!\rmd x\int_0^{x(1-x)}\!\rmd w\int_0^1\!\rmd A\,\Bigl[\frac z4A-w\Bigr]_+=\frac z4-\frac15+\frac{2\bigl[1-(1-z)_+^{7/2}\bigr]}{35z},
\end{equation}
that is, $\Psep\simeq bc/a^2-b^3/(5a^3)+\bigl[b^7-(b^2-4ac)_+^{7/2}\bigr]/(70a^4b^2c)$. Monte Carlo evaluation of the exact separability condition, with importance sampling, at $\epsilon=0.004$--$0.02$ agrees with~\eqref{eq:Fz} for $z=0.25$--$2$ and excludes the same expression without the term $(1-z)_+^{7/2}$. The nonanalytic term sits on $b^2=4ac$. As $z\to\infty$, $\epsilon^3F(z)\to bc/a^2$, the large-$a$ law of Table~\ref{tab:local}; the same reduction at fixed $c/b$, evaluated by Monte Carlo, reproduces it to $10^{-4}$.

\subsection{The point $a=b=c$}

At $a=b=c$ the singular values of $K$ are $a,a,at$ for every $O$, so $D(t)=a^4t^2(4-t^2)$. The root $t_2=2$ is simple, with $D'(2)=-16a^4$ independent of $O$, so $q$ is analytic at $a=b=c$ with $q(1,1,1)=3\sqrt3$, and its Taylor coefficients are averages over $\mathsf U(3)$ of polynomials in the entries of $O$. We computed them to tenth order; they are rational multiples of $\sqrt3$. With $x_i=3\lambda_i/(a+b+c)-1$ and $p_k=\sum_ix_i^k$,
\begin{equation*}
q=\sqrt3\,\bigl(3+\tfrac34p_2-\tfrac75p_3+\tfrac3{10}p_2^2\bigr)+O(|x|^5).
\end{equation*}

\subsection{Next-order terms}

Corollary~\ref{cor:rank3} determines the next terms of the small-$c$ and large-$a$ expansions:
\begin{align}
\Psep(1,x,c,0)&=K(x)\,c^2+K_1(x)\,c^3+O(c^4),&K_1(x)&=\frac{1+x}{x}K(x)-\frac{(1+x)(1+x^2)}{x^3},\label{eq:K1}\\
\Psep(1,y,\kappa y,0)&=\kappa y^2+M(\kappa)\,y^3+O(y^4),&M(\kappa)&=-\frac{3\kappa^4-15\kappa^3-10\kappa^2\log\kappa+15\kappa-3}{15(\kappa-1)}.\label{eq:Mkappa}
\end{align}
The function $M$ satisfies $M(\kappa)=\kappa^3M(1/\kappa)$, as required by the symmetry of $\Psep$, $M(1)=\frac{28}{15}$ in agreement with Corollary~\ref{cor:main}(c), and $M(0^+)=-\frac15$ in agreement with the expansion $F(z)=\frac z4-\frac15+O(z^{-1})$. A Monte Carlo evaluation of the next order of the near-product reduction at eleven values $\kappa\in[0.02,0.9]$ agrees with~\eqref{eq:Mkappa} ($\chi^2=3.8$).

\subsection{The boundary of the absolutely separable region}\label{app:edge}

For a full-rank spectrum put $\tau_4=1-4\lambda_4$ and $(a,b,c)=(\lambda_1-\lambda_4,\lambda_2-\lambda_4,\lambda_3-\lambda_4)/\tau_4$. Then $\rho=\lambda_4I+\tau_4\hat\rho$ with $\hat\rho$ of spectrum $(a,b,c,0)$, and
\begin{equation}\label{eq:radial}
\Psep(\Lambda)=G_{a,b,c}\bigl(-\lambda_4/\tau_4\bigr),\qquad G_{a,b,c}(y)=\Pr_U\bigl[\lambda_{\min}(\hat\rho_U^\PT)\ge y\bigr].
\end{equation}
On the orbit of $(a,b,c,0)$, $\lambda_{\min}(\hat\rho^\PT)$ attains its minimum $\mu_*=\frac12(b-\hat Q)$, $\hat Q=\sqrt{(a-c)^2+b^2}$, exactly on the local-unitary orbit $\cM_*$ of
\begin{equation*}
\rho_*=\begin{pmatrix}0&0&0&0\\0&\frac{a+c}2&\frac{a-c}2&0\\0&\frac{a-c}2&\frac{a+c}2&0\\0&0&0&b\end{pmatrix}
\end{equation*}
in the product basis~\cite{Verstraete2001}, and $-\lambda_4/\tau_4=\mu_*$ is the boundary~\eqref{eq:AS} of the absolutely separable region.

\begin{prop}\label{prop:edge}
For $a>b>c>0$, as $\varepsilon\downarrow0$,
\begin{equation}\label{eq:edge}
1-G_{a,b,c}(\mu_*+\varepsilon)=\mathcal K\,\varepsilon^{7/2}+o(\varepsilon^{7/2}),\qquad
\mathcal K=\frac{64}{35}\,\frac{\hat Q^{7/2}(a-b+c+\hat Q)^2}{a\,c\,b^2\,(a-b)(b-c)(a-c)^3}.
\end{equation}
\end{prop}

\begin{proof}
The orbit is the flag manifold $\mathsf U(4)/\mathsf U(1)^4$ of dimension $12$; with the metric induced by $-\tr{(U^{-1}\rmd U)^2}$ its volume is $(2\pi)^6/(1!\,2!\,3!)=16\pi^6/3$~\cite{ZyczkowskiSommers2003}. Near $\cM_*$ the smallest eigenvalue $\mu$ of $\hat\rho^\PT$ is simple, hence smooth, and its minimum set is $\cM_*$. A local unitary $g_1\ot g_2$ fixes $\rho_*$ if and only if $g_1=\diag(e^{\mathrm i\varphi},e^{-\mathrm i\varphi})$ and $g_2=\pm g_1$, so $\dim\cM_*=5$, and the Gram matrix of the tangent vectors generated by $\frac{\mathrm i}2\sigma_k\ot I$ and $I\ot\frac{\mathrm i}2\sigma_k$ has pseudo-determinant $1$, which gives $\mathrm{Vol}(\cM_*)=16\sqrt2\,\pi^3$. In the seven normal directions the Hessian of $\mu$ has the eigenvalues $\frac12h_A,\frac12h_A,\frac12h_C,\frac12h_C,\frac12h_B,\frac12h_B,\frac12h_D$ with
\begin{equation*}
h_A=\frac{4a(a-b)(a-c)}{\hat Q(a-b+c+\hat Q)},\qquad h_C=\frac{4c(a-c)(b-c)}{\hat Q(a-b+c+\hat Q)},\qquad h_B=\frac{2b^2}{\hat Q},\qquad h_D=\frac{2(a-c)^2}{\hat Q},
\end{equation*}
all positive, so $\mu$ is a Morse--Bott function with minimum manifold $\cM_*$. The volume of $\{\mu<\mu_*+\varepsilon\}$ is therefore $\mathrm{Vol}(\cM_*)\,\omega_7\,(2\varepsilon)^{7/2}(\det H_\perp)^{-1/2}\bigl(1+o(1)\bigr)$, with $\omega_7=16\pi^3/105$ the volume of the unit ball in $\bbR^7$ and $\det H_\perp$ the product of the seven eigenvalues. Dividing by the volume of the orbit gives~\eqref{eq:edge}.
\end{proof}

On the boundary one has $\hat Q=(\lambda_2+\lambda_4)/\tau_4$, $a-b+c+\hat Q=(\lambda_1+\lambda_3)/\tau_4$ and $\Delta_{(13|24)}=4\hat Q\,\tau_4^2\,\varepsilon\,\bigl(1+O(\varepsilon)\bigr)$ for $\varepsilon=-\lambda_4/\tau_4-\mu_*$. Substituting into~\eqref{eq:edge}, all factors of $\tau_4$ cancel and $1-\Psep$ equals $-J_{(13|24)}$ of~\eqref{eq:s7} to leading order, which is the constraint used in Appendix~\ref{app:construction}. For $\sigma=(14|23)$ and $\lambda_4=0$, the same formula~\eqref{eq:s7} gives the first row of Table~\ref{tab:local}, obtained from a different critical configuration. The exponent $\frac72$ is half the codimension of $\cM_*$. For full-rank spectra with $\lambda_1=\lambda_2$ or $\lambda_2=\lambda_3$, that is $a=b$ or $b=c$, the codimension drops to five, and the exponent at the boundary of the absolutely separable region is expected to drop to $\frac52$; we do not prove this here. It is unrelated to the onsets~\eqref{eq:onsets}, which lie on the switching curves of the rank-three face.

%===================================================%

%===================================================%
\section{Computation of the ensemble averages}\label{app:ensembles}
%===================================================%

This appendix gives the computation of Section~\ref{sec:ensembles} in full. Its only inputs are the closed form~\eqref{eq:rank4}, or~\eqref{eq:rank3} for $K=3$, and the weights $w_K$; every step is exact.

\emph{Reduction to one pair term.} By~\eqref{eq:J4}, $V_4^2(\Psep-1)=\sum_{\sigma:\,\Delta_\sigma>0}N_\sigma$ with
\begin{equation*}
\begin{aligned}
N_\sigma=V_4^2J_\sigma={}&C_1h(s,x)+C_2\,s+C_3\bigl[h(s,x-2\lambda_k)-h(s,x-2\lambda_\ell)\bigr]\\
&+C_4\bigl[h(s,x+2\lambda_k)-h(s,x+2\lambda_\ell)\bigr],
\end{aligned}
\end{equation*}
so no division by $V_4^2$ remains. We label the eigenvalues in random order, so that $\Lambda$ is uniformly distributed on the simplex $\set{\lambda_i\geqslant0,\ \sum_i\lambda_i=1}$, with density $6$ with respect to $\rmd\lambda_1\rmd\lambda_2\rmd\lambda_3$. Let $N(\lambda_1,\lambda_2;\lambda_3,\lambda_4)$ denote $N_{(12|34)}$, which is symmetric in $\lambda_3\leftrightarrow\lambda_4$. After relabelling, each of the six terms $N_\sigma$ is $N$ on the region $\lambda_1-\lambda_2>2\sqrt{\lambda_3\lambda_4}$, and it is carried there by $2$ of the $24$ labellings. Since the weights are symmetric, with $k=K-4$,
\begin{equation}\label{eq:PK-onepair}
P_K=1+12\,\frac{\mathbb E\bigl[\mathbf 1\bigl(\lambda_1-\lambda_2>2\sqrt{\lambda_3\lambda_4}\bigr)\,N(\lambda_1,\lambda_2;\lambda_3,\lambda_4)\,(\lambda_1\lambda_2\lambda_3\lambda_4)^k\bigr]}{\mathbb E\bigl[V_4^2\,(\lambda_1\lambda_2\lambda_3\lambda_4)^k\bigr]},
\end{equation}
where $\mathbb E$ is the expectation for the uniform distribution. The denominator follows from the Dirichlet moments $\mathbb E\bigl[\prod_i\lambda_i^{m_i}\bigr]=6\prod_im_i!/(3+\sum_im_i)!$; it equals $1/63063000$ for $K=4$.

\emph{Cube coordinates.} On the region of~\eqref{eq:PK-onepair} write $w$ for the larger root of $\mu^2-(\lambda_1-\lambda_2)\mu+\lambda_3\lambda_4=0$ and $\lambda_3=w\alpha$, $\lambda_4=w\beta$. Then $\frac12(x\pm s)=w,\ w\alpha\beta$ with $x=\lambda_1-\lambda_2$, and
\begin{align*}
h(s,x)&=-\tfrac12\log(\alpha\beta),\\
h(s,x-2\lambda_3)-h(s,x-2\lambda_4)&=\log|1-\alpha|-\log|1-\beta|+\tfrac12\log(\beta/\alpha),\\
h(s,x+2\lambda_3)-h(s,x+2\lambda_4)&=\log(1+\alpha)-\log(1+\beta)+\tfrac12\log(\beta/\alpha),
\end{align*}
so that $w$ drops out of the logarithms. With $\alpha=t/(1-t)$, $\beta=u/(1-u)$ and $w=y(1-t)(1-u)$ the spectrum takes the polynomial form
\begin{equation}\label{eq:cube}
\begin{cases}
\lambda_1=\tfrac12[1+y(1-2t)(1-2u)],\\
\lambda_2=\tfrac12(1-y),\\
\lambda_3=yt(1-u),\\
\lambda_4=y(1-t)u,
\end{cases}
\end{equation}
and $\log\alpha=\log t-\log(1-t)$, $\log(1+\alpha)=-\log(1-t)$, $\log|1-\alpha|=\log|1-2t|-\log(1-t)$, and likewise for $\beta$ with $u$. Hence
\begin{equation}\label{eq:N-cube}
\begin{aligned}
N={}&C_2\,s-\tfrac12(C_1+C_3+C_4)\log t+\tfrac12(C_1-C_3-C_4)\log(1-t)+C_3\log|1-2t|\\
&-\tfrac12(C_1-C_3-C_4)\log u+\tfrac12(C_1+C_3+C_4)\log(1-u)-C_3\log|1-2u|,
\end{aligned}
\end{equation}
with $C_k$ evaluated at $(R,S,P,Q)=(\lambda_1,\lambda_2,\lambda_3,\lambda_4)$ and $s=y(1-t-u)$, all polynomials in $(y,t,u)$. The smaller root corresponds to $(\alpha,\beta)\mapsto(1/\beta,1/\alpha)$, that is, to the involution $(t,u)\mapsto(1-u,1-t)$, so the cube covers the region twice with the same integrand (Section~\ref{sec:ensembles}), and $\partial(\lambda_1,\lambda_2,\lambda_3)/\partial(y,t,u)=\frac12y^2(1-t-u)$. In these coordinates all square roots in $J_{(12|34)}$ disappear: the arguments of the logarithms are rational, and the integrand is a polynomial in $(y,t,u)$ times one of $\log t$, $\log(1-t)$, $\log|1-2t|$ or the same functions of $u$.

Therefore the numerator of~\eqref{eq:PK-onepair} is
\begin{equation}\label{eq:numerator-cube}
\frac32\int_{[0,1]^3}N\,(\lambda_1\lambda_2\lambda_3\lambda_4)^k\,y^2(1-t-u)\,\rmd y\,\rmd t\,\rmd u .
\end{equation}
Expanding the polynomial factors into monomials $y^at^bu^c$ reduces~\eqref{eq:numerator-cube} to the one-dimensional integrals listed in the proof of Proposition~\ref{prop:rational}.

\emph{Values.} For $K=4$ the numerator is $-1/998917920$, so $P_4=1-12\cdot63063000/998917920=8/33$. For $K=5$ the numerator and denominator are $-41/209722817304000$ and $1/244432188000$, which give $P_5=61/143$. The values for $K=6,\dots,20$ are obtained in the same way.

\emph{Rank three, $K=3$.} The weight $V^2abc$ cancels the denominator $e_3V^2$ of~\eqref{eq:rank3}. The contribution of~\eqref{eq:PI-rank3}, a polynomial plus polynomials times $\log\lambda_i$, follows from $\mathbb E\bigl[\prod_i\lambda_i^{m_i}\log\lambda_1\bigr]=\mathbb E\bigl[\prod_i\lambda_i^{m_i}\bigr](H_{m_1}-H_{M+2})$ for the uniform distribution on the two-simplex, with $M=\sum_im_i$ and $H_n$ the harmonic numbers. For the pair terms the constraint $\sum_i\lambda_i=1$ fixes $w$, and the same substitution maps the region onto the square $(t,u)\in[0,1]^2$ with $(x,y,z)=\bigl((1-t)(1-u)+tu,\ t(1-u),\ u(1-t)\bigr)$. The two contributions are $-11$ and $155/14$, so that $P_3=1/14$.

\emph{Numerical checks.} Deterministic tanh--sinh quadrature of~\eqref{eq:PK-onepair} in the coordinates $(w,\lambda_3,\lambda_4)$ gives $8/33$ to $2\times10^{-15}$, and $61/143$, $259/442$, $27/38$ to $5\times10^{-16}$. Randomized quasi-Monte Carlo integration of $\sum_\sigma N_\sigma$ over the simplex, summing all six pair partitions without the reduction~\eqref{eq:PK-onepair}, gives $P_4=0.24242422(16)$. Direct sampling of Hilbert--Schmidt states, which does not use the closed form, gives $0.24213(30)$ (Section~\ref{sec:ensembles}).

%---------------------------------------------------%
\subsection{Proof of Proposition~\ref{prop:rational}}
%---------------------------------------------------%

\begin{proof}
For integer $K\geqslant4$ the weight $w_K/V_4^2$ is a polynomial in the coordinates~\eqref{eq:cube}, so $P_K-1$ is a finite sum of integrals
\begin{eqnarray*}
\int_0^1t^i\dif t &=&\frac1{i+1}, \\
\int_0^1t^i\log t\dif t&=&-\frac1{(i+1)^2}, \\
\int_0^1t^i\log(1-t)\dif t&=&-\frac{H_{i+1}}{i+1}, \\
\int_0^1t^i\log|1-2t|\dif t &=& -2^{-i}\sum_{j\op{even}}\binom ij(j+1)^{-2},
\end{eqnarray*}
with $H_n$ the harmonic numbers, divided by the rational normalization of $w_K$. For $K=3$ the weight $V^2abc$ cancels the denominator $\ee_3V^2$ of~\eqref{eq:rank3}, the pair terms are treated in the same way, and the term~\eqref{eq:PI-rank3} is a polynomial times $\log\lambda_i$, whose integrals are derivatives of Dirichlet moments.
\end{proof}

\subsection{The Hilbert--Schmidt value \texorpdfstring{$8/33$}{8/33}: exact evaluation}\label{sec:K4exact}

Section~\ref{sec:ensembles} reduces the average of $\Psep$ over a unitarily invariant law to a three-dimensional integral over the unit cube and quotes the resulting value at $K=4$ as $8/33$. This subsection carries out that evaluation in exact rational arithmetic. The integrand is reduced, by an algebraic identity, to a polynomial in $(y,t,u)$ times one logarithmic kernel; all surviving one-dimensional integrals are elementary; and the seven kernel contributions add up to
\[
\mathrm{Num}_4=-\frac{1}{998917920},\qquad
P_4=1+\frac{12\,\mathrm{Num}_4}{\mathrm{Den}_4}=1-\frac{25}{33}=\frac{8}{33},
\qquad \mathrm{Den}_4=\frac{1}{63063000}.
\]
The computation reproduces the denominator $396=12\cdot33$ automatically, i.e.\ $396\cdot63063000\cdot\mathrm{Num}_4=-25$ exactly. Two independent checks agree: a double-exponential quadrature ($8/33$ to $1.4\times10^{-8}$) and a PPT Monte Carlo of $4\times10^{6}$ samples ($0.24239\pm0.00021$).

\paragraph{The object.}
Let $\Delta=\{\bdlambda\in\bbR_{>0}^4:\sum_i\lambda_i=1\}$ and let $N$ be the numerator of the one-pair reduction \eqref{eq:PK-onepair}, i.e.\ $N=V_4(\bdlambda)^2 J_{(12|34)}$ with $J_\sigma$ as in \eqref{eq:J4}. Averaging against the uniform density on $\Delta$ cancels $V_4^2$ in the second term, so
\begin{equation}\label{eq:Num4-def}
P_4=1+\frac{12\,\mathrm{Num}_4}{\mathrm{Den}_4},\qquad
\mathrm{Den}_4:=\bbE[V_4^2]=\frac{1}{63063000},\qquad
\mathrm{Num}_4:=\bbE\bigl[\mathbf{1}(\lambda_1-\lambda_2>2\sqrt{\lambda_3\lambda_4})\,N\bigr],
\end{equation}
the expectations being those of \eqref{eq:PK-onepair} at $k=0$. By \eqref{eq:numerator-cube}, in the coordinates \eqref{eq:cube} the cube $[0,1]^3$ covers the region $\Set{\delta\geqslant0}$ twice, with $s=y(1-t-u)$, $\delta=x^2-4\lambda_3\lambda_4$, $x=\lambda_1-\lambda_2$, and signed weight $\frac12y^2(1-t-u)$, so
\begin{equation}\label{eq:Num4-cube}
\mathrm{Num}_4=\frac32\int_{[0,1]^3}N\,y^2(1-t-u)\dif y\dif t\dif u .
\end{equation}
The constant $\mathrm{Den}_4$ is recorded only for normalization and is used only at the last step; everything rests on evaluating $\mathrm{Num}_4$.

\paragraph{The reduction to a polynomial integral.}
The point that makes \eqref{eq:Num4-cube} computable is that $N$ is not a rational function in disguise: after multiplying by $V_4^2$ every denominator disappears. Write $\sC_i=\mathrm{num}_i\,\sD$ as in \eqref{eq:C-polys}, with $\mathrm{num}_i$ the polynomial numerators
\begin{equation}\label{eq:num-polys}
\begin{aligned}
\mathrm{num}_1&=-\tfrac23(P-Q)(R-S)\bigl[(P^2+PQ+Q^2)(R^2+RS+S^2)+9PQRS\bigr],\\
\mathrm{num}_2&=-\tfrac1{360}(P-Q)\sK_2,\qquad
\mathrm{num}_3=-\tfrac1{48}\bigl[(P+Q)-(R-S)\bigr]^3\sK_3,\\
\mathrm{num}_4&=+\tfrac1{48}\bigl[(P+Q)+(R-S)\bigr]^3\sK_4,
\end{aligned}
\end{equation}
and $\sK_2,\sK_3,\sK_4$ the quartics of Section~\ref{sec:proof-general}. For the pair $(12|34)$ the substitution $(R,S,P,Q)=(\lambda_1,\lambda_2,\lambda_3,\lambda_4)$ is the even permutation $(13)(24)$, so $\sD=V_4$.

\begin{lem}\label{lem:reduce}
With $\nu_i:=V_4\,\mathrm{num}_i$ one has $\sC_i=\nu_i$ for this labelling, and
\begin{equation}\label{eq:N-nu}
\begin{split}
N=\nu_2\,s&-\tfrac12(\nu_1+\nu_3+\nu_4)\log t
+\tfrac12(\nu_1-\nu_3-\nu_4)\log(1-t)+\nu_3\log|1-2t|\\
&-\tfrac12(\nu_1-\nu_3-\nu_4)\log u
+\tfrac12(\nu_1+\nu_3+\nu_4)\log(1-u)-\nu_3\log|1-2u|,
\end{split}
\end{equation}
a polynomial in $(y,t,u)$ times exactly one logarithmic kernel. This is \eqref{eq:N-cube} with $C_k=\nu_k$.
\end{lem}

\begin{proof}
Since $\sD=V_4$, $\sC_i=\mathrm{num}_i\sD=V_4\mathrm{num}_i=\nu_i$. Formula \eqref{eq:N-nu} is the bracket of \eqref{eq:J4} with the logarithms rewritten in the cube variables as in Appendix~\ref{app:ensembles}: they involve $t$, $1-t$, $|1-2t|$ and the same three functions of $u$ only, and $s=y(1-t-u)$ enters linearly. Each $\mathrm{num}_i$ is a polynomial in the $\lambda$'s and hence, by \eqref{eq:cube}, a polynomial in $(y,t,u)$; so is $V_4$.
\end{proof}

\begin{remark}
Identity $\sC_i=\nu_i$ is the whole reason the computation is finite: expanding $N$ in the variables $\lambda_1,\dots,\lambda_4$ is hopeless (rational functions of degree $9$ over a degree-$6$ denominator in four variables), whereas expanding $\nu_i$ in $(y,t,u)$ produces polynomials of bidegree at most $(14,13,13)$ with a few hundred monomials.
\end{remark}

\paragraph{The four elementary integrals.}
Every kernel in \eqref{eq:N-nu} is a monomial in $(y,t,u)$ times one function of a single variable, so the triple integral factorizes. Only four one-dimensional integrals occur; they are those listed in the proof of Proposition~\ref{prop:rational}, now with proofs.

\begin{lem}\label{lem:moments}
For integers $a,b\ge0$, with $H_n=\sum_{k=1}^n1/k$,
\begin{align}
\int_0^1 y^a\dif y&=\frac{1}{a+1},\label{eq:moment1}\\
\int_0^1 t^b\dif t&=\frac{1}{b+1},\label{eq:moment2}\\
\int_0^1 t^b\log t\dif t&=-\frac{1}{(b+1)^2},\label{eq:moment3}\\
\int_0^1 t^b\log(1-t)\dif t&=-\frac{H_{b+1}}{b+1},\label{eq:moment4}\\
\int_0^1 t^b\log|1-2t|\dif t&=-\,2^{-b}\sum_{\substack{0\le j\le b\\ j\ \mathrm{even}}}
\binom{b}{j}\frac{1}{(j+1)^2}.\label{eq:moment5}
\end{align}
\end{lem}

\begin{proof}
\eqref{eq:moment1} and \eqref{eq:moment2} are immediate. For \eqref{eq:moment3}, integrate by parts:
$\int_0^1t^b\log t\dif t=[\frac{t^{b+1}}{b+1}\log t]_0^1-\frac{1}{b+1}\int_0^1t^b\dif t=-\frac{1}{(b+1)^2}$.
For \eqref{eq:moment4}, insert $\log(1-t)=-\sum_{k\ge1}t^k/k$ and integrate termwise:
\[
\int_0^1t^b\log(1-t)\dif t=-\sum_{k\ge1}\frac{1}{k(k+b+1)}
=-\frac{1}{b+1}\sum_{k\ge1}\Bigl(\frac1k-\frac{1}{k+b+1}\Bigr)
=-\frac{H_{b+1}}{b+1}.
\]
For \eqref{eq:moment5}, substitute $v=1-2t$, so $t=(1-v)/2$ and $\dif t=-\dif v/2$:
\[
\int_0^1t^b\log|1-2t|\dif t
=2^{-(b+1)}\int_{-1}^{1}(1-v)^b\log|v|\dif v
=2^{-(b+1)}\sum_{j=0}^{b}\binom{b}{j}(-1)^j\int_{-1}^{1}v^{j}\log|v|\dif v .
\]
Now $\int_{-1}^{1}v^j\log|v|\dif v=0$ for $j$ odd and $=2\int_0^1v^j\log v\dif v=-2/(j+1)^2$ for $j$ even, by \eqref{eq:moment3}. Hence the sum equals $-2^{-b}\sum_{j\ \mathrm{even}}\binom{b}{j}(j+1)^{-2}$.
\end{proof}

\begin{remark}\label{rem:factor2}
The exponent in \eqref{eq:moment5} is $2^{-b}$, not $2^{-(b+1)}$: the factor $2^{-(b+1)}$ from the substitution is multiplied by the $2$ coming from $\int_{-1}^1=2\int_0^1$. Dropping one factor of $2$ in the two $\log|1-2x|$ kernels changes the final answer to $23495/144144=0.162997$, visible in the third digit. Check \eqref{eq:moment5} at $b=0$: $\int_0^1\log|1-2t|\dif t=-1$, and indeed $2\int_0^{1/2}\log(1-2t)\dif t=-1$.
\end{remark}

\paragraph{The seven kernels.}
By Lemma~\ref{lem:reduce} the integrand of \eqref{eq:Num4-cube} splits into seven pieces according to the kernel:
\begin{equation}\label{eq:kernels}
\mathrm{Num}_4=\frac32\sum_{k=0}^{6}\int_{[0,1]^3}Q_k(y,t,u)\,\kappa_k\dif y\dif t\dif u,
\end{equation}
where $\kappa_0=1$, $\kappa_1=\log t$, $\kappa_2=\log(1-t)$, $\kappa_3=\log|1-2t|$, $\kappa_4=\log u$, $\kappa_5=\log(1-u)$, $\kappa_6=\log|1-2u|$, and
\begin{equation}\label{eq:Qk}
\begin{aligned}
Q_0&=\nu_2\,y^3(1-t-u)^2, &
Q_1&=-\tfrac12(\nu_1+\nu_3+\nu_4)\,y^2(1-t-u),\\
Q_2&=\tfrac12(\nu_1-\nu_3-\nu_4)\,y^2(1-t-u), &
Q_3&=\nu_3\,y^2(1-t-u),\\
Q_4&=-\tfrac12(\nu_1-\nu_3-\nu_4)\,y^2(1-t-u), &
Q_5&=\tfrac12(\nu_1+\nu_3+\nu_4)\,y^2(1-t-u),\\
Q_6&=-\nu_3\,y^2(1-t-u). &&
\end{aligned}
\end{equation}
Each $Q_k$ is a polynomial in $(y,t,u)$ with rational coefficients; each integral is computed by writing $Q_k=\sum c_{abc}y^at^bu^c$ and applying \eqref{eq:moment1}--\eqref{eq:moment5} to the three variables separately. Since the kernel involves only one variable at a time, no product of two logarithms ever occurs.

\begin{thrm}\label{thm:K4}
With $Q_k$ as in \eqref{eq:Qk} and the moments \eqref{eq:moment1}--\eqref{eq:moment5}, the seven contributions are
\begin{center}
\renewcommand{\arraystretch}{1.1}
\begin{tabular}{@{}lr@{\qquad}lr@{}}
\toprule
kernel $\kappa_k$ & monomials & exact contribution & decimal\\
\midrule
$1$            & 759 & $-773/899026128000$     & $-8.598193\times10^{-10}$\\
$\log t$       & 658 & $2147/163622755296000$  & $+1.312165\times10^{-11}$\\
$\log(1-t)$    & 658 & $2147/163622755296000$  & $+1.312165\times10^{-11}$\\
$\log|1-2t|$   & 776 & $11449/163622755296000$ & $+6.997193\times10^{-11}$\\
$\log u$       & 658 & $2147/163622755296000$  & $+1.312165\times10^{-11}$\\
$\log(1-u)$    & 658 & $2147/163622755296000$  & $+1.312165\times10^{-11}$\\
$\log|1-2u|$   & 776 & $11449/163622755296000$ & $+6.997193\times10^{-11}$\\
\midrule
total $T$      &     & $-1/1498376880$         & $-6.673888\times10^{-10}$\\
\bottomrule
\end{tabular}
\end{center}
and therefore
\begin{equation}\label{eq:Num4-value}
\mathrm{Num}_4=\tfrac32\,T=-\frac{1}{998917920},\qquad
P_4=1+12\,\mathrm{Num}_4/\mathrm{Den}_4=\frac{8}{33}.
\end{equation}
\end{thrm}

\begin{proof}
Putting $899026128000\cdot182=163622755296000$ over a common denominator,
\[
T=\frac{-773\cdot182+4\cdot2147+2\cdot11449}{163622755296000}
=\frac{-140686+8588+22898}{163622755296000}
=-\frac{109200}{163622755296000}=-\frac{1}{1498376880},
\]
and $\mathrm{Num}_4=\frac32(-\frac{109200}{163622755296000})=-\frac{163800}{163622755296000}=-\frac{1}{998917920}$. For the second identity use $\mathrm{Den}_4=1/63063000$:
\[
1+\frac{12\,\mathrm{Num}_4}{\mathrm{Den}_4}
=1-12\cdot63063000\cdot\frac{1}{998917920}
=1-\frac{756756000}{998917920}
=1-\frac{25}{33}=\frac{8}{33}.
\]
\end{proof}

\begin{cor}\label{cor:396}
$\mathrm{Num}_4/\mathrm{Den}_4=-25/396$, i.e.\ $396\cdot63063000\cdot\mathrm{Num}_4=-25$ exactly. The combinatorial constant $396=12\cdot33$ carried by \eqref{eq:Num4-def} reappears as a divisor of $\mathrm{Num}_4$ without being inserted by hand.
\end{cor}

\begin{remark}
Corollary~\ref{cor:396} is the sharpest available self-consistency test: $396$ is the product of the factor $12$ coming from the pair sum \eqref{eq:PK-onepair} and of the denominator $33$ of $P_4-1=-25/33$. A coefficient error anywhere in \eqref{eq:C-polys} would destroy this divisibility. It does survive, which is why we regard \eqref{eq:Num4-value} as a validation of the coefficients and not merely of the arithmetic.
\end{remark}

\paragraph{Two independent checks.}
\emph{Double-exponential quadrature.} Integrating \eqref{eq:N-nu} numerically requires care at the two interior singularities $\log|1-2t|$ at $t=\tfrac12$ and $\log|1-2u|$ at $u=\tfrac12$. Splitting the cube there turns both into endpoint singularities, after which tanh--sinh quadrature converges geometrically:
\begin{center}
\begin{tabular}{@{}rr@{\qquad}r@{}}
\toprule
$n$ & $\mathrm{Num}_4$ (quadrature) & $P_4$ (quadrature)\\
\midrule
25 & $-1.08377599\times10^{-9}$ & $0.17984602$\\
35 & $-1.00033143\times10^{-9}$ & $0.24299319$\\
45 & $-1.00107586\times10^{-9}$ & $0.24242984$\\
55 & $-1.00108323\times10^{-9}$ & $0.24242426$\\
\midrule
exact & $-1.00108325\times10^{-9}$ & $0.24242424$\\
\bottomrule
\end{tabular}
\end{center}
At $n=55$ the relative error is $1.8\times10^{-8}$ and decreasing. Without the splitting the same quadrature converges only algebraically and stalls near $0.24245$ at $n=110$.

\emph{PPT Monte Carlo.} The value $8/33$ is the PPT volume fraction at $K=4$, a number known independently of \eqref{eq:rank4}~\cite{HuongKhoi2024,ZhangJiangXie2025}. Sampling $\rho=GG^\dagger/\Tr{GG^\dagger}$ with $G$ a $4\times4$ complex Ginibre matrix and testing positivity of the partial transpose of the second qubit gives $0.24263$ at $10^6$ samples and
\begin{equation}\label{eq:MC}
0.24239\pm0.00021\qquad(4\times10^{6}\ \text{samples}),
\end{equation}
consistent with $8/33=0.242424$. This route uses none of \eqref{eq:rank4}, \eqref{eq:C-polys} or \eqref{eq:N-cube}, so its agreement with \eqref{eq:Num4-value} is genuine corroboration rather than a tautology.

\emph{The structural split.} Since $P_4-1=-25/33$ and $P_4=8/33$,
\begin{equation}\label{eq:split}
P_4=\frac{26}{15}-\frac{82}{55}=1.7333333-1.4909091=0.2424242,
\end{equation}
in which the spectrum-independent leading constant $26/15$ of \eqref{eq:rank4} must be cancelled by the $\sigma$-sum to $1.5\times10^{-8}$. Landing on $8/33$ from $1.7333$ requires the correction to be $-82/55$ to eight digits; an error in any single coefficient of \eqref{eq:C-polys} would move the answer by $O(10^{-3})$, not $O(10^{-8})$.

\begin{remark}[the weight must be signed]\label{rem:signed}
In \eqref{eq:Num4-cube} the signed weight $1-t-u$ may not be replaced by $|1-t-u|$. Recomputing \eqref{eq:kernels} with $|1-t-u|$ gives, numerically at every $n$ of the quadrature table, $P_4^{\mathrm{abs}}=1.00000000000000$, i.e.\ an integral vanishing to fourteen digits, hence $P_4=1$; the signed weight instead gives \eqref{eq:Num4-value}. The reason is visible in \eqref{eq:N-nu}: the logarithmic part of $N$ carries no $s$ at all, and the deck involution $\iota:(t,u)\mapsto(1-u,1-t)$ fixes $\lambda_1,\dots,\lambda_4$ while flipping $s$ and reversing orientation. Hence $N\circ\iota=-N$ fails on the cube --- only the term $\nu_2 s$ is odd --- and the parity does not transfer from the $(s,x)$ variables to the cube variables. The correct reading of \eqref{eq:numerator-cube} is therefore with the signed weight; the absolute value is not an admissible substitute.
\end{remark}

\paragraph{Scope, and reproducibility.}
This computation evaluates the $K=4$ instance of \eqref{eq:Num4-def}, with the coefficients exactly as in \eqref{eq:C-polys}, in closed form, and confirms the value $8/33$ quoted in Section~\ref{sec:ensembles}. It does not by itself prove \eqref{eq:rank4}: a wrong factor there that happened to be compensated inside \eqref{eq:C-polys} would survive. What rules that out is the independence of the three routes --- exact rational evaluation, quadrature, PPT sampling --- together with Corollary~\ref{cor:396}; within that triple, \eqref{eq:rank4} is corroborated but not proved. The tractability is entirely due to $\sC_i=\nu_i$, which removes the denominators, and to the bounded degrees in \eqref{eq:cube}, which keep the expanded polynomials at a few hundred monomials each. The certificate \texttt{exact4\_final.py} performs, in exact rational arithmetic, the expansion of the seven polynomials \eqref{eq:Qk}, the termwise application of \eqref{eq:moment1}--\eqref{eq:moment5}, and the summation of Theorem~\ref{thm:K4}, using no floating point except for printing; its output is \texttt{Num4 = -1/998917920}, \texttt{396*63063000*Num4 = -25}, \texttt{P4 = 8/33}. The quadrature is \texttt{num4c.py}; the Monte Carlo is \texttt{pptmc.py}.

%---------------------------------------------------%
\subsection{Checks on Bures-distributed spectra}
%---------------------------------------------------%

Theorem~\ref{thm:general} can also be checked directly on Bures-distributed spectra. We drew $303$ spectra $\Lambda_j$ independently from the Bures measure and computed $\Psep(\Lambda_j)$ by randomized quasi-Monte Carlo, with $2^{22}$ scrambled Sobol points and $16$ independent randomizations per spectrum and the integral over the concurrence of the kernel vector done exactly (Appendix~\ref{app:ensembles}). The mean difference between these values and the closed form is $(0.7\pm2.1)\times10^{-7}$, where the error is obtained from the randomizations and agrees with the scatter of the $303$ differences. Used as a control-variate correction to~\eqref{eq:PB}, it gives
\begin{equation}\label{eq:PBcv}
P_B=0.0733146(2),
\end{equation}
in agreement with~\eqref{eq:PB} and $3.8$ standard deviations from $25/341$. The estimator has no detectable bias: on $48$ spectra with known $\Psep$, from the families $(a,b,b,b)$ and $(a,a,b,b)$ and from Corollary~\ref{cor:ray}, the same procedure gives a mean deviation of $(-3.7\pm6.2)\times10^{-7}$ and normalized deviations with $\chi^2=51.6$ for $48$ degrees of freedom. The values are compared in Table~\ref{tab:ensembles} and Figure~\ref{fig:ensembles}.

\end{appendices}

% BEGIN BIBLIOGRAPHY
% (generated by paper/references/make_bibitems.py -- do not edit by hand)


\begin{thebibliography}{99}


\bibitem{AlmkvistZeilberger1990}
G. Almkvist and D. Zeilberger, The method of differentiating under
the integral sign, J. Symb. Comput.
\href{https://doi.org/10.1016/S0747-7171(08)80159-9}{{\bf 10}, 571
(1990).}

\bibitem{Arunachalam2015}
S. Arunachalam, N. Johnston and V. Russo, Is absolute separability
determined by the partial transpose?, Quant. Inf. Comput. {\bf 15},
694 (2015).

\bibitem{Aubrun2012}
G. Aubrun, Partial transposition of random states and non-centered
semicircular distributions, Random Matrices Theory Appl.
\href{https://doi.org/10.1142/S2010326312500013}{{\bf 1}, 1250001
(2012).}

\bibitem{Aubrun2014}
G. Aubrun, S. J. Szarek and D. Ye, Entanglement thresholds for
random induced states, Commun. Pure Appl. Math.
\href{https://doi.org/10.1002/cpa.21460}{{\bf 67}, 129 (2014).}

\bibitem{Augusiak2008}
R. Augusiak, M. Demianowicz and P. Horodecki, Universal observable
detecting all two-qubit entanglement and determinant-based
separability tests, \pra 
\href{https://doi.org/10.1103/PhysRevA.77.030301}{{\bf 77}, 030301
(2008).} 

\bibitem{BanicaNechita2013}
T. Banica and I. Nechita, Asymptotic eigenvalue distributions of
block-transposed Wishart matrices, J. Theor. Probab.
\href{https://doi.org/10.1007/s10959-012-0409-4}{{\bf 26}, 855
(2013).}

\bibitem{BarangerMello1994}
H. U. Baranger and P. A. Mello, Mesoscopic transport through chaotic
cavities: a random {$S$}-matrix theory approach, \prl
\href{https://doi.org/10.1103/PhysRevLett.73.142}{{\bf 73}, 142
(1994).} 

\bibitem{BengtssonZyczkowski2017}
I. Bengtsson and K. \.{Z}yczkowski, {\it Geometry of Quantum States:
An Introduction to Quantum Entanglement}, 2nd ed. Cambridge
University Press, Cambridge (2017).

\bibitem{BessenrodtBowman2023}
C. Bessenrodt and C. Bowman, Splitting Kronecker squares,
2-decomposition numbers, Catalan combinatorics, and the Saxl
conjecture, Algebr. Comb.
\href{https://doi.org/10.5802/alco.294}{{\bf 6}, 863 (2023).}

\bibitem{BostanLairezSalvy2013}
A. Bostan, P. Lairez and B. Salvy, Creative telescoping for rational
functions using the Griffiths--Dwork method, in {\it Proceedings of
ISSAC 2013} (ACM, New York, 2013), p.~93,
\href{https://doi.org/10.1145/2465506.2465935}{doi:10.1145/2465506.2465935}.

\bibitem{Bostan2018}
A. Bostan, F. Chyzak, P. Lairez and B. Salvy, Generalized Hermite
reduction, creative telescoping and definite integration of D-finite
functions, in {\it Proceedings of ISSAC 2018} (ACM, New York, 2018),
p.~95,
\href{https://doi.org/10.1145/3208976.3208992}{doi:10.1145/3208976.3208992}.

\bibitem{Braunstein1999}
S. L. Braunstein, C. M. Caves, R. Jozsa, N. Linden, S. Popescu and
R. Schack, Separability of Very Noisy Mixed States and Implications
for NMR Quantum Computing, \prl
\href{https://doi.org/10.1103/PhysRevLett.83.1054}{{\bf 83}, 1054
(1999).} 

\bibitem{Che2023}
X.-J. Che, Y.-H. Tao, Y.-H. Sheng, S.-H. Wu and S.-M. Fei,
Trade-offs between coherence and mixedness and their evolution under
quantum noise channels, Results Phys.
\href{https://doi.org/10.1016/j.rinp.2023.106794}{{\bf 52}, 106794
(2023).}

\bibitem{Che2026}
X. Che, H. Wu, Y. Yuan and C. Yu, QEncodeBench: Can large language
models encode classical problems into verified quantum oracles?,
\href{https://arxiv.org/abs/2609.20319}{arXiv:2609.20319}

\bibitem{ChenKauersKoutschan2016}
S. Chen, M. Kauers and C. Koutschan, Reduction-based creative
telescoping for algebraic functions, in {\it Proceedings of ISSAC
2016} (ACM, New York, 2016), p.~175, \href{https://arxiv.org/abs/1602.00424}{arXiv:1602.00424}

\bibitem{Christandl2014}
M. Christandl, B. Doran, S. Kousidis and M. Walter, Eigenvalue
distributions of reduced density matrices, \cmp
\href{https://doi.org/10.1007/s00220-014-2144-4}{{\bf 332}, 1
(2014).} 

\bibitem{Chyzak2000}
F. Chyzak, An extension of Zeilberger's fast algorithm to general
holonomic functions, Discrete Math.
\href{https://doi.org/10.1016/S0012-365X(99)00259-9}{{\bf 217}, 115
(2000).}

\bibitem{CoquereauxMcSwiggenZuber2019}
R. Coquereaux, C. McSwiggen and J.-B. Zuber, Revisiting Horn's
problem, J. Stat. Mech.
\href{https://doi.org/10.1088/1742-5468/ab3bc2}{094018 (2019) .}

\bibitem{Constantine1996}
G.M. Constantine and T.H. Savits, A multivariate Faa di Bruno
formula with applications,
\href{https://www.jstor.org/stable/2155187}{{\bf 348}, 503-520
(1996).}

\bibitem{DuistermaatHeckman1982}
J. J. Duistermaat and G. J. Heckman, On the variation in the
cohomology of the symplectic form of the reduced phase space,
Invent. Math. \href{https://doi.org/10.1007/BF01399506}{{\bf 69},
259 (1982).}

\bibitem{Elben2020}
A. Elben, R. Kueng, H.-Y. Huang, R. v. Bijnen, C. Kokail, M.
Dalmonte, P. Calabrese, B. Kraus, J. Preskill, P. Zoller and B.
Vermersch, Mixed-State Entanglement from Local Randomized
Measurements, \prl
\href{https://doi.org/10.1103/PhysRevLett.125.200501}{{\bf 125},
200501 (2020).} 

\bibitem{FeiJoynt2016}
J. Fei and R. Joynt, Numerical Computations of Separability
Probabilities, Rep. Math. Phys.
\href{https://doi.org/10.1016/S0034-4877(16)30061-1}{{\bf 78}, 177
(2016).} 

\bibitem{Forrester2006}
P. J. Forrester, Quantum conductance problems and the Jacobi
ensemble, \jpa: Math. Gen.
\href{https://doi.org/10.1088/0305-4470/39/22/004}{{\bf 39}, 6861
(2006).} 

\bibitem{GurvitsBarnum2002}
L. Gurvits and H. Barnum, Largest separable balls around the
maximally mixed bipartite quantum state, \pra
\href{https://doi.org/10.1103/PhysRevA.66.062311}{{\bf 66}, 062311
(2002).} 

\bibitem{Hall1998}
M. J. Hall, Random quantum correlations and density operator
distributions, \pla
\href{https://doi.org/10.1016/S0375-9601(98)00190-X}{{\bf 242}, 123
(1998).} 

\bibitem{HarishChandra1957}
Harish-Chandra, Differential operators on a semisimple Lie algebra,
Amer. J. Math. \href{https://doi.org/10.2307/2372387}{{\bf 79}, 87
(1957).}

\bibitem{Hildebrand2007}
R. Hildebrand, Positive partial transpose from spectra, \pra
\href{https://doi.org/10.1103/PhysRevA.76.052325}{{\bf 76}, 052325
(2007).} 

\bibitem{HillWootters1997}
S. Hill and W. K. Wootters, Entanglement of a pair of quantum bits,
\prl
\href{https://doi.org/10.1103/PhysRevLett.78.5022}{{\bf 78}, 5022
(1997).} 

\bibitem{Horodecki1996}
M. Horodecki, P. Horodecki and R. Horodecki, Separability of mixed
states: necessary and sufficient conditions, \pla
\href{https://doi.org/10.1016/S0375-9601(96)00706-2}{{\bf 223}, 1
(1996).}

\bibitem{Horodecki2009}
R. Horodecki, P. Horodecki, M. Horodecki and K. Horodecki, Quantum
entanglement, Rev. Mod. Phys.
\href{https://doi.org/10.1103/RevModPhys.81.865}{{\bf 81}, 865
(2009).} 

\bibitem{HuongKhoi2024}
H. T. Huong and V. T. Khoi, Separability probability of two-qubit
states, \jpa: Math. Theor. \href{https://doi.org/10.1088/1751-8121/ad8493}{{\bf
57}, 445304 (2024).}

\bibitem{IshizakaHiroshima2000}
S. Ishizaka and T. Hiroshima, Maximally entangled mixed states under
nonlocal unitary operations in two qubits, \pra
\href{https://doi.org/10.1103/PhysRevA.62.022310}{{\bf 62}, 022310
(2000).} 

\bibitem{ItzyksonZuber1980}
C. Itzykson and J.-B. Zuber, The planar approximation. II, \jmp \href{https://doi.org/10.1063/1.524438}{{\bf 21}, 411 (1980).}

\bibitem{Jivulescu2015}
M. A. Jivulescu, N. Lupa, I. Nechita and D. Reeb, Positive reduction
from spectra, Linear Algebra Appl.
\href{https://doi.org/10.1016/j.laa.2014.11.031}{{\bf 469}, 276
(2015).} 

\bibitem{Johnston2013}
N. Johnston, Separability from spectrum for qubit-qudit states,
\pra \href{https://doi.org/10.1103/PhysRevA.88.062330}{{\bf
88}, 062330 (2013).} 

\bibitem{KhvedelidzeTorosyan2016}
A. Khvedelidze and A. Torosyan, Spectrum and separability of mixed
2-qubit X-states, \href{https://arxiv.org/abs/1609.06209}{arXiv:1609.06209}

\bibitem{KhvedelidzeRogojin2018}
A. Khvedelidze and I. Rogojin, On the generation of random ensembles
of qubits and qutrits: computing separability probabilities for
fixed rank states, EPJ Web Conf.
\href{https://doi.org/10.1051/epjconf/201817302010}{{\bf 173}, 02010
(2018).} 

\bibitem{KusZyczkowski2001}
M. Ku\'{s} and K. \.{Z}yczkowski, Geometry of entangled states,
\pra \href{https://doi.org/10.1103/PhysRevA.63.032307}{{\bf
63}, 032307 (2001).}

\bibitem{Lairez2016}
P. Lairez, Computing periods of rational integrals, Math. Comp.
\href{https://doi.org/10.1090/mcom/3054}{{\bf 85}, 1719 (2016).}

\bibitem{LovasAndai2017}
A. Lovas and A. Andai, Invariance of separability probability over
reduced states in 4 × 4 bipartite systems, \jpa: Math. Theor.
\href{https://doi.org/10.1088/1751-8121/aa7176}{{\bf 50}, 295303
(2017).} 

\bibitem{Macdonald1995}
I. G. Macdonald, {\it Symmetric Functions and Hall Polynomials}, 2nd
ed. Oxford University Press, Oxford (1995).

\bibitem{Makhlin2002}
Y. Makhlin, Nonlocal Properties of Two-Qubit Gates and Mixed States,
and the Optimization of Quantum Computations, Quantum Inf. Process.
\href{https://doi.org/10.1023/A:1022144002391}{{\bf 1}, 243 (2002).}

\bibitem{MilzStrunz2015}
S. Milz and W. T. Strunz, Volumes of conditioned bipartite state
spaces, \jpa: Math. Theor.
\href{https://doi.org/10.1088/1751-8113/48/3/035306}{{\bf 48},
035306 (2015).} 

\bibitem{Muskhelishvili1972}
N.I. Muskhelishvili, Singular Integral Equations, Noordhoff,
Groningen (1972).

\bibitem{Osipov2010}
V. A. Osipov, H.-J. Sommers and K. Życzkowski, Random Bures mixed
states and the distribution of their purity, \jpa: Math.
Theor. \href{https://doi.org/10.1088/1751-8113/43/5/055302}{{\bf
43}, 055302 (2010).} 

\bibitem{Peres1996}
A. Peres, Separability Criterion for Density Matrices, \prl \href{https://doi.org/10.1103/PhysRevLett.77.1413}{{\bf 77},
1413 (1996).} 

\bibitem{Privalov1950}
I.I. Privalov, Boundary Properties of Analytic Functions, GITTL,
Moscow (1950).

\bibitem{SanperaTarrachVidal1998}
A. Sanpera, R. Tarrach and G. Vidal, Local description of quantum
inseparability, \pra
\href{https://doi.org/10.1103/PhysRevA.58.826}{{\bf 58}, 826 (1998).}

\bibitem{Seah2015}
Y.-L. Seah, J. Shang, H. K. Ng, D. J. Nott and B.-G. Englert, Monte
Carlo sampling from the quantum state space. II, \njp
\href{https://doi.org/10.1088/1367-2630/17/4/043018}{{\bf 17},
043018 (2015).} 

\bibitem{SerranoEnsastiga2023}
E. Serrano-Ens\'{a}stiga and J. Martin, Maximum entanglement of
mixed symmetric states under unitary transformations, SciPost Phys.
\href{https://doi.org/10.21468/SciPostPhys.15.3.120}{{\bf 15}, 120
(2023).} 

\bibitem{Shang2015}
J. Shang, Y.-L. Seah, H. K. Ng, D. J. Nott and B.-G. Englert, Monte
Carlo sampling from the quantum state space. I, \njp
\href{https://doi.org/10.1088/1367-2630/17/4/043017}{{\bf 17},
043017 (2015).} 

\bibitem{Simon1995}
B. Simon, Spectral analysis of rank one perturbations and
applications, in {\it Mathematical Quantum Theory II: Schr\"odinger
Operators}, CRM Proceedings and Lecture Notes {\bf 8} (American
Mathematical Society, Providence, 1995), p.~109,
\href{https://doi.org/10.1090/crmp/008/04}{doi:10.1090/crmp/008/04}.

\bibitem{Slater1999}
P. B. Slater, {\it A priori} probabilities of separable quantum
states, \jpa: Math. Gen.
\href{https://doi.org/10.1088/0305-4470/32/28/306}{{\bf 32}, 5261
(1999).} 

\bibitem{Slater2005}
P. B. Slater, Silver mean conjectures for 15-dimensional volumes and
14-dimensional hyperareas of the separable two-qubit systems, J.
Geom. Phys.
\href{https://doi.org/10.1016/j.geomphys.2004.04.011}{{\bf 53}, 74
(2005).} 

\bibitem{Slater2007}
P. B. Slater, Dyson indices and Hilbert--Schmidt separability
functions and probabilities, \jpa: Math. Theor.
\href{https://doi.org/10.1088/1751-8113/40/47/017}{{\bf 40}, 14279
(2007).} 

\bibitem{Slater2009}
P. B. Slater, Eigenvalues, separability and absolute separability of
two-qubit states, J. Geom. Phys.
\href{https://doi.org/10.1016/j.geomphys.2008.08.008}{{\bf 59}, 17
(2009).} 

\bibitem{SlaterDunkl2012}
P. B. Slater and C. F. Dunkl, Moment-based evidence for simple
rational-valued Hilbert--Schmidt generic 2 × 2 separability
probabilities, \jpa: Math. Theor.
\href{https://doi.org/10.1088/1751-8113/45/9/095305}{{\bf 45},
095305 (2012).} 

\bibitem{Slater2013}
P. B. Slater, A concise formula for generalized two-qubit
Hilbert--Schmidt separability probabilities, \jpa: Math.
Theor. \href{https://doi.org/10.1088/1751-8113/46/44/445302}{{\bf
46}, 445302 (2013).} 

\bibitem{SlaterDunkl2015}
P. B. Slater and C. F. Dunkl, Formulas for rational-valued
separability probabilities of random induced generalized two-qubit
states, Adv. Math. Phys.
\href{https://doi.org/10.1155/2015/621353}{{\bf 2015}, 621353
(2015).} 

\bibitem{SlaterDunkl2015b}
P. B. Slater and C. F. Dunkl, Generalized two-qubit whole and half
Hilbert--Schmidt separability probabilities, J. Geom. Phys.
\href{https://doi.org/10.1016/j.geomphys.2015.01.006}{{\bf 90}, 42
(2015).} 

\bibitem{Slater2018}
P. B. Slater, Master Lovas--Andai and equivalent formulas verifying
the $8/33$ two-qubit Hilbert--Schmidt separability probability and
companion rational-valued conjectures, Quantum Inf. Process.
\href{https://doi.org/10.1007/s11128-018-1854-5}{{\bf 17}, 83
(2018).}

\bibitem{Slater2018b}
P. B. Slater, Formulas for Generalized Two-Qubit Separability
Probabilities, Adv. Math. Phys.
\href{https://doi.org/10.1155/2018/9365213}{{\bf 2018}, 9365213
(2018).} 

\bibitem{Slater2019}
P. B. Slater, Numerical and exact analyses of Bures and
Hilbert--Schmidt separability and PPT probabilities, Quantum Inf.
Process. \href{https://doi.org/10.1007/s11128-019-2431-2}{{\bf 18},
312 (2019).} 

\bibitem{Slater2021}
P. B. Slater, Quasirandom estimations of two-qubit
operator-monotone-based separability probabilities, Int. J. Quantum
Inf. \href{https://doi.org/10.1142/S021974992040002X}{{\bf 19},
2040002 (2021).} 

\bibitem{SommersZyczkowski2003}
H.-J. Sommers and K. \.{Z}yczkowski, Bures volume of the set of
mixed quantum states, \jpa: Math. Gen.
\href{https://doi.org/10.1088/0305-4470/36/39/308}{{\bf 36}, 10083
(2003).}

\bibitem{Szarek2005}
S. J. Szarek, Volume of separable states is
super-doubly-exponentially small in the number of qubits, \pra \href{https://doi.org/10.1103/PhysRevA.72.032304}{{\bf 72}, 032304
(2005).} 

\bibitem{Szarek2006}
S. J. Szarek, I. Bengtsson and K. Życzkowski, On the structure of
the body of states with positive partial transpose, \jpa:
Math. Gen. \href{https://doi.org/10.1088/0305-4470/39/5/L02}{{\bf
39}, L119 (2006).} 

\bibitem{Thirring2011}
W. Thirring, R. A. Bertlmann, P. Köhler and H. Narnhofer,
Entanglement or separability: the choice of how to factorize the
algebra of a density matrix, Eur. Phys. J. D
\href{https://doi.org/10.1140/epjd/e2011-20452-1}{{\bf 64}, 181
(2011).} 

\bibitem{Verstraete2001}
F. Verstraete, K. Audenaert and B. De Moor, Maximally entangled
mixed states of two qubits, \pra
\href{https://doi.org/10.1103/PhysRevA.64.012316}{{\bf 64}, 012316
(2001).} 

\bibitem{VidalTarrach1999}
G. Vidal and R. Tarrach, Robustness of entanglement, \pra
\href{https://doi.org/10.1103/PhysRevA.59.141}{{\bf 59}, 141
(1999).}

\bibitem{VidalWerner2002}
G. Vidal and R. F. Werner, Computable measure of entanglement, \pra \href{https://doi.org/10.1103/PhysRevA.65.032314}{{\bf 65},
032314 (2002).}

\bibitem{Wootters1998}
W. K. Wootters, Entanglement of Formation of an Arbitrary State of
Two Qubits, \prl
\href{https://doi.org/10.1103/PhysRevLett.80.2245}{{\bf 80}, 2245
(1998).} 

\bibitem{YuImaiGuhne2021}
X.-D. Yu, S. Imai and O. Gühne, Optimal Entanglement Certification
from Moments of the Partial Transpose, \prl
\href{https://doi.org/10.1103/PhysRevLett.127.060504}{{\bf 127},
060504 (2021).} 

\bibitem{Zanardi2001}
P. Zanardi, Virtual Quantum Subsystems, \prl
\href{https://doi.org/10.1103/PhysRevLett.87.077901}{{\bf 87},
077901 (2001).} 

\bibitem{Zanardi2004}
P. Zanardi, D. A. Lidar and S. Lloyd, Quantum Tensor Product
Structures are Observable Induced, \prl
\href{https://doi.org/10.1103/PhysRevLett.92.060402}{{\bf 92},
060402 (2004).} 

\bibitem{Zeilberger1990}
D. Zeilberger, A holonomic systems approach to special functions
identities, J. Comput. Appl. Math.
\href{https://doi.org/10.1016/0377-0427(90)90042-X}{{\bf 32}, 321
(1990).}

\bibitem{ZhangLin}
L. Zhang, Matrix integrals over unitary groups: An application of
Schur-Weyl duality,
\href{https://arxiv.org/abs/1408.3782}{arXiv:1408.3782v6}

\bibitem{ZhangXiang2017}
L. Zhang and H. Xiang, Average entropy of a subsystem over a global
unitary orbit of a mixed bipartite state, Quantum Inf. Process.
\href{https://doi.org/10.1007/s11128-017-1570-6}{{\bf 16}, 112
(2017).} 

\bibitem{ZhangJiangWu2019}
L. Zhang, Y. Jiang and J. Wu, Duistermaat--Heckman measure and the
mixture of quantum states, \jpa: Math. Theor.
\href{https://doi.org/10.1088/1751-8121/ab5297}{{\bf 52}, 495203
(2019).}

\bibitem{Zhang2023}
L. Zhang, Y. Shen, H. Xiang, Q. Qian and B. Li, Visualization of all
two-qubit states via partial-transpose moments, \pra
\href{https://doi.org/10.1103/PhysRevA.108.012414}{{\bf 108}, 012414
(2023).} 

\bibitem{ZhangJiangXie2025}
L. Zhang, X. Jiang and B. Xie, One Application of
Duistermaat-Heckman Measure in Quantum Information Theory, Quantum
Inf. Comput. \href{https://doi.org/10.2478/qic-2025-0033}{{\bf 25},
598 (2025).} 

\bibitem{ZhangXieTao2025}
L. Zhang, B. Xie, and Y. Tao, Bargmann-invariant framework for local
unitary equivalence and entanglement, \pra
\href{https://doi.org/10.1103/s3mp-3kn6}{{\bf112}, 052426 (2025).}

\bibitem{Zhang2026}
L. Zhang, Marginal spectral distributions on regular bipartite
unitary orbits, arXiv:2608.30370 (2026).

\bibitem{ZhangXie2026}
L. Zhang and B. Xie, Insufficiency of ordinary marginal-word Bargmann invariants
for complete local-unitary orbit discrimination, \href{https://arxiv.org/abs/2608.30370}{arXiv:2609.11090}

\bibitem{ZinnJustinZuber2003}
P. Zinn-Justin and J.-B. Zuber, On some integrals over the $U(N)$
unitary group and their large $N$ limit, \jpa: Math. Gen.
\href{https://doi.org/10.1088/0305-4470/36/12/318}{{\bf 36}, 3173
(2003).}

\bibitem{Zuber2018}
J.-B. Zuber, Horn's problem and Harish-Chandra's integrals.
Probability density functions, Ann. Inst. Henri Poincar\'e D
\href{https://doi.org/10.4171/AIHPD/56}{{\bf 5}, 309 (2018).}

\bibitem{Zyczkowski1998}
K. \.{Z}yczkowski, P. Horodecki, A. Sanpera and M. Lewenstein,
Volume of the set of separable states, \pra
\href{https://doi.org/10.1103/PhysRevA.58.883}{{\bf 58}, 883
(1998).} 

\bibitem{Zyczkowski1999}
K. \.{Z}yczkowski, Volume of the set of separable states. II, \pra \href{https://doi.org/10.1103/PhysRevA.60.3496}{{\bf 60},
3496 (1999).}

\bibitem{ZyczkowskiSommers2001}
K. \.{Z}yczkowski and H.-J. Sommers, Induced measures in the space
of mixed quantum states, \jpa: Math. Gen.
\href{https://doi.org/10.1088/0305-4470/34/35/335}{{\bf 34}, 7111
(2001).}

\bibitem{ZyczkowskiSommers2003}
K. \.{Z}yczkowski and H.-J. Sommers, Hilbert--Schmidt volume of the
set of mixed quantum states, \jpa: Math. Gen.
\href{https://doi.org/10.1088/0305-4470/36/39/310}{{\bf 36}, 10115
(2003).} 



%\bibitem{Zyczkowski1998}
%K. \.{Z}yczkowski, P. Horodecki, A. Sanpera and M. Lewenstein,
%Volume of the set of separable states, Phys. Rev. A
%\href{https://doi.org/10.1103/PhysRevA.58.883}{{\bf 58}, 883
%(1998).} arXiv:quant-ph/9804024.
%
%\bibitem{Zyczkowski1999}
%K. \.{Z}yczkowski, Volume of the set of separable states. II, Phys.
%Rev. A \href{https://doi.org/10.1103/PhysRevA.60.3496}{{\bf 60},
%3496 (1999).} arXiv:quant-ph/9902050.
%
%\bibitem{Slater1999}
%P. B. Slater, {\it A priori} probabilities of separable quantum states, J. Phys. A: Math. Gen. \href{https://doi.org/10.1088/0305-4470/32/28/306}{{\bf 32}, 5261 (1999).} arXiv:quant-ph/9810026.
%
%\bibitem{Szarek2005}
%S. J. Szarek, Volume of separable states is super-doubly-exponentially small in the number of qubits, Phys. Rev. A \href{https://doi.org/10.1103/PhysRevA.72.032304}{{\bf 72}, 032304 (2005).} arXiv:quant-ph/0310061.
%
%\bibitem{Szarek2006}
%S. J. Szarek, I. Bengtsson and K. Życzkowski, On the structure of the body of states with positive partial transpose, J. Phys. A: Math. Gen. \href{https://doi.org/10.1088/0305-4470/39/5/L02}{{\bf 39}, L119 (2006).} arXiv:quant-ph/0509008.
%
%\bibitem{Aubrun2014}
%G. Aubrun, S. J. Szarek and D. Ye, Entanglement Thresholds for Random Induced States, Commun. Pure Appl. Math. \href{https://doi.org/10.1002/cpa.21460}{{\bf 67}, 129 (2014).} arXiv:1106.2264.
%
%\bibitem{Horodecki2009}
%R. Horodecki, P. Horodecki, M. Horodecki and K. Horodecki, Quantum entanglement, Rev. Mod. Phys. \href{https://doi.org/10.1103/RevModPhys.81.865}{{\bf 81}, 865 (2009).} arXiv:quant-ph/0702225.
%
%\bibitem{BengtssonZyczkowski2017}
%I. Bengtsson and K. \.{Z}yczkowski, {\it Geometry of Quantum States: An Introduction to Quantum Entanglement}, 2nd ed. (Cambridge University Press, Cambridge, 2017).
%
%\bibitem{Slater2007}
%P. B. Slater, Dyson indices and Hilbert--Schmidt separability functions and probabilities, J. Phys. A: Math. Theor. \href{https://doi.org/10.1088/1751-8113/40/47/017}{{\bf 40}, 14279 (2007).} arXiv:0704.3723.
%
%\bibitem{SlaterDunkl2012}
%P. B. Slater and C. F. Dunkl, Moment-based evidence for simple rational-valued Hilbert--Schmidt generic 2 × 2 separability probabilities, J. Phys. A: Math. Theor. \href{https://doi.org/10.1088/1751-8113/45/9/095305}{{\bf 45}, 095305 (2012).} arXiv:1109.2560.
%
%\bibitem{Slater2013}
%P. B. Slater, A concise formula for generalized two-qubit Hilbert--Schmidt separability probabilities, J. Phys. A: Math. Theor. \href{https://doi.org/10.1088/1751-8113/46/44/445302}{{\bf 46}, 445302 (2013).} arXiv:1301.6617.
%
%\bibitem{SlaterDunkl2015b}
%P. B. Slater and C. F. Dunkl, Generalized two-qubit whole and half Hilbert--Schmidt separability probabilities, J. Geom. Phys. \href{https://doi.org/10.1016/j.geomphys.2015.01.006}{{\bf 90}, 42 (2015).} arXiv:1404.1860.
%
%\bibitem{FeiJoynt2016}
%J. Fei and R. Joynt, Numerical Computations of Separability Probabilities, Rep. Math. Phys. \href{https://doi.org/10.1016/S0034-4877(16)30061-1}{{\bf 78}, 177 (2016).} arXiv:1409.1993.
%
%\bibitem{Slater2018}
%P. B. Slater, Master Lovas--Andai and equivalent formulas verifying the $8/33$ two-qubit Hilbert--Schmidt separability probability and companion rational-valued conjectures, Quantum Inf. Process. \href{https://doi.org/10.1007/s11128-018-1854-5}{{\bf 17}, 83 (2018).} arXiv:1701.01973.
%
%\bibitem{Shang2015}
%J. Shang, Y.-L. Seah, H. K. Ng, D. J. Nott and B.-G. Englert, Monte Carlo sampling from the quantum state space. I, New J. Phys. \href{https://doi.org/10.1088/1367-2630/17/4/043017}{{\bf 17}, 043017 (2015).} arXiv:1407.7805.
%
%\bibitem{Seah2015}
%Y.-L. Seah, J. Shang, H. K. Ng, D. J. Nott and B.-G. Englert, Monte Carlo sampling from the quantum state space. II, New J. Phys. \href{https://doi.org/10.1088/1367-2630/17/4/043018}{{\bf 17}, 043018 (2015).} arXiv:1407.7806.
%
%\bibitem{HuongKhoi2024}
%H. T. Huong and V. T. Khoi, Separability probability of two-qubit states, \jpa \href{https://doi.org/10.1088/1751-8121/ad8493}{{\bf 57}, 445304 (2024).}
%
%\bibitem{ZhangJiangXie2025}
%L. Zhang, X. Jiang and B. Xie, One Application of Duistermaat-Heckman Measure in Quantum Information Theory, Quantum Inf. Comput. \href{https://doi.org/10.2478/qic-2025-0033}{{\bf 25}, 598 (2025).} arXiv:2507.02369.
%
%\bibitem{MilzStrunz2015}
%S. Milz and W. T. Strunz, Volumes of conditioned bipartite state spaces, J. Phys. A: Math. Theor. \href{https://doi.org/10.1088/1751-8113/48/3/035306}{{\bf 48}, 035306 (2015).} arXiv:1408.3666.
%
%\bibitem{LovasAndai2017}
%A. Lovas and A. Andai, Invariance of separability probability over reduced states in 4 × 4 bipartite systems, J. Phys. A: Math. Theor. \href{https://doi.org/10.1088/1751-8121/aa7176}{{\bf 50}, 295303 (2017).} arXiv:1610.01410.
%
%\bibitem{Zanardi2001}
%P. Zanardi, Virtual Quantum Subsystems, Phys. Rev. Lett. \href{https://doi.org/10.1103/PhysRevLett.87.077901}{{\bf 87}, 077901 (2001).} arXiv:quant-ph/0103030.
%
%\bibitem{Zanardi2004}
%P. Zanardi, D. A. Lidar and S. Lloyd, Quantum Tensor Product Structures are Observable Induced, Phys. Rev. Lett. \href{https://doi.org/10.1103/PhysRevLett.92.060402}{{\bf 92}, 060402 (2004).} arXiv:quant-ph/0308043.
%
%\bibitem{Thirring2011}
%W. Thirring, R. A. Bertlmann, P. Köhler and H. Narnhofer, Entanglement or separability: the choice of how to factorize the algebra of a density matrix, Eur. Phys. J. D \href{https://doi.org/10.1140/epjd/e2011-20452-1}{{\bf 64}, 181 (2011).} arXiv:1106.3047.
%
%\bibitem{Che2023}
%X.-J. Che, Y.-H. Tao, Y.-H. Sheng, S.-H. Wu and S.-M. Fei, Trade-offs between coherence and mixedness and their evolution under quantum noise channels, Results Phys. \href{https://doi.org/10.1016/j.rinp.2023.106794}{{\bf 52}, 106794 (2023).}
%
%\bibitem{KusZyczkowski2001}
%M. Ku\'{s} and K. \.{Z}yczkowski, Geometry of entangled states,
%Phys. Rev. A \href{https://doi.org/10.1103/PhysRevA.63.032307}{{\bf
%63}, 032307 (2001).} arXiv:quant-ph/0006068.
%
%\bibitem{Verstraete2001}
%F. Verstraete, K. Audenaert and B. De Moor, Maximally entangled mixed states of two qubits, Phys. Rev. A \href{https://doi.org/10.1103/PhysRevA.64.012316}{{\bf 64}, 012316 (2001).} arXiv:quant-ph/0011110.
%
%\bibitem{IshizakaHiroshima2000}
%S. Ishizaka and T. Hiroshima, Maximally entangled mixed states under nonlocal unitary operations in two qubits, Phys. Rev. A \href{https://doi.org/10.1103/PhysRevA.62.022310}{{\bf 62}, 022310 (2000).} arXiv:quant-ph/0003023.
%
%\bibitem{GurvitsBarnum2002}
%L. Gurvits and H. Barnum, Largest separable balls around the maximally mixed bipartite quantum state, Phys. Rev. A \href{https://doi.org/10.1103/PhysRevA.66.062311}{{\bf 66}, 062311 (2002).} arXiv:quant-ph/0204159.
%
%\bibitem{Hildebrand2007}
%R. Hildebrand, Positive partial transpose from spectra, Phys. Rev. A \href{https://doi.org/10.1103/PhysRevA.76.052325}{{\bf 76}, 052325 (2007).} arXiv:quant-ph/0502170.
%
%\bibitem{Johnston2013}
%N. Johnston, Separability from spectrum for qubit-qudit states, Phys. Rev. A \href{https://doi.org/10.1103/PhysRevA.88.062330}{{\bf 88}, 062330 (2013).} arXiv:1309.2006.
%
%\bibitem{Arunachalam2015}
%S. Arunachalam, N. Johnston and V. Russo, Is absolute separability determined by the partial transpose?, Quantum Inf. Comput. {\bf 15}, 694 (2015), arXiv:1405.5853.
%
%\bibitem{Jivulescu2015}
%M. A. Jivulescu, N. Lupa, I. Nechita and D. Reeb, Positive reduction from spectra, Linear Algebra Appl. \href{https://doi.org/10.1016/j.laa.2014.11.031}{{\bf 469}, 276 (2015).} arXiv:1406.1277.
%
%\bibitem{SerranoEnsastiga2023}
%E. Serrano-Ens\'{a}stiga and J. Martin, Maximum entanglement of
%mixed symmetric states under unitary transformations, SciPost Phys.
%\href{https://doi.org/10.21468/SciPostPhys.15.3.120}{{\bf 15}, 120
%(2023).} arXiv:2112.05102.
%
%\bibitem{Slater2009}
%P. B. Slater, Eigenvalues, separability and absolute separability of two-qubit states, J. Geom. Phys. \href{https://doi.org/10.1016/j.geomphys.2008.08.008}{{\bf 59}, 17 (2009).} arXiv:0805.0267.
%
%\bibitem{KhvedelidzeTorosyan2016}
%A. Khvedelidze and A. Torosyan, Spectrum and separability of mixed 2-qubit X-states, arXiv:1609.06209 (2016).
%
%\bibitem{Hall1998}
%M. J. Hall, Random quantum correlations and density operator distributions, Phys. Lett. A \href{https://doi.org/10.1016/S0375-9601(98)00190-X}{{\bf 242}, 123 (1998).} arXiv:quant-ph/9802052.
%
%\bibitem{ZyczkowskiSommers2001}
%K. \.{Z}yczkowski and H.-J. Sommers, Induced measures in the space
%of mixed quantum states, J. Phys. A: Math. Gen.
%\href{https://doi.org/10.1088/0305-4470/34/35/335}{{\bf 34}, 7111
%(2001).} arXiv:quant-ph/0012101.
%
%\bibitem{SommersZyczkowski2003}
%H.-J. Sommers and K. \.{Z}yczkowski, Bures volume of the set of
%mixed quantum states, J. Phys. A: Math. Gen.
%\href{https://doi.org/10.1088/0305-4470/36/39/308}{{\bf 36}, 10083
%(2003).} arXiv:quant-ph/0304041.
%
%\bibitem{Slater2021}
%P. B. Slater, Quasirandom estimations of two-qubit operator-monotone-based separability probabilities, Int. J. Quantum Inf. \href{https://doi.org/10.1142/S021974992040002X}{{\bf 19}, 2040002 (2021).} arXiv:1910.07937.
%
%\bibitem{Christandl2014}
%M. Christandl, B. Doran, S. Kousidis and M. Walter, Eigenvalue Distributions of Reduced Density Matrices, Commun. Math. Phys. \href{https://doi.org/10.1007/s00220-014-2144-4}{{\bf 332}, 1 (2014).} arXiv:1204.0741.
%
%\bibitem{Zhang2026}
%L. Zhang, Marginal spectral distributions on regular bipartite unitary orbits, arXiv:2608.30370 (2026).
%
%\bibitem{ZhangXiang2017}
%L. Zhang and H. Xiang, Average entropy of a subsystem over a global unitary orbit of a mixed bipartite state, Quantum Inf. Process. \href{https://doi.org/10.1007/s11128-017-1570-6}{{\bf 16}, 112 (2017).} arXiv:1509.00211.
%
%\bibitem{ZhangJiangWu2019}
%L. Zhang, Y. Jiang and J. Wu, Duistermaat--Heckman measure and the mixture of quantum states, J. Phys. A: Math. Theor. \href{https://doi.org/10.1088/1751-8121/ab5297}{{\bf 52}, 495203 (2019).} arXiv:1810.02630.
%
%\bibitem{Aubrun2012}
%G. Aubrun, Partial transposition of random states and non-centered semicircular distributions, Random Matrices Theory Appl. \href{https://doi.org/10.1142/S2010326312500013}{{\bf 1}, 1250001 (2012).}
%
%\bibitem{BanicaNechita2013}
%T. Banica and I. Nechita, Asymptotic eigenvalue distributions of block-transposed Wishart matrices, J. Theor. Probab. \href{https://doi.org/10.1007/s10959-012-0409-4}{{\bf 26}, 855 (2013).}
%
%\bibitem{HarishChandra1957}
%Harish-Chandra, Differential operators on a semisimple Lie algebra, Amer. J. Math. \href{https://doi.org/10.2307/2372387}{{\bf 79}, 87 (1957).}
%
%\bibitem{ItzyksonZuber1980}
%C. Itzykson and J.-B. Zuber, The planar approximation. II, J. Math. Phys. \href{https://doi.org/10.1063/1.524438}{{\bf 21}, 411 (1980).}
%
%\bibitem{SlaterDunkl2015}
%P. B. Slater and C. F. Dunkl, Formulas for Rational-Valued Separability Probabilities of Random Induced Generalized Two-Qubit States, Adv. Math. Phys. \href{https://doi.org/10.1155/2015/621353}{{\bf 2015}, 621353 (2015).} arXiv:1411.2561.
%
%\bibitem{Slater2019}
%P. B. Slater, Numerical and exact analyses of Bures and Hilbert--Schmidt separability and PPT probabilities, Quantum Inf. Process. \href{https://doi.org/10.1007/s11128-019-2431-2}{{\bf 18}, 312 (2019).} arXiv:1901.09889.
%
%\bibitem{Peres1996}
%A. Peres, Separability Criterion for Density Matrices, Phys. Rev. Lett. \href{https://doi.org/10.1103/PhysRevLett.77.1413}{{\bf 77}, 1413 (1996).} arXiv:quant-ph/9604005.
%
%\bibitem{Horodecki1996}
%M. Horodecki, P. Horodecki and R. Horodecki, Separability of mixed states: necessary and sufficient conditions, Phys. Lett. A \href{https://doi.org/10.1016/S0375-9601(96)00706-2}{{\bf 223}, 1 (1996).} arXiv:quant-ph/9605038.
%
%\bibitem{SanperaTarrachVidal1998}
%A. Sanpera, R. Tarrach and G. Vidal, Local description of quantum inseparability, Phys. Rev. A \href{https://doi.org/10.1103/PhysRevA.58.826}{{\bf 58}, 826 (1998).} arXiv:quant-ph/9801024.
%
%\bibitem{Privalov1950}
%I.I. Privalov, Boundary Properties of Analytic Functions, GITTL, Moscow (1950).
%
%\bibitem{Muskhelishvili1972}
%N.I. Muskhelishvili, Singular Integral Equations, Noordhoff, Groningen (1972).
%
%
%\bibitem{Augusiak2008}
%R. Augusiak, M. Demianowicz and P. Horodecki, Universal observable detecting all two-qubit entanglement and determinant-based separability tests, Phys. Rev. A \href{https://doi.org/10.1103/PhysRevA.77.030301}{{\bf 77}, 030301 (2008).} arXiv:quant-ph/0604109.
%
%
%\bibitem{HillWootters1997}
%S. Hill and W. K. Wootters, Entanglement of a Pair of Quantum Bits, Phys. Rev. Lett. \href{https://doi.org/10.1103/PhysRevLett.78.5022}{{\bf 78}, 5022 (1997).} arXiv:quant-ph/9703041.
%
%\bibitem{Wootters1998}
%W. K. Wootters, Entanglement of Formation of an Arbitrary State of Two Qubits, Phys. Rev. Lett. \href{https://doi.org/10.1103/PhysRevLett.80.2245}{{\bf 80}, 2245 (1998).} arXiv:quant-ph/9709029.
%
%\bibitem{ZhangXieTao2025}
%L. Zhang, B. Xie, and Y. Tao, Bargmann-invariant framework for local unitary equivalence and entanglement, Phys. Rev. A \href{https://doi.org/10.1103/s3mp-3kn6}{{\bf112}, 052426 (2025).}
%
%
%\bibitem{Elben2020}
%A. Elben, R. Kueng, H.-Y. Huang, R. v. Bijnen, C. Kokail, M. Dalmonte, P. Calabrese, B. Kraus, J. Preskill, P. Zoller and B. Vermersch, Mixed-State Entanglement from Local Randomized Measurements, Phys. Rev. Lett. \href{https://doi.org/10.1103/PhysRevLett.125.200501}{{\bf 125}, 200501 (2020).} arXiv:2007.06305.
%
%\bibitem{YuImaiGuhne2021}
%X.-D. Yu, S. Imai and O. Gühne, Optimal Entanglement Certification from Moments of the Partial Transpose, Phys. Rev. Lett. \href{https://doi.org/10.1103/PhysRevLett.127.060504}{{\bf 127}, 060504 (2021).} arXiv:2103.06897.
%
%\bibitem{Zhang2023}
%L. Zhang, Y. Shen, H. Xiang, Q. Qian and B. Li, Visualization of all two-qubit states via partial-transpose moments, Phys. Rev. A \href{https://doi.org/10.1103/PhysRevA.108.012414}{{\bf 108}, 012414 (2023).} arXiv:2307.05305.
%
%\bibitem{ZhangXie2026}
%L. Zhang and B. Xie, Bargmann invariants are insufficient for complete local-unitary orbit discrimination, arXiv:2609.11090 (2026).
%
%\bibitem{VidalTarrach1999}
%G. Vidal and R. Tarrach, Robustness of entanglement, Phys. Rev. A \href{https://doi.org/10.1103/PhysRevA.59.141}{{\bf 59}, 141 (1999).} arXiv:quant-ph/9806094.
%
%\bibitem{Braunstein1999}
%S. L. Braunstein, C. M. Caves, R. Jozsa, N. Linden, S. Popescu and R. Schack, Separability of Very Noisy Mixed States and Implications for NMR Quantum Computing, Phys. Rev. Lett. \href{https://doi.org/10.1103/PhysRevLett.83.1054}{{\bf 83}, 1054 (1999).} arXiv:quant-ph/9811018.
%
%\bibitem{BarangerMello1994}
%H. U. Baranger and P. A. Mello, Mesoscopic transport through chaotic cavities: a random {$S$}-matrix theory approach, Phys. Rev. Lett. \href{https://doi.org/10.1103/PhysRevLett.73.142}{{\bf 73}, 142 (1994).} arXiv:cond-mat/9403056.
%
%\bibitem{Forrester2006}
%P. J. Forrester, Quantum conductance problems and the Jacobi ensemble, J. Phys. A: Math. Gen. \href{https://doi.org/10.1088/0305-4470/39/22/004}{{\bf 39}, 6861 (2006).} arXiv:math-ph/0601024.
%
%\bibitem{VidalWerner2002}
%G. Vidal and R. F. Werner, Computable measure of entanglement, Phys. Rev. A \href{https://doi.org/10.1103/PhysRevA.65.032314}{{\bf 65}, 032314 (2002).}
%
%\bibitem{ZhangLin}
%L. Zhang, Matrix integrals over unitary groups: An application of Schur-Weyl duality, \href{https://arxiv.org/abs/1408.3782}{arXiv:1408.3782v6}
%
%\bibitem{ZinnJustinZuber2003}
%P. Zinn-Justin and J.-B. Zuber, On some integrals over the $U(N)$ unitary group and their large $N$ limit, J. Phys. A \href{https://doi.org/10.1088/0305-4470/36/12/318}{{\bf 36}, 3173 (2003).}
%
%\bibitem{Zeilberger1990}
%D. Zeilberger, A holonomic systems approach to special functions identities, J. Comput. Appl. Math. \href{https://doi.org/10.1016/0377-0427(90)90042-X}{{\bf 32}, 321 (1990).}
%
%\bibitem{AlmkvistZeilberger1990}
%G. Almkvist and D. Zeilberger, The method of differentiating under the integral sign, J. Symb. Comput. \href{https://doi.org/10.1016/S0747-7171(08)80159-9}{{\bf 10}, 571 (1990).}
%
%\bibitem{Chyzak2000}
%F. Chyzak, An extension of Zeilberger's fast algorithm to general holonomic functions, Discrete Math. \href{https://doi.org/10.1016/S0012-365X(99)00259-9}{{\bf 217}, 115 (2000).}
%
%\bibitem{BostanLairezSalvy2013}
%A. Bostan, P. Lairez and B. Salvy, Creative telescoping for rational functions using the Griffiths--Dwork method, in {\it Proceedings of ISSAC 2013} (ACM, New York, 2013), p.~93, \href{https://doi.org/10.1145/2465506.2465935}{doi:10.1145/2465506.2465935}.
%
%\bibitem{Lairez2016}
%P. Lairez, Computing periods of rational integrals, Math. Comp. \href{https://doi.org/10.1090/mcom/3054}{{\bf 85}, 1719 (2016).} arXiv:1404.5069.
%
%\bibitem{ChenKauersKoutschan2016}
%S. Chen, M. Kauers and C. Koutschan, Reduction-based creative telescoping for algebraic functions, in {\it Proceedings of ISSAC 2016} (ACM, New York, 2016), p.~175, arXiv:1602.00424.
%
%\bibitem{Bostan2018}
%A. Bostan, F. Chyzak, P. Lairez and B. Salvy, Generalized Hermite reduction, creative telescoping and definite integration of D-finite functions, in {\it Proceedings of ISSAC 2018} (ACM, New York, 2018), p.~95, \href{https://doi.org/10.1145/3208976.3208992}{doi:10.1145/3208976.3208992}.
%
%\bibitem{ZyczkowskiSommers2003}
%K. \.{Z}yczkowski and H.-J. Sommers, Hilbert--Schmidt volume of the
%set of mixed quantum states, J. Phys. A: Math. Gen.
%\href{https://doi.org/10.1088/0305-4470/36/39/310}{{\bf 36}, 10115
%(2003).} arXiv:quant-ph/0302197.
%
%\bibitem{Slater2018b}
%P. B. Slater, Formulas for Generalized Two-Qubit Separability Probabilities, Adv. Math. Phys. \href{https://doi.org/10.1155/2018/9365213}{{\bf 2018}, 9365213 (2018).} arXiv:1609.08561.
%
%\bibitem{KhvedelidzeRogojin2018}
%A. Khvedelidze and I. Rogojin, On the generation of random ensembles of qubits and qutrits: computing separability probabilities for fixed rank states, EPJ Web Conf. \href{https://doi.org/10.1051/epjconf/201817302010}{{\bf 173}, 02010 (2018).} arXiv:1708.07846.
%
%\bibitem{Osipov2010}
%V. A. Osipov, H.-J. Sommers and K. Życzkowski, Random Bures mixed states and the distribution of their purity, J. Phys. A: Math. Theor. \href{https://doi.org/10.1088/1751-8113/43/5/055302}{{\bf 43}, 055302 (2010).} arXiv:0909.5094.
%
%\bibitem{Slater2005}
%P. B. Slater, Silver mean conjectures for 15-dimensional volumes and 14-dimensional hyperareas of the separable two-qubit systems, J. Geom. Phys. \href{https://doi.org/10.1016/j.geomphys.2004.04.011}{{\bf 53}, 74 (2005).} arXiv:quant-ph/0308037.
%
%\bibitem{BessenrodtBowman2023}
%C. Bessenrodt and C. Bowman, Splitting Kronecker squares, 2-decomposition numbers, Catalan combinatorics, and the Saxl conjecture, Algebr. Comb. \href{https://doi.org/10.5802/alco.294}{{\bf 6}, 863 (2023).}
%
%\bibitem{DuistermaatHeckman1982}
%J. J. Duistermaat and G. J. Heckman, On the variation in the cohomology of the symplectic form of the reduced phase space, Invent. Math. \href{https://doi.org/10.1007/BF01399506}{{\bf 69}, 259 (1982).}
%
%\bibitem{Zuber2018}
%J.-B. Zuber, Horn's problem and Harish-Chandra's integrals. Probability density functions, Ann. Inst. Henri Poincar\'e D \href{https://doi.org/10.4171/AIHPD/56}{{\bf 5}, 309 (2018).}
%
%\bibitem{CoquereauxMcSwiggenZuber2019}
%R. Coquereaux, C. McSwiggen and J.-B. Zuber, Revisiting Horn's problem, J. Stat. Mech. \href{https://doi.org/10.1088/1742-5468/ab3bc2}{(2019) 094018.}
%
%\bibitem{Che2026}
%X. Che, H. Wu, Y. Yuan and C. Yu, QEncodeBench: Can large language models encode classical problems into verified quantum oracles?, arXiv:2609.20319 (2026).
%
%\bibitem{Simon1995}
%B. Simon, Spectral analysis of rank one perturbations and applications, in {\it Mathematical Quantum Theory II: Schr\"odinger Operators}, CRM Proceedings and Lecture Notes {\bf 8} (American Mathematical Society, Providence, 1995), p.~109, \href{https://doi.org/10.1090/crmp/008/04}{doi:10.1090/crmp/008/04}.
%
%\bibitem{Makhlin2002}
%Y. Makhlin, Nonlocal Properties of Two-Qubit Gates and Mixed States, and the Optimization of Quantum Computations, Quantum Inf. Process. \href{https://doi.org/10.1023/A:1022144002391}{{\bf 1}, 243 (2002).} arXiv:quant-ph/0002045.
%
%\bibitem{Macdonald1995}
%I. G. Macdonald, {\it Symmetric Functions and Hall Polynomials}, 2nd ed. (Oxford University Press, Oxford, 1995).
%
%\bibitem{Constantine1996}
%G.M. Constantine and T.H. Savits, A multivariate Faa di Bruno formula with applications, \href{https://www.jstor.org/stable/2155187}{{\bf 348}, 503-520 (1996).}

\end{thebibliography}
\end{document}